\documentclass[11pt,a4paper]{article}

\usepackage[font=small,labelfont=bf,labelsep=period]{caption}
\usepackage{jheppub}

\usepackage[T1]{fontenc}
\usepackage{fix-cm}
\usepackage{lmodern}
\usepackage{mathtools}
\usepackage[mathscr]{euscript}
\usepackage{empheq}
\usepackage{physics}
\usepackage{bbm}
\usepackage{bm}
\usepackage{hhline}
\usepackage{tensor}
\usepackage{tikz}
\usepackage{xcolor}
\usepackage{pifont}
\usepackage{latexsym}
\usepackage{slashed}
\usepackage{multirow}
\usepackage{float}
\usepackage{afterpage}
\usepackage{placeins}
\usepackage{booktabs}
\usepackage{amsthm}
\usepackage{amssymb}
\usetikzlibrary{arrows.meta}
\usepackage{tabularx}
\usepackage{breqn}
\usepackage{extarrows}
\usepackage{makecell}
\usepackage{enumitem}

\usepackage[nameinlink,noabbrev]{cleveref}
\usepackage{bookmark}
\usepackage{booktabs,longtable,array}
\usepackage{listings}

\makeatletter
\newcommand*{\rom}[1]{\expandafter\@slowromancap\romannumeral #1@}
\makeatother
\newcommand{\ii}{\mathrm i}

\newcommand{\cA}{\mathcal{A}}
\newcommand{\cB}{\mathcal{B}}

\newcommand{\AdS}{{\rm AdS}}

\newcommand{\U}{{\rm U}}

\newcommand{\Hilb}{\operatorname{Hilb}}

\newcolumntype{Y}{>{\raggedright\arraybackslash}X}
\newcommand{\C}{\mathbb C}
\newcommand{\Ad}{\operatorname{Ad}}
\newcommand{\Sym}{\operatorname{Sym}}

\newcommand{\Tor}{\operatorname{Tor}}

\newcommand{\zv}{\bm z}
\newcommand{\wv}{\bm w}
\newcommand{\pd}{\operatorname{pd}}
\newcommand{\depth}{\operatorname{depth}}

\newcommand{\Hom}{\operatorname{Hom}}
\newcommand{\Spec}{\operatorname{Spec}}
\newcommand{\Proj}{\operatorname{Proj}}
\newcommand{\CT}{\operatorname{CT}}

\newcommand{\g}{\mathfrak g}
\newcommand{\hsop}{\textsc{hsop}}
\newcommand{\jvec}{\bm j}
\newcommand{\svec}{\bm s}

\newcommand{\one}{\mathbf 1}

\newcommand{\gl}{\mathfrak{gl}}

\newtheorem{proposition}{Proposition}
\newtheorem{conjecture}{Conjecture}

\newtheorem{lemma}{Lemma}
\newtheorem{theorem}{Theorem}

\definecolor{positiveGreen}{RGB}{45,138,72}
\definecolor{specialYellow}{RGB}{247,193,72}
\definecolor{negativeRed}{RGB}{202,62,62}
\definecolor{gridGray}{RGB}{205,211,217}
\definecolor{axisGray}{RGB}{55,62,68}

\tikzset{
	lattice grid/.style={
		draw=gridGray,
		line width=0.45pt
	},
	lattice axis/.style={
		draw=axisGray,
		line width=0.9pt,
		-{Latex[length=2.4mm,width=1.7mm]}
	},
	lattice point/.style={
		circle,
		minimum size=10.8mm,
		inner sep=0pt,
		line width=0.7pt,
		font=\sffamily\scriptsize\bfseries
	},
	legend point/.style={
		circle,
		minimum size=5.6mm,
		inner sep=0pt,
		line width=0.65pt
	}
}

\title{	The fate of Hironaka decomposition in boson–fermion matrix models }

\author{Xuao Zhang}

\affiliation{University of Chinese Academy of Sciences, Beijing 100190, China}

\emailAdd{zhangxuao@ucas.ac.cn}

\abstract{We study $U(N)$ matrix quantum mechanics with $b$ bosonic and $f$ fermionic adjoint matrices. For $N\geq3$ and $b\geq2$, we prove that the singlets form independent towers of bosonic primary excitations above finitely many seed states (secondary invariants) if and only if $b\geq f+2$. Reflection of the Hilbert series numerator in boson number determines exactly which sectors of fixed fermion number admit a secondary basis. At large $N$ and fixed $b$, the smallest purely bosonic secondary basis contains $\exp\{[(b-1)^2/(12b)+o(1)]N^3\}$ states. Yet for any homogeneous choice of primaries, the secondaries alone reproduce the full leading $N^2$ entropy of singlets up to boson number $\alpha N^2$ for every fixed $\alpha>0$. We also discuss properties of the charge distributions of the secondaries and syzygies. }
\renewcommand{\afterTocRuleSpace}{\clearpage}

\newcommand{\papertocdepth}[1]{%
  \setcounter{tocdepth}{#1}%
  \addtocontents{toc}{\protect\setcounter{tocdepth}{#1}}%
}

\makeatletter
\newcommand{\paperpart}[1]{%
  \clearpage
  \refstepcounter{part}%
  \def\@currentlabelname{#1}%
  \addcontentsline{toc}{part}{\partname~\thepart\texorpdfstring{\quad\protect\normalsize}{ }#1}%
  {\centering\bfseries\Large\partname~\thepart\par\nobreak
   \smallskip\large #1\par}\nobreak
}
\makeatother

\begin{document}
\maketitle
\papertocdepth{2}
\flushbottom

\section{Introduction}
\label{sec:intro}

At large \(N\) and fixed charges, the number of traces in a gauge-invariant operator has a simple interpretation in the AdS/CFT correspondence~\cite{Maldacena1998LargeN,GubserKlebanovPolyakov1998Correlators,Witten1998Holography}. Single traces create single-string states, and their products build up the perturbative string Fock space. At finite \(N\), a single trace can be a linear combination of products of shorter traces. The restriction to \(N\) colors has a particularly direct bulk interpretation in the half-BPS sector of \(\mathcal N=4\) super Yang--Mills theory. A subdeterminant of a complex scalar can antisymmetrize at most \(N\) color indices, in accord with the upper bound on the angular momentum of a sphere giant graviton~\cite{McGreevyEtAl:2000Giant,BalasubramanianEtAl:2002Giant}. How much of the Fock space description survives once we impose all the trace relations? We address this question for matrix oscillators with both bosonic and fermionic species.

This question arises naturally in collective field theory, where the gauge invariants themselves serve as dynamical variables~\cite{Jevicki:1979mb,deMelloKoch:2002nq}. In a matrix model the collective variables are traces of words in the matrices, often called loops~\cite{deMelloKoch:2025ngs}. Consider a single bosonic creation matrix \(X\). The Cayley--Hamilton identity expresses every \(\Tr X^k\) with \(k>N\) as a polynomial in \(\Tr X,\ldots,\Tr X^N\). Arbitrary monomials in these \(N\) traces acting on the vacuum give a basis of singlets. With several matrices, eliminating long traces generally leaves relations among products of the shorter ones~\cite{procesi1976invariant}. Which loops can we still excite independently at finite $N$?

Several approaches tell us which states survive at a given charge. In the half-BPS sector, Schur polynomials give an orthogonal basis in which the rank constraint simply excludes Young diagrams with more than \(N\) rows~\cite{Corley:2001zk}. Restricted Schur polynomials extend the construction to several matrices, including fermions~\cite{Bhattacharyya:2008rb,deMelloKoch:2012sie}, and have been used to describe open strings attached to giant gravitons~\cite{KochSmolicSmolic:2007Giants}. To count states we can instead impose Gauss's law by integrating over the gauge holonomy around the thermal circle~\cite{Sundborg:1999ue,Aharony:2003sx,Kristensson:2020nly}. Trace relations then constrain the partition function~\cite{KochJevickiZheng:2026Thermal}. Beyond constructing a basis at each fixed charge, we would like to know whether the entire singlet Hilbert space can be generated from a finite set of states by repeated and independent action of a common set of gauge-invariant creation operators.

For \(b\) bosonic matrices transforming in the adjoint of \(U(N)\), the Hironaka decomposition gives a remarkably simple answer~\cite{deMelloKoch:2025ngs,deMelloKoch:2025rkw,deMelloKochEtAl:2026Lectures}. We can choose algebraically independent bosonic invariants \(p_1,\ldots,p_D\), the \emph{primaries}, and a finite set of operators \(\eta_\alpha\), the \emph{secondaries}, including the identity, such that every singlet of definite charge has a unique expansion
\[
 |\Phi\rangle=\sum_\alpha P_\alpha(p_1,\ldots,p_D)\,\eta_\alpha|0\rangle .
\]
Each \(P_\alpha\) is a polynomial in the primaries. Thus the states \(p_1^{n_1}\cdots p_D^{n_D}\eta_\alpha|0\rangle\) form a basis, with no upper bound on any \(n_r\). Every seed supports the same tower of excitations: a primary of degree \(d_r\) adds \(d_r\) bosons irrespective of the seed on which it acts. For \(b\geq2\) the number of primaries is \(D=bN^2-(N^2-1)=(b-1)N^2+1\): a generic configuration has \(N^2-1\) independent color rotations~\cite{deMelloKoch:2025qeq}. The stronger statement that these towers span the singlet space \emph{without overlap} follows from the Hochster--Roberts theorem for bosonic polynomial invariants~\cite{hochster1974rings}. Here independence means linear independence of the states, not orthogonality or the absence of mixing under time evolution.

This organization suggests that the primaries create perturbative excitations, while heavy secondaries may describe distinct nonperturbative backgrounds on which these excitations propagate~\cite{deMelloKoch:2025qeq,deMelloKoch:2025rkw}. In low-rank matrix integrals secondaries distinguish branches with the same primary data. For actions depending only on the primaries, these branches can give rise to additional saddles~\cite{deMelloKochRodrigues2026secondary,deMelloKochEtAl:2026Resurgence}. Yet some secondaries are surprisingly light. At fixed \(b\geq2\), the number of cyclic words grows exponentially with their length, whereas only \(D\) directions can be primary. With single-trace primaries one therefore needs a nontrivial secondary already by length \(O(\log N)\), well before the first finite-\(N\) trace identity~\cite{deMelloKochRudraMahu2026Overcrowding}. A light operator can behave like a new oscillator at low occupation even though sufficiently high powers of it generate no new independent seeds~\cite{deMelloKoch:2025rkw}.

Which of these seeds account for the entropy at a given energy? For two bosonic matrices, de Mello Koch, Kim and Van Zyl found exponentially many secondaries below a cutoff of order \(N^2\) in boson number~\cite{deMelloKoch:2025qeq}. The total size of a secondary basis depends on the choice of primaries, and the charge of the lightest nontrivial seed tells us little about that of a typical one. Consider bosonic oscillators of frequency \(m\) and count states up to excitation energy \(E=\alpha mN^2\), with \(\alpha>0\) fixed. If we count only the seeds below this cutoff, do we recover the leading \(O(N^2)\) entropy of all singlets in the same window? Does the answer depend on the choice of primaries? We show in section~\ref{subsubsec:color-counts} that for any fixed \(b\geq2\) the seeds alone reproduce the full \(N^2\) term in the entropy, independently of the choice of homogeneous primaries.

Can we still organize the states into independent towers when we add fermions? Adjoint fermions are essential in the BFSS and BMN matrix models~\cite{BanksEtAl:1997BFSS,BerensteinEtAl:2002BMN}. At finite \(N\), trace relations enter both the construction of BPS operators and the evaluation of supersymmetric indices~\cite{Choi:2023vdm,Eleftheriou:2026yct}. Trace and Schur bases are known for a single fermionic matrix~\cite{Berenstein:2019esh}, and fermionic extensions of the Cayley--Hamilton identities have been studied for mixed systems~\cite{Eleftheriou:2026yct,Procesi:2026rnu}. Hironaka decompositions are known for commuting bosonic matrices~\cite{deMelloKochEtAl:2025Collective}. For diagonal matrices, Gadde, Raj and Tomar proved that the towers remain independent for \(b\geq1\) bosonic and \(f\geq0\) fermionic species~\cite[section~3 and appendix~A]{GaddeRajTomar2026Hironaka}. We study the full finite-\(N\) singlet space of \(b\) bosonic and \(f\) fermionic adjoint creation matrices without imposing commutativity or a supercharge constraint.

If all fermionic modes were color singlets, each allowed occupation would simply give another copy of the bosonic singlet space. This is exactly what happens for the free traces \(\Tr\psi_a\). For the traceless modes the situation is different. If \(\mathcal H_B\) and \(\mathcal H_F\) are the bosonic and fermionic Fock spaces before the color projection, Gauss's law requires only the \emph{total} color to vanish:
\[
 \mathcal H_{\rm singlet}=(\mathcal H_B\otimes\mathcal H_F)^{U(N)}
 \supseteq \mathcal H_B^{U(N)}\otimes\mathcal H_F^{U(N)} .
\]
For example, \(\Tr(X\Psi)\) pairs the traceless component of \(X\) with a traceless fermion \(\Psi\). Neither component is a singlet. A fermionic color multiplet contributes to the singlet space only if the bosons can supply its dual representation. The Pauli principle leaves finitely many fermionic multiplets. For each one, invariant theory guarantees that a finite set of bosonic dressings generates all the others by multiplication with the primaries (section~\ref{subsec:no-new-krull-directions}). Does each singlet have a unique expansion in these seeds? If so, we can ask how the boson and fermion numbers of a uniformly chosen seed are correlated. If the towers overlap, we must first understand what the charge distribution counts.

To see what can go wrong, distinguish two kinds of trace relations. In the bosonic theory products of secondaries satisfy~\cite{deMelloKoch:2025rkw}
\[
 \eta_\alpha\eta_\beta=\sum_\gamma C_{\alpha\beta}^{\ \ \gamma}(\boldsymbol p)\,\eta_\gamma .
\]
This multiplication rule limits the independent powers of a secondary, but leaves its entire tower of primary excitations intact. In the mixed model, choose a minimal set of homogeneous seeds \(g_\alpha\) that generate all singlets over the bosonic primary ring. A different kind of relation can now occur:
\[
 \sum_\alpha P_\alpha(\boldsymbol p)\,g_\alpha=0,
 \qquad \text{with some }P_\alpha\ne0 .
\]
For a homogeneous relation, a nonzero constant term in \(P_\alpha\) would let us solve for \(g_\alpha\) in terms of the other seeds. Minimality therefore forces all constant terms to vanish. We need every seed, yet some of their primary excitations are linearly dependent.

Consider first a redundant trace. With one bosonic matrix \(X\) and one traceless fermionic matrix \(\Psi\) at \(N=2\), Cayley--Hamilton gives
\[
 \Tr(\Psi X^2)=\Tr(X)\Tr(\Psi X).
\]
We can discard the longer trace as a seed. The four operators in \eqref{eq:one-one-representatives} generate independent towers under \(\Tr X\) and \(\Tr X^2\).

Now take two bosonic matrices and one fermionic species at \(N=3\). A single traceless fermion transforms in the \(\mathbf 8\) of \(SU(3)\) and its towers are independent. Two identical fermions occupy \(\Lambda^2\mathbf 8=\mathbf 8\oplus\mathbf{10}\oplus\overline{\mathbf{10}}\). In the two new channels even a minimal set of seeds gives overlapping towers. No change of bosonic primaries removes the obstruction, but adding a third bosonic matrix does.

What does this overlap look like in a partition function? Suppose we first count all towers as independent. An independent relation removes one state, and its primary multiples require further subtractions. Factoring out the primary excitations reduces this family of subtractions to a single negative monomial in the numerator. This sign has nothing to do with fermion parity: every singlet enters the thermal trace with positive weight. If a new seed starts at the same charges, it can mask the subtraction. We need a test that goes beyond the sign of an individual coefficient.

A clue comes from the \(\mathfrak{su}(2|3)\) sector of free \(\mathcal N=4\) super Yang--Mills theory, with three scalar and two fermionic letters. At small \(N\), Kristensson and Wilhelm found that its numerators lack the reflection symmetry of the purely bosonic sector~\cite[section~4.1]{Kristensson:2020nly}. Their thermal partition function weights a scalar by \(z\) and a fermion by \(z^{3/2}\). We keep the two fugacities independent and factor out the free fermion traces. We can then test reflection in boson number at each fixed number of traceless fermions. Does the first loss of reflection locate the first overlap between towers? The same bosonic dressings can be probed by replacing the fermions with a static color source~\cite[section~3.3]{Maldacena:2018gauge}, linking the relations to thermal Polyakov loop moments in a purely bosonic model.

\subsection{Summary of results}
\label{sec:intro:summary}

Part~\ref{part:singlets} asks when bosonic primaries generate independent towers of singlets. Part~\ref{part:charges} uses the charge distribution to determine which towers dominate the thermal trace and what the signed count reveals about relations between towers.

\medskip
\noindent\textbf{Part~\ref{part:singlets}. Gauge invariants, trace relations, and Hironaka decomposition}

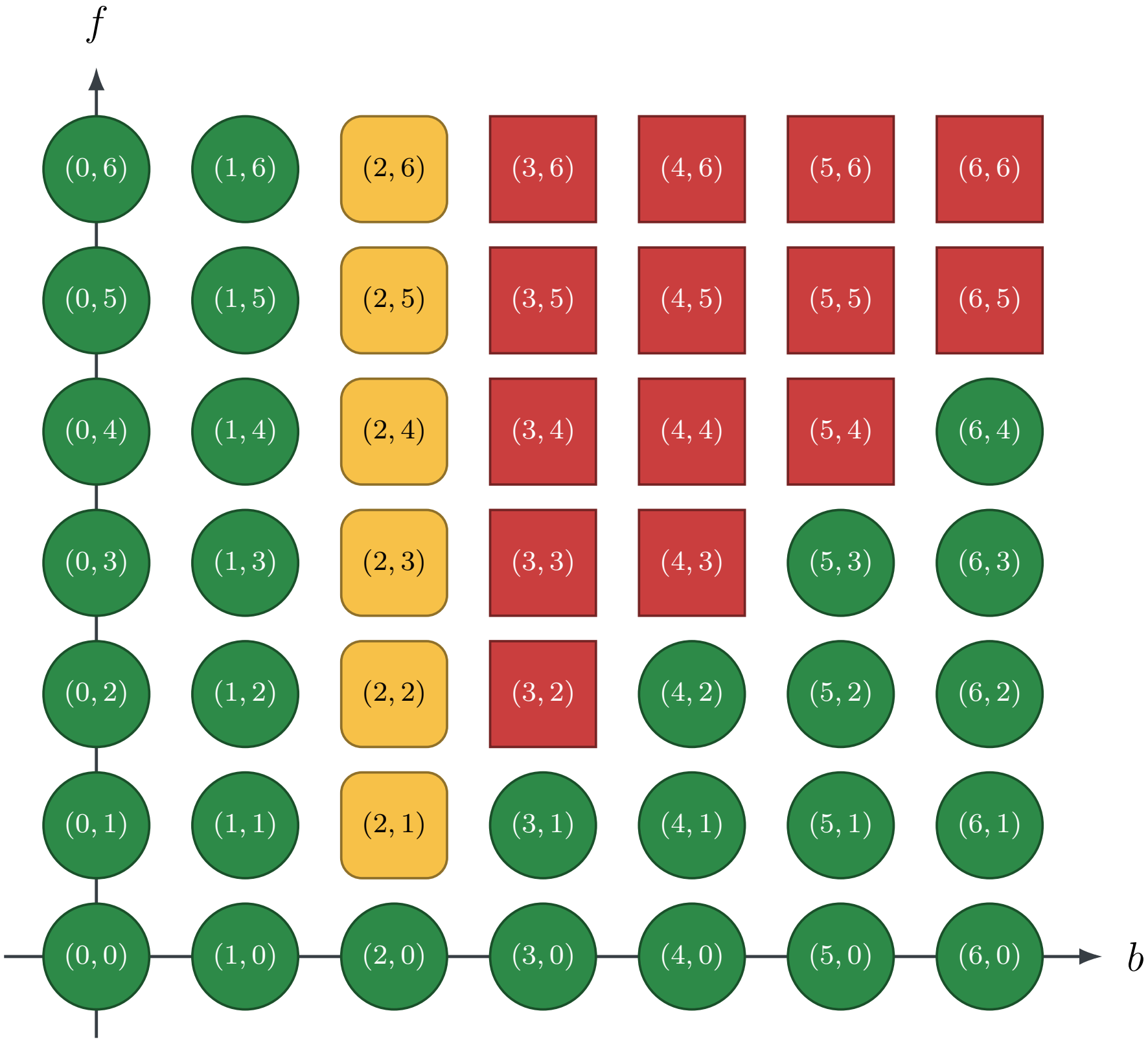
\begin{figure}[htbp]
	\centering 
	\caption[Classification of secondary bases]{Models with $(b,f)$ species with a unique expansion in secondary operators. Green circles admit a basis at every rank, yellow rounded squares only at \(N=1,2\), and red squares only at \(N=1\).}
	\label{fig:HironakaExistence}
	\begin{tikzpicture}[x=1.52cm,y=1.34cm]
		\draw[lattice axis]
		(-0.62,0) -- (6.76,0)
		node[right=1mm,font=\large] {\(b\)};
		\draw[lattice axis]
		(0,-0.62) -- (0,6.78)
		node[above=1mm,font=\large] {\(f\)};
		
		\foreach \ib in {0,...,6} {
			\foreach \jf in {0,...,6} {
				\def\pointcorners{0pt}
				\ifnum\ib<\numexpr\jf+2\relax
				\def\pointfill{negativeRed}\def\pointshape{rectangle}
				\def\pointtext{white}
				\else
				\def\pointfill{positiveGreen}\def\pointshape{circle}
				\def\pointtext{white}
				\fi
				
				\ifnum\ib<2
				\def\pointfill{positiveGreen}\def\pointshape{circle}
				\def\pointtext{white}
				\fi
				
				\ifnum\ib=2
				\ifnum\jf>0
				\def\pointfill{specialYellow}\def\pointshape{rectangle}\def\pointcorners{6pt}
				\def\pointtext{black}
				\fi
				\fi
				
				\node[
				lattice point,shape=\pointshape,rounded corners=\pointcorners,
				fill=\pointfill,
				draw=\pointfill!58!black,
				text=\pointtext
				] at (\ib,\jf) {\((\ib,\jf)\)};
			}
		}
	\end{tikzpicture}
\end{figure}

\begin{itemize}[leftmargin=*,itemsep=0.55\baselineskip]
\item \textbf{Section~\ref{sec:algebra}. What does the numerator count?} A sector is \emph{free} if every singlet has a unique expansion in a fixed finite set of seeds with polynomial coefficients in the bosonic primaries. The seeds then form a basis of \emph{secondary invariants}. This is a strict Hironaka decomposition.

We assign weight \(z^jw^s\) to a state with \(j\) bosons and \(s\) fermions. We remove the \(f\) independent traces \(\Tr\psi_a\) from the Hilbert series \(H\), leaving \(F=f(N^2-1)\) fermion modes, and retain the bosonic traces. If the algebraically independent primaries have degrees \(d_r\), removing their excitations gives
\begin{equation}
 \mathcal Q(z,w)=\widehat H(z,w)\prod_r(1-z^{d_r})
 =\sum_s w^s\mathcal Q_s(z)
 =\sum_{s,j}c_{s,j}w^sz^j,\qquad
 \widehat H=\frac{H}{(1+w)^f}.
 \label{eq:intro-charge-map}
\end{equation}
Each row \(\mathcal Q_s\) collects the terms at fixed fermion number \(s\). In a free row \(c_{s,j}\) counts secondaries. In general it counts generators minus independent relations, plus relations among relations, and so on. The signs record the level of these relations, or \emph{syzygies}, even for a noninteracting Hamiltonian.

\item \textbf{Section~\ref{sec:color-neutralization}. Which operators give rise to a negative coefficient?} We reduce the Molien--Weyl integral to a finite sum over fermionic color multiplets by counting the bosonic states that neutralize each multiplet. At \((b,f,N)=(3,2,2)\), removing the bosonic traces as well recovers the \(SU(2)\) singlet counts of dimensionally reduced \(D=4\) supersymmetric Yang--Mills theory~\cite{CampostriniWosiek2004D4,Trzetrzelewski2007singlets}. Applying the same color decomposition to \emph{Koszul homology} separates the generators from their relations.

For example, the coefficient \(-9\) in the \((3,3,2)\) model comes from nine explicit trace relations. In the \((4,3,2)\) model the same coefficient counts ten generators minus nineteen relations, while a \(+1\) comes entirely from a relation among relations (table~\ref{tab:app-operator-cells}). At three colors we identify the six relations in the \((2,1,3)\) example above.

\item \textbf{Section~\ref{sec:Algebra}. When does a secondary basis exist?} For full \(U(N)\) matrices we find the following classification, independent of the choice of primaries (theorem~\ref{thm:classification} and figure~\ref{fig:HironakaExistence}):
\[
 \boxed{\text{Hironaka}\ \Longleftrightarrow\
 N=1,\ \text{or}\ b\leq1,\ \text{or}\ f=0,\ \text{or}\ (b,N)=(2,2),\ \text{or}\ b\geq f+2.}
\]
For \(b\geq f+2\) every fermionic color multiplet satisfies Van den Bergh's sufficient condition for freeness~\cite{van1990cohen,vspenko2017non}. To prove the converse outside the exceptional cases, we ask which rows retain the temperature reflection symmetry of the purely bosonic partition function~\cite{Kristensson:2020nly,deMelloKoch:2025ngs}.

At two colors the classification follows from the work of Van den Bergh and Broer on \(SL_2\) covariants~\cite{VanDenBergh1991SL2,vanDenBergh1994converse,Broer1994BinaryForms}. We extend the reflection test from individual two-color channels to the full sector at fixed \(s\) for arbitrary \(N\) by evaluating the reflection defect directly in the singlet integral. Let \(B_{b,N}=\deg_z\mathcal Q_0\). For \(b,N\geq2\) with \((b,N)\ne(2,2)\), theorem~\ref{thm:row-freeness} gives
\[
 \text{the row at \(s\) is free}\quad\Longleftrightarrow\quad
 \mathcal Q_s(z)=z^{B_{b,N}}\mathcal Q_s(z^{-1}).
\]
In a nonfree model reflection first fails at \(s=(b-1)(N-1)\). Every row with fewer particles or fewer holes remains free. At fixed \(b,f\) it therefore takes order \(N\) fermions to see the first obstruction.
\end{itemize}

\medskip
\FloatBarrier
\noindent\textbf{Part~\ref{part:charges}. Charge distribution of the secondaries and syzygies}

\smallskip
\noindent Figure~\ref{fig:intro-charge-maps} shows what changes when we add a second fermion species to three bosonic matrices at \(N=2\). On the left every row reflects about \(j=3/2\). On the right the \(s=2\) row extends past the purely bosonic range and ends with two negative entries, \(-3\) and \(-1\). The positive entries alone would put the mean at \(66/34\). The two subtractions restore the center to \((66-5\cdot3-6)/(34-3-1)=3/2\), even though reflection is lost. They give only one sign change as \(j\) increases.

The right panel resolves the \(\mathfrak{su}(2|3)\) example into separate fermion sectors. The thermal count of ref.~\cite{Kristensson:2020nly} uses the full series \(H(z,z^{3/2})\), whereas the figure displays the numerator of \(\widehat H(z,w)\) with the free fermion traces removed. For this field content, the first loss of bosonic reflection occurs at \(s=2(N-1)\) traceless fermions for every \(N\geq2\).

\begin{figure}[htbp]
 \centering
 \begin{tikzpicture}[x=6.5mm,y=5.3mm,font=\small]
  \foreach \offset/\nf/\toprow/\rows in {
   0/1/3/{{1,0,0,1,0,0,0},{0,3,3,0,0,0,0},{0,3,3,0,0,0,0},{1,0,0,1,0,0,0}},
   9/2/6/{{1,0,0,1,0,0,0},{0,6,6,0,0,0,0},{1,9,15,9,0,-3,-1},{4,6,18,20,0,-6,-2},{1,9,15,9,0,-3,-1},{0,6,6,0,0,0,0},{1,0,0,1,0,0,0}}}{
   \begin{scope}[shift={(\offset,0)}]
    \node[font=\small\bfseries] at (3,\toprow+1.15) {\((b,f,N)=(3,\nf,2)\)};
    \node at (-0.88,\toprow+0.85) {\(s\)};
    \node at (6.95,-0.9) {\(j\)};
    \foreach \j in {0,...,6} \node[font=\scriptsize] at (\j,-0.9) {\(\j\)};
    \foreach \row [count=\s from 0] in \rows {
     \node[font=\scriptsize] at (-0.88,\s) {\(\s\)};
     \foreach \v [count=\j from 0] in \row {
      \def\cellcolor{white}
      \ifnum\v>0 \def\cellcolor{blue!13}\fi
      \ifnum\v<0 \def\cellcolor{orange!42}\fi
      \filldraw[fill=\cellcolor,draw=black!30,line width=.25pt] (\j-.5,\s-.5) rectangle (\j+.5,\s+.5);
      \ifnum\v=0\relax\else \node[font=\scriptsize] at (\j,\s) {\(\v\)};\fi
     }
    }
   \end{scope}
  }
 \end{tikzpicture}
 \caption[Coefficient maps on either side of the freeness boundary]{Coefficients \(c_{s,j}\) of \eqref{eq:intro-charge-map} at fixed fermion number \(s\) and boson number \(j\). Only the three middle rows of the right panel extend beyond the pure bosonic range \(0\leq j\leq3\). Both panels use the three linear traces \(\Tr X_i\) and the six quadratic traces \(\Tr(X_iX_k)\), \(i\leq k\), so the bosonic denominator is \((1-z)^3(1-z^2)^6\). The free fermion traces have been removed. Blue cells are positive, orange cells are negative, and blank cells are zero. All coefficients at \(j>6\) vanish in both models.}
 \label{fig:intro-charge-maps}
\end{figure}
\FloatBarrier

\begin{itemize}[leftmargin=*,itemsep=0.55\baselineskip]
\item \textbf{Section~\ref{sec:charge-identities}. What survives when reflection fails?} For \(b,N\geq2\) the sum of row \(s\) is \(\binom Fs\) times the sum of the purely bosonic row. Except at \(b=N=2\), all rows have the same signed mean \(B_{b,N}/2\), and the shift in their signed variance measures the mean quadratic color Casimir of the fermions.

A static source with the color content of \(s\) fermions probes the ratio \(\mathcal Q_s/\mathcal Q_0\) in the purely bosonic Gaussian model. Loss of reflection produces odd powers of inverse temperature in this response. For three bosonic matrices of frequency \(m\) at two colors, the spin-two channel responsible for the negative entries in figure~\ref{fig:intro-charge-maps} first appears in the fourth moment of the normalized Polyakov loop \(P=\Tr U/2\). While the second moment contains only even powers of \(\beta m\), the fourth has a cubic term. At inverse temperature \(\beta\) we find
\[
 \frac{\operatorname{Var}(|P|^2)}{\langle |P|^2\rangle^2}=(1-e^{-\beta m})^3 .
\]

\item \textbf{Section~\ref{sec:survey}. How many secondaries lie in a given energy range?} For two bosonic matrices, de Mello Koch, Kim and Van Zyl obtained a lower bound of \(\exp(cN^2)\), with \(c>0\), on the number of secondaries below a suitable cutoff of order \(N^2\)~\cite[eqs.~(3.35)--(3.37)]{deMelloKoch:2025qeq}. We show that for every fixed \(b\geq2\) and \(\alpha>0\), the logarithms of the secondary count and the full bosonic singlet count up to \(j=\alpha N^2\) agree at leading order in \(N^2\), for any homogeneous choice of primaries. Counting the \emph{entire} basis gives a different scale. Even the smallest purely bosonic basis has
\[
 \log\mathcal Q_0(1)\sim\frac{(b-1)^2}{12b}\,N^3 .
\]

For the optimal primaries of section~\ref{subsubsec:large-color-results}, a typical secondary contains exponentially many bosons. At fixed \(\beta m>0\), choose \(\alpha\) sufficiently large. The window \(j\leq\alpha N^2\) contains an exponentially small fraction of the seeds, yet their towers account for almost the entire thermal trace by \eqref{eq:thermal-tower-contrast}. These seeds carry the leading latent heat of deconfinement, \(mN^2/4\) (section~\ref{subsubsec:color-counts}).

For \(b\geq f+2\) the normalized coefficients give the charge distribution of a uniformly chosen secondary. At two colors with standard Gram primaries and \(b=f+2\), the symmetry \(c_{s,j}=c_{j,s}\) in figure~\ref{fig:intro-charge-maps} holds throughout the charge plane. On the axes it equates bosonic secondary counts to purely fermionic singlet counts, as in the analogous vector model identity of ref.~\cite[eq.~(6.9)]{deMelloKochJoungYoon2026HiddenFermions}. The charges are uncorrelated but dependent at finite \(b,f\). As \(f\to\infty\) with \(b\geq f+2\), we prove a local Gaussian law for boson number and asymptotic independence of the charges.

\item \textbf{Section~\ref{sec:charge-boundary}. How far does a row extend?} Let \(R(s)\) be the last boson number with a nonzero coefficient at fixed \(s\). Changing the primaries can shift \(R(s)\), but leaves \(R(s)-B_{b,N}\) unchanged. On the critical line \(b=f+1\), each splitting of the colors into blocks requires a minimum number of fermions. The resulting staircase bounds \(R(s)\) from above and gives the exact boundary for \(2\leq N\leq5\). With sufficiently many fermion species, we show that the central part of the boundary is a vertical translation of the one-boson curve.

\item \textbf{Section~\ref{sec:sign-reversals}. Do sign changes count levels of relations?} At two colors a nonfree spin channel has \(b-2\) levels of relations~\cite[proposition~5.1]{Broer1994BinaryForms}. For general \(b,N\geq2\) we obtain a sharp upper bound on the number of levels, or equivalently on the length of a minimal free resolution,
\[
 \delta_{b,N}=\frac{(N-1)[N(b-1)-2]}{2}.
\]
For \(f\geq b-1\) the half-filled row \(s_*=\lfloor F/2\rfloor\) attains this bound. At fixed \(b,f\), relations first appear with \(O(N)\) fermions and reach \(O(N^2)\) levels near half filling.

Now fix \(b,N\) and increase \(f\). At half filling, generators and relations at all levels share a limiting distribution in \(x=j/\sqrt f\). By \eqref{eq:surviving-fraction}, only a fraction of order \(f^{-\delta_{b,N}/2}\) of their combined multiplicity survives the alternating sum in the bulk, away from zeros of the signed profile. At two colors with standard Gram degrees, the row eventually changes sign exactly \(b-2=\delta_{b,2}\) times, skipping zeros. We conjecture equality with \(\delta_{b,N}\) at higher rank for the degrees in appendix~\ref{app:primaries}. Changing the degrees can change the reversal count while preserving the resolution length.

\item \textbf{Section~\ref{sec:discussion}. From counting to dynamics.} We discuss secondaries as possible backgrounds, a test of the Polyakov loop prediction in an interacting model, and the nine relations of section~\ref{sec:color-neutralization} in the BMN supercharge complex.
\end{itemize}
\FloatBarrier

\paperpart{Gauge invariants, trace relations, and Hironaka decomposition }\label{part:singlets}

\section{Singlets, primary dressings and signed counts}
\label{sec:algebra}
The Gauss law selects the singlets at each pair of charges \((j,s)\). To identify which singlets start new families, we must also follow multiplication by bosonic invariants.

\subsection{The singlet Fock space and the two charges}
\label{sec:algebra:review}
Let \(X_i\), \(1\leq i\leq b\), and \(\psi_a\), \(1\leq a\leq f\), be bosonic and fermionic creation operators, respectively. Each is a full complex \(N\times N\) matrix. A gauge transformation \(g\in U(N)\) acts by simultaneous conjugation,
\begin{equation}
 X_i\longmapsto gX_i g^{-1},\qquad
 \psi_a\longmapsto g\psi_a g^{-1}.
 \label{eq:gauge-action}
\end{equation}
Write \(V=\mathfrak{gl}_N(\C)\) for the space of matrices. The pairing \((X,Y)\mapsto\Tr(XY)\) identifies \(V\) with its dual \(V^*\). Acting on the vacuum with the matrix entries gives the singlet algebra
\begin{equation}
 \cA_{b,f}^{(N)}
 =\left[\Sym\!\left((V^*)^{\oplus b}\right)
       \otimes\bigotimes_{a=1}^{f}\Lambda^\bullet V^*\right]^{GL_N(\C)} .
 \label{eq:mixed-invariant-algebra}
\end{equation}
The superscript \(GL_N(\C)\) selects the states invariant under simultaneous conjugation. The symmetric algebra \(\Sym\) describes the commuting bosonic entries, although the matrices themselves need not commute. The exterior algebra \(\Lambda^\bullet\) includes all fermion occupations with at most one particle per mode.

The compact group \(U(N)\) and its complexification \(GL_N(\C)\) have the same polynomial invariants. The center acts trivially, so restriction to \(SU(N)\) leaves the singlet count unchanged. Imposing tracelessness removes oscillator modes.

Let \(\jvec=(j_1,\ldots,j_b)\) and \(\svec=(s_1,\ldots,s_f)\) record the occupation of each species. The two charges used throughout are \(j=\sum_i j_i\) and \(s=\sum_a s_a\), with total word length \(\ell=j+s\). In the full Fock space each \(s_a\) ranges from \(0\) to \(N^2\). Write \(\zv^{\jvec}=\prod_i z_i^{j_i}\) and \(\wv^{\svec}=\prod_a w_a^{s_a}\); the subscript \((\jvec;\svec)\) selects operators with precisely these occupations. The flavor-refined singlet Hilbert series is
\begin{equation}
 H_{b,f}^{(N)}(\zv;\wv)=
 \sum_{\jvec,\svec}\dim\!\left(\cA_{b,f}^{(N)}\right)_{\jvec;\svec}\,
       \zv^{\jvec}\wv^{\svec}.
 \label{eq:Hilbert-definition}
\end{equation}
For a graded space \(L\), let \(L_j\) be its subspace of boson number \(j\). Its Hilbert series is \(\Hilb(L;z)=\sum_{j\geq0}(\dim_{\C}L_j)z^j\). Here there are two charges, so \(H_{b,f}^{(N)}(z,w)\), with \(z_i=z\) and \(w_a=w\), counts singlets at fixed \((j,s)\). We use an ordinary trace on the Fock space, so every singlet has weight \(+1\) in its charge sector.

Each matrix contains one color singlet. Let \(t_i=\Tr X_i\), \(\theta_a=\Tr\psi_a\), and write \(\one_N\) for the identity matrix. We separate the trace modes from the traceless matrices \(Y_i,\Psi_a\) by writing
\begin{equation}
 X_i=\frac{t_i}{N}\one_N+Y_i,\qquad
 \psi_a=\frac{\theta_a}{N}\one_N+\Psi_a,\qquad
 \Tr Y_i=\Tr\Psi_a=0 .
 \label{eq:odd-trace-split}
\end{equation}
We retain the full bosons \(X_i\) and use only the traceless fermions \(\Psi_a\) in the reduced singlet algebra \(\widehat{\cA}_{b,f}^{(N)}\). Its Hilbert series is \(\widehat H\). Each \(\theta_a\) can occur at most once, so
\begin{equation}
 \cA_{b,f}^{(N)}\simeq
 \Lambda(\theta_1,\ldots,\theta_f)\otimes\widehat{\cA}_{b,f}^{(N)},
 \qquad H_{b,f}^{(N)}=\prod_{a=1}^{f}(1+w_a)\,\widehat H_{b,f}^{(N)} .
 \label{eq:trace-factorization}
\end{equation}
The reduced fermion charge thus extends to \(F=f(N^2-1)\). Each bosonic trace \(t_i\) contributes a factor \((1-z_i)^{-1}\). We include these linear traces in the bosonic denominator in the standard presentations used below. Removing them from both the letter algebra and the parameter algebra gives the same reduced numerator. All diagonal entries have zero weight, since diagonal color rotations leave them unchanged. For each matrix only the trace spans a singlet under the full color group.

Haar averaging projects onto the trivial color representation. If a one-particle mode has eigenvalue \(\lambda\) under \(U\), its bosonic occupation sum is \(1/(1-z\lambda)\), and its fermionic occupation sum is \(1+w\lambda\). For the reduced series the bosonic modes span \(V=\mathfrak{gl}_N\), while the fermionic modes span its traceless summand \(\g=\mathfrak{sl}_N\). Multiplying the occupation sums over these modes gives the Molien--Weyl integral~\cite{Weyl1939ClassicalGroups,Aharony:2003sx,Kristensson:2020nly}
\begin{equation}
 \boxed{\displaystyle
 \widehat H_{b,f}^{(N)}(\zv;\wv)=\int_{U(N)}\!d\mu(U)\,
 \frac{\prod_{a=1}^{f}\det_{\g}(1+w_a\Ad_U)}
      {\prod_{i=1}^{b}\det_V(1-z_i\Ad_U)} .}
 \label{eq:MW-group}
\end{equation}
Here \(d\mu(U)\) is the invariant (Haar) measure normalized to unit integral, and \(\Ad_U\) acts on a matrix by \(X\mapsto UXU^{-1}\). The subscript on each determinant specifies which one-particle color modes enter its product. The eigenvalues of \(\Ad_U\) on \(V\) are the ratios \(\epsilon_\alpha/\epsilon_\beta\) of eigenvalues of \(U\). Write \(\chi_m=\Tr U^m\,\Tr U^{-m}\) for the corresponding character at \(U^m\). Removing the identity matrix leaves character \(\chi_m-1\), so the oscillator factor in the reduced integral has the plethystic form~\cite{Benvenuti:2006qr}
\begin{equation}
 \exp\!\left[\sum_{m\geq1}\frac{1}{m}
       \left(\chi_m\sum_{i=1}^{b}z_i^m+(-1)^{m+1}(\chi_m-1)\sum_{a=1}^{f}w_a^m\right)\right].
 \label{eq:MW-plethystic}
\end{equation}
The signs in the exponent come from \(\log(1+w_a\lambda)\). Appendix~\ref{app:MolienWeyl} gives the contour form \eqref{eq:final-MW} and its reduction. For \(|z_i|<1\) the integral selects the constant term in the eigenvalues of \(U\). The net power of each eigenvalue must vanish after including the Weyl measure.

In the purely bosonic case, the singlet projection in \eqref{eq:MW-group} also underlies the large-\(N\) thermodynamics of the gauged Gaussian matrix model, including partial deconfinement~\cite{HanadaJevickiPengWintergerst2019Anatomy}. In the coupled model of ref.~\cite{AletHanadaJevickiPeng2021Entanglement}, the two normal-mode frequencies give distinct bosonic fugacities \(z_i=e^{-\beta\omega_i}\) in \eqref{eq:MW-plethystic}, where \(\beta\) is the inverse temperature. The distinction between the extended Hilbert space and its gauge-singlet subspace also plays an important role in understanding entanglement between matrix degrees of freedom~\cite[sec.~2.1]{GautamHanadaJevickiPeng2023MatrixEntanglement}.

\paragraph{Particle--hole symmetry.} At fixed boson number the reduced singlet count is invariant under \(s\leftrightarrow F-s\). Let \(A\) denote the holonomy on the \(n\) modes of one fermion flavor. Its eigenvalues other than \(1\) form reciprocal pairs \(\epsilon_\alpha/\epsilon_\beta,\epsilon_\beta/\epsilon_\alpha\). Thus \(\det A=1\) and \(A^{-1}\) has the same spectrum as \(A\). The identity
\begin{equation}
 \det(1+wA)=w^n\det A\,\det(1+w^{-1}A^{-1})
           =w^n\det(1+w^{-1}A)
 \label{eq:charge-pointwise-ph}
\end{equation}
exchanges particles and holes. The top exterior power is a singlet, so the exchange commutes with singlet projection. Applying \eqref{eq:charge-pointwise-ph} to each flavor with a common fugacity gives
\begin{equation}
 H(z,w)=w^{fN^2}H(z,w^{-1}),\qquad
 \widehat H(z,w)=w^{f(N^2-1)}\widehat H(z,w^{-1}).
 \label{eq:fock-ph}
\end{equation}
The difference of the two exponents is precisely the number of free fermion traces in \eqref{eq:trace-factorization}.

This particle--hole symmetry is not specific to matrix models. The argument applies whenever the fermionic one-particle representation is self-dual and has trivial determinant. A related symmetry appears in the gauged complex SYK model, where charge conjugation exchanges occupied and empty modes and maps the sector of charge \(Q\) to that of charge \(-Q\)~\cite[eqs.~(2.12)--(2.16)]{ZhangPeng2025GaugingComplexSYK}.

\subsection{A basis over the bosonic primaries}
\label{subsec:no-new-krull-directions}
A homogeneous system of parameters (hsop) for the bosonic invariant ring \(\cB_{b,N}=\cA_{b,0}^{(N)}\) consists of algebraically independent homogeneous operators \(p_1,\ldots,p_D\) of positive degree such that \(\cB_{b,N}\) is finite over \(S=\C[p_1,\ldots,p_D]\). Finiteness means that every bosonic invariant is an \(S\)-linear combination of a fixed finite list of operators. The coefficients need not be unique.

The number \(D\) is the dimension of the bosonic quotient. The transformations that fix every matrix in a tuple form its stabilizer. For \(b\geq2\) only scalar matrices stabilize a generic tuple. The conjugation orbit therefore has dimension \(N^2-1\), leaving \(D=bN^2-(N^2-1)\) independent parameters. For \(b=1\) the \(N\) eigenvalue invariants give \(D=N\). For \(b=0\) we take \(D=0\) and \(S=\C\).

The same \(S\) suffices in the mixed theory. To see why, let \(\mathcal J\) denote the ideal of all operators of positive fermion charge. Exterior occupation gives
\begin{equation}
 \mathcal J^{\,fN^2+1}=0,\qquad
 \cA_{b,f}^{(N)}/\mathcal J\simeq\cB_{b,N}.
 \label{eq:nilpotent-fermion-ideal}
\end{equation}
The nilpotent directions leave the dimension of the reduced space unchanged. At fixed \(\svec\), the fermions span \(\bigotimes_a\Lambda^{s_a}V^*\). To form a singlet, a fermionic multiplet must pair with bosonic polynomials in the dual color representation. We call these polynomials \emph{covariants}. Multiplication by a bosonic invariant preserves their transformation law. The resulting module of covariants is finite over \(\cB_{b,N}\) by reductive invariant theory~\cite{derksen2015computational}. There are only finitely many choices of \(\svec\). This proves finiteness over \(S\) for the full algebra and for its odd-trace-reduced factor.

Throughout this section let \(M=\widehat{\cA}_{b,f}^{(N)}\). Multiplication by the primaries makes \(M\) a graded \(S\)-module. A \emph{strict bosonic-primary Hironaka decomposition} means that this module is free. Every operator then has a unique expansion in a finite basis of homogeneous secondaries \(\eta_\alpha\) with coefficients in \(S\),
\begin{equation}
 M=\bigoplus_{\alpha}S\,\eta_\alpha .
 \label{eq:strict-secondary-basis}
\end{equation}
In the pure-boson theory such a basis exists for every hsop: the invariant ring is Cohen--Macaulay by the Hochster--Roberts theorem~\cite{hochster1974rings}. In the present setting this means that no primary becomes a zero divisor after the preceding primaries have been set to zero. This property need not survive the addition of fermions. Restoring the odd traces tensors any reduced basis with the exterior basis in \eqref{eq:trace-factorization}. The classification uses parameters homogeneous in total bosonic degree. Separate bosonic flavor charges can be retained for the module computation whenever the chosen parameters respect that grading. Write \(d_r=\deg p_r\). For the common fugacities \(z,w\), define the fixed-primary, odd-trace-reduced numerator by
\begin{equation}
 \mathcal Q_{b,f,N}(z,w)
 =\widehat H_{b,f}^{(N)}(z,w)\prod_{r=1}^{D}(1-z^{d_r})
 =\sum_{s=0}^{F}\sum_{j\geq0} c_{s,j}\,w^s z^j .
 \label{eq:fixed-primary-secondary-polynomial}
\end{equation}
For a free module, each \(\eta_\alpha\) contributes one monomial of its charge. We include the identity \(\eta_0=1\) in the secondary basis, so the constant term counts the vacuum. Products of different secondaries can still satisfy trace identities. For example, in the \(U(N)\) vector model the identity suffices up to \(N\) vector flavors. Further flavors require nontrivial secondaries~\cite{KochGhoshVanZyl:2025Fortuity}. In the matrix models studied here the multiplicities depend on the chosen primary degrees~\cite{deMelloKoch:2025ngs}. Appendix~\ref{app:primaries} distinguishes explicit systems (\textbf{E}), degrees realized by a general choice (\textbf{P}) and candidates (\textbf{X}). For a candidate list the numerator is exact, but its interpretation in terms of generators and relations requires a parameter system of those degrees.

\paragraph{Example: one boson and one fermion at \(N=2\).}
Take \(p_1=\Tr X\) and \(p_2=\Tr X^2\). Dividing the full contour integral \eqref{eq:N2mixed-integral} by the factor \(1+w\) for \(\Tr\psi\) gives
\begin{equation}
 \widehat H_{1,1}^{(2)}(z,w)
 =\frac{1+zw+zw^2+w^3}
        {(1-z)(1-z^2)}.
 \label{eq:one-one-reduced-HS}
\end{equation}
With one flavor of each kind, \eqref{eq:odd-trace-split} gives \(Y=X-\tfrac12p_1\one_2\) and \(\Psi=\psi-\tfrac12(\Tr\psi)\one_2\). In the order in which the monomials occur in the numerator, the four reduced representatives are
\begin{equation}
 1,\qquad \Tr(Y\Psi),\qquad \Tr(Y\Psi^2),\qquad \Tr(\Psi^3).
 \label{eq:one-one-representatives}
\end{equation}
Scalar matrices act trivially by conjugation. Dividing \(GL_2(\C)\) by these scalars gives the effective color group \(PGL_2\simeq SO_3(\C)\), under which \(Y\) and \(\Psi\) transform as three-vectors. The fermion sectors \(\Lambda^0,\Lambda^3\) are scalars and \(\Lambda^1,\Lambda^2\) are vectors. A scalar invariant of one vector \(Y\) is a polynomial in \(Y\cdot Y\propto\Tr Y^2=p_2-p_1^2/2\). A vector covariant is \(Y\) times such a polynomial, since an antisymmetric contraction of two identical copies of \(Y\) vanishes. Thus each sector has a single free generator, as in \eqref{eq:one-one-representatives}.

The same singlets admit a second Hironaka decomposition. Multiplying the numerator and denominator of \eqref{eq:one-one-reduced-HS} by \(1+z\) gives
\[
 \widehat H_{1,1}^{(2)}(z,w)
 =\frac{1+zw+zw^2+w^3}{(1-z)(1-z^2)}
 =\frac{(1+z)(1+zw+zw^2+w^3)}{(1-z^2)^2}.
\]
At the operator level, the second denominator corresponds to replacing \(p_1=\Tr X\) by \(p_1^2=(\Tr X)^2\) while keeping \(p_2=\Tr X^2\). Every polynomial in \(p_1,p_2\) splits uniquely into its even and odd parts in \(p_1\), so \(S=\C[p_1,p_2]=S'\oplus p_1S'\) with \(S'=\C[p_1^2,p_2]\). Thus each of the four original secondaries \(\eta_\alpha\) in \eqref{eq:one-one-representatives} gives two secondaries over \(S'\), namely \(\eta_\alpha\) and \(p_1\eta_\alpha\). Their charges differ by one, giving the factor \(1+z\) in every row. The two bases have four and eight elements, respectively, yet give the same singlet degeneracy at every pair of charges once we restore the primary excitations. For fixed primary degrees, \eqref{eq:fixed-primary-secondary-polynomial} fixes the charge distribution even if the operators representing the primaries change. \emph{Each choice of basis gives a unique expansion of every singlet.}

\subsection{What a signed coefficient counts}
\label{sec:algebra:trace-relations}
Color contractions organize singlets into products of traces of words. For homogeneous words \(A,B\), let \(|A|\) denote fermion number modulo two. Moving the entries of \(A\) past those of \(B\) in the color-index sum gives graded cyclicity,
\begin{equation}
 \Tr(AB)=(-1)^{|A||B|}\Tr(BA).
 \label{eq:graded-cyclicity}
\end{equation}
If a cyclic rotation returns the same word with a minus sign, its trace vanishes; for example, \(\Tr(\psi_a^2)=-\Tr(\psi_a^2)=0\). Exchanging two odd trace factors likewise gives a minus sign, so the square of an odd trace vanishes.

At fixed word length \(\ell\), graded cyclicity and graded exchange of trace factors exhaust the trace relations for \(N\geq\ell\).\footnote{This stable range follows from Schur--Weyl duality. Schur and restricted Schur bases encode the finite-\(N\) cutoff in their Young diagrams~\cite{Corley:2001zk,deMelloKoch:2012sie}. For bosonic matrices the restricted Schur product rule computes multiplication by a primary in that basis~\cite{BhattacharyyaKochStephanou:2008Product}. For the analogous construction of invariant bases and their product rules in bosonic and fermionic tensor models, see ref.~\cite{KochGossmanTribelhorn:2017Tensor}.} For \(N<\ell\), additional identities can arise because antisymmetrization over \(N+1\) color indices vanishes. For homogeneous matrix words \(W_a\) kept in a fixed order, the resulting identity reads
\begin{equation}
 \sum_{\sigma\in S_{N+1}}\!\operatorname{sgn}(\sigma)
 \sum_{i_1,\ldots,i_{N+1}=1}^{N}
 (W_1)_{i_1 i_{\sigma(1)}}\cdots
 (W_{N+1})_{i_{N+1} i_{\sigma(N+1)}}=0 .
 \label{eq:TRGeneral}
\end{equation}
Here \(S_{N+1}\) permutes the \(N+1\) index slots, and \(\operatorname{sgn}(\sigma)\) is \(+1\) for an even permutation and \(-1\) for an odd one. The matrix entries have the same order in every term. Regrouping a contraction into traces requires exchanging entries, which supplies the fermionic signs. For \(N=2\) this gives the polarized trace identity
\begin{align}
 0={}&\Tr A\,\Tr B\,\Tr C+\Tr(ABC)+\epsilon_{BC}\Tr(ACB)\notag\\
    &-\Tr(AB)\Tr C-\epsilon_{BC}\Tr(AC)\Tr B-\Tr A\,\Tr(BC),
 \qquad \epsilon_{BC}=(-1)^{|B||C|}.
 \label{eq:TRN=2}
\end{align}
Substituting composite words produces identities at higher charges. The bosonic trace theory is due to Razmyslov and Procesi~\cite{razmyslov1974trace,procesi1976invariant}. Graded trace invariants and finite-rank identities for fermionic matrices are treated in~\cite{berele1988trace,Procesi:2026rnu}. Eleftheriou, Ji and Murthy provide Mathematica code that generates fermionic trace relations from the signed polarized Cayley--Hamilton identities~\cite[section~4.3 and appendix~F]{Eleftheriou:2026yct}. For the \((3,2,3)\) model, Ambrozi{\'n}ski reduces an overcomplete set of trace products using matrix identities and the Gram matrix of Fock states~\cite[sections~3.2--3.3]{Ambrozinski2014ThreeColors}.

\paragraph{Minimal free resolutions and syzygies.}
Finite-\(N\) identities also restrict the Hilbert space in bilocal holography, where one can impose them on the collective states or study the representation of the invariant operator algebra~\cite{KochJevickiYoon:2026Bilocal,AhnEtAl:2026Bilocal}. In the matrix model we first impose the trace identities. We then ask which operators in \(M=\widehat{\mathcal A}_{b,f}^{(N)}\) must still be specified once multiplication by the bosonic primaries is allowed. Write \(\mathfrak m=(p_1,\ldots,p_D)\) for the ideal of polynomials in \(S\) with zero constant term. The \(D\) primaries generate this ideal: its elements are sums \(\sum_{r=1}^{D}p_r P_r\) with arbitrary \(P_r\in S\). Thus \(\mathfrak m M=\sum_{r=1}^{D}p_r M\) is spanned by operators obtained by multiplying a lower-charge operator by at least one primary. The quotient \(Q=M/\mathfrak m M\) removes these primary multiples. By induction in bosonic degree, any homogeneous basis of \(Q\) lifts to a minimal generating set for \(M\).

A \emph{free resolution} records these generators and all the relations needed to recover the operator space~\cite{eisenbud2013commutative,weibel1994introduction}. For each chosen generator \(\eta_\alpha\), introduce a basis symbol \(u_\alpha\) of the same charges. In the free module \(F_0=\bigoplus_\alpha S u_\alpha\) all primary dressings of different symbols are independent. Substituting the actual operators defines a surjection \(\epsilon:F_0\to M\), \(u_\alpha\mapsto\eta_\alpha\). The elements of its kernel are the first relations, or \emph{syzygies}, among the operators \(\eta_\alpha\). Choose generators for this kernel and introduce a free module \(F_1\) with one basis element for each chosen relation. The map \(F_1\to F_0\) sends that element to the combination it represents. If there are relations among these combinations, record them in \(F_2\), and continue. This gives the free resolution
\begin{equation}
	\cdots\longrightarrow F_2\xrightarrow{\partial_2}F_1
	\xrightarrow{\partial_1}F_0\xrightarrow{\epsilon} M\longrightarrow0 .
	\label{eq:free_resolution}
\end{equation}
The sequence is exact: the image of each map accounts for the entire kernel of the next. It is \emph{minimal} if at every level we use a minimal homogeneous generating set for that kernel, starting with a minimal generating set for \(M\). For instance, adding a symbol \(u'\) for an operator already represented by \(p_1u_\alpha\) forces us to add the redundant relation \(u'-p_1u_\alpha=0\). Its coefficient of \(u'\) is one, so the symbol and its relation can be eliminated together. In a minimal graded resolution every entry of every \(\partial_i\), \(i\geq1\), lies in \(\mathfrak m\); equivalently, these maps all vanish when the primaries are set to zero.

\paragraph{The Koszul complex and its homology.}
To count the generators and relations at given charges without constructing the maps \(\partial_i\) for each model, we use the Koszul complex of the primaries~\cite{eisenbud2013commutative,weibel1994introduction}. Introduce a bookkeeping vector \(e_r\) with the same internal degree as \(p_r\), and put \(E=\mathrm{span}_{\C}\{e_1,\ldots,e_D\}\). The first differential \(d_1\) sends \(\sum_r m_r e_r\) to \(\sum_r p_r m_r\). For two primary labels \(r_1<r_2\), the next differential \(d_2\) sends \(m\,e_{r_1}\wedge e_{r_2}\) to \(p_{r_1}m\,e_{r_2}-p_{r_2}m\,e_{r_1}\). Applying \(d_1\) gives \((p_{r_2}p_{r_1}-p_{r_1}p_{r_2})m=0\), since the two primaries commute. For the primary list \(\boldsymbol p=(p_1,\ldots,p_D)\), the chain space and its differential at level \(i\) are
\begin{align}
 K_i(\boldsymbol p;M)&=M\otimes_{\C}\Lambda^i E,\label{eq:koszul-chain}\\
 d_i(m\otimes e_{r_1}\wedge\cdots\wedge e_{r_i})
 &=\sum_{a=1}^{i}(-1)^{a-1}p_{r_a}m\otimes
 e_{r_1}\wedge\cdots\wedge\widehat{e}_{r_a}\wedge\cdots\wedge e_{r_i}.
 \label{eq:koszul-differential}
\end{align}
The hat omits that basis vector. Since the primaries are even and commute, \(d_i d_{i+1}=0\). The exterior degree \(i\) counts primary slots in the complex, while \(s\) counts occupied physical fermion modes. Each differential preserves the total charges \((j,s)\) and any finer grading in which the chosen primaries are homogeneous. Let \(\gamma\) denote a charge in such a grading. For \(I=\{r_1<\cdots<r_i\}\), write \(e_I=e_{r_1}\wedge\cdots\wedge e_{r_i}\). The chain space at the target charge is
\begin{equation}
 K_i(\boldsymbol p;M)_\gamma
 =\bigoplus_{\substack{I\subseteq\{1,\ldots,D\}\\ |I|=i}}
       M_{\gamma-\sum_{r\in I}\deg p_r}\,e_I .
 \label{eq:graded-chain-space}
\end{equation}
A summand is absent if any occupation number in its source charge is negative. For instance, in the \((b,f,N) = (3,3,2)\) model the primary \(\Tr(X_1X_2)\) draws its contribution to \(K_1\) at \(\gamma=(\jvec;\svec)\) from operators with one fewer \(X_1\), one fewer \(X_2\), and the same fermion occupations. Multiplication by this trace gives the corresponding block of \(d_1\). If the bosonic flavors are counted only in total, this same block maps \(M_{j-2,s}\) into \(M_{j,s}\).

A cycle is a combination sent to zero by \(d_i\); a boundary is one already produced by \(d_{i+1}\). Their quotient \(H_i=\ker d_i/\operatorname{im}d_{i+1}\) keeps only cycles not accounted for by boundaries. At \(i=0\) there is no bookkeeping vector \(e_r\) to remove: \(\Lambda^0 E=\C\), so \(K_0=M\) by definition, and the sum in \eqref{eq:koszul-differential} is empty. Thus \(d_0:M\to0\) is the zero map and every operator in \(M\) is a cycle. The boundaries at this level are precisely the primary multiples, since \(d_1(\sum_r m_r e_r)=\sum_r p_r m_r\). It is the quotient by these boundaries that removes the dressings:
\[
 H_0(\boldsymbol p;M)=\frac{\ker d_0}{\operatorname{im}d_1}
 =\frac{M}{p_1M+\cdots+p_DM}=\frac{M}{\mathfrak m M}=Q.
\]

\begin{list}{}{\setlength{\leftmargin}{1.5em}\setlength{\rightmargin}{0pt}\setlength{\topsep}{0.4\baselineskip}}
\item[]\phantomsection\label{ex:primary-boundary}\textbf{Example.}\enspace Return to \(\mathcal O=\Tr(Y\Psi)\) in \eqref{eq:one-one-representatives}, with \(p_1=\Tr X\) and \(p_2=\Tr X^2\). At \((j,s)=(4,1)\) the two singlets are \(p_1^3\mathcal O\) and \(p_1p_2\mathcal O\). We can build the second singlet by applying either primary last. In \(K_1\) the two choices differ by a boundary,
\[
 p_1\mathcal O\,e_2-p_2\mathcal O\,e_1
 =d_2(\mathcal O\,e_1\wedge e_2).
\]
At these charges \(K_0,K_1,K_2\) have dimensions \(2,3,1\), respectively. The map \(d_1\) reaches both singlets. Its one-dimensional kernel is precisely the image of \(d_2\) displayed above. Thus all three homology groups vanish at these charges. Both singlets belong to the family of \(\mathcal O\).
\end{list}

The quotient map \(\pi:M\to Q\) sends an operator to its class modulo primary dressings. Appending this map in place of the zero map \(d_0\) gives the augmented complex
\[
 \cdots\longrightarrow K_2(\boldsymbol p;M)\xrightarrow{d_2}
 K_1(\boldsymbol p;M)\xrightarrow{d_1} K_0 = M\xrightarrow{\pi}Q\longrightarrow0 .
\]
The sequence is always exact at \(M\) and \(Q\): the kernel of \(\pi\) is precisely \(\mathfrak m M=\operatorname{im}d_1\), and every class in \(Q\) has an operator representative. With coefficients in the parameter ring itself, \(M=S\) and \(Q=S/\mathfrak m=\C\), and \(\pi\) sends a polynomial in the primaries to its constant term. Each \(K_i(\boldsymbol p;S)=S\otimes_\C\Lambda^i E\) is free over \(S\). Moreover, after setting \(p_1,\ldots,p_{r-1}\) to zero in \(S\), the next variable \(p_r\) still acts injectively. The variables therefore form a regular sequence, so their Koszul complex is exact in positive degree~\cite{eisenbud2013commutative}. The augmented complex is therefore a free resolution of \(\C\) over \(S\). For a free \(M\), each basis operator contributes a charge-shifted copy of this resolution, giving a free resolution of \(Q\). For a general operator module \(M\), the augmented complex still has the same exact last two terms, but its positive homology can be nonzero.

\paragraph{Equivalence of the two descriptions.}
This gives two ways to count the relations. For \(S\)-modules \(L\) and \(M\), choose a free resolution \(P_\bullet\to L\). In \(P_i\otimes_S M\) a primary may act on either factor, so \((p_r u)\otimes m=u\otimes(p_r m)\). We tensor the resolution with \(M\) and take homology at level \(i\) to obtain \(\Tor_i^S(L,M)=H_i(P_\bullet\otimes_S M)\). The result is independent of the chosen resolution, and one can equivalently resolve the second argument and tensor with the first~\cite{weibel1994introduction}.

For our singlet count, take \(L=\C=S/\mathfrak m\). Resolving \(\C\) by the Koszul complex gives \(K_\bullet(\boldsymbol p;S)\otimes_S M=K_\bullet(\boldsymbol p;M)\), with the explicit differentials \eqref{eq:koszul-differential}. Alternatively, resolve \(M\) by its minimal free resolution \(F_\bullet\) and tensor with \(\C\). This sets every primary to zero. Since the entries of each \(\partial_i\) lie in \(\mathfrak m\), the differentials vanish and each remaining basis element contributes one homology class:
\begin{equation} \label{eq:Tor}
	\boxed{ H_i(\boldsymbol p;M)\simeq\Tor_i^S(\C,M)\simeq F_i/\mathfrak m F_i. }
\end{equation}
Thus the dimension computed by the Koszul complex counts the basis elements required at level \(i\) of a minimal resolution of \(M\). In particular, \(H_0\) counts minimal operator generators, \(H_1\) counts independent first relations among them, and \(H_2\) counts minimal relations among those relations. If \(H_1=0\) in every charge, the minimal resolution has no \(F_1\): the map \(F_0\to M\) is then injective as well as surjective. This is precisely the unique free expansion in \eqref{eq:strict-secondary-basis}.

Keeping the charges in \eqref{eq:Tor} gives the graded Betti numbers:
\begin{equation}
	\beta_{i;j,s}=\dim_\C\Tor_i^S(\C,M)_{j,s}
	=\dim_\C H_i(\boldsymbol p;M)_{j,s}.
	\label{eq:betti-koszul}
\end{equation}
What does the Hilbert numerator count when the primary dressings are not independent? Consider first the Koszul complex for a single bosonic primary \(p\) of charge \(d\). At charges \((j,s)\) there is just one map, \(M_{j-d,s}\,e\to M_{j,s}\), sending \(m e\) to \(p m\). Its target counts all operators at \((j,s)\); its source counts the operators that can be dressed by \(p\) to reach those charges. The target \(K_0=M\) has Hilbert series \(\widehat H(z,w)\), while the source \(K_1=M e\) has series \(z^d\widehat H(z,w)\), since \(e\) carries the same charges \((d,0)\) as \(p\). Subtracting the source count from the target count gives
\[
 \Hilb(K_0;z,w)-\Hilb(K_1;z,w)=(1-z^d)\widehat H(z,w).
\]
If multiplication by \(p\) is injective, this subtraction removes exactly the operators in \(pM\) and leaves the Hilbert series of \(M/pM\). More generally, it is the \emph{image} of the map, not its whole source, that counts independent dressings. At each charge, subtracting the source therefore subtracts too much by the dimension of the kernel. Equivalently, the dimension of the target minus that of the source is the dimension of the cokernel (\(H_0\)) minus that of the kernel (\(H_1\)). This is why the alternating count need not count generators alone.

For \(D\) primaries, a basis vector in \(K_i\) consists of an operator in \(M\) together with \(i\) distinct symbols \(e_r\), as in \eqref{eq:koszul-chain}. In the alternating sum over \(i\), omitting \(e_r\) contributes a factor of \(1\), while including it contributes \(-z^{\deg p_r}\): it raises the bosonic charge by \(\deg p_r\) and the homological degree by one, without changing the fermion charge. Each symbol can occur at most once, so summing over all subsets gives
\[
 \sum_{i=0}^{D}(-1)^i\Hilb(K_i;z,w)
 =\widehat H(z,w)\prod_{r=1}^{D}(1-z^{\deg p_r})
 =\mathcal Q_{b,f,N}(z,w).
\]
Thus the numerator in \eqref{eq:fixed-primary-secondary-polynomial} is the Euler characteristic of the Koszul complex, evaluated separately at each pair of charges. To see what survives the cancellation, consider the rank of any differential \(d_i:K_i\to K_{i-1}\) at fixed \((j,s)\). It counts both the dimension lost in passing from \(K_i\) to \(\ker d_i\) and the dimension of the boundaries \(\operatorname{im}d_i\) in \(K_{i-1}\). These contributions occur at adjacent levels with opposite signs. The alternating sum of chain dimensions therefore equals the alternating sum of homology dimensions. Using \eqref{eq:betti-koszul}, we obtain
\begin{equation}
 \boxed{\displaystyle c_{s,j}=\sum_{i=0}^{D}(-1)^i\,\beta_{i;j,s}.}
 \label{eq:alternating-betti}
\end{equation}
The cell at charges \((j,s)\) lies in row \(s\) and column \(j\). For a free module only \(H_0\) survives, so its entry \(c_{s,j}\) counts secondary basis operators. In general it counts generators minus first relations plus relations among relations, and so on, at the same physical charges. A negative coefficient requires nonzero homology at some odd \(i\); an everywhere nonnegative numerator does not prove freeness, since even and odd contributions can cancel. The ranks of the Koszul differentials distinguish these possibilities.

Table~\ref{tab:app-operator-cells} shows how much information this sum can lose. Two sectors have \(c_{s,j}=-9\). In the first, nine relations account for the full deficit. In the second, nineteen relations cancel ten generators. The entry \(+1\) at \((j,s)=(8,3)\) comes entirely from a second relation. Appendix~\ref{app:operator-tests} computes the individual Betti numbers.

\begin{table}[!htb]
\centering
\begin{tabular}{@{}cccccc@{}}
\toprule
\((b,f,N)\)&\((j,s)\)&\(c_{s,j}\)&Generators&First relations&Second relations\\
\midrule
\((3,3,2)\)&\((5,2)\)&\(-9\)&0&9&0\\
\((4,3,2)\)&\((6,3)\)&\(-9\)&10&19&0\\
\((4,3,2)\)&\((8,3)\)&\(+1\)&0&0&1\\
\((2,1,3)\)&\((8,2)\)&\(-6\)&0&6&0\\
\bottomrule
\end{tabular}
\caption[Generators and relations at fixed charges]{The same coefficient can arise from different sets of operators. The last three columns give \(\beta_{i;j,s}\) for \(i=0,1,2\) with the primaries of section~\ref{sec:color-neutralization} and the free fermion traces removed. All higher levels vanish at these charges.}
\label{tab:app-operator-cells}
\end{table}

\section{From color multiplets to operator relations}
\label{sec:color-neutralization}
\label{subsec:charge-covariants}

The fermion Fock space contains only finitely many color multiplets. This observation gives a new algorithm for computing the Hilbert series on both sides of the freeness wall. For each distinct fermionic multiplet we compute the bosonic multiplicity of its dual once and reuse it at every fermion number. The Molien--Weyl projection \eqref{eq:MW-group} then reduces to a finite sum over color representations. We implement the sum using spins at \(N=2\) (section~\ref{subsubsec:charge-rank-one}) and pairs of Dynkin labels at \(N=3\) (section~\ref{subsubsec:charge-rank-two}).

At small \(N\) and large \(b\) or \(f\), this sum can be substantially faster than evaluating the Molien--Weyl integral by residues.\footnote{For \(N=3\) and \((b,f)=(16,1)\), the color sum took \(0.21\) seconds and the residue calculation \(1.47\) seconds. For \((b,f)=(2,16)\) the corresponding times were \(1.40\) and \(18.50\) seconds. These are wall times for the full Hilbert series on a Ryzen 9 9955HX with a limit of 16 threads, using the weight recursion of appendix~\ref{app:channel-cutoff} for the color sum. The two methods agreed coefficient by coefficient.} The Hilbert series gives the signed entries in table~\ref{tab:app-operator-cells}. Applying the same color decomposition to the Koszul homology separates the generators from the relations at those charges.

Take \(N\geq2\) and \(f\geq1\). In the reduced singlet algebra \(M=\widehat{\cA}_{b,f}^{(N)}\), let \(M_{\svec}\) denote the sector with occupations \(\svec\) of the traceless fermions. The row \(M_s=\bigoplus_{|\svec|=s}M_{\svec}\) fixes only the total fermion number \(s\) and includes all boson numbers. We use the same bosonic primaries in every row and write \(D_B(z)=\prod_r(1-z^{d_r})\). Extracting the coefficient of \(w^s\) gives
\begin{equation}
 \widehat H_s(z)=[w^s]\widehat H(z,w),\quad
 \mathcal{Q}_s(z)=D_B(z)\widehat H_s(z)=\sum_j c_{s,j}z^j,\quad
 \mathcal Q(z,w)=\sum_{s=0}^F w^s\mathcal{Q}_s(z).
 \label{eq:charge-row}
\end{equation}
The series \(\widehat H_s\) counts all singlets in \(M_s\), whereas the coefficients of \(\mathcal Q_s\) are alternating sums of Betti numbers. At \(s=0\) we write \(\widehat H_0(z)=H_{b,0}^{(N)}(z)\equiv H_{N,b}(z)\).

Scalar matrices act trivially by conjugation, so the effective complex color group is \(G=PGL_N(\C)\). Write \(V_\lambda\) for the irreducible color representation of highest weight \(\lambda\). Before singlet projection the fermionic states span \(U_s=\Lambda^s((\g^*)^{\oplus f})\), with \(\dim U_s=\binom Fs\). The trace pairing identifies \(U_s\) with its dual, so \(V_\lambda\) and \(V_\lambda^*\) occur with the same multiplicity \(m_{f,s}(\lambda)\). Each copy of \(V_\lambda^*\) pairs with a bosonic copy of \(V_\lambda\). With \(V=\mathfrak{gl}_N\) this gives
\begin{align}
 M_s&=\bigl[\Sym((V^*)^{\oplus b})\otimes U_s\bigr]^G   \simeq\bigoplus_\lambda m_{f,s}(\lambda)\,\Hom_G\bigl(V_\lambda,\Sym((V^*)^{\oplus b})\bigr),\notag\\
 \mathcal{Q}_s(z)&=\sum_\lambda m_{f,s}(\lambda)K_{b,N;\lambda}(z),\notag\\
 K_{b,N;\lambda}(z)&=D_B(z)\Hilb\!\bigl(\Hom_G(V_\lambda,\Sym((V^*)^{\oplus b}));z\bigr).
 \label{eq:charge-color-decomposition}
\end{align}
Here \(\Hom_G\) is the space of \(G\)-equivariant linear maps from \(V_\lambda\) to the bosonic polynomials. Equivariance means that applying a color rotation before or after the map gives the same result. By Schur's lemma, each copy of \(V_\lambda\) contributes one independent map. The coefficient of \(z^j\) in the Hilbert series of this space therefore counts copies of \(V_\lambda\) at boson number \(j\). Removing the primary denominator gives the channel polynomial \(K_{b,N;\lambda}\), which can have negative coefficients. Only the singlet channel contributes at \(s=0\). At \(s=1\) each flavor supplies one adjoint, so \(\mathcal Q_1=fK_{b,N;\mathrm{adj}}\).

\subsection{The spin sum at two colors}
\label{subsubsec:charge-rank-one}
For two colors the effective compact group is \(SO(3)\): a traceless matrix is a spin-one vector. A bosonic tensor of spin \(\ell\) and a fermionic tensor of spin \(m\) make precisely one singlet if \(\ell=m\), and none otherwise. This evaluates the Molien--Weyl projection without using residues. We first remove the scalar traces of both sets of oscillators.

Use a weight variable \(u\) such that the three spin-one weights are \(u,1,u^{-1}\). One fermion flavor contributes \((1+wu)(1+w)(1+w/u)\). Let \(e_{f,\ell}\) count weight \(\ell\geq0\) in the \(f\)-flavor exterior algebra. Every integer spin \(m\geq\ell\) contributes one such weight; subtracting the next weight isolates the spin-\(\ell\) states:
\begin{equation}
	\begin{aligned}
		e_{f,\ell}(w) &=[u^\ell]\big[(1+wu)(1+w)(1+w/u)\big]^f = (1+w)^f\sum_{a=0}^{f-\ell}
		\binom{f}{a+\ell}\binom{f}{a}w^{2a+\ell},\\
		\mu_{f,\ell}(w)&=e_{f,\ell}(w)-e_{f,\ell+1}(w).
	\end{aligned}  \label{eq:charge-rank-one-mu}
\end{equation}
Here \(0\leq\ell\leq f\), \(e_{f,f+1}=0\): at most one positive-weight mode can be filled per flavor. Thus \(m_{f,s}(\ell)=[w^s]\mu_{f,\ell}(w)\) counts the copies of spin \(\ell\) at fixed fermion number \(s\).

For \(b\geq1\), separate the bosonic zero-weight modes and perform the same subtraction on the symmetric Fock space:
\begin{equation}
 C_{b,\ell}(z)=[u^\ell]\frac{1}{(1-zu)^b(1-z/u)^b},\qquad
 h_{b,\ell}(z)=\frac{C_{b,\ell}(z)-C_{b,\ell+1}(z)}{(1-z)^b}.
 \label{eq:charge-rank-one-h}
\end{equation}
Thus \(h\) counts spin multiplicities for \emph{traceless} bosons. To evaluate \(C_{b,\ell}\), note that weight \(\ell\) requires \(\ell+a\) positive and \(a\) negative quanta. Summing their binomial degeneracies gives \(z^\ell\binom{b+\ell-1}{\ell}{}_2F_1(b+\ell,b;\ell+1;z^2)\). Here \({}_2F_1(A,B;C;v)\) denotes the Gauss hypergeometric series with coefficient \((A)_a(B)_a/[(C)_a\,a!]\) at order \(v^a\), where \((A)_a=A(A+1)\cdots(A+a-1)\) and \((A)_0=1\). By \href{https://dlmf.nist.gov/15.8.E1}{Euler's transformation} the sum has a finite evaluation:
\begin{align}
 C_{b,\ell}(z)=\frac{z^\ell A_\ell(z^2)}{(1-z^2)^{2b-1}},\qquad
 A_\ell(v)=\binom{b+\ell-1}{\ell}\sum_{a=0}^{b-1}
   \frac{(1-b)_a(\ell+1-b)_a}{(\ell+1)_a\,a!}\,v^a . 
 \label{eq:charge-rank-one-finite}
\end{align}
For \(\ell=0\), the same Euler transformation gives the Hilbert series \(C_{b,0}(z)\) of the one-color vector model with \(b\) flavors and meson fugacity \(t=z^2\)~\cite[eqs.~(2.18) and~(6.13)]{deMelloKochJoungYoon2026HiddenFermions}.
Pairing equal spins and restoring the scalar traces yields the reduced and full partition functions in the conventions of \eqref{eq:trace-factorization}:
\begin{align}
 \widehat H_{b,f}^{(2)}(z,w)
 &=\frac{1}{(1-z)^b}\sum_{\ell=0}^{f}\mu_{f,\ell}(w)h_{b,\ell}(z),
 &H_{b,f}^{(2)}(z,w)&=(1+w)^f\widehat H_{b,f}^{(2)}(z,w).
 \label{eq:charge-rank-one-full}
\end{align}
 For \(b=0\) the bosonic vacuum has spin zero, so \(h_{0,\ell}=\delta_{\ell0}\) (one for \(\ell=0\), zero otherwise) and the reduced answer is \(\mu_{f,0}\). For \(b=1\), \(h_{1,\ell}=z^\ell/(1-z^2)\); at \(f=1\) this recovers \eqref{eq:one-one-reduced-HS}.

For \(b\geq2\) the standard Gram presentation admits Teranishi's system of \(b\) linear and \(3b-3\) quadratic primaries~\cite[section~7]{teranishi1988hilbert} (see appendix~\ref{app:primaries}). For \(N=2\) we label the color representation by its spin \(\ell\), so the numerator \(K_{b,N;\lambda}\) of \eqref{eq:charge-color-decomposition} is written \(K_{b,2;\ell}\). Removing the primary dressings gives
\begin{equation}
 K_{b,2;\ell}(z)=(1-z^2)^{3b-3}h_{b,\ell}(z),\qquad
 \mathcal Q_{b,f,2}(z,w)=
    \sum_{\ell=0}^{f}\mu_{f,\ell}(w)K_{b,2;\ell}(z).
 \label{eq:charge-rank-one-numerator}
\end{equation}
Each \(K_{b,2;\ell}\) is a polynomial because the corresponding covariants form a finite module over the parameter algebra. For example, \(K_{2,2;\ell}=(\ell+1)z^\ell+\ell z^{\ell+1}\); at \(\ell=1\) the two bosonic color vectors and their cross product form a basis of spin-one covariants over the primary algebra, of degrees \(1,1,2\). For \(b=2,3\) our \(h_{b,\ell}\) agree with the \(SO(3)\) covariant series of Dhont, Cassam-Chena{\"i} and Patras~\cite[sections~2.3.2--2.3.3]{DhontCassamChenaiPatras2021Molien}. This spin sum gives every numerator coefficient. To separate its homological contributions one needs the additional information in appendix~\ref{app:koszul-spin}.

\subsection{Nine trace relations at two colors}
\label{sec:NoHironaka}
\label{subsec:survey-interior}

For \(b=3\) and \(N=2\), the spin sum \eqref{eq:charge-rank-one-numerator} shows how negative coefficients first arise. At \(f=1\) every row is free. The fermions carry at most spin one, and we show below that a first relation requires spin at least two. At \(f=2\) a gap at \(j=4\) separates the positive and negative parts of the \(s=2\) row in figure~\ref{fig:intro-charge-maps}.

The \(f=2\) result admits an independent check from \(D=4\) supersymmetric Yang--Mills quantum mechanics. For \(SU(2)\) with two fermions and \(1,3,5\) bosons, Campostrini and Wosiek count \(9,63,240\) singlets, respectively~\cite[table~2]{CampostriniWosiek2004D4}. Their bosons are traceless, so the six Gram parameters contribute a factor \((1-z^2)^6\) in extracting the numerator. This gives \mbox{\(c_{2,5}=240-6\cdot63+15\cdot9=-3\)}. The same row follows from the generating functions of Trzetrzelewski~\cite[appendix~E]{Trzetrzelewski2007singlets} and Ydri~\cite[eq.~(4.18)]{Ydri2026Molien} after multiplying their numerators by \(1+z\) to use the Gram denominator.

For the same field content, removing the fermion traces in the diagonal \(1/8\)-BPS model leaves sixteen secondaries over six bosonic primaries~\cite[eqs.~(3.10)--(3.13)]{GaddeRajTomar2026Hironaka}. The two remaining fermion modes are odd under color exchange. Their product is invariant, so the \(s=2\) row repeats the bosonic row \(1+3z^2\). For full matrices, two fermions occupy two of six modes and can carry color spin two. This channel gives both negative terms in \(1+9z+15z^2+9z^3-3z^5-z^6\), the \(s=2\) numerator for the nine primaries of figure~\ref{fig:intro-charge-maps}.

For three fermion flavors, the spin sum \eqref{eq:charge-rank-one-full} gives the reduced Hilbert series in the two-fermion sector,
\begin{equation}
 \widehat H_2(z)=[w^2]\widehat H_{3,3}^{(2)}(z,w)
 =\frac{3+18z+36z^2+27z^3-9z^5-3z^6}{(1-z)^3(1-z^2)^6}.
 \label{eq:survey-two-fermion-series}
\end{equation}
The factors in the denominator come from the three linear boson traces and the six quadratic Gram invariants. By \eqref{eq:charge-row}, the coefficient of \(z^j\) in the numerator \(\mathcal Q_2(z)\) gives the entry in column \(j\) of the boxed row in figure~\ref{fig:survey-matched}. The gap at \(j=4\) persists, but the deficit at \(j=5\) grows from three to nine.

\begin{figure}[tb]
\centering
\begin{tikzpicture}[x=8.5mm,y=5.2mm,font=\small]

\begin{scope}

 \draw[step=1,gray!35,thin,shift={(-.5,-.5)}] (0,0) grid (8,10);
 \foreach \j in {0,...,7} \node at (\j,-.95) {\j};
 \foreach \s in {0,...,9} \node at (-1,\s) {\s};
 \node at (3.5,-1.9) {\(j\)}; \node at (-1,10.35) {\(s\)};
 \foreach \j/\s/\v in {0/0/1,3/0/1,1/1/9,2/1/9,0/2/3,1/2/18,2/2/36,3/2/27,5/2/-9,6/2/-3,0/3/10,1/3/27,2/3/75,3/3/84,4/3/15,5/3/-24,6/3/-16,7/3/-3,0/4/6,1/4/54,2/4/108,3/4/108,4/4/45,5/4/-27,6/4/-33,7/4/-9,0/5/6,1/5/54,2/5/108,3/5/108,4/5/45,5/5/-27,6/5/-33,7/5/-9,0/6/10,1/6/27,2/6/75,3/6/84,4/6/15,5/6/-24,6/6/-16,7/6/-3,0/7/3,1/7/18,2/7/36,3/7/27,5/7/-9,6/7/-3,1/8/9,2/8/9,0/9/1,3/9/1}{
  \ifnum\v<0\relax\def\shadecell{orange!35}\else\def\shadecell{blue!16}\fi
  \fill[\shadecell] (\j-.47,\s-.47) rectangle (\j+.47,\s+.47);
  \node[font=\fontsize{8}{9}\selectfont,inner sep=0pt] at (\j,\s) {\(\v\)};
 }
 \draw[black!65,densely dashed] (3.5,-.48) -- (3.5,9.48);
 \draw[black!80,line width=.7pt] (-.5,1.5) rectangle (7.5,2.5);
 \draw[black!70,line width=.6pt] (5,2) circle[x radius=.42,y radius=.43];
 \node[font=\footnotesize] at (4,2) {\(0\)};
 \draw[black!80,line width=.7pt] (6.44,1.56)--(6.44,2.44);
 \draw[black!70] (6.45,2) -- (8.1,2);
 \node[anchor=west,font=\footnotesize] at (8.1,2) {\(j=6\)};
\end{scope}
\end{tikzpicture}
\caption[The two-fermion deficit at three flavors]{Reduced coefficients for \((b,f,N)=(3,3,2)\) with the same primary ring as in figure~\ref{fig:intro-charge-maps}. Blue and orange cells give positive and negative coefficients, respectively. Blank cells vanish. The dashed line marks the end of the pure bosonic row. The boxed row has a zero at \(j=4\), a deficit of nine at \(j=5\) and its last occupied site at \(j=6\).}
\label{fig:survey-matched}
\end{figure}

\paragraph{From a negative coefficient to nine operator relations.}
In the circled cell of figure~\ref{fig:survey-matched}, we can count all primary dressings of the lower-charge families as independent and compare the result with the singlet projection,
\[
 [z^5]\frac{3+18z+36z^2+27z^3}{(1-z)^3(1-z^2)^6}=3060,
 \qquad
 [z^5w^2]\widehat H_{3,3}^{(2)}=3051 .
\]
The term \(-9z^5\) in \eqref{eq:survey-two-fermion-series} corrects this overcount. To decide how many relations contribute, we need the individual homology groups in \eqref{eq:alternating-betti}.

Write \(H_i=H_i(\boldsymbol p;M)_{j,s}\) at the charges under consideration. Use the traceless matrices \(Y_i,\Psi_\alpha\) of \eqref{eq:odd-trace-split} with \(i,\alpha=1,2,3\). In each flavor space take \(\epsilon_{123}=+1\). Define the six quadratic primaries and two families of single-fermion trace operators
\begin{align}
 g_{ij} =\Tr(Y_iY_j), \qquad u_{i\alpha} =\Tr(Y_i\Psi_\alpha),\qquad C_{k\alpha} =\tfrac12\sum_{i,j=1}^{3}\epsilon_{kij}\Tr(Y_iY_j\Psi_\alpha).
 \label{eq:survey-cofactors}
\end{align}
The other three primaries are the linear traces \(t_i\). Since \(g_{ij}=p_{ij}-\tfrac12 t_i t_j\) with \(p_{ij}=\Tr(X_iX_j)\), replacing \(p_{ij}\) by \(g_{ij}\) leaves the primary ring in figure~\ref{fig:intro-charge-maps} unchanged. At \((j,s)=(5,2)\) the nine trace relations are
\begin{equation}
 \mathcal S_{m\mu}=\sum_{r,i,k=1}^{3}\sum_{\rho,\sigma=1}^{3}\epsilon_{mri}\epsilon_{\mu\rho\sigma}\,g_{rk}C_{k\rho}u_{i\sigma}=0,\qquad m,\mu=1,2,3 .
 \label{eq:survey-nine}
\end{equation}
To see how a trace relation gives a Koszul cycle, let \(e^{\rm Gr}_{rk}=e^{\rm Gr}_{kr}\) be the basis vector that records which Gram primary \(g_{rk}\) dresses the operator \(C_{k\rho}u_{i\sigma}\). Replacing \(g_{rk}\) by this label in each term of \eqref{eq:survey-nine} gives the chain
\[
 Z_{m\mu}=\sum_{r,i,k=1}^{3}\sum_{\rho,\sigma=1}^{3}\epsilon_{mri}\epsilon_{\mu\rho\sigma}\,(C_{k\rho}u_{i\sigma})\otimes e^{\rm Gr}_{rk}\in K_1(\boldsymbol p;M)_{5,2}.
\]
By \eqref{eq:koszul-differential}, \(d_1\) puts the primary back: \(d_1(O\otimes e^{\rm Gr}_{rk})=g_{rk}O\). The trace identity therefore gives
\[
 d_1 Z_{m\mu}=\mathcal S_{m\mu}=0.
\]
Thus each \(Z_{m\mu}\) is a cycle. Appendix~\ref{app:case-nine} proves that these nine cycles are independent modulo boundaries and exhaust \(H_1\). No other level contributes at this charge. Under the bosonic and fermionic flavor groups \(SU(3)_B\times SU(3)_F\), the relations transform as \((\overline{\mathbf 3},\overline{\mathbf 3})\), with one antifundamental index for each group.

\paragraph{Counting the relations by spin.}
The primaries act only on the bosons, so we can compute their homology before selecting singlets. Remove the bosonic traces and let \(A\) be the polynomial ring on the traceless bosons. Write \(U\) for the color representation of the occupied fermions. For \(M=(A\otimes U)^G\) and \(S=\C[\boldsymbol p]\subset A^G\), we have
\begin{equation}
 \Tor_i^S(\C,M)\simeq H_i(\boldsymbol p;M)
 \simeq\bigl(H_i(\boldsymbol p;A)\otimes U\bigr)^G .
 \label{eq:universal-covariant-koszul}
\end{equation}
The first isomorphism uses the Koszul resolution of \(\C\) over \(S\). The second says that we can compute the bosonic homology once, keeping its color indices, and then contract with the fermions to make singlets. Indeed, each Koszul differential multiplies by color-singlet primaries and acts trivially on \(U\); tensoring with \(U\) and projecting onto singlets by group averaging are both exact. Changing the fermion occupations therefore changes only the final color contraction. Restoring the bosonic traces as independent primary variables does not change the answer: their own Koszul complex leaves only the constants in degree zero.

At \(N=2\) the color contraction in \eqref{eq:universal-covariant-koszul} pairs multiplets of equal spin, as in section~\ref{subsubsec:charge-rank-one}. Take the list of all Gram pairings of the traceless bosons. Let \(t_{i,j,\ell}\) count spin-\(\ell\) multiplets in its bosonic Koszul homology at level \(i\) and boson number \(j\), and let \(H_i^{\rm Gr}(j,s)\) denote the mixed homology for this same list. The singlet projection commutes with homology even when the list of all pairings is redundant; it is then the Koszul homology for the full list, not necessarily the Betti numbers for a choice of parameters. At fermion number \(s\) there are \(m_{f,s}(\ell)\) fermionic copies of spin \(\ell\). Each matched pair contains one singlet, so
\begin{equation}
 \dim H_i^{\rm Gr}(j,s)=\sum_{\ell=0}^{f}t_{i,j,\ell}\,m_{f,s}(\ell).
 \label{eq:survey-betti}
\end{equation}
For \(b=3\) the six Gram pairings are the quadratic parameters. The orthogonal Littlewood complexes assign a color spin and a homological degree to each contributing flavor Young diagram~\cite{samSnowdenWeyman2013littlewood}. At \(j=5\), \eqref{eq:app-three-boson-betti} gives three copies of spin two in \(H_1\), while the generators carry spins four and five. Two fermions can match only spin two among these channels. Each choice of two distinct flavors supplies one highest-weight state by filling both weight-\(+1\) modes. Thus \(c_{2,5}=-3\binom f2\), giving \(0,-3,-9\) for \(f=1,2,3\), respectively.

For these three models each nonzero cell receives contributions from just one level. By \eqref{eq:app-three-boson-betti}, spin \(\ell\geq1\) supplies generators at \(j=\ell,\ell+1\), and spin zero at \(j=0,3\). First relations require \(\ell\geq2\) and occur at \(j=\ell+3,\ell+4\). There are no higher relations. Since the fermion spin is at most \(f\), for \(f\leq3\) all generators lie at \(j\leq4\) and all relations at \(j\geq5\). Blue cells count generators and orange cells count first relations in absolute value:
\[
 \beta_{0;j,s}=\max(c_{s,j},0),\qquad
 \beta_{1;j,s}=\max(-c_{s,j},0).
\]
The gap at \(j=4\) in the boxed row of figure~\ref{fig:survey-matched} is a genuine absence of classes. The row contains \(3+18+36+27=84\) generators and \(9+3=12\) first relations. To compute the rank of \(M_2\) over \(S\), we allow rational functions of the primaries as coefficients and take the dimension over this field. With no higher relations, this rank is \(84-12=72\).

\subsection{Generators and two levels of relations}
Consider \((b,f,N)=(4,3,2)\). The four traceless bosonic matrices give ten pairings \(g_{ac}=\Tr(Y_aY_c)\), but their Gram matrix has rank at most three. We keep the four linear traces and use nine quadratics, replacing \(g_{14},g_{23}\) by their sum. With a common fugacity for the four matrices, the pure bosonic Hilbert series is~\cite[eq.~(3.39)]{deMelloKoch:2025ngs}
\[
 H_{2,4}(z)=\frac{1+z^2+4z^3+z^4+z^6}{(1-z)^4(1-z^2)^9}.
\]
The numerator gives the bottom row of figure~\ref{fig:survey-four-map}. Its last term counts a single bosonic secondary at \(j=6\). In the \(s=3\) row the coefficient becomes negative at this same charge and turns positive again at \(j=8\). Table~\ref{tab:survey-four-betti} resolves the two sign changes by homological degree. Appendix~\ref{app:case-plus} derives the table for the nine quadratic parameters above. Keeping all ten pairings in \eqref{eq:survey-betti} would give a different complex.

\begin{figure}[!htbp]
\centering
\begin{tikzpicture}[x=8.5mm,y=5.2mm,font=\small]
 \draw[step=1,gray!35,thin,shift={(-.5,-.5)}] (0,0) grid (11,10);
 \foreach \j in {0,...,10} \node at (\j,-.95) {\j};
 \foreach \s in {0,...,9} \node at (-1,\s) {\s};
 \node at (5,-1.9) {\(j\)}; \node at (-1,10.35) {\(s\)};
 \foreach \coeffs [count=\s from 0] in {%
    {1,0,1,4,1,0,1,0,0,0,0},
    {0,12,18,12,18,12,0,0,0,0,0},
    {3,24,69,96,69,24,3,0,0,0,0},
    {10,36,144,256,189,56,-9,-16,1,4,1},
    {6,72,204,336,339,132,-51,-48,3,12,3},
    {6,72,204,336,339,132,-51,-48,3,12,3},
    {10,36,144,256,189,56,-9,-16,1,4,1},
    {3,24,69,96,69,24,3,0,0,0,0},
    {0,12,18,12,18,12,0,0,0,0,0},
    {1,0,1,4,1,0,1,0,0,0,0}%
 }{
  \foreach \val [count=\j from 0] in \coeffs {
   \ifnum\val=0\relax\else
    \ifnum\val<0\relax\def\shadecell{orange!35}\else\def\shadecell{blue!16}\fi
    \fill[\shadecell] (\j-.47,\s-.47) rectangle (\j+.47,\s+.47);
    \node[font=\fontsize{8}{9}\selectfont,inner sep=0pt] at (\j,\s) {\(\val\)};
   \fi
  }
 }
 \draw[black!65,densely dashed] (6.5,-.48) -- (6.5,9.48);
 \draw[black!80,line width=.7pt] (-.5,2.5) rectangle (10.5,3.5);
 \foreach \j in {6,8} \draw[black!70,line width=.6pt] (\j,3) ellipse [x radius=.42,y radius=.43];
\end{tikzpicture}
\caption[Two sign changes in the three-fermion row]{Reduced coefficients \(c_{s,j}\) for \((b,f,N)=(4,3,2)\) from the spin sum \eqref{eq:charge-rank-one-numerator}. As in figure~\ref{fig:survey-matched}, blue and orange indicate positive and negative coefficients, blank cells are zero and the dashed line marks the end of the pure bosonic row. In the boxed \(s=3\) row, the circled entries mark the first negative coefficient and the return to positive values. Table~\ref{tab:survey-four-betti} gives their decomposition.}
\label{fig:survey-four-map}
\end{figure}

\begin{table}[!htbp]
\centering
\begin{tabular}{@{}l*{11}{r}@{}}
\toprule
\(j\) &0&1&2&3&4&5&6&7&8&9&10\\
\midrule
\(\dim H_0\)&10&36&144&256&189&56&10&0&0&0&0\\
\(\dim H_1\)&0&0&0&0&0&0&19&16&0&0&0\\
\(\dim H_2\)&0&0&0&0&0&0&0&0&1&4&1\\
\midrule
\(c_{3,j}\)&10&36&144&256&189&56&\(-9\)&\(-16\)&1&4&1\\
\bottomrule
\end{tabular}
\caption[Betti numbers at three fermions]{The reduced \(s=3\) row for \((b,f,N)=(4,3,2)\), summed over fermion flavors. The first three rows give \(\dim H_i=\beta_{i;j,3}\) at each \(j\). Their alternating sum gives \(c_{3,j}\) in the last row. Generators and first relations coexist at \(j=6\). The positive tail at \(j=8,9,10\) counts only relations among relations.}
\label{tab:survey-four-betti}
\end{table}

The first circled entry in figure~\ref{fig:survey-four-map} is \(-9\). At \(j=5,s=2\) in figure~\ref{fig:survey-matched} the same number came from nine first relations alone. Here, at \(j=6,s=3\), it counts \emph{ten generators minus nineteen first relations}.

To see the ten generators, write \(\tau=g_{14}=-g_{23}\) modulo the nine quadratic primaries. The Gram determinant sets \(\tau^4=0\), while \(\tau^3\) survives as the highest pure-boson secondary. The ten generators can be represented by
\begin{equation}
 \tau^3\Tr(\Psi_\alpha\Psi_\beta\Psi_\gamma),
 \qquad 1\leq\alpha\leq\beta\leq\gamma\leq3 .
 \label{eq:survey-four-generators}
\end{equation}
The trace of three traceless two-color matrices contracts their color vectors with the antisymmetric tensor. Exchanging two fermions gives a second minus sign, so the flavor tensor is symmetric and has \(\dim\Sym^3\C^3=10\) components. As shown in appendix~\ref{app:case-plus}, these ten operators in the spin-zero channel exhaust the generators at this charge. The nineteen first relations arise entirely from the spin-three channel.

\paragraph{A second syzygy at \texorpdfstring{\(j=8\)}{j=8}.}
The second circled entry, \(+1\), counts a relation among relations. After splitting off the four linear traces, nine quadratic primaries remain. Multiplying each of the nineteen first relations at \(j=6\) by each quadratic gives \(171\) formal dressings. These exhaust \(F_1\) at \((8,3)\), since the sixteen relations at \(j=7\) cannot reach \(j=8\) and no first relation starts there.

To see which dressings cancel, order the quadratics \(p_1,\ldots,p_9\) as in \eqref{eq:app-nine-quadratics}. We can choose nine of the nineteen first relations in the form
\[
 R_{r'}=\sum_{r=1}^9 p_r[Z_{rr'}],\qquad
 [Z_{rr'}]=-[Z_{r'r}],\qquad r'=1,\ldots,9 .
\]
Each \([Z_{rr'}]\) is a linear combination of generator symbols for operators with four bosons and three fermions. For example, \([Z_{12}]\) represents
\[
 -\frac{1}{16}\Bigl[\Tr(Y_3\Psi_1)\Tr(Y_4\Psi_2)
                   \Tr([Y_3,Y_4]\Psi_3)\Bigr]_{\ell=3}.
\]
The spin-three projection symmetrizes the three fermion color indices and subtracts their traces before contraction with the bosons, keeping the fermions in flavor order. Substituting the actual operators for the symbols makes each \(R_{r'}\) vanish.

Now keep the generator symbols. In the resolution \eqref{eq:free_resolution}, let \(\rho_{r'}\) be the basis element of \(F_1\) with \(\partial_1\rho_{r'}=R_{r'}\). The second syzygy is
\begin{align}
 \mathfrak s_8
 &=g_{11}\rho_1+g_{22}\rho_2+g_{33}\rho_3+g_{44}\rho_4+g_{12}\rho_5
   +g_{13}\rho_6 \notag\\
 &\quad +(g_{14}+g_{23})\rho_7+g_{24}\rho_8+g_{34}\rho_9 ,
 \label{eq:survey-second-syzygy}\\
 \partial_1\mathfrak s_8
 &=\sum_{r'=1}^9 p_{r'}R_{r'}
   =\sum_{r<r'}p_rp_{r'}\bigl([Z_{rr'}]+[Z_{r'r}]\bigr)=0 .\notag
\end{align}
For example, \(g_{11}R_1\) contains \(g_{11}g_{22}[Z_{21}]\), which cancels \(g_{22}g_{11}[Z_{12}]\) in \(g_{22}R_2\). Every pair cancels in \(F_0\) before we evaluate a single trace. Appendix~\ref{app:case-plus} constructs the full array \eqref{eq:app-second-array} and shows that the Koszul cycle associated with \eqref{eq:survey-second-syzygy} spans \(H_2\) at these charges (see \eqref{eq:app-second-syzygy}--\eqref{eq:app-spin-three-cycle}). Thus only \(170\) of the \(171\) dressings are independent. The \(+1\) in table~\ref{tab:survey-four-betti} corrects the overcount of first relations without introducing a new generator.

\paragraph{When generators and relations coexist.}
Even at \(b=3\), four fermion species suffice for generators and relations to coexist. The fermions can reach spin four, so a generator at \(j=5\) can now coexist with the spin-two relations. At \(s=4\) the spin-four multiplicity is \(\binom f4\). For spin two, count the weight-two states and subtract the weight-three states as in \eqref{eq:charge-rank-one-mu}. Two positive and two neutral modes give \(\binom f2^2\) choices. Three positive modes and one negative mode give \(f\binom f3\) more, exactly canceled by the weight-three count (three positive modes and one neutral mode). At \(j=5\), \eqref{eq:app-three-boson-betti} pairs spin four with \(5^2-1=24\) generators and spin two with \(2^2-1=3\) relations per multiplet. Hence
\begin{equation}
 c_{4,5}=\underbrace{24\binom f4}_{\dim H_0}
         -\underbrace{3\binom f2^2}_{\dim H_1}.
 \label{eq:survey-first-overlap}
\end{equation}
At \(f=4\) this is \(24-108=-84\). The coefficient turns positive at \(f=16\), where \(43680\) generators and \(43200\) first relations leave only \(480\) in the numerator. Here \(s=4\) and \(j=5\) stay fixed. As \(f\) grows, the two terms in \eqref{eq:survey-first-overlap} scale as \(f^4\) and \(3f^4/4\), leaving \(c_{4,5}\sim f^4/4\). Section~\ref{subsec:survey-limits} considers rows in which both the particle and hole numbers grow. In that limit the leading contributions cancel in the bulk of a nonfree model.
\FloatBarrier

\subsection{Three colors and six first relations}
\label{subsubsec:charge-rank-two}
At two colors a spin is its own dual. At three colors the differences between successive components of the highest weight give two nonnegative integers \((p,q)\), the Dynkin labels. The dual multiplet has labels \((q,p)\). Thus a fermion in a \(\mathbf{10}=(3,0)\) needs a boson in a \(\overline{\mathbf{10}}=(0,3)\) to make a singlet. We now count how often each partner occurs, keeping the boson and fermion charges independent.

Let \(\epsilon_1,\epsilon_2,\epsilon_3\) be the eigenvalues of a diagonal color rotation, with \(\epsilon_1\,\epsilon_2\,\epsilon_3=1\), and put \(u=\epsilon_1/\epsilon_2,\ v=\epsilon_2/\epsilon_3\). The entry in position \((i,k)\) of either matrix species acquires the phase \(\epsilon_i/\epsilon_k\). The six off-diagonal modes therefore have weights \(a\in\mathcal R=\{u,v,uv,u^{-1},v^{-1},(uv)^{-1}\}\); the two independent traceless diagonal modes have weight one. A fermionic mode of weight \(a\) is either empty or occupied, contributing \(1+wa\), whereas a bosonic mode can be occupied any number of times, contributing \((1-za)^{-1}\). The ordinary weight multiplicities, before assembling the states into color multiplets, are the coefficients
\begin{align}
 E_{r,t}(w)&=[u^rv^t]\,(1+w)^{2f}\prod_{a\in\mathcal R}(1+wa)^f,\notag\\
 B_{r,t}(z)&=[u^rv^t]\,\frac{1}{(1-z)^{2b}}\prod_{a\in\mathcal R}(1-za)^{-b}.
 \label{eq:three-color-weights}
\end{align}
Here \([u^rv^t]\) selects the specified color phase and leaves the charge fugacity untouched. A multiplet generally contains many weights, and different multiplets can share a weight. To count whole multiplets, write \(r=(2p+q)/3,\ t=(p+2q)/3\); these are the exponents of the highest-weight phase in our variables. Only integral \(r,t\) occur because every oscillator carries a ratio of eigenvalues. For either array \(A=E,B\), the three-color counterpart of the two-color subtraction in \eqref{eq:charge-rank-one-mu} is
\begin{equation}
 (\mathscr D A)_{r,t}=A_{r,t}-A_{r+1,t}-A_{r,t+1}
                  +A_{r+2,t+1}+A_{r+1,t+2}-A_{r+2,t+2}.
 \label{eq:three-color-difference}
\end{equation}
The derivation is in appendix~\ref{app:three-color-sum}. Apply this subtraction on both sides: \(\mu_{f;(p,q)}(w)=(\mathscr D E)_{r,t}\) and \(h_{b;(p,q)}(z)=(\mathscr D B)_{r,t}\). For \(\lambda=(p,q)\), \(m_{f,s}(\lambda)=[w^s]\mu_{f;(p,q)}(w)\) counts the fermionic copies of the multiplet, and \(h_{b;(p,q)}(z)\) counts its bosonic copies by degree. Pairing a multiplet with its dual gives one singlet per pair of copies. Restoring the \(b\) scalar bosonic traces gives the convention of \eqref{eq:charge-rank-one-full}:
\begin{equation}
 \widehat H_{b,f}^{(3)}(z,w)=\frac{1}{(1-z)^b}
          \sum_{(p,q)}\mu_{f;(p,q)}(w)\,h_{b;(q,p)}(z),
 \qquad H_{b,f}^{(3)}=(1+w)^f\widehat H_{b,f}^{(3)} .
 \label{eq:three-color-partition}
\end{equation}
The sum runs over the finite list of multiplets in the fermion Fock space. Inverting all three eigenvalues leaves each oscillator product unchanged, so conjugate multiplets have equal multiplicities; counting dual fermionic coordinates as in \eqref{eq:charge-color-decomposition} gives the same sum.

The decomposition \eqref{eq:charge-color-decomposition} uses the same singlet projection as the character integral of Trzetrzelewski~\cite{Trzetrzelewski2007singlets}, the flavor-resolved Young-diagram sum of de Mello Koch, Diaz and Nokwara~\cite[eq.~(3.18)]{deMelloKoch:2012sie} and Berele's hook-Schur formula~\cite[theorem~1.3]{bereleHookMatrix}. We compute the bosonic multiplicity of each required color multiplet once and reuse it in every fermion row. This also gives a check on contour calculations such as the \((3,2,5)\) example in~\cite[section~4.1]{Kristensson:2020nly}.

For more than three colors the multiplets are labeled by \(N-1\) Dynkin indices, and the same pairing with the dual representation applies. Appendix~\ref{app:channel-cutoff} gives the weight recursion and the stopping degree needed to reconstruct the rational Hilbert series.

\paragraph{One row from three color channels.} Take two bosonic matrices, one fermionic matrix and \(s=2\). Two identical fermions occupy the antisymmetric part of \(\mathbf8\otimes\mathbf8\). At weight \(uv\) there are three pairs: the \(uv\) mode with either of the two neutral modes, and the \(u\) mode with the \(v\) mode. At weights \(u^2v\) and \(uv^2\) there is one pair each; all weights of greater total exponent vanish. Thus \eqref{eq:three-color-difference} gives \(3-1-1=1\) copy of the \(\mathbf8=(1,1)\) and one copy each of \((3,0)\) and \((0,3)\). This exhausts \(\binom82=28=8+10+10\) states. For the primary degrees in appendix~\ref{app:primaries}, the two degree-one traces cancel the trace factor in \eqref{eq:three-color-partition}; the remaining factor is \(D_B(z)/(1-z)^2=(1-z^2)^3(1-z^3)^4(1-z^4)\). Multiplying each of the three bosonic channels by this factor and adding gives
\begin{align}
 \mathcal Q_2(z)&=K_{2,3;(1,1)}(z)+K_{2,3;(3,0)}(z)+K_{2,3;(0,3)}(z)\notag\\
 &=2z+6z^2+16z^3+18z^4+18z^5+8z^6-6z^8-4z^9-2z^{10}.
 \label{eq:three-color-two-fermion-row}
\end{align}
The term \(2z\) counts two ways to contract the adjoint pair with a single boson. At degree seven the coefficient vanishes. At degree eight it is \(-6\).

The three channels contribute \(0,-3,-3\) at degree eight, respectively (appendix~\ref{app:three-color-sum}). With the ten primaries of Teranishi~\cite{teranishi1986ring}, the rank computation with the scalar fermion traces restored gives \(\dim H_1^{\rm full}=8876-3876-4994=6\). All six classes survive removal of the traces, and no other homology occurs at this charge (appendix~\ref{app:case-six}). Each conjugate channel therefore supplies three first relations. Sorting the same six classes by boson occupations gives two at each of \((5,3),(4,4),(3,5)\).

The same row ends with \(-2z^{10}\). The pure bosonic row, \(\mathcal Q_0(z)=1+z^6\), ends four degrees earlier.

In all three models in table~\ref{tab:app-operator-cells}, the displayed relations occur at \(s=(b-1)(N-1)\). Is this the first fermion number at which freeness fails? Which rows still admit a secondary basis when the full algebra does not? We answer these questions in the next section. 

\section{When does a secondary basis exist?}
\label{sec:Algebra}

Bosonic primaries preserve fermion number. A secondary basis for the full model therefore requires a basis in every row over the same primaries. When this fails, the first nonfree row always occurs at \(s=(b-1)(N-1)\). After introducing our conclusions and setting up the stage, Section~\ref{subsec:free-side} bounds the fermionic color charges to establish global freeness and treats the exceptional models. Section~\ref{subsec:nonfree-wall} rules out a global basis in all other cases by testing bosonic reflection. For theories where the global Cohen-Macaulayness is broken, Section~\ref{subsec:charge-reflections} shows why sectors with few fermionic particles or few holes remain free. Section~\ref{subsec:reflection-recursion} proves that every intervening row loses reflection and, on the critical line \(b=f+1\), computes the correction recursively from smaller matrices.

\begin{theorem}[Global classification of secondary bases]\label{thm:classification}
Let \(b,f\geq0\) count the bosonic and fermionic species and let \(N\geq1\) be the matrix size. Over \(\C\), or any algebraically closed field of characteristic zero, the model admits a strict bosonic-primary Hironaka decomposition if and only if at least one of the following holds:
\begin{equation}
 N=1,\qquad b=0,\qquad f=0,\qquad b=1,\qquad (b,N)=(2,2),\qquad b\geq f+2 .
 \label{eq:classification}
\end{equation}
If a strict basis exists for one homogeneous system of bosonic parameters, it exists for every such system, though its charges and multiplicities need not be the same. Here homogeneity refers to total bosonic degree; the theorem does not guarantee a parameter system with prescribed degrees in the individual bosonic flavors.
\end{theorem}

For example, two bosonic matrices and one fermionic species admit a basis at \(N=2\) but not at \(N=3\). Adding a third bosonic matrix restores freeness at every rank.

For the individual rows \(M_s\) we remove the free fermion traces as in section~\ref{sec:color-neutralization}. Of the \(F=f(N^2-1)\) remaining modes, \(s\) are occupied and \(F-s\) are empty. Let \(t=\min(s,F-s)\) count particles or holes, whichever are fewer. For the chosen primaries, \(B_{b,N}=\deg_z\mathcal Q_0\) is the highest boson number in the pure bosonic row.

\begin{theorem}[Classification at fixed fermion number]\label{thm:row-freeness}
Let \(b,N\geq2\), \((b,N)\ne(2,2)\), and \(0\leq s\leq F\). The following statements are equivalent:
\[
 \begin{aligned}
 \text{\rm (i)}\quad & M_s\text{ is free over the bosonic parameter ring }S.\\
 \text{\rm (ii)}\quad & \mathcal Q_s(z)=z^{B_{b,N}}\mathcal Q_s(z^{-1}).\\
 \text{\rm (iii)}\quad & b\geq f+2\quad\text{or}\quad t<(b-1)(N-1).
 \end{aligned}
\]
\end{theorem}

Thus reflection about \(j=B_{b,N}/2\) tests whether the signed coefficients count a secondary basis. At \(b=N=2\) every row is free, even when reflection fails.

In a nonfree model the two protected bands extend equally far from the empty and filled states. For the three models in table~\ref{tab:app-operator-cells}, theorem~\ref{thm:row-freeness} gives
\[
 \begin{array}{c@{\qquad}c@{\qquad}c}
 (b,f,N)&\text{First nonfree }s&\text{Protected }s\\ \hline
 (3,3,2)&2&0,1,8,9\\
 (4,3,2)&3&0,1,2,7,8,9\\
 (2,1,3)&2&0,1,7,8
 \end{array}
\]
The criterion applies to the entire row \(M_s=\bigoplus_{|\svec|=s}M_{\svec}\), which includes all boson numbers and all flavor occupations at fixed \(s\). In the \((3,3,2)\) model, for example, the sector \((1,1,0)\) is nonfree, while \((2,0,0)\) at the same \(s\) is free. Two identical fermions in the latter sector form a single spin-one multiplet, below the spin needed for a first relation (section~\ref{sec:NoHironaka}).

At fixed \(b\geq2\) and \(f\geq b-1\), the first nonfree fermion number grows linearly with \(N\), whereas the number of available modes grows quadratically. Any fixed number of particles or holes therefore admits independent families at sufficiently large \(N\). A different scale governs the appearance of a new seed. For fixed \(b\ge2\) and homogeneous single-trace primaries, de Mello Koch, Rudra and Mahu showed that a nontrivial purely bosonic secondary must occur by degree \(2\log_b N+\log_b\log_b N+O_b(1)\)~\cite{deMelloKochRudraMahu2026Overcrowding}. Such a seed can appear while all its primary dressings remain independent.

\paragraph{A criterion independent of the primaries.}
Changing the primaries can move or conceal a negative coefficient. In the \((1,1,2)\) example of section~\ref{subsec:no-new-krull-directions}, changing their degrees doubled the number of families while preserving uniqueness. In contrast, no choice of primaries restores uniqueness in the three models above.

Fix the fermion occupations \(\svec\) and take \(M_{\svec}\ne0\). We test independence by removing the primary dressings one at a time. A sequence of homogeneous bosonic invariants of positive degree is \emph{regular} if multiplication by each invariant remains injective after we set the preceding ones to zero. In other words, the next dressing must keep distinct operators distinct in the quotient. The maximum length of a regular sequence is the \emph{depth} of the sector. The sector is \emph{maximal Cohen--Macaulay} if its depth equals \(D=\dim\cB_{b,N}\). This condition is equivalent to freeness over \(S\)~\cite{bruns3910} and is independent of the choice of primaries.

\paragraph{Removing the scalar traces.}
To apply the depth test we also remove the bosonic traces. The remaining matrices \(Y_i,\Psi_a\) lie in \(\g=\mathfrak{sl}_N\) and transform by conjugation under \(G=PGL_N(\C)\). Set
\begin{equation}
 \label{eq:tracefree-sector}
 \begin{alignedat}{2}
  A &= \Sym\!\big((\g^{\oplus b})^*\big),\qquad & U_{\svec} &= \bigotimes_{a=1}^{f}\Lambda^{s_a}\g^*,\\
  B &= A^G,                                     & M_{\svec}^{\rm tl} &= (A\otimes U_{\svec})^G,\qquad 0\leq s_a\leq N^2-1 .
 \end{alignedat}
\end{equation}
Here \(A\) is the polynomial ring on the traceless bosons. For example, the bosonic covariant \(P(Y)\) in the singlet \(\Tr(\Psi_a P(Y))\) transforms by conjugation. For general \(\svec\), the fermions carry \(U_{\svec}\), and projection onto \(G\)-invariants pairs their color indices with those of the bosonic covariants. Traces of bosonic words generate \(B=A^G\)~\cite{procesi1976invariant}. Multiplication by \(B\) preserves \(\svec\), making \(M_{\svec}^{\rm tl}\) a \(B\)-module.

Restoring the bosonic traces gives \(M_{\svec}\simeq\C[t_1,\ldots,t_b]\otimes M_{\svec}^{\rm tl}\). A basis extends by adjoining the \(t_i\), and setting them to zero recovers a basis for the traceless sector. Restoring the fermion traces gives a finite direct sum of charge-shifted copies, including the original module, by \eqref{eq:trace-factorization}. Thus neither operation changes whether the full model is free. The row criterion in theorem~\ref{thm:row-freeness} counts only the traceless fermions.

Let \(D_{\rm tl}=\dim B\). Choose homogeneous parameters \(\boldsymbol p=(p_1,\ldots,p_{D_{\rm tl}})\) for \(B\) and, in this proof, let \(S=\C[\boldsymbol p]\) denote the parameter ring with the linear traces removed. For \(b,N\ge2\), subtracting the generic orbit dimension gives \(D_{\rm tl}=D-b=(b-1)(N^2-1)\). As in section~\ref{subsec:no-new-krull-directions}, reductive invariant theory makes \(M_{\svec}^{\rm tl}\) finite over \(B\) and hence over \(S\)~\cite{mumford1994geometric,derksen2015computational}. No nonzero polynomial in \(B\) can annihilate a nonzero element of \(A\otimes U_{\svec}\). Thus every nonzero sector has full support, meaning that it remains nonzero locally at every point of the bosonic quotient. For such a sector we have~\cite{bruns3910,eisenbud2013commutative}\footnote{Freeness here refers to the polynomial ring \(S\). Invariants in \(B\) outside \(S\) may themselves require secondary operators.}
\begin{equation}
 M_{\svec}^{\rm tl}\text{ is free over }S
 \ \Longleftrightarrow\ 
 \operatorname{depth}_B M_{\svec}^{\rm tl}=D_{\rm tl}
 \ \Longleftrightarrow\ 
 H_i(\boldsymbol p;M_{\svec}^{\rm tl})=0\quad(i>0).
 \label{eq:classification-depth-test}
\end{equation}
Here \(\operatorname{depth}_B\) measures depth at the ideal of positive-degree elements of \(B\). At full depth every homogeneous system of parameters is a regular sequence on the sector. Thus multiplication by \(p_r\) acts injectively on \(M_{\svec}^{\rm tl}/(p_1,\ldots,p_{r-1})M_{\svec}^{\rm tl}\) at each step. Each successive quotient therefore multiplies the Hilbert series by \(1-z^{\deg p_r}\). Homogeneous lifts of a basis of \(M_{\svec}^{\rm tl}/(\boldsymbol p)M_{\svec}^{\rm tl}\) generate \(M_{\svec}^{\rm tl}\), and their free dressings give the correct dimension at every charge.

In each such sector the unique expansion reads
\[
 \mathcal O=\sum_{\alpha}P_\alpha(\boldsymbol p)\,\eta_{\alpha,\svec},
 \qquad P_\alpha(\boldsymbol p)\in S=\C[p_1,\ldots,p_{D_{\rm tl}}].
\]

Since the primaries preserve \(\svec\), a row is free exactly when each of its nonzero flavor sectors has full depth. Requiring this at every \(s\) gives the global criterion. We start with the color representations for which all primary dressings are independent.

\subsection{The stable range and the exceptional free models}
\label{subsec:free-side}
Take \(N,b\ge2\). A color weight specifies the charges under diagonal color generators. For \(x=\operatorname{diag}(x_1,\ldots,x_N)\), the matrix unit \(E_{ik}\) has charge \(x_i-x_k\). Call the roots with \(i<k\) positive, collect them in \(\Phi^+\), and write \(2\rho=\sum_{\alpha\in\Phi^+}\alpha\). Let \(n_\alpha\) be the excess of occupied \(+\alpha\) modes over occupied \(-\alpha\) modes. Each flavor supplies one mode of each sign. Thus every weight of \(U_{\svec}\) has the form
\begin{equation}
 \mu=\sum_{\alpha\in\Phi^+}n_\alpha\alpha,\qquad
 -f\leq n_\alpha\leq f,\qquad
 \mu+2\rho=\sum_{\alpha\in\Phi^+}(1+n_\alpha)\alpha .
 \label{eq:classification-fermion-weights}
\end{equation}
The diagonal adjoint modes have weight zero: they contribute states but do not change the bound. In each irreducible fermionic color multiplet there is a state annihilated by all raising operators. Its weight, the highest weight \(\lambda\), obeys the same bound. The freeness criterion below tests the shifted weight \(\lambda+2\rho\).

In the form needed here, Van den Bergh's strongly critical criterion says the following~\cite{van1990cohen,vspenko2017non}. Let \(V_\lambda\) be an irreducible color representation of highest weight \(\lambda\). If the bosonic representation has a stable point\footnote{\label{fn:stable-bosonic-background}A bosonic configuration \((Y_1,\ldots,Y_b)\) is stable if its orbit under \(PGL_N(\C)\) is closed and its stabilizer is finite. Here ``closed'' means that any limit of configurations gauge-equivalent to the original tuple is still gauge-equivalent to it; see appendix~\ref{app:reflection-proof} for an explicit example. For \(b,N\geq2\), take \(Y_1\) diagonal and traceless with distinct eigenvalues, let \(Y_2\) cyclically permute its eigenvectors, and set the remaining matrices to zero. Any \(Y_1\)-invariant subspace is spanned by a subset of these eigenvectors, but no nonempty proper subset is preserved by \(Y_2\). The tuple is thus irreducible and its orbit is closed~\cite{le1990semisimple}. A matrix commuting with \(Y_1\) must be diagonal; commuting also with \(Y_2\) forces its diagonal entries to coincide. Hence the stabilizer consists only of scalars in \(GL_N(\C)\) and is trivial in \(PGL_N(\C)\).} and \(\lambda+2\rho\) lies in the weight window \eqref{eq:classification-window} below, then \((A\otimes V_\lambda^*)^G\) is Cohen--Macaulay. The window consists of sums of the bosonic weights with one real coefficient in \((-1,0]\) per weight, including multiplicities~\cite[definition~4.4.1 and theorem~4.4.3]{vspenko2017non}. For a pair \(\alpha,-\alpha\) the difference of two such coefficients ranges over \((-1,1)\). With \(b\) copies this gives the window
\begin{equation}
 \Sigma_b=\left\{\sum_{\alpha\in\Phi^+} t_\alpha\alpha\ \middle|\ -b<t_\alpha<b\right\}.
 \label{eq:classification-window}
\end{equation}

If \(b\geq f+2\), then \(\lvert1+n_\alpha\rvert\leq f+1<b\). Equation~\eqref{eq:classification-fermion-weights} thus puts every shifted highest weight \(\lambda+2\rho\) inside \(\Sigma_b\).\footnote{The trace pairing identifies \(\g^*\) and \(\g\) as color representations, so \(U_{\svec}\) and its dual obey the same weight bound.} Applying the theorem to each irreducible summand gives full depth, and \eqref{eq:classification-depth-test} gives a free basis in every sector. At \(b=f+1\), filling all positive-root modes gives the shifted highest weight \(2b\rho\), exactly on the open boundary of \(\Sigma_b\). Section~\ref{subsec:nonfree-wall} determines what happens there by testing the singlet partition function.

The same shift is visible in the singlet projection. For a positive root let \(x\) be the corresponding ratio of holonomy eigenvalues. In the symmetric Weyl measure \eqref{eq:weyl-integration} the pair of roots contributes \((1-x)(1-x^{-1})\), with leading power \(x^1\) as \(x\to\infty\). For this root pair, \(x^k\) represents the color weight \(k\alpha\), so the leading term of the Weyl factor as \(x\to\infty\) picks out its largest weight, \(+\alpha\). At generic nonzero fugacities the oscillator factors for that pair contribute a power \(x^{-1}\) per boson and \(x^{+1}\) per fermion~\cite{Kristensson:2020nly}. The net power is \(x^{1+f-b}\): the extra unit comes from the gauge measure, not from a matter oscillator. The sum of the positive roots is \(2\rho\), so the Haar contribution is precisely the shift encountered above. 

Two limits are immediate. At \(N=1\) all letters are singlets, so the fermion occupation monomials form a basis over the bosonic polynomial ring. At \(f=0\) the only sector is \(B\) itself. The Hochster--Roberts theorem makes \(B\) Cohen--Macaulay~\cite{hochster1974rings}. Homogeneous lifts of a basis of \(B/(p_1,\ldots,p_{D_{\rm tl}})B\) form a free basis of \(B\) over \(\C[p_1,\ldots,p_{D_{\rm tl}}]\)~\cite{stanley1996combinatorics}.

We now turn to three special cases in which freeness holds for \emph{any} number of fermionic species, for three different reasons.

\paragraph{No bosonic matrix: a finite singlet space.}
For \(b=0\) there are no bosonic primaries: the parameter sequence is empty and \(S=\C\). Before gauge projection the \(f\) full fermionic matrices provide \(fN^2\) creation operators. Their exterior algebra has dimension \(2^{fN^2}\), so its singlet subspace is finite dimensional as well. Choose a basis \(\{\eta_\alpha\}\) of that subspace with definite fermion occupations. Then
\[
 \cA_{0,f}^{(N)}=\bigoplus_\alpha \C\,\eta_\alpha .
\]
Since there is no bosonic dressing, this gives a strict secondary decomposition. Products of the \(\eta_\alpha\) may still be dependent. For one full fermionic matrix the algebra is explicitly the exterior algebra on \(\Tr(\psi^{2k-1})\), \(1\leq k\leq N\)~\cite[theorem~1.3]{itoh2016invariant}. Consequently \(H_{0,1}^{(N)}(w)=\prod_{k=1}^{N}(1+w^{2k-1})\), of total dimension \(2^N\), while for \(\widehat H_{0,1}^{(N)}\) the product starts at \(k=2\) because \(\Tr\psi\) has been removed. The full product counts the states of the gauged fermionic matrix oscillator~\cite{Berenstein:2019esh}. The proof at general \(f\) requires only finite dimensionality.

\paragraph{One bosonic matrix: separating the trace factors.}
For \(b=1\) and \(N\geq2\), first consider the traceless boson \(Y\) of \eqref{eq:odd-trace-split}. The invariant ring is \(B=\C[\Tr(Y^2),\ldots,\Tr(Y^N)]\), the ring of symmetric polynomials in the eigenvalues of \(Y\). Thus, for one bosonic matrix, the trace invariants themselves form the polynomial ring of primaries, \(S=B\). To construct mixed invariants, however, we also need bosonic dressings with open color indices, as \(Y\) in \(\Tr(\Psi Y)\). Kostant's separation theorem~\cite{kostant1963lie} can describe the polynomials \(A=\Sym(\g^*)\) that still carry color. There is a graded space of harmonic polynomials \(\mathcal H\)\footnote{In oscillator language, these are the degree-\(j\) states annihilated by every bosonic trace annihilation operator; they need not themselves be color singlets.} for which multiplication gives an isomorphism
\[
 B\otimes\mathcal H \xrightarrow{\ \sim\ } A,\qquad p\otimes h\longmapsto ph .
\]
Thus, after choosing a homogeneous basis of harmonics, every polynomial in the matrix entries has a unique expansion in that basis with invariant trace polynomials as coefficients. The multiplication map respects color: the trace factors are singlets, while the harmonics can carry the indices needed to contract with fermions.

Now couple \(Y\) to a finite-dimensional color representation \(U\) and project onto gauge singlets. The trace factors can be pulled through this projection unchanged, giving
\begin{equation}
 (A\otimes U)^G \simeq B\otimes(\mathcal H\otimes U)^G .
 \label{eq:classification-kostant}
\end{equation}
The last factor is finite dimensional because each irreducible color representation occurs in \(\mathcal H\) with finite multiplicity~\cite{kostant1963lie}. Taking \(U=U_{\svec}\), a homogeneous basis of \((\mathcal H\otimes U_{\svec})^G\) therefore gives the secondary operators in that occupation sector. For \(b=f=1\), Korcyl gives an oscillator construction in which composite fermionic operators act on states built from bosonic traces~\cite[eq.~(25)]{Korcyl2010Bricks}. Adding fermion species changes \(U_{\svec}\), but not the separation of bosonic trace factors. Restoring \(\Tr X\) as an independent degree-one primary gives the full bosonic convention used in both \(H\) and \(\widehat H\); restoring the free fermionic traces gives \(H\). 

\paragraph{Two bosonic matrices at \(N=2\): regularity before the singlet projection.}
The two traceless bosons are vectors \(x,y\) of \(SO_3(\C)\), the adjoint realization of \(PGL_2\). Their invariants are generated by the three Gram entries \(x\cdot x,\ x\cdot y,\ y\cdot y\)~\cite{Weyl1939ClassicalGroups}. No oriented volume can be formed with only two vectors, and a generic symmetric \(2\times2\) matrix is realized as their Gram matrix, so the three entries are algebraically independent. 

To control the fermion sectors, we show that the Gram entries form a regular sequence in the polynomial ring of the six \emph{uncontracted} components. When all three Gram entries vanish, the span of \(x,y\) is totally isotropic (the dot product of any two vectors in it vanishes) and hence at most one-dimensional in \(\C^3\). If \(x\ne0\), we must therefore have \(y=\lambda x\). Choosing \(x\) on the cone \(x\cdot x=0\) gives two parameters, and \(\lambda\in\C\) gives a third. If \(x=0\), only \(y\cdot y=0\) remains, so this locus has dimension two. The common zero set thus has dimension \(2+1=3\), hence codimension three in \(\C^6\). Three equations of this codimension in a polynomial ring form a regular sequence~\cite{bruns3910}.

The positive Koszul homology of the Gram entries therefore vanishes \emph{before} imposing the singlet constraint. Tensoring with \(U_{\svec}\) and projecting onto singlets by compact-group averaging are both exact, so this homology vanishes afterwards as well. By \eqref{eq:classification-depth-test}, every occupation sector is free over the Gram polynomials for every \(f\); the scalar traces can then be restored as in \eqref{eq:trace-factorization}. This separation of the Gram factors also follows from the harmonic decomposition for \(k\) vectors in dimension \(m\) when \(m\geq 2k-1\)~\cite[theorem~A]{Lavicka2019Semistable}. Here \(m=3\) and \(k=2\) saturate the bound.

For one traceless fermionic matrix, occupations \(s=0,3\) are color singlets, while \(s=1,2\) each transform as a vector. In either vector sector the three independent bosonic dressings are \(x\), \(y\), and \(x\times y\). Together with the two singlets this gives the eight basis elements found by Ydri~\cite[section~5.3]{Ydri2026Molien}.

\subsection{Bosonic reflection and the nonfree side of the wall}
\label{subsec:reflection-test}
\label{subsec:nonfree-wall}

What does the color bound of section~\ref{subsec:free-side} imply for the partition function under \(z\mapsto z^{-1}\)? Restore the bosonic traces and take \(b,N\geq2\). The \(b\) matrices have \(bN^2\) independent entries, and their quotient by conjugation has dimension \(D=bN^2-(N^2-1)\). Consider first a single color channel. By \eqref{eq:charge-color-decomposition}, the series \(K_{b,N;\lambda}(z)/D_B(z)\) counts copies of \(V_\lambda\) among the bosonic polynomials, including all primary dressings.

Stanley's functional equation for compact connected groups applies to a single channel under a sufficient condition on its character~\cite[theorem~4.3]{Stanley1979Combinatorics}. To see which charges enter this condition, expand the product of the character and the Weyl measure in the color eigenvalues. Each monomial specifies a set of diagonal charges that the bosonic occupations must cancel. Stanley's \emph{critical character} condition tests all these shifted weights. In our model the stronger condition \(\lambda+2\rho\in\Sigma_b\) of \eqref{eq:classification-window} suffices~\cite{van1990cohen}. Since conjugation acts with unit determinant on the matrix entries, inversion pairs \(V_\lambda\) with its dual \(V_{\lambda^*}=V_\lambda^*\):
\[
 \frac{K_{b,N;\lambda}(z^{-1})}{D_B(z^{-1})}
 =(-1)^D z^{bN^2}\frac{K_{b,N;\lambda^*}(z)}{D_B(z)} .
\]
The trace pairing on the fermions gives \(V_\lambda\) and \(V_\lambda^*\) equal multiplicities at the same fermion number \(s\). Thus, when every channel in the row passes the test, summing over channels gives a reflection law for the row itself. In particular, this holds throughout the stable range \(b\geq f+2\).

On the wall \(b=f+1\), filling all positive-root modes puts \(\lambda+2\rho=2b\rho\) on the boundary of \(\Sigma_b\). The weight bound alone cannot tell us whether the row containing this multiplet reflects. Would a free secondary basis still force reflection in such a row? Let \(M\) be the singlet module at fixed \(s\). Its Hilbert series \(\Hilb(M;z)=\sum_j\dim M_j\,z^j\) is the coefficient of \(w^s\) in \(H(z,w)\) if we keep the scalar fermion traces, or in \(\widehat H(z,w)\) if we remove them.

\begin{lemma}[Bosonic reflection of a free charge sector]\label{lem:free-row-reflection}
Let \(b,N\geq2\) and \((b,N)\ne(2,2)\). If \(M\) is free over a polynomial ring of bosonic parameters, then its Hilbert series obeys the rational-function identity
\begin{equation}
 \Hilb(M;z^{-1})=(-1)^D z^{bN^2}\Hilb(M;z).
 \label{eq:free-row-reflection}
\end{equation}
\end{lemma}

In a free row, secondary operators occur with equal multiplicities at reflected bosonic charges. Restoring the primary dressings gives the inversion factor in \eqref{eq:free-row-reflection}, which is independent of the fermion number \(s\) and of the degrees of the chosen primaries. Appendix~\ref{app:reflection-proof} proves the lemma. If the entire model had a free secondary basis, every row would obey this test; we can therefore look for a contradiction without identifying a nonfree row in advance.

First take \(f=b-1\), with \(b,N\geq2\) and \((b,N)\ne(2,2)\). We will evaluate the same signed singlet count in two ways. Here we use \(H\), with the free fermion traces included, so that each fermion species has exactly the same color modes as a full boson. Set
\begin{equation}
 I(q)=H_{b,b-1}^{(N)}(q,-q)
     =\sum_{j,s}(-1)^s q^{j+s}\dim(\cA_{b,b-1}^{(N)})_{j,s}.
 \label{eq:wall-signed-count}
\end{equation}
At fixed holonomy, a color eigenvalue \(\lambda\) contributes \(1/(1-q\lambda)\) for each bosonic species and \(1-q\lambda\) for each fermionic species. The \(b-1\) pairs cancel before the Haar integral is taken. The remaining integral counts the invariants of one bosonic matrix: on a diagonal matrix these are symmetric polynomials in its eigenvalues, freely generated by the traces of degrees \(1,\ldots,N\). Consequently
\begin{equation}
 I(q)=\prod_{r=1}^N(1-q^r)^{-1},\qquad
 \frac{I(q^{-1})}{I(q)}=(-1)^N q^{N(N+1)/2}.
 \label{eq:wall-exact-inversion}
\end{equation}
The exponent is the sum of the degrees of the independent single-matrix traces.

Suppose now that the mixed model has a strict secondary basis. Because the primaries carry zero fermion number, the fixed-\(s\) rows are direct summands and each has full depth by \eqref{eq:classification-depth-test}. Apply lemma~\ref{lem:free-row-reflection} to each row and sum with weight \(w^s\): this inverts \(z\) at fixed \(w\). To invert \(w\) as well, exchange occupied and empty fermion slots using \eqref{eq:fock-ph}. There are \(fN^2\) slots, so the two operations give
\begin{equation}
 H(z^{-1},w^{-1})=(-1)^D z^{bN^2}w^{-fN^2}H(z,w).
 \label{eq:all-free-inversion}
\end{equation}
Taking \(z=q,\ w=-q\) on the wall gives \(bN^2-fN^2=N^2\) and \(D+fN^2=2(b-1)N^2+1\). A free basis would therefore require
\begin{equation}
 \frac{I(q^{-1})}{I(q)}=-q^{N^2}.
 \label{eq:wall-free-inversion}
\end{equation}
For every \(N\geq2\), the powers in \eqref{eq:wall-exact-inversion} and \eqref{eq:wall-free-inversion} differ by \(N^2-N(N+1)/2=N(N-1)/2>0\). The disagreement proves that at least one fermion sector fails to be free on the wall.

Finally take \(f>b-1\). Operators in which the extra flavors are empty form exactly the \(b-1\) flavor model. Multiplication by any bosonic primary preserves these occupations, so this subspace is a direct summand over the same parameter ring. If the larger model were free, its parameter sequence would be regular on each direct summand, including the wall model. The contradiction above rules this out and completes the proof of theorem~\ref{thm:classification}. Appendix~\ref{app:local-dressings} gives a second proof which identifies a specific nonfree flavor sector by counting the bosonic dressings of charged fermions.

\subsection{Particle--hole symmetry and protected fermion sectors}
\label{subsec:charge-reflections}

The signed count \(H(q,-q)\) detects a failure of reflection on the wall without identifying the rows responsible. To prove that condition (iii) of theorem~\ref{thm:row-freeness} protects a row, we return to the reduced series and fix the total fermion number \(s\), summing over flavor occupations. Since the primary denominator is the same in every row, particle--hole symmetry \eqref{eq:fock-ph} gives
\begin{equation}
 \mathcal Q(z,w)=w^F\mathcal Q(z,w^{-1}),\qquad
 \mathcal Q_s(z)=\mathcal Q_{F-s}(z),\qquad c_{s,j}=c_{F-s,j}.
 \label{eq:charge-ph}
\end{equation}
This identity pairs rows at the same boson number throughout the phase diagram. Bosonic reflection instead pairs \(j\) with \(B_{b,N}-j\) within a single row. In the three-color example \eqref{eq:three-color-two-fermion-row}, the two-fermion row extends to \(j=10\) while \(B_{2,3}=6\). It therefore fails reflection about \(B_{2,3}/2\). Lemma~\ref{lem:free-row-reflection} rules out a free basis for this row.

For \(b,N\geq2\) with \((b,N)\ne(2,2)\), we first prove the sufficient condition
\begin{equation}
 \boxed{\quad t<(b-1)(N-1)\ \text{ or }\ b\geq f+2
 \quad\Longrightarrow\quad \mathcal Q_s(z)=z^{B_{b,N}}\mathcal Q_s(z^{-1}).\quad}
 \label{eq:charge-edge}
\end{equation}
The second condition covers every row in the stable chamber. The first protects a band next to the empty and filled states even on the nonfree side of the wall.

To prove the edge condition, probe the color of the occupied modes with a real diagonal generator \(x=(x_1,\ldots,x_N)\), \(\sum_i x_i=0\). A single off-diagonal mode has charge \(x_i-x_k\), of magnitude at most \(M_x=\max_i x_i-\min_i x_i\). For a given flavor, the fermion modes \(E_{ik}\) and \(E_{ki}\) carry opposite charges and can each be occupied at most once, so their net charge has magnitude at most \(|x_i-x_k|\); summing over \(i<k\) gives the bound \(A_x=\sum_{i<k}|x_i-x_k|\) per flavor and hence \(fA_x\) in total. Another bound we need is \(A_x\geq(N-1)M_x\). The pair of extreme eigenvalues contributes \(M_x\), and for each of the \(N-2\) intermediate eigenvalues its two distances to the extremes add to another \(M_x\). Counting occupied slots or holes gives the same bound in absolute value, since a filled flavor has zero color weight. Thus every highest weight \(\lambda\) in the row satisfies
\begin{equation}
 |\lambda(x)|\leq\min(tM_x,fA_x),\qquad |2\rho(x)|\leq A_x .
 \label{eq:charge-color-bound}
\end{equation}
The window \(\Sigma_b\) of \eqref{eq:classification-window} extends up to \(bA_x\) in direction \(x\). If \(t<(b-1)(N-1)\), then \(tM_x<(b-1)A_x\) for every nonzero \(x\); the Weyl shift adds at most \(A_x\). Hence \(\lambda+2\rho\) lies strictly inside the window for every color constituent of the row. The criterion of section~\ref{subsec:free-side} makes this row free. In the stable chamber the bound \(\lvert(\lambda+2\rho)(x)\rvert\le(f+1)A_x<bA_x\) for \(x\ne0\) gives the same conclusion for all \(s\). As an example, operators with one fermion insertion have the form \(\Tr(\Psi_a P(X))\), where \(P\) transforms as a matrix under conjugation. Freeness of this module of matrix concomitants is also a classical result~\cite[theorem~7.3.6]{vanDenBergh1989trace}.

The reflection now has an operator interpretation. Recall from section~\ref{sec:algebra:trace-relations} that \(H_0=H_0(\boldsymbol p;M)=M/\mathfrak m M\) removes all primary dressings. Since the primaries carry no fermion number, the component \((H_0)_{j,s}\) at boson number \(j\) and fermion number \(s\) is precisely the degree-\(j\) part of \(M_s/\mathfrak m M_s\). When \(M_s\) is free over \(S\), \(\dim (H_0)_{j,s}\) counts the independent secondaries at these charges. The degree matching in appendix~\ref{app:reflection-proof} pairs their spaces at fixed \(s\):
\begin{equation}
 (H_0)_{B_{b,N}-j,\,s}\simeq ((H_0)_{j,s})^*,
 \qquad B_{b,N}=\sum_r d_r-bN^2 .
 \label{eq:charge-seed-partner}
\end{equation}
The $s = 0$ row contains the identity at \(j=0\) as the only invariant, so its partner fixes the one-dimensional top component at \(B_{b,N}=\deg_z\mathcal Q_0\)~\cite{stanley1978hilbert}. In a free row with $s>0$, the pairing comes from the color dual of the same fermion sector. In both cases taking dimensions gives \eqref{eq:charge-edge}. For the pure two-matrix row, restoring the primary denominator recovers bosonic temperature reflection, \(H_{N,2}(z^{-1})=(-1)^{N-1}z^{2N^2}H_{N,2}(z)\), with \(z=e^{-\beta}\) and \(\beta\) the inverse temperature in oscillator units~\cite{Kristensson:2020nly,deMelloKoch:2025ngs}.

At the first unprotected charge \(s=(b-1)(N-1)\), take \(f\geq b-1\) and occupy the matrix units \(E_{1k}\) (a single nonzero entry in row one, column \(k\)), \(2\leq k\leq N\), in each of \(b-1\) flavors. This wedge is a highest-weight state: a raising operation either annihilates a factor or repeats an occupied mode. Along \(x=((N-1)/N,-1/N,\ldots,-1/N)\), each occupied mode carries unit charge and \(A_x=N-1\). The shifted weight thus reaches \(s+(N-1)=bA_x\), exactly the boundary of the sufficient window.

\begin{list}{}{\setlength{\leftmargin}{1.5em}\setlength{\rightmargin}{0pt}\setlength{\topsep}{0.4\baselineskip}}
\item[]\textbf{Example.}\enspace Consider the \((3,3,2)\) model of section~\ref{sec:NoHironaka}. Take \(X_1\) diagonal with distinct eigenvalues and \(X_2=X_3=0\). The remaining color rotation is a relative \(U(1)\). Filling the \(E_{12}\) mode in each of two fermion flavors gives charge \(+2\) under this \(U(1)\). The off-diagonal fluctuations of \(X_2,X_3\) give two bosons \(u_1,u_2\) of charge \(+1\) and two \(v_1,v_2\) of charge \(-1\). The lowest dressings that neutralize the pair are \(v_1^2,v_1v_2,v_2^2\).

Take the three local parameters \(\ell_1=u_1v_1\), \(\ell_2=u_1v_2+u_2v_1\) and \(\ell_3=u_2v_2\). Multiplying the three dressings by these parameters gives nine products, but there are only eight monomials with one \(u\) and three \(v\)'s. The products obey one relation,
\begin{equation}
 \ell_1 v_2^2-\ell_2 v_1v_2+\ell_3 v_1^2=0 .
 \label{eq:classification-local-relation}
\end{equation}
To test whether this relation contributes to \(H_1\), count each neutral pair \(uv\) as one dressing step. The three lowest dressings have degree zero, and the Koszul symbols \(e_i\) for the parameters \(\ell_i\) each have degree one. Equation~\eqref{eq:classification-local-relation} gives a cycle at the first step,
\[
 v_2^2 e_1-v_1v_2 e_2+v_1^2 e_3\in\ker d_1 .
\]
In the one-fermion example of section~\ref{ex:primary-boundary}, the cycle came from \(K_2\). Here the two primary slots in \(K_2\) require at least two dressing steps. The cycle therefore spans the local \(H_1\) at degree one.
\end{list}

This local calculation detects a nonfree sector with fermion occupations \((1,1,0)\) (appendix~\ref{app:local-dressings}). The nine global trace relations in \eqref{eq:survey-nine} require a separate count at fixed boson number. For general \(b,N\), which rows from \(s=(b-1)(N-1)\) to its hole partner lose reflection?

\subsection{Reflection recursion and the criterion for freeness}
\label{subsec:reflection-recursion}

For \(b,N\geq2\) and \(f\geq b-1\), every row between the two bands protected by \eqref{eq:charge-color-bound} loses reflection. To prove this, we track the poles that cross the integration contours when we invert the boson fugacity. On the critical line \(b=f+1\), singlet counts at smaller matrix sizes determine the entire correction.

Keep \(b,f\) fixed and write \(\widehat H^{(N)}=\widehat H_{b,f}^{(N)}(z,w)\). Define the reflected series by
\begin{equation}
 \widehat H^{(N)}_\star(z,w)
 =(-1)^{(b-1)N^2+1}z^{-bN^2}\widehat H^{(N)}(z^{-1},w).
 \label{eq:reflected-series}
\end{equation}
The inversion acts on the rational function obtained after projection. For \(b,N\geq2\), multiplying by the primary denominator in \eqref{eq:charge-row} gives the difference within row \(s\),
\begin{equation}
 \Delta_s(z)
 =z^{B_{b,N}}\mathcal Q_s(z^{-1})-\mathcal Q_s(z)
 =D_B(z)[w^s]\bigl(\widehat H^{(N)}_\star-\widehat H^{(N)}\bigr).
 \label{eq:reflection-defect}
\end{equation}
The negative powers have a direct interpretation. For \(j>0\), the coefficient of \(z^{-j}\) in \(\Delta_s\) is precisely \(c_{s,B_{b,N}+j}\). We will use this fact in section~\ref{subsubsec:roof-critical}.

\paragraph{Splitting the colors.}
In the symmetric Weyl integral \eqref{eq:eigenvalue-MW}, a pair of eigenvalues with ratio \(u\) contributes
\begin{equation}
 W(u)=\frac{(1-u)(1-u^{-1})(1+wu)^f(1+w/u)^f}
 {(1-zu)^b(1-z/u)^b}.
 \label{eq:reflection-pair}
\end{equation}
Inverting \(z\) exchanges the two bosonic pole locations \(z\) and \(z^{-1}\). Keeping the integration circles fixed during this exchange would miss the poles that cross them. To account for the change, partition the \(N\) labeled colors into an ordered list \(\pi\) of \(\ell\) nonempty blocks. In \(\CT_\pi\) we take the constant term in every \(\epsilon_i\) with the following expansions for \(0<|z|<1\).
Within a block we use the usual expansion on \(|z|<|u|<|z|^{-1}\). Between blocks we take \(u\) to be the eigenvalue in the earlier block divided by the one in the later block and expand at \(u=0\). This orientation is possible since \(W(u)=W(u^{-1})\). Equivalently, use equal radii within each block and increase the radius from one block to the next by a factor greater than \(|z|^{-1}\).

For \(N\geq1\) and \(b,f\geq0\), the exact reflection formula is
\begin{equation}
 \widehat H^{(N)}_\star
 =\frac{(1+w)^{f(N-1)}}{N!(1-z)^{bN}}
 \sum_{\pi}(-1)^{\ell-1}\CT_\pi
 \prod_{i<j}W(\epsilon_i/\epsilon_j).
 \label{eq:reflection-blocks}
\end{equation}
The single block gives \(\widehat H^{(N)}\). The sign in front of the constant term changes with each additional block. Appendix~\ref{app:reflection-blocks} derives this alternating sum from color neutrality.

Which splittings can contribute to the reflection defect? The symmetry \(W(u)=W(u^{-1})\) is manifest in \eqref{eq:reflection-pair}, but for a pair joining different blocks we need to know which powers of \(u\) occur near the origin. Factoring out the powers of \(u\) from \(1-u^{-1}\), \(1+w/u\) and \(1-z/u\) gives the same rational function in the form
\begin{equation}
 W(u)=(-1)^{b+1}z^{-b}u^{b-f-1}
 \frac{(1-u)^2(1+wu)^f(u+w)^f}{(1-zu)^b(1-u/z)^b}.
 \label{eq:reflection-origin}
\end{equation}
The fraction is analytic at \(u=0\) and takes the value \(w^f\) there. Thus the Laurent expansion starts at \(u^{b-f-1}\). A term \(u^m=(\epsilon_i/\epsilon_j)^m\) carries color charges \(+m\) and \(-m\) at its two ends.

Label the colors in block order and cut between two successive blocks, with \(k\) colors on the left. Rotate the first \(k\) eigenvalues by a common phase \(e^{\ii\theta}\). Ratios on either side of the cut are unchanged, whereas every ratio crossing it acquires the same phase \(e^{\ii\theta}\). The constant term in \eqref{eq:reflection-blocks} must be neutral under this rotation. If \(m_{ij}\) is the power chosen for the pair \(i,j\), the \(k(N-k)\) crossing pairs therefore obey
\[
 \sum_{i\leq k<j}m_{ij}=0,\qquad m_{ij}\geq b-f-1 .
\]
Each exponent is minus the sum of the others, so their lower bounds also give it an upper bound. Every pair joining distinct blocks crosses at least one such cut. Hence only finitely many powers can contribute on each pair, and the sign of the lowest power distinguishes three cases.
\begin{itemize}[leftmargin=*,itemsep=2pt]
 \item For \(b\geq f+2\), every crossing power is strictly positive. No cut is compatible with color neutrality, so only the single block survives and \(\widehat H^{(N)}_\star=\widehat H^{(N)}\).
 \item For \(b=f+1\), the crossing powers are nonnegative. Their sum can vanish only if each vanishes separately. Every pair joining different blocks then contributes the constant \(W(0)=(-1)^f w^f z^{-b}\), leaving an ordinary singlet integral in each block.
 \item For \(b\leq f\), positive and negative powers can cancel across the cut. For example, in the split \(1+2\) the choice \(m_{12}=1\), \(m_{13}=-1\) leaves the factor \(\epsilon_3/\epsilon_2\). The two-color integral must supply the opposite charges. In general we obtain lower-rank integrals with monomial insertions in the eigenvalues.
\end{itemize}

We can also read off how many fermions a cut requires. In \eqref{eq:reflection-origin} each term in \((u+w)^f\) has total degree \(f\) in \(u,w\). The prefactor \(u^{b-f-1}\) shifts this to \(b-1\), and the remaining factors expand in nonnegative powers of both variables. Thus every term \(u^m w^q\) satisfies \(m+q\geq b-1\). For example, a power \(m=-1\) requires at least \(b\) fermions on that pair. Summing over the cut cancels the color charges \(m_{ij}\) but adds the fermion numbers \(q_{ij}\). For \(b,N\geq2\) this gives
\[
 s\geq\sum_{i\leq k<j}q_{ij}
 =\sum_{i\leq k<j}(m_{ij}+q_{ij})
 \geq(b-1)k(N-k)\geq(b-1)(N-1).
\]
The smallest cut isolates a single color and crosses \(N-1\) pairs. Particle--hole symmetry \eqref{eq:charge-ph} imposes the same bound on \(F-s\) for a nonzero defect. This recovers the two protected bands in \eqref{eq:charge-edge} directly from the singlet integral.

\paragraph{A closed recursion on the critical line.}
At \(b=f+1\) the factor \(w^f\) in \(W(0)\) fixes the occupation of every crossing pair: all \(f\) modes from \((1+w/u)^f\) are filled and those from \((1+wu)^f\) are empty. Since no eigenvalue dependence remains between blocks, the recursion closes on singlet partition functions at smaller matrix sizes.

\begin{theorem}[Critical reflection]\label{thm:critical-reflection}
For \(b=f+1\geq2\) the reduced series at every matrix size satisfies
\begin{equation}
 \boxed{\displaystyle
 \widehat H^{(N)}_\star
 =\widehat H^{(N)}-(1+w)^f
 \sum_{k=1}^{N-1}W(0)^{k(N-k)}
 \widehat H^{(k)}\widehat H^{(N-k)}_\star .}
 \label{eq:critical-recursion}
\end{equation}
The initial value is \(\widehat H^{(1)}_\star=\widehat H^{(1)}=(1-z)^{-b}\).
\end{theorem}

\begin{proof}
For ordered block sizes \(n_1,\ldots,n_\ell\), there are \(N!/\prod_a n_a!\) choices of labels. Dividing by \(N!\) supplies the Weyl normalization of each block. The bosonic diagonal factors multiply to \((1-z)^{-bN}\). Each block has lost one fermion trace per flavor, whereas the original matrix loses only one per flavor. The \(\ell-1\) relative traces per flavor supply \((1+w)^{f(\ell-1)}\).

As in section~\ref{subsec:charge-reflections}, take a decreasing diagonal generator \(x\), with equal entries inside each block and distinct entries in successive blocks. There are \(r_x=\sum_{a<c}n_an_c\) positive roots joining different blocks. Equation~\eqref{eq:reflection-blocks} becomes
\begin{equation}
 \widehat H^{(N)}_\star
 =\sum_{\substack{n_1+\cdots+n_\ell=N\\n_a\geq1}}
 (-1)^{\ell-1}(1+w)^{f(\ell-1)}
 W(0)^{r_x}\prod_{a=1}^{\ell}\widehat H^{(n_a)} .
 \label{eq:critical-splittings}
\end{equation}
The sum includes every ordering and every length. A first block of size \(k<N\) has \(k(N-k)\) pairs joining it to the rest. Its contribution factors into \(-(1+w)^f W(0)^{k(N-k)}\widehat H^{(k)}\) times the sum for \(\widehat H^{(N-k)}_\star\). This gives \eqref{eq:critical-recursion}.
\end{proof}

For two colors the only correction is \(-(1+w)^f W(0)(\widehat H^{(1)})^2\). At three colors the two orderings of \(1+2\) and the splitting \(1+1+1\) give
\[
 \widehat H^{(3)}_\star-\widehat H^{(3)}
 =-2(1+w)^f W(0)^2\widehat H^{(1)}\widehat H^{(2)}
   +(1+w)^{2f}W(0)^3(\widehat H^{(1)})^3 .
\]
At \((b,f)=(2,1)\) only the first term contributes to \(s=2\). Its leading term at \(z=0\) is \(-2z^{-4}\) in that row. Since \(D_B(0)=1\), reflection about \(B_{2,3}/2\) gives \(-2z^{6+4}=-2z^{10}\), in agreement with \eqref{eq:three-color-two-fermion-row}.

\paragraph{Which rows lose reflection?}
For general \(b,N\geq2\), write \(r=(b-1)(N-1)\), as in appendix~\ref{app:local-dressings}. The charge bound derived from \eqref{eq:reflection-origin} allows a reflection defect only for \(r\leq s\leq F-r\). To show that every such row loses reflection when \(f\geq b-1\), we must rule out cancellations between splittings. At \(z=1\), the split \(1+(N-1)\) gives the largest pole among all corrections. Its leading coefficients have the same sign and cover every intervening row, as shown in appendix~\ref{app:reflection-order}. Hence for \(f\geq b-1\),
\begin{equation}
 \boxed{\begin{aligned}
 \Delta_s(z)&=0 &&\text{if } t<r,\\
 \operatorname{ord}_{z=1}\Delta_s&=2r-1 &&\text{if } t\geq r,
 \end{aligned}\qquad t=\min(s,F-s).}
 \label{eq:reflection-order}
\end{equation}
Here \(\operatorname{ord}_{z=1}\) denotes the order of vanishing at \(z=1\), given by the lowest power of \(z-1\) with nonzero coefficient. For \(f<b-1\) all rows reflect.

\paragraph{Completion of the proof of theorem~\ref{thm:row-freeness}.}
Section~\ref{subsec:charge-reflections} proves (iii) \(\Rightarrow\) (i) by bounding the color charge of the particles or holes. For a free row, lemma~\ref{lem:free-row-reflection} gives (i) \(\Rightarrow\) (ii) after we remove the primary denominator. If (iii) fails, then \(f\geq b-1\) and \(t\geq r\). Equation~\eqref{eq:reflection-order} gives a finite order of vanishing, so \(\Delta_s\) is not identically zero. This proves (ii) \(\Rightarrow\) (iii) and completes the converse of \eqref{eq:charge-edge}. At \(b=N=2\) every row is free, even when \eqref{eq:reflection-order} detects a loss of reflection.

At two colors, the freeness criterion in theorem~\ref{thm:row-freeness} also follows directly from classical results on modules of covariants for systems of binary forms. Each traceless bosonic matrix transforms as a binary quadratic, \(\Sym^2\C^2\), and color spin \(\ell\) corresponds to \(\Sym^{2\ell}\C^2\). For \(b\geq3\), Van den Bergh's sufficient condition~\cite[theorem~5.7]{VanDenBergh1991SL2} and its converse~\cite[theorem~1.1]{vanDenBergh1994converse} imply that the spin-\(\ell\) channel is free over the primary ring precisely when \(\ell\leq b-2\). The row is a direct sum of these channels, so it suffices to check the largest spin present. Filling the fermion modes of weights \(+1,0,-1\) in that order gives \(\ell_{\max}=\min(s,f,3f-s)\). Thus \(\ell_{\max}\leq b-2\) is equivalent to \(b\geq f+2\) or \(\min(s,3f-s)<b-1\), exactly condition~(iii) at \(N=2\). The exceptional case \(b=2\), in which every spin channel is free, also appears in Van den Bergh's classification~\cite[theorem~1.1(A)]{vanDenBergh1994converse}.

For systems of binary forms, Broer computed the deviation from Stanley's functional equation discussed in section~\ref{subsec:reflection-test} and related it to the Cohen--Macaulay property~\cite{Broer1994BinaryForms}. Here the block expansion \eqref{eq:reflection-blocks} of the Molien--Weyl integral treats the reflection defect uniformly at arbitrary matrix size. It gives the recursion \eqref{eq:critical-recursion} on the critical line and the exact order of vanishing \eqref{eq:reflection-order} in every row that loses reflection. The latter supplies the converse needed to extend the fixed-fermion-number classification to \(N\geq3\).

\paragraph{Why two more bosonic species?}
The two units in \(b\geq f+2\) have different origins. Consider a bosonic background with two inequivalent irreducible blocks of sizes \(1\) and \(N-1\). The off-diagonal entries connecting them carry charge \(+1\) or \(-1\) under the relative \(U(1)\). Of the \(b(N-1)\) bosonic fluctuations of each sign, \(N-1\) are pure gauge: the same change of color basis rotates all \(b\) matrices. This leaves \(r=(b-1)(N-1)\) modes of each sign and accounts for the first unit.

The second unit comes from the need to stay strictly below charge \(r\). Each fermion species has \(N-1\) positive modes, so the Pauli principle bounds the charge by \(f(N-1)\). If \(f\geq b-1\), filling the positive modes of \(b-1\) species gives charge \(+r\) at \(s=r\). Bosons can neutralize this charge, but for \(r\geq2\) the lowest dressings already obey relations after one further excitation: acting with the \(2r-1\) local neutral parameters produces more products than independent states, as shown in \eqref{eq:local-dressing-deficit}. Thus freeness in every row requires \(f(N-1)<r\), or \(b\geq f+2\). The weight bound \eqref{eq:charge-color-bound} shows that this inequality suffices in every color direction. The exception \(b=N=2\) has \(r=1\), for which the deficit vanishes.

\paperpart{Charge distribution of the secondaries and syzygies }\label{part:charges}

\section{Exact charge sum rules and thermal observables}
\label{sec:charge-identities}

Which properties of the charge distribution survive when bosonic reflection fails? The three-color row \eqref{eq:three-color-two-fermion-row} ends four degrees beyond the pure bosonic range, yet its signed mean is \(\mathcal Q_2'(1)/\mathcal Q_2(1)=3\), exactly the center of the pure bosonic row. Its coefficients sum to \(\mathcal Q_2(1)=\mathcal Q_0(1)\binom{8}{2}=56\).

The reflection defect of section~\ref{subsec:reflection-recursion} explains why the center survives. It also has a physical interpretation. A static source carrying the color of \(s\) fermions selects the bosonic states that can screen it. Their partition function, normalized by the partition function without the source, is \(\mathcal Q_s(z)/\mathcal Q_0(z)\). Its high-temperature limit gives the row sum relative to the pure bosonic row (section~\ref{subsec:charge-cumulants}). The quadratic term measures the mean color Casimir (section~\ref{subsec:color-width}). Comparing even cumulants across sources tests whether the full model admits a secondary basis (section~\ref{subsec:even-cumulants}). Odd powers test reflection at fixed \(s\) (section~\ref{subsec:thermal-holonomy}).

\subsection{The row sum and the common center}
\label{subsec:charge-cumulants}

The order of vanishing of the reflection defect \(\Delta_s\) at \(z=1\), derived in section~\ref{subsec:reflection-recursion}, constrains the moments of the row. We first determine its total weight.

\paragraph{Rank of a color channel.}
A fermion multiplet \(V_\lambda\) forms one singlet with each copy of its dual. Its dimension fixes the rank of the bosonic dressings over the common primary ring \(S\). For \(b,N\geq2\), we find
\begin{equation}
 \boxed{K_{b,N;\lambda}(1)=(\dim V_\lambda)\,\mathcal Q_0(1).}
 \label{eq:charge-channel-rank}
\end{equation}
At \(z=1\) each generator at level \(i\) of \eqref{eq:free_resolution} contributes \((-1)^i\). The sum over boson number thus gives the rank over \(S\), which counts secondaries in a free channel.

A dressing assigns a covector \(P(X)\in V_\lambda^*\) to each bosonic background \(X\). At a generic \(X\) we can choose all its components freely. Only the identity in \(G=PGL_N(\C)\) fixes \(X\) (footnote~\ref{fn:stable-bosonic-background}), so \(P(g\cdot X)=g\cdot v\) defines a regular map on the orbit for any \(v\in V_\lambda^*\). The orbit is closed, hence the map extends polynomially to all tuples. Averaging the extension over the compact form of \(G\) restores covariance and preserves \(P\) on the orbit.

A basis of \(V_\lambda^*\) thus yields \(\dim V_\lambda\) dressings with nonzero determinant at \(X\). By Cramer's rule, every other dressing expands in this basis with coefficients given by ratios of determinants. Each determinant is invariant since \(G\) has no nontrivial one-dimensional representations. The rank over the bosonic invariant ring \(\cB_{b,N}\) is therefore \(\dim V_\lambda\)~\cite{brionDixmier1991,brion1993modules}. Multiplying by the rank of \(\cB_{b,N}\) over \(S\), namely \(\mathcal Q_0(1)\), gives \eqref{eq:charge-channel-rank}.

This argument includes \(b=N=2\). For \(b=1\), the diagonal color rotations that fix a generic diagonal matrix restrict \(P(X)\) to the zero-weight subspace. Its dimension then replaces \(\dim V_\lambda\).

The primary factors cancel in \(K_{b,N;\lambda}(z)/\mathcal Q_0(z)\). Thus \eqref{eq:charge-channel-rank} also fixes the ratio of the leading pole coefficients of the two Hilbert series at \(z=1\). The same dimension factor relates the Bernstein degrees of a color multiplet and the singlet in the vector model with at least as many flavors as colors~\cite[eq.~(B.3)]{deMelloKochJoungYoon2026HiddenFermions}.

\paragraph{Rank at fixed fermion number.}
At fixed \(s\), the multiplets in \eqref{eq:charge-color-decomposition} exhaust the \(\binom Fs\) states of \(s\) fermions in \(F=f(N^2-1)\) modes. Summing \eqref{eq:charge-channel-rank} over these multiplets gives
\begin{equation}
 \mathcal Q_s(1)=\mathcal Q_0(1)\sum_\lambda m_{f,s}(\lambda)\dim V_\lambda
 =\mathcal Q_0(1)\binom Fs,\qquad
 \mathcal Q(1,w)=\mathcal Q_0(1)(1+w)^F .
 \label{eq:charge-binomial}
\end{equation}
For diagonal matrices, Gadde, Raj and Tomar obtain \((N!)^{b-1}(1+w)^{f(N-1)}\) at \(z=1\) after removing the fermion traces and taking the first \(N\) power sums of each bosonic species as primaries~\cite[eq.~(3.16)]{GaddeRajTomar2026Hironaka}. In both models the exponent of \(1+w\) counts the remaining fermion modes, \(N-1\) per flavor for diagonal matrices and \(N^2-1\) for full matrices. The diagonal coefficients count secondaries. Equation~\eqref{eq:charge-binomial} extends the binomial law to nonfree rows, where the rank is an alternating sum.

The two-fermion row \eqref{eq:three-color-two-fermion-row} provides a check at three colors. Since \(\mathcal Q_0(z)=1+z^6\), \eqref{eq:charge-channel-rank} predicts ranks \(16\), \(20\) and \(20\) for the \(\mathbf8\), \(\mathbf{10}\) and \(\overline{\mathbf{10}}\), respectively. The polynomials in appendix~\ref{app:three-color-sum} reproduce all three ranks, giving \(\mathcal Q_2(1)=56=2\binom82\). Each decuplet contributes \(-3\) at \(z^8\), so its rank \(20\) is a signed sum.

In a free row, choose a secondary basis adapted to the color decomposition. The fraction of secondary singlets supplied by channel \(\lambda\) is
\[
 \frac{m_{f,s}(\lambda)K_{b,N;\lambda}(1)}{\mathcal Q_s(1)}
 =\frac{m_{f,s}(\lambda)\dim V_\lambda}{\binom Fs}.
\]
This is exactly the fraction of the fermion space in that channel \emph{before} singlet projection. For a free model, uniform sampling of all secondaries also gives the binomial law \(2^{-F}\binom Fs\) for \(s\), with mean \(F/2\) and variance \(F/4\).

\paragraph{Why every row has the same center.}
We now fix an $s$ and keep track of the boson number \(j\). Write \(\kappa_n(\mathcal Q_s)=[(z\partial_z)^n\log\mathcal Q_s(z)]_{z=1}\); the logarithm is regular there because the row sum is positive. Acting on \(z^j\), the derivative \(z\partial_z\) brings down \(j\). Thus \(\kappa_1=\sum_j j\,c_{s,j}/\mathcal Q_s(1)\) is the row center, and the second logarithmic derivative \(\kappa_2\) is the mean of \(j^2\) minus the square of the mean of \(j\). These are the ordinary mean and variance when one samples a free secondary basis uniformly. For signed rows the same derivatives define signed cumulants, which are no longer moments of a probability distribution.

Take \(b,N\geq2\), \((b,N)\ne(2,2)\) and \(f\geq1\). The reflection difference of every row vanishes to at least third order at \(z=1\) by \eqref{eq:reflection-order} and the stable result. Differentiating \eqref{eq:reflection-defect} once therefore gives \(B_{b,N}\mathcal Q_s(1)-2\mathcal Q_s'(1)=0\). Since the row sum in \eqref{eq:charge-binomial} is positive,
\begin{equation}
 \boxed{\kappa_1(\mathcal Q_s)=\kappa_1(\mathcal Q_0)=B_{b,N}/2.}
 \label{eq:charge-common-center}
\end{equation}
This explains how a signed row can extend past the pure bosonic range while retaining its center. More generally, put \(z=e^{-x}\) and compare \(e^{B_{b,N}x/2}\mathcal Q_s(e^{-x})\) at \(x\) and \(-x\). Taking the logarithm preserves the order of their difference because their common value at zero is nonzero. In a row that fails reflection, the first nonzero odd cumulant above the mean thus has order \(2(b-1)(N-1)-1\).

There is also a geometric check. The common denominator cancels in the row ratio, so \eqref{eq:charge-binomial} and \eqref{eq:charge-common-center} give
\begin{equation}
 \frac{\mathcal Q_s(z)}{\mathcal Q_0(z)}
 =\frac{\widehat H_s(z)}{H_{N,b}(z)}
 =\binom Fs+O\bigl((1-z)^2\bigr).
 \label{eq:charge-brion-center}
\end{equation}
Brion's theorem on Hilbert series of covariants~\cite{brion1993modules} gives the same absence of a linear term. The generic orbit is closed with trivial stabilizer. The determinant of the fermion representation is a character of \(PGL_N(\C)\), hence trivial, and the fermion space carries no boson number. The nonprincipal locus consists of the quotient points represented by reducible tuples, whose matrices share a nonzero proper invariant subspace. Its codimension is at least \(2(b-1)(N-1)-1\) by appendix~\ref{app:reflection-proof}. In the stated range this excludes a codimension-one contribution.

\subsection{The width and the fermionic color Casimir}\label{subsec:color-width}
For \(b,N\ge2\), \((b,N)\ne(2,2)\) and \(f\ge1\), the same row ratio gives the width difference. Set \(z=e^{-x}\) and divide the ratio by its value \(\binom Fs\) at \(x=0\). The normalized ratio starts at one, and the common center makes its linear term vanish. Its quadratic coefficient is therefore also the quadratic coefficient of its logarithm. Using \(\partial_x=-z\partial_z\), we obtain
\[
 \log\!\left[\frac{\widehat H_s(e^{-x})}{\binom Fs\,H_{N,b}(e^{-x})}\right]
 =\tfrac12\bigl[\kappa_2(\mathcal Q_s)-\kappa_2(\mathcal Q_0)\bigr]x^2+O(x^3).
\]
The singlet projector \eqref{eq:MW-group} gives a second way to compute this coefficient. Write \(\Tr_s U\) for the trace of the color rotation \(U\) on the \(\binom Fs\) states of \(U_s\). The pure bosonic partition function \(H_{N,b}(e^{-x})\) normalizes the Haar measure weighted by the bosonic oscillators. Subtracting the value of the normalized character at the identity gives
\[
 \frac{\widehat H_s(e^{-x})}{\binom Fs\,H_{N,b}(e^{-x})}-1
 =\int\!\left(\frac{\Tr_s U}{\binom Fs}-1\right)d\nu_x(U),
 \quad
 d\nu_x(U) \equiv \frac{d\mu(U)}{H_{N,b}(e^{-x})\,\det_V(1-e^{-x}\Ad_U)^b}.
\]
As \(x\to0^+\), this measure concentrates near the identity of the effective color group \(PSU(N)=SU(N)/\mathbb Z_N\). Write \(U=e^{ixy}\) there, with \(y\) a traceless Hermitian generator. A state of \(y\)-charge \(a\) contributes \(e^{ixa}\) to the trace. The charges sum to zero because every color generator is traceless in the fermion representation. At fixed \(y\), the leading change in the normalized character thus measures the mean squared charge:
\[
 \frac{\Tr_s e^{ixy}}{\binom Fs}-1
 =-\frac{x^2}{2}\,\frac{\Tr_s(y^2)}{\binom Fs}+O(x^3).
\]
Color invariance fixes how this mean can depend on \(y\). In an orthonormal basis of Hermitian generators \(T^A\), the invariant trace form \(\Tr_s(T^A T^B)\) is proportional to \(\delta^{AB}\), since the color algebra is simple~\cite{fulton2013representation}. Summing over \(A=B\) fixes the proportionality constant: there are \(N^2-1\) generators and their squared sum is the quadratic Casimir \(C_2=\sum_A T^A T^A\). Thus for \(y=\sum_A y_A T^A\),
\[
 \frac{\Tr_s(y^2)}{\binom Fs}
 =\frac{\|y\|^2}{N^2-1}\,\langle C_2\rangle_s,
 \qquad \|y\|^2=\sum_A y_A^2,\qquad
 \langle C_2\rangle_s=\frac{\Tr_s C_2}{\binom Fs}.
\]
The two factors have distinct origins: the bosonic measure sets the mean of \(\|y\|^2\), while the choice of fermion row sets \(\langle C_2\rangle_s\). Appendix~\ref{app:charge-width-MW} shows that the limiting bosonic measure has a finite, positive second moment and that holonomies outside a fixed neighborhood of the identity contribute \(o(x^2)\). The coefficient of \(x^2\) is therefore this bosonic second moment times \(-\langle C_2\rangle_s/[2(N^2-1)]\). At \(s=1\) the color space is \(f\) copies of the adjoint, so \(\langle C_2\rangle_1\) is the adjoint Casimir, independent of \(f\). Fixing the common constant from this row and comparing with the logarithmic curvature gives
\begin{equation}
 \kappa_2(\mathcal Q_0)-\kappa_2(\mathcal Q_s)
 =\lambda_{b,N}\,\frac{\langle C_2\rangle_s}{\langle C_2\rangle_1},
 \qquad
 \lambda_{b,N}=\kappa_2(\mathcal Q_0)-\kappa_2(\mathcal Q_1)>0 .
 \label{eq:charge-width-casimir}
\end{equation}
The singlet projection thus relates fluctuations of \emph{boson number} on the left to the mean squared \emph{fermionic color charge} on the right.

It remains to evaluate the color factor. Diagonalize one color generator on the \(F\) one-particle modes, with eigenvalues \(a_1,\ldots,a_F\) summing to zero. An \(s\)-fermion state occupies a subset \(I\) of distinct slots and has charge \(\sum_{i\in I}a_i\). In its squared charge a given diagonal term \(a_i^2\) appears in \(\binom{F-1}{s-1}\) subsets, whereas a pair \(a_i a_k\), \(i\ne k\), appears in \(\binom{F-2}{s-2}\). Since \(2\sum_{i<k}a_ia_k=-\sum_i a_i^2\), for \(1\leq s<F\) this gives
\begin{equation}
 \sum_{|I|=s}\left(\sum_{i\in I}a_i\right)^2
 =\left[\binom{F-1}{s-1}-\binom{F-2}{s-2}\right]\sum_i a_i^2
 =\binom{F-2}{s-1}\sum_i a_i^2 .
 \label{eq:charge-exterior-trace}
\end{equation}
A binomial coefficient with negative lower index is zero. Divide by the number \(\binom Fs\) of states, compare with the one-particle average \(F^{-1}\sum_i a_i^2\), and sum over the generators \(T^A\). The ratio is \(F\binom{F-2}{s-1}/\binom Fs=s(F-s)/(F-1)\). At \(s=0,F\), the empty and completely filled sectors are singlets and have zero Casimir. Substitution in \eqref{eq:charge-width-casimir} gives the width for every row:
\begin{equation}
 \boxed{\kappa_2(\mathcal Q_s)=\kappa_2(\mathcal Q_0)
              -\lambda_{b,N}\frac{s(F-s)}{F-1}.}
 \label{eq:charge-width}
\end{equation}
The width shift vanishes for the empty and filled states and is largest near the half filling. Changing the bosonic primaries changes the absolute centers and widths in general, but not their row-to-row differences: the common dressing factor cancels in \(\widehat H_s(z)/H_{N,b}(z)\). If the \(f\) free trace fermions are restored, the number of slots becomes \(fN^2\). The extra slots have zero color charge, so they dilute the one-particle mean Casimir, and hence \(\lambda_{b,N}\), by the factor \((N^2-1)/N^2\).

\paragraph{Two limits on the probabilistic interpretation.}
For \(b=N=2\), pairs sharing an eigenline form a codimension-one locus. With the standard Gram primaries \(\mathcal Q_0=1\). For one fermion flavor, the two vectors and their cross product give \(\mathcal Q_1=2z+z^2\). Its rank is three as predicted by \eqref{eq:charge-binomial}, yet its mean is \(4/3\) while the pure row has mean zero. The width law also fails. With two fermion flavors the \(s=1,2\) rows are \(4z+2z^2\) and \(1+6z+6z^2+2z^3\), with variances \(2/9\) and \(16/25\). Extrapolating the parabola from \(s=0,1\) would give only \(16/45\) at \(s=2\).

For \((b,f,N)=(3,3,2)\), the signed variance can be negative. Expanding the color projection \eqref{eq:MW-group} gives the \(s=0,1\) rows of figure~\ref{fig:survey-matched},
\begin{equation}
 \mathcal{Q}_0=1+z^3,\qquad \mathcal{Q}_1=9z+9z^2 .
 \label{eq:charge-signed-check}
\end{equation}
The numerator \(\mathcal Q_2\) in \eqref{eq:survey-two-fermion-series} and its hole partner each have rank \(72=2\binom92\). Although \(\mathcal Q_2\) is asymmetric, its signed mean is \(3/2\), the same as for \(\mathcal Q_0\). The first two rows give \(\lambda_{3,2}=9/4-1/4=2\). Hence \(\kappa_2(\mathcal Q_2)=9/4-2(2\cdot7)/8=-5/4\), in agreement with direct differentiation. The negative value comes from cancellations in the signed count.

\subsection{Testing for a secondary basis with even cumulants}
\label{subsec:even-cumulants}

How does the thermal cost of screening a static source vary with its fermion number? The width shift \eqref{eq:charge-width} is linear in \(X=s(F-s)\) on both sides of the wall. Higher even cumulants distinguish the two sides. At \(x=0\), the \(2n\)th derivative of \(\log[\mathcal Q_s(e^{-x})/\mathcal Q_0(e^{-x})]\) gives the primary-independent difference \(\kappa_{2n}(\mathcal Q_s)-\kappa_{2n}(\mathcal Q_0)\). By particle--hole symmetry we need only interpolate in \(X\) over \(0\leq s\leq\lfloor F/2\rfloor\). For \(N\geq3\), \(b\geq2\) and \(f\geq1\), we find
\begin{equation}
 \boxed{\text{A global secondary basis exists}
 \quad\Longleftrightarrow\quad
 \deg_X\kappa_{2n}(\mathcal Q_s)\leq n\quad\text{for all }n\geq1.}
 \label{eq:even-cumulant-test}
\end{equation}
In the \((2,1,3)\) model, for example, the fourth cumulant contains \(-9X^3/35\). This cubic term alone rules out a global basis. The reflection defect \eqref{eq:reflection-defect} identifies which sectors fail to be free.

\paragraph{Proof sketch.}
Each pair of holonomy eigenangles separated by \(\theta\) contributes \((1+w)^2-4w\sin^2(\theta/2)\) per fermion flavor in \eqref{eq:reflection-pair}. Selecting the sine term \(k\) times and extracting \(w^s\) gives the occupation factor in the normalized character,
\[
 \frac{\binom{F-2k}{s-k}}{\binom Fs}
 =\prod_{a=0}^{k-1}\frac{X-a(F-a)}{(F-2a)(F-2a-1)} .
\]
Within a cluster of angular width \(x\), each selection brings two powers of \(x\). Separating the eigenangles into \(\ell\) clusters with \(p\) pairs between clusters suppresses the bosonic measure by \(x^{2(b-1)p-(\ell-1)}\) relative to a single cluster \eqref{eq:charge-proper-gap}. At most \(fp\) selections can then avoid the factor \(x^2\). For \(b\geq f+2\), the suppression more than compensates for this gain since \(p\geq\ell-1\). Thus degree \(k\) requires at least \(2k\) powers of \(x\), a bound preserved by taking the logarithm.

For \(f\geq b-1\), two clusters of sizes \(1+(N-1)\) give the first odd power \(x^d\), with \(d=2(b-1)(N-1)-1\) as in \eqref{eq:reflection-order}. The first violation at even order comes from three clusters of sizes \(1+1+(N-2)\). Here \(p=2N-3\), and selecting all \(fp\) factors between clusters gives
\begin{equation}
 J=(b-1)(2N-3)-1,\qquad \deg_X\kappa_{2J}(\mathcal Q_s)=f(2N-3)>J .
 \label{eq:even-cumulant-excess}
\end{equation}
All terms of this highest degree have the same sign. Below order \(2J\), the only contributions that can exceed the degree bound come from two clusters. They carry an odd power of \(x\), and averaging over angles within each cluster adds only even powers. Products of two odd terms first enter the logarithm at order \(2d>2J\). Thus two distinct holonomy configurations reveal the same threshold \(f=b-1\) for the loss of a global basis in theorem~\ref{thm:classification}.

\subsection{Trace relations in thermal Polyakov loop moments}
\label{subsec:thermal-holonomy}

Which of the relations counted in section~\ref{sec:color-neutralization} enter a thermal observable? Consider a gauged Gaussian model of \(b\) bosonic matrices with common frequency \(m\), at inverse temperature \(\beta\). Put \(z=e^{-\beta m}\) and let \(U\) be the thermal holonomy. We write the average with the probability measure \(d\nu_{\beta m}(U)\) defined above as \(\langle\cdot\rangle_{b,z}\). The scalar bosonic traces cancel from this measure. Full and traceless bosonic matrices therefore give the same normalized averages.

A Wilson line in a specified representation selects states that can neutralize its color charge~\cite[sec.~3.3]{Maldacena:2018gauge}. Here we can choose the charge carried by \(s\) traceless fermions. The fermions specify the representation \(U_s\) in \eqref{eq:charge-color-decomposition}. The thermal ensemble contains only bosons. Dividing the projected character by the pure bosonic partition function gives
\begin{equation}
 \boxed{\displaystyle
 \big\langle\chi_{U_s}(U)\big\rangle_{b,z}
 =\frac{\widehat H_s(z)}{H_{N,b}(z)}
 =\frac{\mathcal Q_s(z)}{\mathcal Q_0(z)} .}
 \label{eq:thermal-character}
\end{equation}
The primary factors cancel. For \(0<z<1\) the ratio is nonnegative by state counting and at most \(\binom Fs\) by the character bound. Its high-temperature limit saturates this bound by \eqref{eq:charge-binomial}.

\paragraph{A thermal test of independence.}
Since the pure bosonic row reflects, \eqref{eq:reflection-defect} gives
\begin{equation}
 \frac{\mathcal Q_s(z^{-1})}{\mathcal Q_0(z^{-1})}
 -\frac{\mathcal Q_s(z)}{\mathcal Q_0(z)}
 =\frac{\Delta_s(z)}{\mathcal Q_0(z)} .
 \label{eq:thermal-reflection}
\end{equation}
Here \(z\mapsto z^{-1}\) acts on the rational function after projection. It sends \(x=\beta m\) to \(-x\) in the Taylor series at \(x=0\), where \(\mathcal Q_0(1)>0\). The difference on the left therefore isolates the odd powers of \(x\). For \(b,N\ge2\) with \((b,N)\ne(2,2)\), the character average has an even expansion if and only if the entire sector \(M_s\) is free, by theorem~\ref{thm:row-freeness}. In a nonfree sector \eqref{eq:reflection-order} fixes the first nonzero odd power to be
\[
  (\beta m)^{2(b-1)(N-1)-1}.
\]
Only the expansion at positive temperature is needed for this test. It detects an obstruction to independent towers without resolving the individual operator relations.

\paragraph{The second moment.}

Write \(P=\Tr U/N\) for the normalized Polyakov loop. One fermion supplies \(f\) copies of the traceless adjoint, with character \(|\Tr U|^2-1\) per copy. Hence
\begin{equation}
 \big\langle |P|^2\big\rangle_{b,z}
 =\frac{1}{N^2}\left(1+\frac{\mathcal Q_1(z)}{f\,\mathcal Q_0(z)}\right).
 \label{eq:thermal-second}
\end{equation}
In particular, for \(b,N\ge2\) outside \(b=N=2\), the common center and the width shift in \eqref{eq:charge-common-center} and \eqref{eq:charge-width} give
\begin{equation}
 1-\big\langle |P|^2\big\rangle_{b,z}
 =\frac{N^2-1}{2N^2}\,\lambda_{b,N}(\beta m)^2
 +O\bigl((\beta m)^3\bigr).
 \label{eq:thermal-curvature}
\end{equation}
The same constant that governs the shift of the second cumulant thus fixes the leading departure of the second moment from unity.

\paragraph{Which moment first requires a relation?}
At \(N=2\) the overall \(U(1)\) phase drops out of \(|P|\). Write \(\chi_\ell\) for the spin-\(\ell\) character of \(SU(2)\). Character orthogonality gives \(\langle\chi_\ell\rangle_{b,z}=h_{b,\ell}(z)/h_{b,0}(z)\) in the notation of \eqref{eq:charge-rank-one-h}. The identity \(4|P|^2=\chi_0+\chi_1\) implies that \(4^k|P|^{2k}\) contains spins at most \(k\), with spin \(k\) occurring once. For \(b\ge3\) the corresponding covariant modules are free through spin \(b-2\) and nonfree at spin \(b-1\), as discussed at the end of section~\ref{subsec:reflection-recursion}~\cite{VanDenBergh1991SL2,vanDenBergh1994converse}. The first moment in this sequence whose color decomposition contains a nonfree module is therefore
\begin{equation}
 \big\langle |P|^{2(b-1)}\big\rangle_{b,z},\qquad N=2,\quad b\ge3 .
 \label{eq:thermal-first-channel}
\end{equation}
In fact, \eqref{eq:thermal-first-channel} is the first of these moments with an odd power in its high-temperature expansion. To see this, take \(f=b-1\) auxiliary fermion species. For \(0\le s\le f\), the highest spin in \(U_s\) is \(s\). Its multiplicity is \(\binom fs\), since each of the \(s\) occupied modes must have spin projection \(+1\) and a distinct flavor. Starting at \(s=0\) and subtracting the lower spins successively in \eqref{eq:thermal-character}, we find that \(\langle\chi_\ell\rangle_{b,z}\) is even in \(\beta m\) through \(\ell=b-2\). At \(s=b-1\) the new spin occurs once, both in \(U_s\) and in \(4^s|P|^{2s}\). It supplies the first odd term in the moment, at order \((\beta m)^{2b-3}\).

\paragraph{Three bosonic matrices at two colors.}
The first such moment is the fourth. Squaring \(\chi_0+\chi_1\) gives \(2\chi_0+3\chi_1+\chi_2\), so
\begin{equation}
 \big\langle |P|^4\big\rangle_{3,z}
 =\frac{1}{16}\left(2+3\frac{h_{3,1}(z)}{h_{3,0}(z)}
                         +\frac{h_{3,2}(z)}{h_{3,0}(z)}\right).
 \label{eq:thermal-fourth}
\end{equation}
The spin sum \eqref{eq:charge-rank-one-h} gives the three series with a common Gram denominator~\cite{DhontCassamChenaiPatras2021Molien},
\begin{equation}
 (1-z^2)^6
 \begin{pmatrix}h_{3,0}(z)\\ h_{3,1}(z)\\ h_{3,2}(z)\end{pmatrix}
 =
 \begin{pmatrix}
  1+z^3\\ 3z+3z^2\\ 6z^2+8z^3-3z^5-z^6
 \end{pmatrix}.
 \label{eq:thermal-spin-series}
\end{equation}
Spin two occurs once in the two-fermion row of the right panel of figure~\ref{fig:intro-charge-maps} and three times in the boxed row of figure~\ref{fig:survey-matched}. Thus the same term \(-3z^5\) accounts for the deficit of three in the first example and the nine first relations \eqref{eq:survey-nine} in the second. Dropping both negative terms would change the high-temperature limit of \(h_{3,2}/h_{3,0}\) from \(5\) to \(7\). Equation~\eqref{eq:thermal-fourth} would then give \(9/8\), in conflict with \(|P|\le1\).

Keeping all terms gives
\begin{align}
 \big\langle |P|^2\big\rangle_{3,z}
 &=\frac{(1+z)^2}{4(1-z+z^2)},&
 \big\langle |P|^4\big\rangle_{3,z}
 &=\frac{(2-z)(1+z)^4}{16(1-z+z^2)} .
 \label{eq:thermal-exact-moments}
\end{align}
The common factors cancel in the relative variance,
\begin{equation}
 \boxed{\displaystyle
 \frac{\operatorname{Var}_{3,z}(|P|^2)}{\langle |P|^2\rangle_{3,z}^{\,2}}
 =\frac{\langle |P|^4\rangle_{3,z}}{\langle |P|^2\rangle_{3,z}^{\,2}}-1
 =(1-e^{-\beta m})^3 .}
 \label{eq:thermal-variance}
\end{equation}
At zero temperature the Haar values are \(1/4\) and \(1/8\). At high temperature \(1-\langle |P|^2\rangle_{3,z}\) starts at order \((\beta m)^2\). The quadratic contributions cancel in the variance, leaving the cubic term from spin two. Thus the same channel that first requires subtractions in the singlet count controls the leading fluctuations of \(|P|^2\).

\section{Charge statistics in the free regime}
\label{sec:survey}
\label{sec:Hironaka}

What charges does a typical secondary carry? In the stable chamber \(b\geq f+2\), the coefficients \(c_{s,j}\) count elements of a homogeneous secondary basis. We can therefore read the sum rules of section~\ref{sec:charge-identities} as statements about probabilities. We take \(N\geq2\) and \(f\geq1\), except that the pure bosonic row only requires \(b\geq2\) and allows \(f=0\).

Section~\ref{subsec:free-support} determines the support of the charge distribution and explains why the low-energy tail of the bosonic secondary basis dominates the thermal trace at large \(N\). Section~\ref{subsec:charge-correlations} shows how the width of the boson number distribution depends on fermion number even though the two charges have zero covariance. We then focus on two colors with the standard Gram primaries. Section~\ref{subsec:charge-exchange} establishes the symmetry under exchange of the two charges at \(b=f+2\). Section~\ref{subsec:local-law} derives a local Gaussian law for each fermion row as \(b\) grows, and section~\ref{subsec:asymptotic-independence} quantifies how rapidly the charges become independent as both flavor numbers grow.

\subsection{The support and typical charges of a free basis}
\label{subsec:free-support}

Bosonic reflection \eqref{eq:charge-edge} excludes \(j>B_{b,N}\), since the reflected degree would be negative. The row at \(s=0\) contains both \(j=0\) and \(j=B_{b,N}\). Particle--hole symmetry \eqref{eq:charge-ph} gives the same endpoints at \(s=F\). The convex hull of the occupied cells is therefore the rectangle \((j,s)\in[0,B_{b,N}]\times[0,F]\). Individual rows can end earlier.

Choose a secondary uniformly from the basis, including the identity. At fixed \(s\) the probability of boson number \(j\) is \(c_{s,j}/\mathcal Q_s(1)\). By \eqref{eq:charge-binomial} the probability of \(s\) is \(2^{-F}\binom Fs\), exactly the law of \(F\) independent fermionic slots with occupation probability \(1/2\). Gauss's law pairs the colors, yet summing over the available bosonic dressings in the basis restores the relative weights of the fermionic sectors before projection.

Summing the row counts and taking the logarithm gives
\begin{equation}
 \log\mathcal Q(1,1)=\log\mathcal Q_0(1)+f(N^2-1)\log 2 .
 \label{eq:secondary-entropy}
\end{equation}
The fermionic increment in \eqref{eq:secondary-entropy} is independent of the primary degrees. Restoring the \(f\) scalar fermion traces adds \(f\log 2\). The first term depends on the choice of bosonic primaries~\cite{deMelloKoch:2025ngs}. How much of it comes from states with boson number of order \(N^2\)?

\subsubsection{The size of the basis and the charge of a typical state}
\label{subsubsec:large-color-results}

For the pure bosonic row write
\begin{equation}
 \mathcal S(J)=\sum_{0\le j\le J}c_{0,j},\qquad
 \Pr(j=k)=\frac{c_{0,k}}{\mathcal Q_0(1)} .
 \label{eq:color-cumulative}
\end{equation}
We include the identity and count each basis element once, without its primary dressings. At fixed \(N\), \(\mathcal S(J)\) reaches the full count \(\mathcal Q_0(1)\) at \(J=B_{b,N}\). Bosonic reflection already relates the low and high ends of the distribution:
\begin{equation}
 \langle j\rangle_{s=0}=\frac{B_{b,N}}{2},\qquad
 \sum_{j\ge B_{b,N}/2} c_{0,j}\ge\frac{\mathcal Q_0(1)}{2}.
 \label{eq:survey-many-colors}
\end{equation}

We now fix \(b\ge2\) and let \(N\) grow. The pure bosonic row exists independently of the fermions, including at \(f=0\). We use total bosonic degree and keep the \(b\) linear traces. Among \emph{actual} homogeneous systems of parameters we minimize the degree product \(\Pi=\prod_{r=1}^D d_r\), maximize the first nontrivial secondary degree \(j_+\) among ties, then minimize \(B_{b,N}\) among the remaining ties. This is the order of comparison in appendix~\ref{app:primary-selection}. We allow homogeneous polynomials in traces, without a single-trace restriction.

Minimizing \(B_{b,N}\) first and then \(\Pi\) can change the primary degrees and \(j_+\), but leaves the large-\(N\) limits in \eqref{eq:primary-color-product} and \eqref{eq:primary-color-bounds} unchanged. The thermodynamic results are universal: for any \hsop{}, the secondaries alone reproduce the \(N^2\) terms in the free energy and entropy at fixed temperature and in the logarithm of the singlet count up to charge \(\alpha N^2\) for fixed \(\alpha>0\); see \eqref{eq:thermal-low-seeds} and \eqref{eq:color-physical-window}.

\begin{theorem}[Secondary counts and charges at fixed bosonic flavor number]\label{thm:color-statistics}
With the convention of appendix~\ref{app:primary-selection}, the logarithms of the degree product and the secondary rank have the same leading term:
\begin{equation}
 \boxed{\displaystyle
 \lim_{N\to\infty}\frac{\log\Pi}{N^3}
 =\lim_{N\to\infty}\frac{\log\mathcal Q_0(1)}{N^3}
 =\frac{(b-1)^2}{12b}.}
 \label{eq:primary-color-product}
\end{equation}
The highest and typical boson numbers are exponential in \(N\):
\begin{equation}
 \boxed{\displaystyle
 \frac{\log B_{b,N}}{N}\longrightarrow\frac{b-1}{12b},
 \qquad \frac{\log(1+j)}{N}\xrightarrow{\ \mathrm{prob.}\ }\frac{b-1}{12b}.}
 \label{eq:primary-color-bounds}
\end{equation}
The constants in \eqref{eq:primary-color-product} and the first limit in \eqref{eq:primary-color-bounds} also bound the corresponding lower limits for any homogeneous system of parameters. For each fixed \(\alpha>0\) the cumulative counts satisfy
\begin{equation}
 \log\mathcal S(\alpha N^2)=\Theta_{b,\alpha}(N^2),\qquad
 \log\mathcal S(\alpha N^3)=(b-1)N^2\log N+O_{b,\alpha}(N^2).
 \label{eq:color-windows}
\end{equation}
\end{theorem}

\paragraph{Secondary entropy versus thermal entropy.}
How can the entropy of the bosonic secondary basis grow as \(N^3\) when the model has only \(bN^2\) elementary oscillators and its thermal entropy at fixed temperature is at most of order \(N^2\)?

The answer lies in the energies of the seeds. The secondary entropy \(\log\mathcal Q_0(1)\) is the entropy of a uniform distribution over all seeds, regardless of energy. For the basis of theorem~\ref{thm:color-statistics}, a typical seed then has boson number \(j=\exp[(\gamma_b+o(1))N]\), where \(\gamma_b=(b-1)/(12b)\). Restricting the count to \(j\leq\alpha N^2\) leaves only a tiny fraction of the basis, but this fraction still contains \(\exp[\Theta(N^2)]\) seeds by \eqref{eq:color-windows}.

Now give each oscillator frequency \(m\) and measure energies from the vacuum. At fixed \(\beta m>0\), the Boltzmann suppression \(e^{-\beta m j}\) of a typical seed outweighs even the growth of the entire basis. To see which towers dominate the thermal trace, write \(z=e^{-\beta m}\) and \(Z(\beta)=H_{N,b}(z)=H_{b,0}^{(N)}(z)\). Summing over primary excitations multiplies every seed weight \(z^j\) by the same factor \(\prod_r(1-z^{d_r})^{-1}\)~\cite{KochJevickiZheng:2026Thermal}. It cancels in the fraction of the trace carried by towers of a given seed charge. Thus
\[
 \Pr\nolimits_{\rm unif}(j=k)=\frac{c_{0,k}}{\mathcal Q_0(1)},\qquad
 \Pr\nolimits_\beta(j=k)=\frac{c_{0,k}z^k}{\mathcal Q_0(z)}.
\]
For fixed \(b\) and \(\beta m>0\), choose \(\alpha\) sufficiently large. The \emph{same} set of towers then satisfies, for some \(\kappa>0\),
\begin{equation}
 \boxed{\begin{aligned}
  \Pr\nolimits_{\rm unif}(j\leq\alpha N^2)
   &=\exp\!\left\{-\left[\frac{(b-1)^2}{12b}+o(1)\right]N^3\right\},\\
  \Pr\nolimits_\beta(j\leq\alpha N^2)
   &\geq 1-e^{-\kappa N^2}.
 \end{aligned}}
 \label{eq:thermal-tower-contrast}
\end{equation}
The first line follows by dividing \(\mathcal S(\alpha N^2)\) by \(\mathcal Q_0(1)\). For the second, every state in a tower with \(j>J\) has energy \(E>mJ\), so \(e^{-\beta E}\leq z^{J/2}e^{-\beta E/2}\). Summing over singlets gives
\begin{equation}
 \Pr\nolimits_\beta(j>J)\leq\Pr\nolimits_\beta(E>mJ)
 \leq z^{J/2}\frac{Z(\beta/2)}{Z(\beta)}
 \leq z^{J/2}(1-\sqrt z)^{-bN^2}.
 \label{eq:thermal-tower-tail}
\end{equation}
The last step uses the vacuum contribution \(Z(\beta)\geq1\) and bounds \(Z(\beta/2)\) by dropping Gauss's law. At \(J=\alpha N^2\) this gives \(\kappa=\alpha\beta m/2+b\log(1-\sqrt z)>0\) for sufficiently large \(\alpha\). A smaller window may suffice at a given temperature.

\emph{An exponentially small fraction of the secondary basis therefore supports almost the entire thermal trace.} In section~\ref{subsubsec:color-counts} we show that even after removing the primary excitations, these low-energy seeds reproduce any order-\(N^2\) term in the free energy and entropy.

\subsubsection{Why the primary degrees become exponentially large}
\label{subsubsec:color-divisibility}
\label{subsubsec:color-product}

Consider a background in which each of the \(b\) matrices sends one color block to the next around a cycle of length \(m\ge2\). A trace closes the color indices, so its length must be a multiple of \(m\). For example, on a three-cycle all quadratic traces vanish, whereas a cubic trace can go once around the cycle. The same selection rule applies to products of traces. A primary of degree \(d\) can therefore probe this background only if \(m\mid d\).

How many such primaries do we need? Scaling every matrix by a primitive \(m\)-th root of unity can be undone by a change of basis on the blocks. Let \(u_m\) be the dimension of the set of points in the gauge quotient left fixed by this scaling. At any such point a degree-\(d\) invariant equals itself times the \(d\)-th power of that root, so the same selection rule holds throughout the fixed locus. The surviving primaries must cut this locus down to the origin. This requires at least \(u_m\) degrees divisible by \(m\). A degree divisible by several distinct primes contains their product. Counting each power of each prime separately gives
\[
 \log\Pi\ \geq\ S_N:=\sum_{p^a\le N}u_{p^a}\log p ,
\]
where \(p\) runs over primes and \(a\ge1\).

Appendix~\ref{app:primary-large-rank} shows that \(u_m\sim (b-1)^2(N-m)^2/(4b)\) when \(m/N\) stays away from zero and one. To leading order the prime number theorem replaces the sum over primes weighted by \(\log p\) by an integral. Thus
\[
 S_N\sim\frac{(b-1)^2}{4b}\int_0^N(N-x)^2\,dx
 =\frac{(b-1)^2}{12b}N^3 .
\]
Higher prime powers contribute only at subleading order. The appendix also constructs a genuine system of parameters attaining \(\log\Pi=S_N\) for all sufficiently large \(N\).

There are only \(D_{\rm tl}=(b-1)(N^2-1)\) nonlinear primaries. Dividing by their number gives the mean logarithm of their degrees,
\[
 \frac{\log\Pi_{\min}}{D_{\rm tl}}=\gamma_b N+o(N).
\]
The highest charge \(B_{b,N}=\sum_r d_r-bN^2\) depends on the \emph{sum} of the degrees. The arithmetic--geometric mean inequality therefore forces \(B_{b,N}\) to grow at least as \(\exp[(\gamma_b+o(1))N]\). To attain this lower bound on the growth rate, one must distribute the large prime factors across the primaries. Appendix~\ref{app:primary-large-rank} shows how to do so while preserving both the minimum product and the latest possible onset \(j_+\) of nontrivial secondaries. Concentrating one copy of every prime up to \(N\) in a single degree instead can raise the rate from \(\gamma_b\) to \(1\) at the same secondary rank.

\subsubsection{From the degree product to the number of states}
\label{subsubsec:color-counts}

To turn this estimate for \(\Pi\) into a count of secondaries, we need the coefficient of the leading pole of the full bosonic singlet partition function \(H_{N,b}(z)\). Write
\[
 L_{b,N}=\lim_{z\uparrow1}(1-z)^D H_{N,b}(z),\qquad
 \mathcal Q_0(1)=\Pi L_{b,N}.
\]
A transcendence basis from the generators of degree at most \(N^2\) gives a polynomial subalgebra and \(L_{b,N}\ge N^{-2D}\). For an upper bound put the first matrix in diagonal form and rescale its eigenvectors so that the off-diagonal entries of the first row of the second matrix equal one. A dense set of tuples can be brought to this affine slice of dimension \(D\). Restriction preserves linear independence and cannot increase the degree. Thus for the count of all singlets, including primary dressings,
\begin{equation}
 \mathcal S(J)\le A_N(J):=\sum_{j\le J}[z^j]H_{N,b}(z)
 \le \binom{D+\lfloor J\rfloor}{D}.
 \label{eq:color-slice}
\end{equation}
Summing these cumulative bounds gives \(H_{N,b}(z)\le(1-z)^{-D}\) for \(0<z<1\). Hence \(L_{b,N}\le1\) and \(\log\mathcal Q_0(1)=\log\Pi+O_b(N^2\log N)\). This proves \eqref{eq:primary-color-product}.

\paragraph{The typical boson number.}
How often does a uniformly sampled secondary fall below the exponential scale of the roof? Fix \(0<\varepsilon<\gamma_b\) and set \(J=\exp[(\gamma_b-\varepsilon)N]\) in \eqref{eq:color-slice}. Dividing by the total count gives
\begin{equation}
 \Pr(j\le J)\le
 \exp\!\left[-(b-1)\varepsilon N^3+o(N^3)\right].
 \label{eq:color-tail}
\end{equation}
The upper tail ends at \(B_{b,N}\), proving the convergence in probability in \eqref{eq:primary-color-bounds}. In fact the same estimate holds uniformly in \(s\) in the stable chamber. On the slice a covariant in the \(s\)-th row has \(\binom Fs\) components. This factor in the upper bound cancels against the row sum in \eqref{eq:charge-binomial}. Reflection still bounds the support by \(B_{b,N}\).

\paragraph{Counting below a polynomial cutoff.}
How much of \(A_N(J)\) comes from primary dressings? The optimization leaves a gap in the primary degrees. There are only \(L\le N^{4/3+o(1)}\) nonlinear primaries below the first nontrivial secondary degree \(j_+\), and all other nonlinear primaries have exponentially large degrees by \eqref{eq:color-low} and \eqref{eq:color-degree-gap} in appendix~\ref{app:primary-large-rank}. For any polynomial cutoff \(J\), only these \(L\) primaries and the \(b\) linear traces can occur in a dressing. Each can occur at most \(J\) times, so
\[
 0\le\log A_N(J)-\log\mathcal S(J)
 \le (L+b)\log(1+J)=o(N^2).
\]
To estimate \(A_N\) from below put \(t=1-z\). Applying \eqref{eq:weyl-integration} to the positive bosonic integrand of \eqref{eq:MW-group} gives
\begin{equation}
 H_{N,b}(z)\ge e^{-C_b N^2}t^{-D}\qquad(0<z<1)
 \label{eq:color-weyl-lower}
\end{equation}
for a constant \(C_b\). To see this, fix one angle to zero by common rotation and restrict the others to \(\theta_i=t x_i\), \(0\le x_i\le1\). Each pair has \(\lvert1-ze^{\mathrm i(\theta_i-\theta_k)}\rvert\le2t\), and the corresponding Vandermonde factor is at least \(4t^2(x_i-x_k)^2/\pi^2\). Including the \(bN\) diagonal modes and the angular measure gives the power \(N-1-bN-2(b-1)\binom N2=-D\). The integral of the squared Vandermonde on this cube is at least \(e^{-O(N^2)}\) by Jensen's inequality: for independent uniform \(x,y\) the means of \(\log|x-y|\) and \(\log x\) are \(-3/2\) and \(-1\). The Weyl normalization also fits in this bound.

Choose a sufficiently large constant \(A\) depending only on \(b\). For \(J\ge2AN^2\), take \(t=AN^2/J\). The terms above \(J\) in \(H_{N,b}(z)\) sum to at most
\[
 z^{J/2} H_{N,b}(\sqrt z)
 \le e^{-AN^2/2}\,2^D t^{-D},
\]
less than half the lower bound \eqref{eq:color-weyl-lower}. Removing the weights from the remaining terms only increases the sum. Together with \eqref{eq:color-slice} this gives
\begin{equation}
 \log A_N(J)=D\log(J/N^2)+O_b(N^2)
 \qquad (J\ge2AN^2).
 \label{eq:color-cutoff}
\end{equation}

At \(J=\alpha N^3\) this proves the second estimate in \eqref{eq:color-windows}. At \(J=\alpha N^2\) the upper bound follows directly from \eqref{eq:color-slice}. Choose a fixed \(\lambda>\max(2A,\alpha)\) large enough that \eqref{eq:color-cutoff} gives \(\log A_n(\lambda n^2)\ge c_b n^2\) with \(c_b>0\). Take \(n=\lfloor N\sqrt{\alpha/\lambda}\rfloor\). Restriction to an \(n\times n\) block with zeros elsewhere maps the invariant ring onto the smaller ring, since every trace word lifts. Consequently \(A_N(\alpha N^2)\ge A_n(\lambda n^2)\), which gives the missing lower bound. This completes the proof of theorem~\ref{thm:color-statistics}.

\paragraph{How much do primary excitations contribute?}
The common dressing factor cancels in the relative weights of the towers in \eqref{eq:thermal-tower-contrast}, but it still enters \(Z(\beta)\). For \emph{any} homogeneous system of parameters its contribution to \(\log Z(\beta)\) is subleading at fixed \(b\geq2\) and \(0<z=e^{-\beta m}<1\):
\begin{equation}
 \log P_{\rm prim}(z)=\log\frac{H_{N,b}(z)}{\mathcal Q_0(z)}
 =-\sum_{r=1}^D\log(1-z^{d_r})=o(N^2).
 \label{eq:thermal-primary-weight}
\end{equation}
Indeed, for fixed \(k\) there are at most \(C_b(k)\) primaries of degree at most \(k\), where \(C_b(k)\) counts cyclic words of length up to \(k\) (appendix~\ref{app:primary-selection}). These terms contribute \(O_{b,k,z}(1)\). The rest contribute at most \(-D\log(1-z^{k+1})\). Divide by \(N^2\), take \(N\to\infty\) and then \(k\to\infty\). This estimate need not be uniform as \(z\uparrow1\).

To compare entropies, Jensen's inequality gives \(e^{\beta\langle E\rangle_\beta/2}\leq\langle e^{\beta E/2}\rangle_\beta=Z(\beta/2)/Z(\beta)\). Hence
\[
 S_{\rm th}=\log Z(\beta)+\beta\langle E\rangle_\beta
 \leq 2\log Z(\beta/2)-\log Z(\beta)
 \leq -2bN^2\log(1-\sqrt z).
\]
Applying the same bound to the primary excitations gives \(S_{\rm prim}\leq 2\log P_{\rm prim}(\sqrt z)-\log P_{\rm prim}(z)=o(N^2)\) by \eqref{eq:thermal-primary-weight}. The seed and primary entropies add because \(Z(\beta)=\mathcal Q_0(z)P_{\rm prim}(z)\).

It remains to check that the omitted seeds carry negligible energy as well as negligible weight. Put \(J=\alpha N^2\) as in \eqref{eq:thermal-tower-contrast} and \(Z_{\rm seed}(\beta;J)=\sum_{j\leq J}c_{0,j}z^j\). For large \(N\), \(jz^{j/2}\) decreases for \(j\geq J\). Splitting the Boltzmann factor as in \eqref{eq:thermal-tower-tail} gives
\[
 \sum_{j>J}j\,c_{0,j}z^j
 \leq Jz^{J/2}\mathcal Q_0(\sqrt z)\leq J e^{-\kappa N^2}.
\]
The omitted weight is at most \(e^{-\kappa N^2}\). Since the retained sum includes the vacuum and its mean charge is at most \(J\), the normalized mean charge changes by at most \(2Je^{-\kappa N^2}\). Thus
\begin{equation}
 \boxed{\begin{aligned}
  \log Z(\beta)&=\log Z_{\rm seed}(\beta;J)+o(N^2),\\
  S_{\rm th}&=(1-\beta\partial_\beta)\log Z_{\rm seed}(\beta;J)+o(N^2).
 \end{aligned}}
 \label{eq:thermal-low-seeds}
\end{equation}
Here the derivative holds \(J\) fixed. \emph{The low-energy secondaries alone determine the full \(N^2\) contribution to the free energy and entropy whenever it is present.} Primary excitations can still matter at leading order when these quantities are of order one.

\paragraph{Counting singlets below an energy cutoff.}
The same primary estimate controls the unweighted count. Each secondary of charge at most \(J\) admits at most \(z^{-J}H_{N,b}(z)/\mathcal Q_0(z)\) primary dressings below the cutoff, since each allowed dressing has weight at least \(z^J\). Hence
\[
 0\le\log\frac{A_N(J)}{\mathcal S(J)}
 \le -J\log z+\log\frac{H_{N,b}(z)}{\mathcal Q_0(z)} .
\]
Set \(J=\alpha N^2\) with \(\alpha>0\) fixed. After division by \(N^2\), the upper limit as \(N\to\infty\) is at most \(-\alpha\log z\) for every \(z<1\) in the physical range. Taking \(z\uparrow1\) now gives
\begin{equation}
 \log\mathcal S(\alpha N^2)=\log A_N(\alpha N^2)+o(N^2).
 \label{eq:color-physical-window}
\end{equation}
Thus the low-energy seeds reproduce the leading logarithm of the full singlet count for \emph{every} fixed \(\alpha>0\). This statement concerns the cumulative count up to energy \(\alpha mN^2\), not the degeneracy at a single energy.

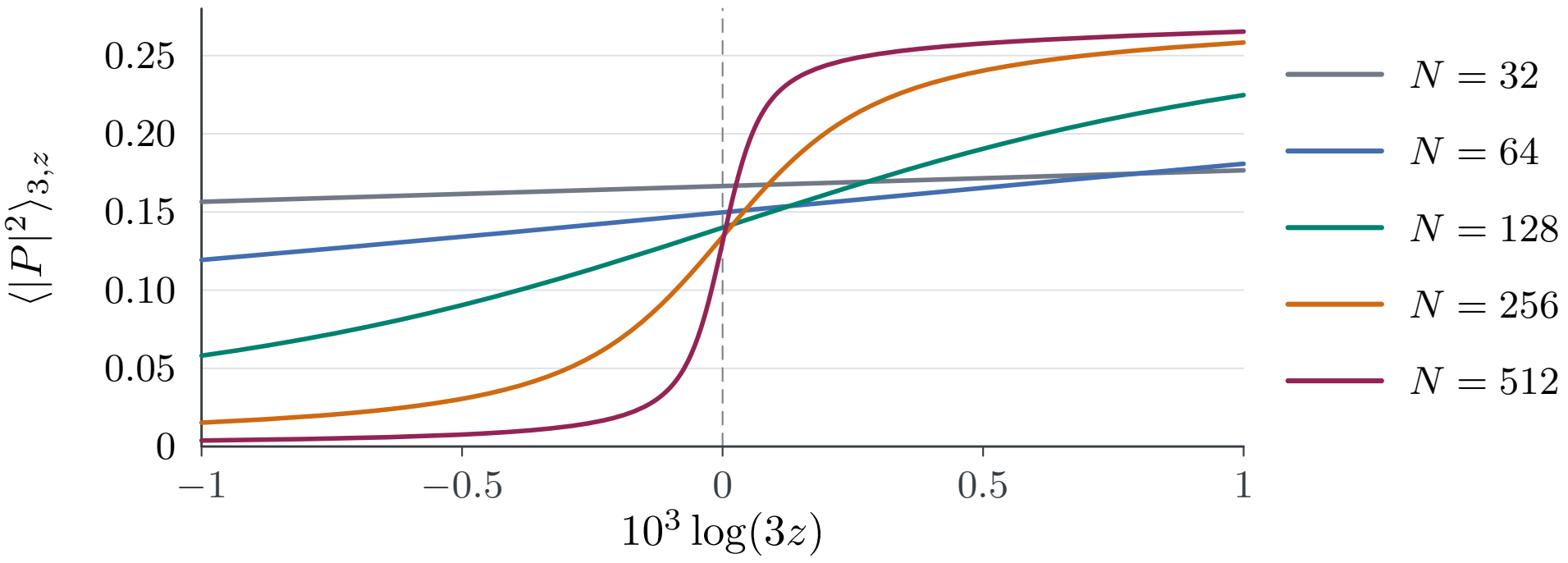
\begin{figure}[tbp]
 \centering
\begin{tikzpicture}[x=4.2cm,y=12.6cm,font=\footnotesize,line cap=round,line join=round]
 \definecolor{loopSlate}{HTML}{717986}
 \definecolor{loopBlue}{HTML}{436EB0}
 \definecolor{loopGreen}{HTML}{008270}
 \definecolor{loopAmber}{HTML}{CF6A12}
 \definecolor{loopWine}{HTML}{942455}
 \foreach \val in {0.05,0.10,0.15,0.20,0.25}{
   \draw[gridGray!68,line width=0.35pt] (-1,\val) -- (1,\val);
   \node[left=2pt] at (-1,\val) {\(\val\)};
 }
 \draw[axisGray!65,densely dashed] (0,0) -- (0,.28);
 \draw[axisGray,line width=.55pt] (-1,.28) -- (-1,0) -- (1,0);
 \node[left=2pt] at (-1,0) {\(0\)};
 \foreach \val in {-1,-0.5,0,0.5,1}{
   \draw[axisGray] (\val,0) -- ++(0,-.006) node[below] {\(\val\)};
 }
 \node[rotate=90,font=\small] at (-1.33,.14) {\(\langle \lvert P\rvert^2\rangle_{3,z}\)};
 \node[font=\small] at (0,-.055) {\(10^3\log(3z)\)};
 \draw[loopSlate,line width=1.05pt] plot coordinates {
   (-1,0.156493) (1,0.176614)
 };
 \draw[loopSlate,line width=1.15pt] (1.085,0.238) -- (1.265,0.238) node[right=2pt,text=black] {\(N=32\)};
 \draw[loopBlue,line width=1.05pt] plot coordinates {
   (-1,0.119312) (-0.72,0.127488) (-0.41,0.13688) (0.61,0.168851) (1,0.180824)
 };
 \draw[loopBlue,line width=1.15pt] (1.085,0.189) -- (1.265,0.189) node[right=2pt,text=black] {\(N=64\)};
 \draw[loopGreen,line width=1.05pt] plot coordinates {
   (-1,0.058087) (-0.93,0.061557) (-0.87,0.064779) (-0.8056641,0.068505) (-0.7446289,0.072313)
   (-0.6835938,0.076399) (-0.6225586,0.08077) (-0.5615234,0.085433) (-0.5004883,0.090388) (-0.44,0.095581)
   (-0.378418,0.101146) (-0.3173828,0.106923) (-0.25,0.113571) (-0.1220703,0.126821) (0.13,0.153964)
   (0.24,0.165543) (0.3540039,0.176974) (0.41,0.182309) (0.4638672,0.187243) (0.53,0.193016)
   (0.5981445,0.198623) (0.66,0.203408) (0.73,0.208473) (0.793457,0.212751) (0.86,0.216927)
   (0.93,0.220996) (1,0.224752)
 };
 \draw[loopGreen,line width=1.15pt] (1.085,0.140) -- (1.265,0.140) node[right=2pt,text=black] {\(N=128\)};
 \draw[loopAmber,line width=1.05pt] plot coordinates {
   (-1,0.015266) (-0.88,0.017347) (-0.77,0.019824) (-0.72,0.021199) (-0.67,0.02278)
   (-0.63,0.024223) (-0.59,0.025861) (-0.55,0.027733) (-0.51,0.029891) (-0.479126,0.031793)
   (-0.4486084,0.033917) (-0.4180908,0.036326) (-0.39,0.038842) (-0.3631592,0.04156) (-0.3356934,0.044711)
   (-0.3112793,0.047876) (-0.2868652,0.051431) (-0.2624512,0.055429) (-0.2410889,0.059332) (-0.2197266,0.063649)
   (-0.1983643,0.068413) (-0.177002,0.073652) (-0.1556396,0.079385) (-0.1373291,0.084698) (-0.1190186,0.090376)
   (-0.1,0.096645) (-0.0793457,0.103848) (-0.0610352,0.110536) (-0.04,0.118503) (0.0335693,0.147364)
   (0.0640869,0.159021) (0.0823975,0.165728) (0.0976563,0.171108) (0.112915,0.176272) (0.13,0.181778)
   (0.1495361,0.187695) (0.1678467,0.192867) (0.1861572,0.197675) (0.2044678,0.202127) (0.2227783,0.206237)
   (0.2441406,0.210624) (0.2655029,0.214601) (0.2868652,0.218203) (0.3143311,0.22234) (0.3417969,0.225988)
   (0.3723145,0.229549) (0.402832,0.232668) (0.4364014,0.235673) (0.47,0.238308) (0.51,0.241045)
   (0.55,0.243429) (0.59,0.245525) (0.64,0.247819) (0.69,0.249822) (0.74,0.251592)
   (0.8,0.253467) (0.86,0.255126) (1,0.258367)
 };
 \draw[loopAmber,line width=1.15pt] (1.085,0.091) -- (1.265,0.091) node[right=2pt,text=black] {\(N=256\)};
 \draw[loopWine,line width=1.05pt] plot coordinates {
   (-1,0.003817) (-0.8,0.00477) (-0.64,0.005962) (-0.51,0.007482) (-0.46,0.008295)
   (-0.41,0.009306) (-0.37,0.010312) (-0.33,0.011562) (-0.29,0.013156) (-0.26,0.014674)
   (-0.23,0.016588) (-0.21,0.018167) (-0.19,0.020079) (-0.17,0.022439) (-0.15,0.025424)
   (-0.14,0.027231) (-0.13,0.02931) (-0.1220703,0.03119) (-0.1144409,0.033231) (-0.1075745,0.035296)
   (-0.1014709,0.037343) (-0.0953674,0.039617) (-0.09,0.041832) (-0.0846863,0.044248) (-0.0793457,0.046927)
   (-0.0747681,0.049445) (-0.07,0.052307) (-0.0648499,0.0557) (-0.0602722,0.059) (-0.0564575,0.06197)
   (-0.0518799,0.065814) (-0.0480652,0.06926) (-0.0434875,0.073698) (-0.0396729,0.077655) (-0.0358582,0.081848)
   (-0.0312805,0.087189) (-0.0274658,0.091889) (-0.0236511,0.096803) (-0.0160217,0.107203) (-0.0083923,0.118197)
   (0.0068665,0.140901) (0.01297,0.149823) (0.0190735,0.158434) (0.025177,0.166617) (0.0320435,0.175203)
   (0.0389099,0.18306) (0.0457764,0.190157) (0.0526428,0.196506) (0.0564575,0.199722) (0.0610352,0.203304)
   (0.0656128,0.206601) (0.0701904,0.209632) (0.0747681,0.212418) (0.08,0.215326) (0.0846863,0.217705)
   (0.09,0.220169) (0.0953674,0.222433) (0.100708,0.224484) (0.1068115,0.226612) (0.112915,0.228537)
   (0.1220703,0.231097) (0.13,0.233046) (0.14,0.235211) (0.15,0.237105) (0.16,0.238776)
   (0.18,0.241594) (0.2,0.243882) (0.23,0.246624) (0.26,0.24879) (0.3,0.251079)
   (0.34,0.252905) (0.38,0.254413) (0.43,0.255984) (0.49,0.257548) (0.55,0.258869)
   (0.62,0.260194) (0.79,0.262798) (1,0.265329)
 };
 \draw[loopWine,line width=1.15pt] (1.085,0.042) -- (1.265,0.042) node[right=2pt,text=black] {\(N=512\)};
\end{tikzpicture}
 \caption[The Polyakov loop near deconfinement]{The second moment of the Polyakov loop for three bosonic matrices. The finite-\(N\) curves steepen around \(T_{\rm H}\) (vertical line). The numerical integral retains all powers of the first winding and expands the higher windings through total winding number 16.}
 \label{fig:polyakov-second-moment}
\end{figure}

\paragraph{The Polyakov loop and the latent heat.}
A physical example of \eqref{eq:thermal-low-seeds} is the energy jump at deconfinement. Let \(\langle j\rangle_\beta=z\partial_z\log\mathcal Q_0(z)\) be the mean charge of a thermally sampled seed. Differentiating the bosonic integral \eqref{eq:MW-plethystic} and subtracting the primary contribution gives
\[
 \frac{\langle j\rangle_\beta}{N^2}
 =b\sum_{\ell\geq1}z^\ell\left\langle\left|\frac{\Tr U^\ell}{N}\right|^2\right\rangle_{b,z}
 -\frac{1}{N^2}\sum_{r=1}^D\frac{d_r z^{d_r}}{1-z^{d_r}} .
\]
The last term vanishes at large \(N\) by the same degree estimate as in \eqref{eq:thermal-primary-weight}, since \(d z^d/(1-z^d)\to0\) as \(d\to\infty\). Take \(N\to\infty\) first, then approach \(T_{\rm H}=m/\log b\) from either side. All higher windings vanish at the limiting saddles and \(bz\to1\)~\cite[section~3]{HanadaJevickiPengWintergerst2019Anatomy}. Thus \(\langle j\rangle_\beta/N^2\) and \(\langle |P|^2\rangle_{b,z}\) have the same jump, from \(0\) to \(1/4\) (figure~\ref{fig:polyakov-second-moment}). The low-energy secondaries therefore carry the full leading latent heat \(mN^2/4\).

\subsubsection{Comparison with two-matrix partition functions}
\label{subsubsec:color-example}

A Gaussian approximation concerns the shape of the normalized distribution near its center. Neither the total count nor \eqref{eq:color-tail} determines this shape. We can, however, fix the exponential scale of the width \(\sigma_0\) without assuming a Gaussian. Take \(d=\max_r d_r\). For large \(N\) we have \(d>N\). A nonzero cycle of length \(d\) would need at least \(d\) colors, so \(u_d=0\) and the pole order satisfies \(\pi_d\le u_d\) (appendix~\ref{app:primary-large-rank}). The Hilbert series thus has no pole at \(\zeta=e^{2\pi\mathrm i/d}\), and the primary factor \(1-z^d\) forces \(\mathcal Q_0(\zeta)=0\). Taking the real part after centering at \(B_{b,N}/2\) and using \(\cos x\ge1-x^2/2\) gives
\[
 \frac{d}{\sqrt{2}\,\pi}\le\sigma_0\le\frac{B_{b,N}}2,\qquad
 \lim_{N\to\infty}\frac{\log\sigma_0}{N}=\frac{b-1}{12b},
\]
since \(d\ge(B_{b,N}+bN^2)/D\). These statements concern the limit at fixed \(b\). The local Gaussian law in section~\ref{subsec:local-law} takes a different limit: it fixes \(N=2\) and increases \(b\).

For two matrices, the finite-\(N\) fit of de Mello Koch and Jevicki concerns the \emph{full} numerator sum. Using data through \(N=7\), they found \(\exp(1.1N^2-3.3N)\)~\cite[figure~2]{deMelloKoch:2025ngs}. At \(N=4\) the sum is \(48\), including the identity. At \(N=7\) their choice gives more than \(2\times10^{13}\) terms counted with multiplicity. The denominators need not agree with ours. For example, at \(N=5\) the highest charge in that parametrization is \(54\), whereas the certified system in table~\ref{tab:blueprint-primary-degrees} gives \(62\). The fit cannot persist at arbitrarily large \(N\): by \eqref{eq:primary-color-product}, even the \emph{smallest} homogeneous secondary basis has \(\log\mathcal Q_0(1)=(1/24+o(1))N^3\).

By contrast, de Mello Koch, Kim and Van Zyl~\cite[eqs.~(3.35)--(3.37)]{deMelloKoch:2025qeq} obtained their lower bound on the full count by showing that \(\mathcal S(\alpha N^2)\) alone grows at least as \(\exp(cN^2)\) for suitable constants \(\alpha,c>0\). Equations~\eqref{eq:color-windows} and~\eqref{eq:color-physical-window} show that \(N^2\) is precisely the scale of \(\log\mathcal S(\alpha N^2)\) for \emph{every} fixed \(\alpha>0\), any fixed \(b\geq2\) and any homogeneous choice of primaries. Removing the cutoff and taking the large-\(N\) limit do not commute. For the smallest two-matrix basis,
\[
 \lim_{\alpha\to\infty}\lim_{N\to\infty}\frac{\log\mathcal S(\alpha N^2)}{N^3}=0,
 \qquad
 \lim_{N\to\infty}\lim_{\alpha\to\infty}\frac{\log\mathcal S(\alpha N^2)}{N^3}=\frac{1}{24}.
\]
Indeed, at fixed \(N\) the cutoff eventually includes the entire basis, whereas at fixed \(\alpha\) the typical seed has exponentially larger boson number than the cutoff.

\begin{figure}[tbp]
 \centering
 \includegraphics[width=\linewidth]{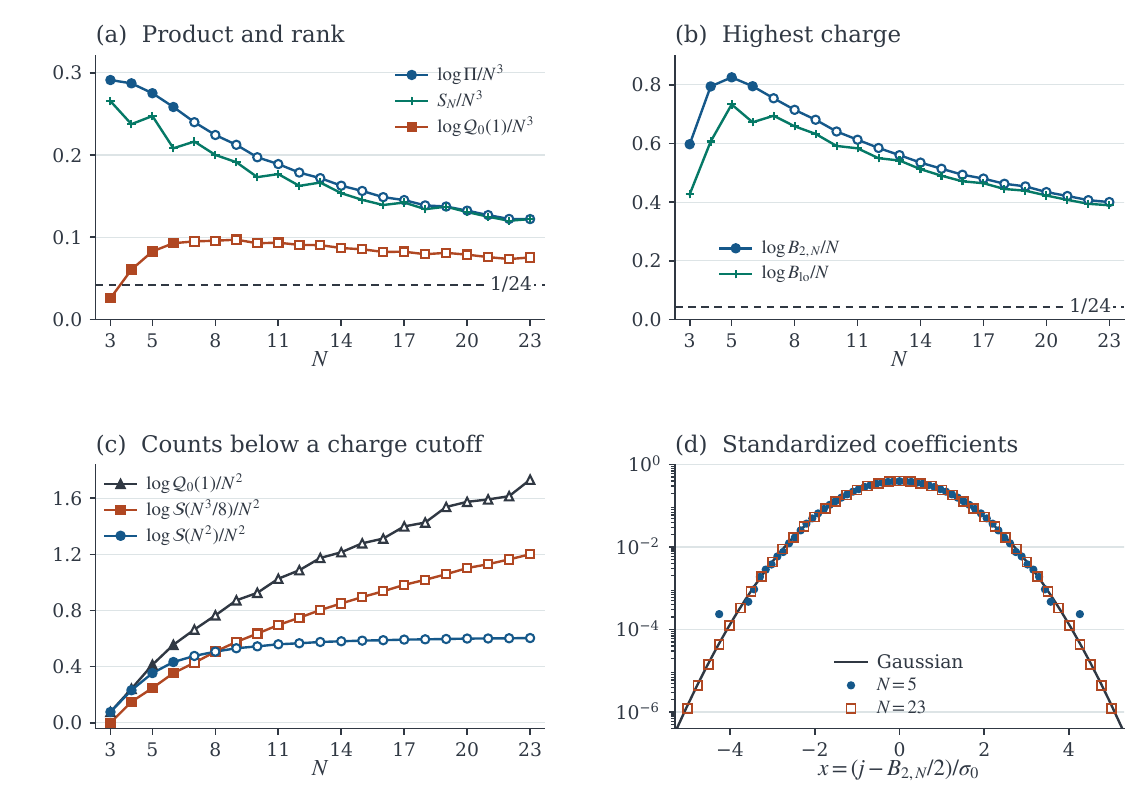}
 \caption[Secondary counts and charge scales for two matrices]{Two bosonic matrices, \(3\le N\le23\). Filled symbols denote realized degrees (\(N\le6\)), open symbols candidate degrees. Crosses show bounds independent of the choice of degrees. (a) Logarithms of the degree product and numerator sum, with the lower bound \(S_N\) on \(\log\Pi\), all divided by \(N^3\). (b) Logarithms of the highest charge and its bound \eqref{eq:color-am}, divided by \(N\). Dashed lines in (a,b) give the limits for the optimal \hsop{}, not fits. (c) Logarithms of cumulative counts divided by \(N^2\). We use \(N^3/8\) since \(N^3\) exceeds the full range at every plotted \(N\). (d) Nonzero values of \(\sigma_0 c_{0,j}/\mathcal Q_0(1)\) and the standard normal density. At \(N=23\) we show every 42nd site from the center.}
 \label{fig:color-bosons}
\end{figure}

For figure~\ref{fig:color-bosons} we keep the two linear traces and apply the order of comparison of appendix~\ref{app:primary-selection} to lists satisfying the pole, trace and null-cone restrictions. The null cone distinguishes degrees that the poles count together. At \(N=6\), for instance, only degrees \(10,15,\ldots\) can contribute on the three-dimensional family of appendix~\ref{app:primary-existence}. A quintic cannot replace one of the three degree-ten parameters in table~\ref{tab:blueprint-primary-degrees}, even though the number of multiples of five would be unchanged.

We multiply each exact partition function by \(\prod_d(1-z^d)^{a_d}\) and check that the resulting polynomial is reciprocal and has nonnegative coefficients. Through \(N=6\) we know that the degrees are realized. For \(7\le N\le23\) the null-cone tests are partial: the polynomials are exact for the trial denominators, but need not count secondary bases.

The bounds in panels (a,b) hold independently of the trial lists. For all \(253\) pairs with \(2\le m\le N\le23\), the pole order \(\pi_m\) in the reduced series equals the upper bound on \(u_m\) from the cyclic blocks.\footnote{For fixed \(m\) start with \(U_n=0\) for \(n<m\). For \(n\ge m\), take the maximum of \(1+Q(v)\) in \eqref{eq:color-cycle-form} over positive \(m\)-tuples of sum \(n\) satisfying the two adjacent ratio bounds, and of \(U_k+U_{n-k}\) for \(1\le k<n\). This accounts for all simple summands. We find \(\pi_m=U_N\), so \(\pi_m\le u_m\le U_N\) fixes \(u_m\).} Thus the poles determine \(S_N\) exactly in this range. At \(N=23\) the trial product saturates \eqref{eq:color-valuation}:
\[
 \Pi=\exp S_{23}\simeq 3.635\times10^{644}.
\]
If realized, this list would therefore have minimum rank. Saturating the product bound does not fix the sum of the degrees. At \(N=23\), \eqref{eq:color-am} gives \(B_{2,23}\ge7722\). The pole, trace and null-cone inequalities together give the stronger bound \(B_{2,23}\ge9051\), even without fixing the product.\footnote{The companion calculations give an integer linear combination of these inequalities with right-hand side \(10\,107\). The coefficient of each \(a_d\) is at most \(d\) for every \(d\ge2\). Adding the two traces and subtracting \(2N^2\) gives the stated bound.} Our trial list, which maximizes \(j_+\) at minimum product before minimizing the sum, gives \(j_+=8\) and \(B_{2,23}=9918\).

The trial ratio \(B_{2,N}/N^3\) falls from \(0.7420\) at \(N=21\) to \(0.7203\) at \(N=22\), then rises to \(0.8152\) at \(N=23\). At \(N=23\) the three ratios \(\log\Pi/N^3\), \(\log\mathcal Q_0(1)/N^3\) and \(\log B_{2,N}/N\) are \(0.1220\), \(0.0753\) and \(0.4001\), still far from the common limit \(1/24\) for the optimal systems.

Why is the exponential growth in \eqref{eq:primary-color-bounds} hard to see in panel (b)? With the two linear traces fixed, \(B_{2,N}\) is the sum of \(d_r-2\) over the \(N^2-1\) nonlinear primaries. Separating their number from their mean excess degree gives
\[
 \frac{\log B_{2,N}}{N}
 =\frac{\log(N^2-1)}{N}
 +\frac{1}{N}\log\!\left(\frac{B_{2,N}}{N^2-1}\right).
\]
At \(N=23\) this reads \(0.4001=0.2726+0.1275\) to four decimal places. The first term alone is \(6.5\) times the limiting rate \(1/24\). It first falls below that rate at \(N=269\). This comparison concerns only the number of primaries; it does not locate the onset of asymptotic behavior in their mean degree. An apparent cubic growth over the available range is therefore compatible with the exponential law.

The fraction \(\mathcal S(N^2)/\mathcal Q_0(1)\) falls from \(0.227\) at \(N=5\) to \(2.74\times10^{-17}\) at \(N=10\) and \(6.41\times10^{-260}\) at \(N=23\). In contrast, the maximum absolute difference between the standardized coefficients in panel (d) and the standard normal density, evaluated on the full lattice, is \(5.95\times10^{-3}\) at \(N=5\) and \(3.39\times10^{-4}\) at \(N=23\). A good description of the center does not determine the weight in this distant tail or establish a local limit theorem at fixed \(b\).

\FloatBarrier
\subsection{Correlations between the two charges}
\label{subsec:charge-correlations}

At fixed \(j\), particle--hole symmetry \eqref{eq:charge-ph} pairs \(s\) with \(F-s\), so the mean fermion number in every occupied column is \(F/2\). At fixed \(s\), the mean boson number is \(B_{b,N}/2\) by \eqref{eq:charge-common-center}. Averaging over the rows gives
\[
 \langle js\rangle
 =\sum_{s=0}^{F}2^{-F}\binom Fs\,s\,\frac{B_{b,N}}{2}
 =\frac{B_{b,N}F}{4}
 =\langle j\rangle\langle s\rangle .
\]
The covariance therefore vanishes.

The widths reveal the dependence between the two charges. The mean squared color charge of the fermions is largest near half filling, where \eqref{eq:charge-width-casimir} gives the narrowest distribution of boson number. Since \(s(F-s)=F^2/4-(s-F/2)^2\), the conditional variance of \(j\) grows linearly with \((s-F/2)^2\). Its slope is \(\lambda_{b,N}/(F-1)\) by \eqref{eq:charge-width}. The same \(\lambda_{b,N}\) sets the thermal curvature in \eqref{eq:thermal-curvature}.

\subsection{Boson--fermion exchange symmetry at two colors}
\label{subsec:charge-exchange}

At \(N=2\) with the standard Gram primaries, exchanging \(j\) and \(s\) preserves every multiplicity when \(b=f+2\). We first check this symmetry on the two axes.

The two axes of the charge map count different kinds of singlets. Along \(s=0\) we count purely bosonic secondaries after removing the primary dressings. Along \(j=0\) there are no bosons to carry color, so the fermions must form a singlet on their own. The latter count is independent of \(b\). With the standard Gram primaries, the two counts agree at every charge on the boundary \(b=f+2\) of the stable chamber:
\begin{equation}
 \boxed{\mathcal Q_{f+2,f,2}(t,0)=K_{f+2,2;0}(t)
 =\mu_{f,0}(t)=\mathcal Q_{f+2,f,2}(0,t).}
 \label{eq:two-color-axes}
\end{equation}
Thus the number of bosonic secondaries of degree \(k\) built from \(f+2\) matrices equals the number of singlets made from \(k\) traceless fermions of \(f\) flavors. A related identity for fundamental and antifundamental vectors uses the meson number as the grading~\cite[eq.~(6.9)]{deMelloKochJoungYoon2026HiddenFermions}.

To see how the shift by two arises, set \(\ell=0\) in the fermionic weight subtraction~\eqref{eq:charge-rank-one-mu}. Multiplying by \((1-t)^2/(1+t)^f\) and collecting even and odd powers with Pascal's identity gives
\[
 \frac{(1-t)^2}{(1+t)^f}\,\mu_{f,0}(t)
 =\sum_{a=0}^{f+1}\binom{f+1}{a}^{\!2}t^{2a}
 -t\sum_{a=0}^{f}\binom{f+2}{a+1}\binom fa\,t^{2a}.
\]
These are precisely the numerators of \(C_{b,0}(t)\) and \(C_{b,1}(t)\) in \eqref{eq:charge-rank-one-finite} at \(b=f+2\). In the bosonic spin-zero channel, \eqref{eq:charge-rank-one-h} and \eqref{eq:charge-rank-one-numerator} multiply their difference by \((1-t^2)^{b-2}/(1-t)^b=(1+t)^f/(1-t)^2\). This recovers \(\mu_{f,0}(t)\) and proves \eqref{eq:two-color-axes}.

\paragraph{The pure bosonic axis.}
For \(b\ge2\), let \(\langle j\rangle_{s=0}\) and \(\operatorname{Var}(j\mid s=0)\) denote the mean and variance of \(j\) in the pure bosonic row. Only the spin-zero kernel \(K_{b,2;0}\) contributes. We insert the finite sum \eqref{eq:charge-rank-one-finite} into \eqref{eq:charge-rank-one-numerator} and cancel the removable pole at \(z=1\). The value there and the first two logarithmic derivatives give
\begin{equation*}
 \mathcal{Q}_0(1)=\frac{2^{b-2}}{b-1}\binom{2b-4}{b-2},\quad
 \langle j\rangle_{s=0}=\frac{3(b-2)}{2}=\frac{B_{b,2}}{2},\quad
 \operatorname{Var}(j\mid s=0)=\frac{3(b-2)(2b-3)}{4(2b-5)} .
\end{equation*}
For \(b\ge3\) this variance fixes the reference value in \eqref{eq:charge-width} for every fermion row.

\paragraph{The pure fermion axis.}
At \(j=0\) we sample the singlets of \(f\) traceless fermion flavors with equal weight, including the vacuum. By \eqref{eq:two-color-axes} their charge distribution is the pure bosonic distribution above with \(b=f+2\) and \(j\) replaced by \(s\). For \(f\geq1\) the total count, mean and variance are therefore
\begin{equation*}
 \mu_{f,0}(1)=\frac{2^f}{f+1}\binom{2f}{f},\qquad
 \langle s\rangle_{j=0}=\frac{3f}{2},\qquad
 \operatorname{Var}(s\mid j=0)=\frac{3f(2f+1)}{4(2f-1)} .
\end{equation*}
In a free model, fixing \(j=0\) preserves the binomial mean in \eqref{eq:charge-binomial} but increases the variance by a factor of \((2f+1)/(2f-1)\). The \(j=0\) column of the nonfree \((3,3,2)\) model in figure~\ref{fig:survey-matched} reads \((1,0,3,10,6,6,10,3,0,1)\) in order of increasing \(s\), with peaks at \(3\) and \(6\) around the mean \(9/2\). The same sequence gives the \(s=0\) row at \((5,3,2)\).

\paragraph{Exchange of the two charges.}
The same spin projection determines the joint distribution. Write \(n=b-2\geq f\geq1\), so that \(B_{b,2}=3n\) and \(F=3f\). Put \(r_z=(1-z)/(1+z)\) and \(r_w=(1-w)/(1+w)\). For \(0<z<1\), set \(\tan(\vartheta/2)=r_z\sqrt t\) in the two-color integral \eqref{eq:independence-integral}, where \(e^{i\vartheta}\) is the ratio of holonomy eigenvalues. The bosons supply \(b\) powers of \(1+t r_z^2\), the fermions remove \(f\), and the measure \((1-\cos\vartheta)\,d\vartheta\) removes two more. This leaves the exponent \(b-f-2=n-f\). After normalization we obtain
\begin{equation}
 \frac{\mathcal Q(z,w)}{\mathcal Q(1,1)}
 =\left(\frac{1+z}{2}\right)^{3n}\left(\frac{1+w}{2}\right)^F
 \left\langle (1+t r_z^2)^{n-f}(1+t r_z^2 r_w^2)^f\right\rangle ,
 \label{eq:survey-charge-mobius}
\end{equation}
where the brackets denote an average over \(t>0\) with density proportional to \(t^{1/2}(1+t)^{-b}\).

At \(b=f+2\) we have \(n=f\). The two prefactors in \eqref{eq:survey-charge-mobius} then have the same exponent, and the average depends on the fugacities only through \(r_z^2r_w^2\). The correspondence between the two axes thus extends to the entire charge map,
\begin{equation}
 \boxed{\mathcal Q_{f+2,f,2}(z,w)=\mathcal Q_{f+2,f,2}(w,z),
 \qquad c_{s,j}=c_{j,s}.}
 \label{eq:charge-exchange}
\end{equation}
Both marginals are exactly binomial. The mixed factor \((1+t r_z^2r_w^2)^f\) still couples the charges at finite \(f\). For example, the variance of \(s\) at \(j=0\) exceeds the marginal variance. For \(b>f+2\), setting \(w=1\) leaves the factor \((1+t r_z^2)^{n-f}\), which changes the boson marginal.

\subsection{The local Gaussian law}\label{subsec:local-law}

For two colors and the standard Gram degrees, take \(1\le f\le b-2\). Theorem~\ref{thm:classification} guarantees a free basis throughout this range. The width law \eqref{eq:charge-width} combines the pure bosonic variance in section~\ref{subsec:charge-exchange} with \(\lambda_{b,2}=2/(2b-5)\) from \eqref{eq:charge-lambda-two-color}. With \(F=3f\) and \(\sigma_s^2=\kappa_2(\mathcal Q_s)\), we obtain
\begin{equation}
 \sigma_s^2=\frac{3(b-2)(2b-3)}{4(2b-5)}
 -\frac{2}{2b-5}\,\frac{s(F-s)}{F-1} .
 \label{eq:survey-row-variance}
\end{equation}

The empty and filled rows are the widest, the rows nearest half filling are the narrowest, and at fixed \(f\) their variances differ by only \(O_f(1/b)\) against a common variance of order \(b\). At higher rank, \eqref{eq:charge-width} gives the same dependence on \(s\) through \(s(F-s)/(F-1)\). The pure-row variance, and hence the absolute width, depends on the primary degrees.

As \(b\to\infty\), the rescaled boson number approaches a Gaussian uniformly over all fermion rows. The center \(B_{b,2}/2=3(b-2)/2\) grows linearly in \(b\), whereas the width grows as \(\sqrt{3b/4}\). With the exact variance \eqref{eq:survey-row-variance}, the local error satisfies
\begin{equation}
 \max_{0\leq s\leq F}\ \sup_{j\in\mathbb Z}
 \left|\sigma_s\frac{c_{s,j}}{\mathcal Q_s(1)}
 -\frac{1}{\sqrt{2\pi}}\exp\!\left[-\frac{(j-B_{b,2}/2)^2}{2\sigma_s^2}\right]\right|
 =O(b^{-1}),\qquad N=2 .
 \label{eq:survey-local}
\end{equation}
The error bound is uniform in \(f\), even for the empty and filled rows. Appendix~\ref{app:charge-independence} shows that the probability at each site differs from the symmetric binomial law with \(3(b-2)\) trials by \(O(b^{-3/2})\). Rescaling by the row width gives \eqref{eq:survey-local}. For \(f=3\) the maximum error falls from \(1.8030\times10^{-3}\) at \(b=20\) to \(2.0913\times10^{-4}\) at \(b=160\), with no fitted parameters.

At two colors, fix \(j\) within a bounded number of standard deviations of \(B_{b,2}/2\). The normalized rows \(c_{s,j}/\mathcal Q_s(1)\) agree to leading order. Restoring their row totals from \eqref{eq:charge-binomial} gives \(c_{s,j}/\sum_{s'}c_{s',j}=2^{-F}\binom Fs[1+O_f(b^{-1})]\) there. The binomial is exact after summing over \(j\), but only asymptotic in a fixed-$j$ column.

At two colors the same local law also applies along the pure fermion axis. By \eqref{eq:two-color-axes}, the \(s=0\) row of \eqref{eq:survey-local} at \(b=f+2\) gives the normalized \(j=0\) column, with mean \(3f/2\) and width asymptotic to \(\sqrt{3f/4}\) as \(f\to\infty\).

At higher rank we tested the same approximation numerically. For \(f=1\) we give \(b\) times the maximum error in \eqref{eq:survey-local}, with center \(B_{b,N}/2\) and the corresponding row variance. Except at \((b,N)=(8,5)\) we use \eqref{eq:primary-many-species}. The exceptional list is \(1^8\,2^{36}\,3^{40}\,4^{28}\,5^{36}\,6^{14}\,8^6\,12^8\), with \(B_{8,5}=520\). Only this list remains a candidate. At \((b,N)=(14,5)\), proposition~\ref{prop:five-parameters} gives an \hsop{} with \(B_{14,5}=970\).
\[
 \begin{array}{c|cc|cc}
 N & b & b\times\text{error} & b & b\times\text{error}\\ \hline
 3 & 16 & 0.01286 & 64 & 0.01218\\
 4 & 16 & 0.00847 & 32 & 0.00821\\
 5 &  8 & 0.00850 & 14 & 0.00798
 \end{array}
\]
The weak dependence of the scaled error on \(b\) is consistent with a \(1/b\) law. Only at two colors do we prove this rate.\footnote{As a separate check at five colors, the certified systems with larger degree products in appendix~\ref{app:primaries} give scaled errors \(0.00610\) at \(b=8\) and \(0.00569\) at \(b=14\). The size of the error depends on the primary degrees.}

\subsection{Asymptotic independence}
\label{subsec:asymptotic-independence}
At fixed \(N\geq2\), a limiting ratio \(b/f>1\) eventually puts the model on the free side. A ratio below one puts it on the nonfree side when both species numbers diverge. Near unity the offset matters. At \(b-f=2\) the model is free, whereas at \(b-f=1\) it is eventually nonfree. In the two-color stable chamber, \(b/f\to\alpha\) with \(1\leq\alpha<\infty\) gives \(B_{b,2}/F\to\alpha\) and \(\sigma_s^2/f\to3\alpha/4\), uniformly in the filling fraction.

Even at \(b=f+2\), where the two charges obey the exchange symmetry \eqref{eq:charge-exchange}, the row widths vary with \(s\). The common center makes the covariance vanish throughout the stable chamber. To quantify the remaining dependence, we compare the joint distribution with the product of its marginals.

Take \(N=2\) with the standard Gram primaries and write \(n=b-2\geq f\), so \(B_{b,2}=3n\) and \(F=3f\). Let \(P_d(k)=2^{-d}\binom dk\). With \(q_j=\sum_s c_{s,j}\), the two marginal probabilities are \(q_j/\mathcal Q(1,1)\) and \(P_F(s)\). The total variation distance satisfies
\begin{equation}
 \operatorname{TV}
 =\frac{1}{2\mathcal Q(1,1)}\sum_{s,j}\left|c_{s,j}-P_F(s)q_j\right|
 \sim \frac{2}{3\pi e\,n^2}
 \qquad (f\to\infty,\ n\geq f).
 \label{eq:survey-charge-tv}
\end{equation}
For \(b/f\to\alpha\) with \(1\leq\alpha<\infty\), this gives \(f^2\operatorname{TV}\to 2/(3\pi e\,\alpha^2)\). At \(f=160\) the exact coefficients give \(f^2\operatorname{TV}\simeq 0.07843,0.07758,0.07647\) for \(b-f=2,3,4\), respectively. All three sequences approach \(2/(3\pi e)=0.0780664\ldots\).

To isolate the dependence, subtract the product of the actual marginals from the joint distribution. In \eqref{eq:survey-charge-mobius} this cancels all terms of order \(r_w^0\) inside the average, both at \(n=f\) and at \(n>f\). The leading term that remains is \(f\langle t\rangle r_z^2r_w^2\). On the binomial scales \(x=(2j-3n)/\sqrt{3n}\) and \(y=(2s-F)/\sqrt F\), we obtain
\begin{equation}
 \frac{c_{s,j}-P_F(s)q_j}{\mathcal Q(1,1)}
 =P_{3n}(j)P_F(s)\frac{(x^2-1)(y^2-1)}{6n^2}+R_{s,j},
 \qquad \sum_{s,j}|R_{s,j}|=o(n^{-2}).
 \label{eq:survey-charge-mixed}
\end{equation}
The leading correction couples the squared fluctuations of the charges. It is positive when both charges lie within one binomial standard deviation of their means or both lie outside. The error bound includes the tails of the distribution.

Under the product of the two binomial laws, \(x\) and \(y\) tend to independent standard normals. Their bounded fourth moments allow us to take the mean absolute value in \eqref{eq:survey-charge-mixed}. For a standard normal \(Z\),
\[
 \left\langle |Z^2-1|\right\rangle
 =4\int_1^\infty (x^2-1)\frac{e^{-x^2/2}}{\sqrt{2\pi}}\,dx
 =\frac{4}{\sqrt{2\pi e}} .
\]
The factor \(1/2\) in total variation then gives \(n^2\operatorname{TV}\to (4/\sqrt{2\pi e})^2/12\), as in \eqref{eq:survey-charge-tv}.

At higher rank the width law constrains the second moment of each row. A fourth-order expansion of \(\log[\widehat H_s(e^{-x})/H_{N,b}(e^{-x})]\) could distinguish further color invariants. Extending the independence estimate would also require controlling contributions that leave the second moments unchanged, including those from holonomies away from the identity.

\section{The boundary of the charge distribution}
\label{sec:charge-boundary}

At fixed fermion number \(s\), we can raise the boson number of any singlet without limit by multiplying it by powers of \(\Tr X_1\). How far does the spectrum extend once we remove the towers generated by the bosonic primaries? In a free row, the \emph{roof} \(R(s)\) is the largest boson number carried by a secondary. In a nonfree row, it is the last degree at which the alternating count of generators and relations is nonzero. The roof can move even when the center stays fixed. In the \((2,1,3)\) model, the rows at \(s=0\) and \(s=2\) are both centered at \(j=3\), yet the first ends at \(j=6\) and the second at \(j=10\) with coefficient \(-2\) (see \eqref{eq:three-color-two-fermion-row}).

In the stable chamber the pure bosonic roof \(B_{b,N}\) bounds every row (section~\ref{subsec:free-support}). Section~\ref{subsec:intrinsic-boundary} shows that the relative height \(R(s)-B_{b,N}\) is independent of the choice of primaries. Section~\ref{subsubsec:roof-critical} uses the reflection recursion of section~\ref{subsec:reflection-recursion} to explain the staircase on the critical line \(b=f+1\): each color splitting requires a minimum number of fermions. The two orderings of \(1+2\) account for the four extra bosons in the example above. Section~\ref{subsec:survey-roofs} derives the one-matrix roof by filling fermion modes in order of decreasing principal height and determines when adding bosonic matrices simply shifts this curve. Section~\ref{subsubsec:roof-low-ranks} gives the full boundary at two colors and, for sufficiently many fermion flavors, at three colors. At four colors an intermediate band of rows separates the region protected by reflection from the region where the shift is exact.

\subsection{The intrinsic excess above the bosonic roof}
\label{subsec:intrinsic-boundary}

The boson number \(j\) of an operator is intrinsic. Whether its class survives after quotienting by primary multiples depends on \(S\). For example, replacing \(p_1\) by \(p_1^2\) in section~\ref{sec:algebra} multiplies every row by \(1+z\). More generally, changing from \(S\) to \(S'\) multiplies all rows by the same factor \(D'_B(z)/D_B(z)\). If the primary degree lists agree, the coefficients agree even when the representatives differ.

For a nonzero row its \emph{roof} is \(R(s)=\max\{j:c_{s,j}\ne0\}\), irrespective of the sign at that degree or of holes below it. In particular, \(R(0)=B_{b,N}\). Use \(B'_{b,N}\) for the corresponding degree with a second choice of primaries. Taking degrees of the polynomial identity \(D_B \mathcal{Q}'_s=D'_B \mathcal{Q}_s\) gives, for every nonzero row,
\begin{equation}
 R'(s)-R(s)=\deg D'_B-\deg D_B,\qquad
 R'(s)-B'_{b,N}=R(s)-B_{b,N} .
 \label{eq:charge-relative-roof}
\end{equation}
The relative height \(R(s)-B_{b,N}\) is therefore intrinsic. Section~\ref{sec:charge-identities} used the expansion of \(\Delta_s\) at \(z=1\) to study the center of the row. For \(b,N\geq2\), the negative powers at \(z=0\) determine the excess. If \(R(s)>B_{b,N}\), then \eqref{eq:reflection-defect} gives a pole of order \(R(s)-B_{b,N}\).

The pure bosonic roof \(B_{b,N}\) does not mark the onset of negative coefficients in a mixed row. For example, in the \((2,1,4)\) model with the primary degrees listed in appendix~\ref{app:primaries}, the \(s=7\) row has negative coefficients at \(j=19,\ldots,23\) and \(j=30,\ldots,36\), on opposite sides of \(B_{2,4}=24\). We therefore show the full range of \(j\) in the coefficient maps.

\subsection{The critical staircase}
\label{subsubsec:roof-critical}

To bound \(R(s)\) on the critical line \(b=f+1\), we apply the reflection recursion \eqref{eq:critical-recursion} of theorem~\ref{thm:critical-reflection}. The bound rises in steps because a new splitting can contribute only when enough fermions are available to fill all the positive slots between its blocks.

For a color splitting \(n_1+\cdots+n_\ell=N\), the diagonal generator \(x\) of \eqref{eq:critical-splittings} has \(r_x=\sum_{a<c}n_an_c\) positive roots of nonzero charge. Taking successive sums of the ordered blocks gives a flag of nested color subspaces. If \(P_x\) is the subgroup of \(G\) preserving this flag, then \(G/P_x\) parametrizes all such flags and \(r_x=\dim(G/P_x)\).

To reach the boundary of the weight window \eqref{eq:classification-window}, the fermions must supply \((b-1)A_x=fA_x\). This exhausts all \(fr_x\) positive slots. In the reflected series the same count appears in
\[
 W(0)^{r_x}=(-1)^{fr_x} w^{fr_x} z^{-br_x}.
\]
Its fermion power fixes the first row that can receive the contribution. Its pole at \(z=0\) bounds the number of extra bosons. The remaining factors determine whether the coefficient at that degree vanishes.

\begin{theorem}[Roof on the critical line]\label{thm:critical-roof}
Let \(b=f+1\geq2\), \(N\geq2\) and \(t=\min(s,F-s)\geq f(N-1)\). Then
\begin{equation}
 \boxed{R(s)\leq B_{b,N}+b r_*,
 \qquad r_*=\max\{r_x:fr_x\leq t\}.}
 \label{eq:survey-critical-prediction}
\end{equation}
For \(2\leq N\leq5\) equality holds for every \(f\). At any \(N\), the coefficient deciding equality is
\begin{equation}
 c_{s,B_{b,N}+br_*}
 =(-1)^{fr_*}[w^{t-fr_*}]
 \sum_{\substack{n_1+\cdots+n_\ell=N\\r_x=r_*}}
 (-1)^{\ell-1}(1+w)^{f(\ell-1)}
 \prod_{a=1}^{\ell}\widehat H^{(n_a)}(0,w).
 \label{eq:critical-roof-coefficient}
\end{equation}
The sum includes all ordered splittings with this value of \(r_x\).
\end{theorem}

\begin{proof}
Particle--hole symmetry \eqref{eq:charge-ph} lets us work with row \(t\). By \eqref{eq:reflection-defect}, the coefficient of \(z^{-j}\) in \(\Delta_t\) is \(c_{t,B_{b,N}+j}\) for \(j>0\). Multiply \eqref{eq:critical-splittings} by \(D_B(z)\) and take the coefficient of \(w^t\). Only \(fr_x\leq t\) can contribute. The block series are regular at \(z=0\), so no power below \(z^{-br_*}\) occurs. At this power only the maximizing splittings contribute, with \(D_B(0)=1\) and each block reduced to its pure fermion singlets. This proves the bound and \eqref{eq:critical-roof-coefficient}.

\paragraph{Which charges can the remaining fermions carry?}
\label{subsec:survey-reference}

At \(z=0\) the denominator \(D_B\) equals one. Thus \(c_{s,0}\) counts pure fermion singlets even in a signed row. To evaluate \eqref{eq:critical-roof-coefficient}, we need to know which fermion numbers occur in each block.

In a block of size \(n\ge2\) with one traceless flavor, the singlets form an exterior algebra with one generator in each degree \(3,5,\ldots,2n-1\). Each generator can occur at most once, giving the polynomial \(\prod_{k=2}^{n}(1+w^{2k-1})\)~\cite{koszul1950homologie,reeder1997exterior}. For \(f\geq2\) every charge from \(0\) to \(F_n=f(n^2-1)\) occurs except \(1\) and \(F_n-1\). Appendix~\ref{app:roof-degrees} constructs the singlets from invariant pairs and a three-form.

\paragraph{Saturation at low rank.}

For \(N=2,3,4,5\) the respective sets of nonzero \(r_x\) are
\[
 \{1\},\qquad \{2,3\},\qquad \{3,4,5,6\},\qquad \{4,6,7,8,9,10\}.
\]
Each entry comes from a single unordered partition, so all its orderings have the same sign. When \(f=1\), the gaps in these lists leave at most one fermion to place before the last step. A relative trace supplies it. On the last step all blocks are singletons and the \(N-1\) relative traces suffice since \(t-\binom N2\leq\lfloor(N-1)/2\rfloor\).

For \(f\geq2\), the pure fermion charges in a block of size \(n\geq2\) run from zero to \(f(n^2-1)\) with gaps of at most two. The product retains this bound on gaps, as one can fill the blocks successively. The \(f(\ell-1)\) relative traces fill the gaps and extend the support through \(f\sum_a(n_a^2-1)+f(\ell-1)=F-2fr_*\). This includes \(t-fr_*\), proving equality.
\end{proof}

\paragraph{The four-color plateau.}
At \((b,f,N)=(3,2,4)\) the split into two pairs of colors produces a plateau that cannot arise by splitting off one color at a time (figure~\ref{fig:survey-critical}). Here \(F=30\), \(B_{3,4}=60\) for the degrees of appendix~\ref{app:primaries}, and \(W(0)=w^2z^{-3}\). The four corrections in \eqref{eq:critical-splittings} are
\begin{align*}
 \widehat H^{(4)}_\star-\widehat H^{(4)}
 &=-2(1+w)^2 w^6 z^{-9}\widehat H^{(1)}\widehat H^{(3)}
   -(1+w)^2 w^8 z^{-12}(\widehat H^{(2)})^2\\
 &\quad+3(1+w)^4 w^{10} z^{-15}(\widehat H^{(1)})^2\widehat H^{(2)}
   -(1+w)^6 w^{12} z^{-18}(\widehat H^{(1)})^4 .
\end{align*}
In rows \(s=8,9\), only the \(2+2\) term can reach \(j=72\). The \(1+3\) term stops at 69, and the three-block term first enters at \(s=10\). Since a single traceless fermion cannot form a singlet,
\[
 c_{s,72}=-[w^{s-8}](1+w)^2\bigl(\widehat H^{(2)}(0,w)\bigr)^2,
 \qquad c_{8,72}=-1,\quad c_{9,72}=-2 .
\]
These two nonzero coefficients explain the plateau missed by successively splitting off one color. The same extraction gives all four steps up to half filling. The last column lists coefficients in order of increasing \(t\).
\begin{center}
\begin{tabular}{@{}lcccl@{}}
\toprule
Splitting & \(r_x\) & \(t\) & \(R(s)\) & \(c_{s,R(s)}\)\\
\midrule
\(1+3\) & 3 & \(6,7\) & 69 & \(-2,-4\)\\
\(2+2\) & 4 & \(8,9\) & 72 & \(-1,-2\)\\
\(1+1+2\) & 5 & \(10,11\) & 75 & \(3,12\)\\
\(1+1+1+1\) & 6 & \(12,13,14,15\) & 78 & \(-1,-6,-15,-20\)\\
\bottomrule
\end{tabular}
\end{center}
We tested both the degree \eqref{eq:survey-critical-prediction} and the coefficient \eqref{eq:critical-roof-coefficient} against 27 complete arrays at \(b=f+1\). The fermion species counts were \(f=1,\ldots,15\) for \(N=2\), \(1,\ldots,7\) and \(9\) for \(N=3\), \(1,2,3\) for \(N=4\), and \(1\) for \(N=5\). Both predictions agree in all 365 rows with \(t\ge f(N-1)\).

\begin{figure}[tb]
\centering
\input{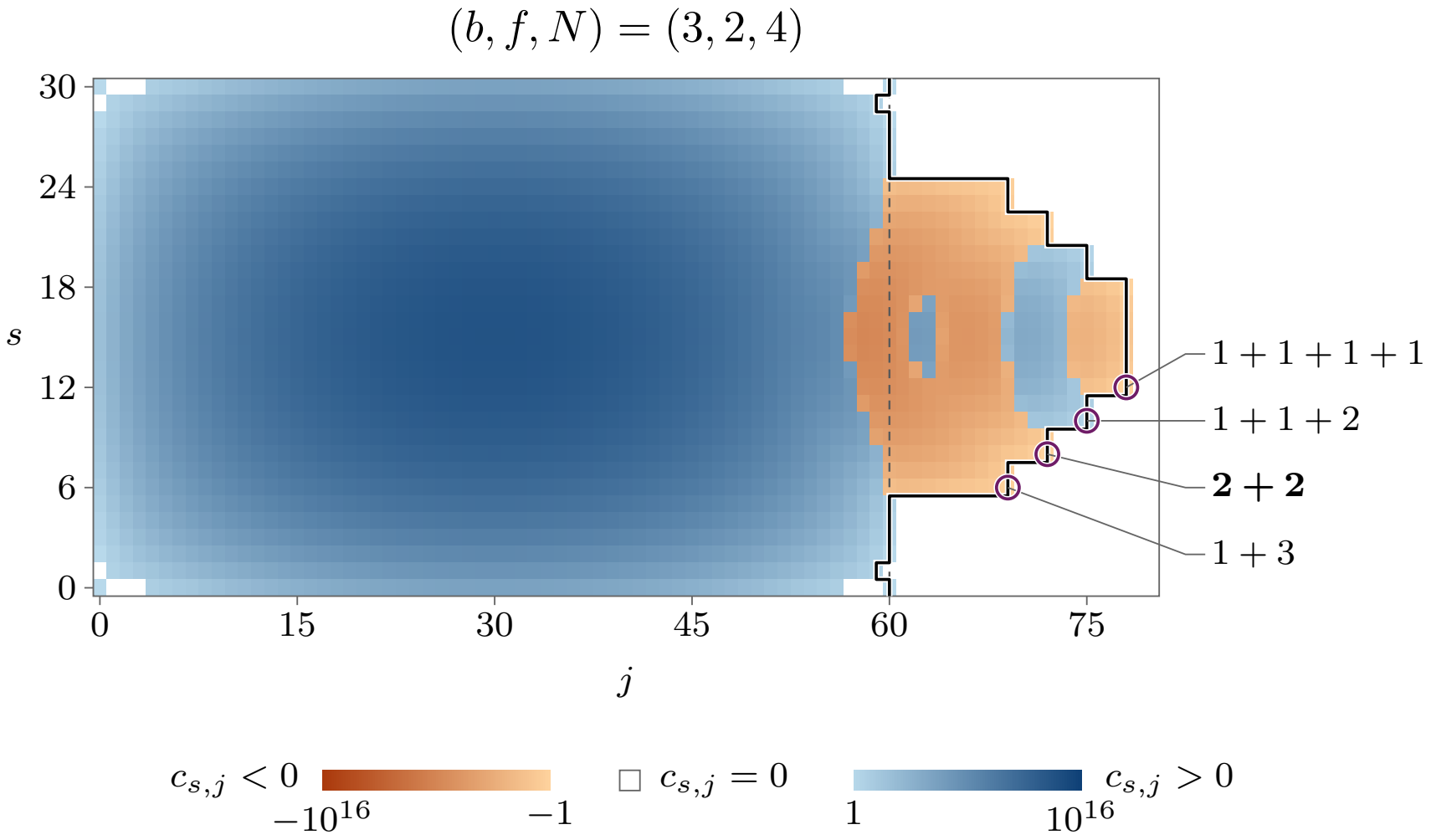}
\caption[The four-color critical staircase]{The critical staircase for \((b,f,N)=(3,2,4)\) with the status-P degrees of appendix~\ref{app:primaries}. The black line follows the last nonzero coefficient of each row of \(c_{s,j}\). The dashed line marks \(B_{3,4}=60\). Each circle marks the first particle row of a splitting in \eqref{eq:critical-roof-coefficient}. The \(2+2\) split gives the step starting at \((j,s)=(72,8)\). Particle--hole symmetry supplies the upper half.}
\label{fig:survey-critical}
\end{figure}

\paragraph{Two ways to lose a step at higher rank.}
At \((b,f,N)=(2,1,6)\) and \(s=7\), only \(1+5\) and its reverse contribute beyond \(B_{2,6}\). They have \(r_x=5\), and the next splitting has \(r_x=8\). The coefficient at the bound is
\[
 c_{7,B_{2,6}+10}=2[w^2](1+w)\widehat H^{(5)}(0,w)=0 .
\]
One relative trace cannot supply both remaining fermions, and a single flavor has no pure singlet of degree one or two. Adding one boson allows \(\Tr(X_i\Psi)\) and \(\Tr(X_i\Psi^2)\), each for \(i=1,2\). These exhaust the trace contractions since \(\Tr\Psi=\Tr\Psi^2=0\). The first operator pairs with a relative trace to supply the second fermion. The two block orderings thus give \(c_{7,B_{2,6}+9}=8\). Thus \(R(7)-B_{2,6}=9\), one below the bound for any choice of primary degrees by \eqref{eq:charge-relative-roof}.

At \(N=9\) and \(s=30f\), every maximizing splitting has \(r_x=30\), leaving no fermions to place. Now distinct partitions cancel. The condition \(\sum_a n_a^2=21\) gives \(3+2+2+2\), \(3+3+1+1+1\) and \(4+1+1+1+1+1\). Their signed ordering counts sum to \(-4+10-6=0\). Each pure bosonic block starts with \(1+bz\), so the next coefficient is \(b(-4\cdot4+10\cdot5-6\cdot6)=-2b\). The linear term of \(D_B\) multiplies the vanishing sum, and smaller splittings enter at least \(b\) powers later. Thus \(R(30f)=B_{b,9}+30b-1\) for every \(f\geq1\).

\FloatBarrier

\subsection{The one-matrix boundary and its translation}
\label{subsec:survey-roofs}

\paragraph{One bosonic species.}

A second regime emerges when there are enough fermion species to populate all the required color modes. The reference curve comes from a single bosonic matrix. Factoring out its trace primaries of degrees \(1,\ldots,N\) leaves the harmonic polynomials of the adjoint by Kostant's separation of variables \eqref{eq:classification-kostant}~\cite{kostant1963lie}. The highest bosonic degree that can neutralize a fermion multiplet equals the \emph{principal height} of its highest weight.

To compute the height of a color weight, evaluate it on the traceless diagonal generator with entries \((N+1-2i)/2\), \(1\leq i\leq N\). The fermion mode in position \((i,k)\) has height \(k-i\).\footnote{Under a diagonal color rotation \(U=\operatorname{diag}(e^{\mathrm{i}\vartheta_1},\ldots,e^{\mathrm{i}\vartheta_N})\), conjugation multiplies the fermion component \((\Psi_a)_{ik}\) by \(e^{\mathrm{i}(\vartheta_i-\vartheta_k)}\). Setting \(\vartheta_i=t(N+1-2i)/2\) gives the phase \(e^{\mathrm{i}t(k-i)}\). Its charge \(k-i\) is the height; it labels a color weight, not the boson number \(j\).} For each \(q=1,\ldots,N-1\), there are \(N-q\) matrix entries on the \(q\)-th diagonal above the main diagonal and just as many below. Thus the list of single-particle heights contains \(f(N-q)\) copies each of \(+q\) and \(-q\), and \(f(N-1)\) zeros from the independent traceless diagonal modes. Sort this list as \(h_1\geq\cdots\geq h_F\). Heights add, and Pauli exclusion allows each mode to be occupied only once, so the largest height at fermion number \(s\) is \(\sum_{a=1}^{s}h_a\). This counts color height only; we now determine how many bosons can supply the matching color representation.

Fix one irreducible color representation in the \(s\)-fermion sector. To form a singlet, the bosonic harmonics must supply its dual. Denote the highest weight of this dual by \(\gamma\). Each adjoint mode has weight zero or a root, so \(\gamma\) lies in the root lattice, the set of integer combinations of roots. The generalized-exponent polynomial \(E_\gamma(z)\) counts copies of the dual in the bosonic harmonics by bosonic degree~\cite{hesselink1980nullcone,kato1982spherical}. We first show that \(\deg_z E_\gamma\) equals the principal height of \(\gamma\). To compute \(\deg_z E_\gamma\), we use the weight formula
\begin{equation}
 E_\gamma(z)=\sum_{u\in{\cal W}}(-1)^{\ell(u)}
 {\cal P}_z\bigl(u(\gamma+\rho)-\rho\bigr).
 \label{eq:survey-exponents}
\end{equation}
Here the Weyl group \({\cal W}=S_N\) permutes color eigenvalues; \(\ell(u)\) is the number of inversions of the permutation, so \((-1)^{\ell(u)}\) is its sign. The shift \(\rho\) is half the sum of positive roots. The coefficient of \(z^k\) in \({\cal P}_z(\nu)\) counts ways to write \(\nu\) as a sum of \(k\) positive roots, allowing repetitions and disregarding order. For \(u=1\) the largest number of roots in a partition of \(\gamma\) equals its height. The unique partition attaining it uses only simple roots, the roots of height one associated with adjacent color indices. The components of \(\gamma+\rho\) are strictly decreasing, as are the entries of the generator defining height. Any nonidentity permutation therefore lowers the height, so no other term can cancel the highest power. The highest weights of a representation and its dual have the same height, since duality reverses and negates the diagonal entries. Thus, for each fermion representation, the height of its highest weight is the largest degree of a bosonic harmonic with which it can form a singlet.

It remains to maximize this degree over the fermion representations present at fixed \(s\). Filling the \(s\) highest slots gives a state of height \(\sum_{a=1}^{s}h_a\), the largest in the sector. Its weight must be a highest weight: any other weight in an irreducible representation lies below its highest weight by a sum of positive roots and hence has strictly smaller height. The dual representation therefore occurs in the bosonic harmonics at degree \(\sum_{a=1}^{s}h_a\). This gives a singlet at that degree, and no representation in the sector can give one at a higher degree after the primaries are removed. The highest bosonic degree at fixed \(s\) is therefore
\begin{equation}
 R(s)=\sum_{a=1}^s h_a,\qquad 0\leq s\leq F .
 \label{eq:survey-principal-roof}
\end{equation}

\begin{list}{}{\setlength{\leftmargin}{1.5em}\setlength{\rightmargin}{0pt}\setlength{\topsep}{0.4\baselineskip}}
\item[]\textbf{Example.}\enspace For a direct check in trace notation, take \(s=1\). The highest slot has height \(N-1\). In a product of traces with one fermion, only one trace contains \(\Psi_a\); all other traces are pure bosonic primaries or polynomials in them. The possible secondary representatives for each flavor \(a\) are therefore
\[
 \Tr(\Psi_a X),\quad \Tr(\Psi_a X^2),\quad\ldots,\quad \Tr(\Psi_a X^{N-1}).
\]
The term with no \(X\) vanishes because \(\Psi_a\) is traceless. Cayley--Hamilton reduces \(X^N\) and all higher powers to lower powers with coefficients in the trace primaries. The displayed operators can be shown to be linearly independent over those primaries, so \(R(1)=N-1\).
\end{list}

The ascending roof in \eqref{eq:survey-principal-roof} has successive slopes \(N-1,N-2,\ldots,1\). The maximum \(R_{\max}:=\max_{0\leq s\leq F}R(s)\) is first attained at \(s=f\binom N2\), where \(R_{\max}=f\sum_{k=1}^{N-1}k(N-k)=f\binom{N+1}{3}\). The zero slots produce the plateau, and holes give the descending half. In particular the piecewise-linear interpolation in \((s/f,R/f)\) is exactly independent of \(f\). At \(j=R_{\max}\) every positive slot is occupied, no negative slot is occupied, and any subset of the Cartan slots may be filled. Restoring the individual fermion fugacities \(\wv=(w_1,\ldots,w_f)\) gives the flavor multiplicities at this charge,
\begin{equation}
 [z^{R_{\max}}]\mathcal Q_{1,f,N}(z;\wv)
 =\prod_{a=1}^f w_a^{\binom N2}(1+w_a)^{N-1}
 \ \xrightarrow{\,w_a=w\,}\ w^{f\binom N2}(1+w)^{f(N-1)} .
 \label{eq:survey-top-column}
\end{equation}
\begin{list}{}{\setlength{\leftmargin}{1.5em}\setlength{\rightmargin}{0pt}\setlength{\topsep}{0.4\baselineskip}}
	\item[]\textbf{Example.}\enspace Take \((b,f,N)=(1,1,3)\). Reading off the eight traceless matrix modes and then taking successive partial sums gives
	\[
	\begin{aligned}
		(h_1,\ldots,h_8)&=(2,1,1,0,0,-1,-1,-2),\\
		(R(0),\ldots,R(8))&=(0,2,3,4,4,4,3,2,0).
	\end{aligned}
	\]
	The three positive-height modes give \(j=4\) at \(s=3\). Occupying either or both of the two diagonal modes adds fermions but no height, so the roof stays at \(4\) through \(s=5\). The height is the same in these three sectors, but the multiplicities at that height are \(1,2,1\): the top column is \(w^3(1+w)^2\), as in \eqref{eq:survey-top-column}. For \(f\) flavors, each height in the first line occurs \(f\) times as often. On the particle half, the first \(f\) slots contribute two units each, the next \(2f\) contribute one each, and the zero modes give the plateau. Including the hole partners, this yields \(R(s)=\min(2t,t+f,4f)\) with \(t=\min(s,8f-s)\).
\end{list}

The roof specifies the last occupied degree in each row; it does not determine whether the intermediate degrees are occupied. For example, at \(N=4\) the representation of highest weight \(2\omega_2\), where \(\omega_2\) is the highest weight of the antisymmetric two-index color tensor, has \(E_{2\omega_2}(z)=z^2+z^4\) by \eqref{eq:survey-exponents}. Whether every \(1\leq j\leq R(s)\) is occupied in the one-boson model thus depends on different color representations filling one another's gaps; at general rank this is unknown.

\paragraph{Several bosonic species.}
\label{subsubsec:roof-translation}
Write \(R_{b,f,N}(s)\) for the last occupied degree. In the one-matrix model \(B_{1,N}=0\) for the trace primaries. With more bosons, the excess \(R_{b,f,N}(s)-B_{b,N}\) is independent of the primary degrees by \eqref{eq:charge-relative-roof}. We compare the two curves at the same \(s,f,N\).

\begin{samepage}
\begin{theorem}[Translation of the roof]\label{thm:roof-translation}
Let \(b,N\geq2\) and set \(q=(b-1)\lfloor N^2/4\rfloor\). If \(f\geq q\), then throughout \(q\leq s\leq F-q\),
\begin{equation}
 R_{b,f,N}(s)-B_{b,N}
 =R_{1,f,N}(s)+b\binom N2-(b-1)\binom{N+1}{3}.
 \label{eq:roof-translation}
\end{equation}
At \(t=q-1\) the left-hand side is strictly smaller than the right-hand side. Thus \(q\) is the exact starting row of the uninterrupted translated interval, although individual rows outside it may happen to obey the same equality.
\end{theorem}
\end{samepage}

On the critical line \(b=f+1\), the threshold becomes \(q=f\lfloor N^2/4\rfloor\). For \(N\ge3\) this exceeds \(f\), so theorem~\ref{thm:roof-translation} does not cover the critical staircase of section~\ref{subsubsec:roof-critical}. At two colors \(q=f\) and \(R_{1,f,2}(s)=f\) for \(t\ge f\). Theorems~\ref{thm:critical-roof} and~\ref{thm:roof-translation} then both give \(R(s)=B_{b,2}+b\).

\begin{figure}[!tbp]
\centering
\input{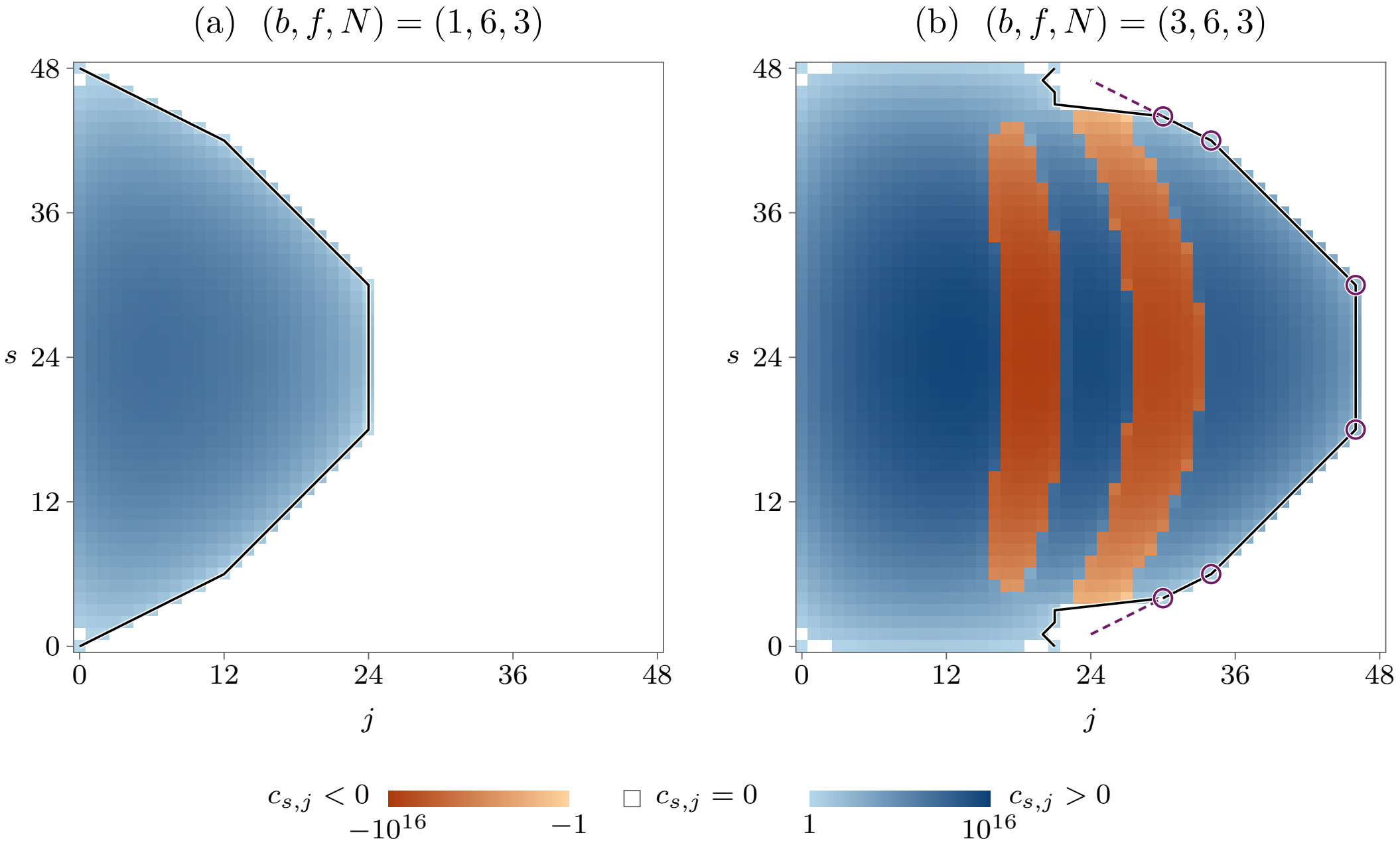}
\caption[Translation of the three-color roof]{At \(N=3\) and \(f=6\), adding two bosonic matrices shifts the roof by 22 units throughout \(4\le s\le44\). Both panels show \(c_{s,j}\) on the same axes and logarithmic color scale, with zero in white. Black lines join the last nonzero cells in successive rows. In (b) open circles mark the endpoints and corners of \(R_{1,6,3}(s)+22\) in the translated range. Dashed lines extrapolate this curve beyond that range.}
\label{fig:roof-three-translation}
\end{figure}

Equation~\eqref{eq:roof-translation} translates the whole curve: it preserves the changes of slope as successive color weights fill up, as well as the horizontal plateau. It does not translate the coefficients inside the curve. In particular, if \(b,N\) are fixed and \(s/f\) tends to any value strictly between \(0\) and \(N^2-1\), both the particle and hole numbers eventually exceed \(q\). The difference of the two roofs is then exactly constant, not merely sublinear in \(f\).

The one-matrix ordering \(N-1,N-2,\ldots,0\) maximizes the degree when \(\min(t,f)\ge q\). Merging adjacent heights would reduce the charge carried by each highest-root fermion more than it saves on bosonic dressings. For the maximizing ordering, the colors form a single chain. Across a cut after color \(i\), the fermions must supply \((b-1)i(N-i)\) units after the Weyl shift. The widest cut fixes \(q\).

Summing over the \(b\) species on each chain edge gives a positive multiplicity, so the leading contributions have a common sign. At \(t=q-1\) the sum on the widest cut vanishes. Appendix~\ref{app:roof-translation-proof} derives the degree bound and checks the coefficient at both sides of this threshold.

For \(N=5\) and \(b=3\) the widest cut separates two colors from three, so \(q=12\) and \(R_{3,f,5}-B_{3,5}=R_{1,f,5}-10\) in the translated interval. At \(f=64\), \(R_{3,f,5}-B_{3,5}-R_{1,f,5}\) jumps from \(-17\) at \(s=11\) to \(-10\) at \(s=12\) and stays there through the hole partner of that row. These differences do not depend on the choice of primaries.

Figure~\ref{fig:roof-three-translation} separates the onset of translation from the first change of slope. For \(f=6\), \(N=3\) and \(b=3\), the predicted shift is \(B_{3,3}+1=22\). At \(s=3\) the two rows end at 6 and 21. At \(s=4\) they end at 8 and 30. From there through \(s=44\) the shift stays fixed, even as the slope changes at \(s=6\) and the plateau begins at \(s=18\).

\subsection{Complete boundaries at low rank and the intermediate region}
\label{subsubsec:roof-low-ranks}
\paragraph{Two colors.}
For \(N=2\) and \(b\geq2\), use the \(b\) linear and \(3b-3\) quadratic Gram degrees of section~\ref{subsubsec:charge-rank-one}. The pure reference is \(B_{b,2}=3b-6\). Set \(t=\min(s,3f-s)\) and \(\ell_f(s)=\min(t,f)\). The exact boundary is
\begin{equation}
 R(s)=\begin{cases}
 B_{b,2},&t=0,\\
 B_{b,2}-1,&t=1,\ b\geq3,\\
 B_{b,2},&t\geq2,\ \ell_f(s)\leq b-2,\\
 B_{b,2}+\ell_f(s)+1,&\ell_f(s)\geq b-1 .
 \end{cases}
 \label{eq:survey-two-color-roof}
\end{equation}
The largest available spin is \(\ell_f(s)=\min(t,f)\). By particle--hole symmetry it suffices to fill \(t\) slots. Occupy the \(+1\) modes first and put any remaining particles in zero-weight modes. The resulting weight is maximal, so it also gives the highest spin. The smallest spin is zero at \(t=0\) and for \(t\ge2\) by the pure fermion support in section~\ref{subsec:survey-reference}. At \(t=1\) only the spin-one adjoint occurs.

The degree of a bosonic channel first decreases with spin and then jumps above \(B_{b,2}\). Appendix~\ref{app:two-spin-degree} gives

\begin{equation}
 \deg K_{b,2;\ell}=
 \begin{cases}B_{b,2}-\ell,&\ell\leq b-2,\\ B_{b,2}+\ell+1,&\ell\geq b-1.\end{cases}
 \label{eq:survey-spin-degree}
\end{equation}
Below the jump, the smallest available spin fixes the degree. Above it, the largest available spin wins outright. Its leading coefficient cannot cancel because the spin multiplicity is positive. This proves \eqref{eq:survey-two-color-roof}. Since \(R_{1,f,2}(s)=\ell_f(s)\), the high branch agrees with \eqref{eq:roof-translation} at \(q=b-1\) with relative shift \(+1\). At \(b=2\) this branch starts at spin one even though the module is free. Extending beyond the pure bosonic range therefore does not imply a relation. For even \(b\) a nonfree high branch can also have a positive leading coefficient.

\paragraph{Three colors.}
At three colors the protected rows at the edge and the translated rows in the interior meet without leaving a gap. More explicitly, for \(b\geq2,\ f\geq2(b-1)\), and \(t=\min(s,8f-s)\), one has
\begin{equation}
 R_{b,f,3}(s)-B_{b,3}=
 \begin{cases}
 -1,&t=1,\\
 0,&0\leq t<2(b-1),\quad t\ne1,\\
 4-b+\min(2t,t+f,4f),&t\geq2(b-1).
 \end{cases}
 \label{eq:roof-three-complete}
\end{equation}

Indeed, for \(t<2(b-1)\) the row reflects about \(B_{b,3}/2\) by \eqref{eq:charge-edge}. Its last degree is therefore \(B_{b,3}\) minus its first degree. Since \(f\geq2\), the pure-fermion singlets of section~\ref{subsec:survey-reference} supply a constant term except at \(t=1\). A single traceless fermion has no singlet by itself, but \(\Tr(X_a\Psi_c)\) is a singlet of degree one. It survives primary subtraction because the degree-zero row coefficient is zero. Particle--hole symmetry gives the same first degree for a single hole. These observations give the first two lines. 

For the remaining rows \(q=2(b-1)\), the shift in \eqref{eq:roof-translation} is \(3b-4(b-1)=4-b\), and \eqref{eq:survey-principal-roof} gives the one-boson curve displayed in the third line. For instance \(b=2\) gives \(B_{2,3}=6\) in the presentation of appendix~\ref{app:primaries}, hence the absolute roof is \(8+\min(2t,t+f,4f)\) for all \(f\geq2,\ t\geq2\).

The condition \(f\ge2(b-1)\) in the three-color formula matters. Take \((b,f,N)=(6,6,3)\). A two-block split offers two unit heights per flavor and first reaches its boundary at \(t=10\). The principal ordering offers heights \((2,1,1)\). Its six height-two slots supply 12 of the required 20 units, so it first reaches the boundary at \(t=14\). Between these charges, the interpolation \(B_{6,3}+t+2\) would predict \(j=81\) at \(t=13\), since \(B_{6,3}=66\) by proposition~\ref{prop:three-parameters}. The two profiles in \eqref{eq:roof-tree-bound} give upper bounds 80 and 83. Direct extraction gives \(c_{13,80}=-432\) and zero at \(j=81,82,83\). The row ends one degree below the interpolation. A weight at the boundary need not survive the singlet projection.

\paragraph{The gap at four colors.}

For \(N\ge4\), the two thresholds can differ even when \(f\ge q\). Reflection protects \(t<(b-1)(N-1)\) by theorem~\ref{thm:row-freeness}. Theorem~\ref{thm:roof-translation} guarantees translation from \(t=q\) onward. At four colors the two thresholds are \(3(b-1)\) and \(4(b-1)\). Neither result fixes the intervening rows.

\begin{figure}[!htbp]
\centering
\input{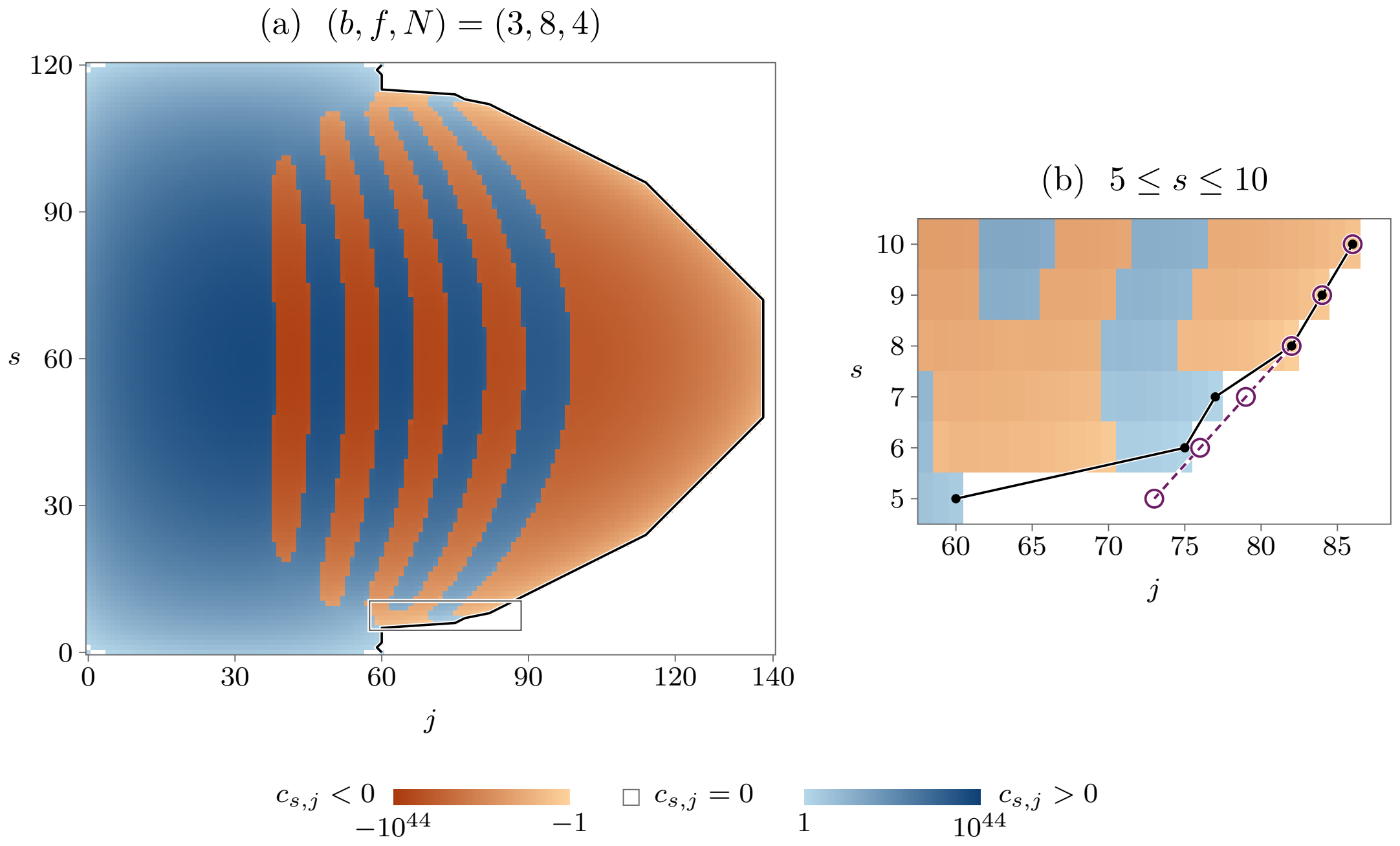}
\caption[Onset of translation at four colors]{At \((b,f,N)=(3,8,4)\) the measured roof first follows the translated curve without interruption at \(s=8\). Panel (b) enlarges the box in (a) on the same logarithmic color scale. Filled dots mark the last occupied charge in each row. Open circles give \(R_{1,8,4}(s)+58\), with a dashed line below the threshold. Both panels use the degrees marked P in appendix~\ref{app:primaries}.}
\label{fig:roof-four-transition}
\end{figure}

In figure~\ref{fig:roof-four-transition}, \(B_{3,4}=60\) and the relative shift is \(3\binom42-2\binom53=-2\). The last protected row at \(s=5\) ends at 60. The next two end at 75 and 77, below the extrapolated values 76 and 79. At \(s=8\) the last charge reaches \(R_{1,8,4}(8)+58=82\). The same shift holds through \(s=112\). Thus the end of the protected band and the onset of translation are distinct.

\FloatBarrier

\section{Resolution length and sign reversals}
\label{sec:sign-reversals}

The roof \(R(s)\) traces the outer edge of the charge map in figure~\ref{fig:roof-four-transition}. What determines the number of blue and orange bands along a horizontal cut? All operators on that cut have the same fermion parity. The alternating signs in \eqref{eq:alternating-betti} come from counting generators, subtracting first relations, adding back relations among relations, and so on. Can the pattern of signs tell us how far this sequence continues?

Section~\ref{subsec:strip-observable} counts sign reversals at half filling and shows how the count depends on the primary degrees. In section~\ref{subsec:strip-amplitude} we derive a sharp bound on the resolution length from the excess dimension of the zero fiber, \(\delta_{b,N}=(b-1)\binom N2-(N-1)\) for \(b,N\geq2\). For \(f\geq b-1\), the fermions can neutralize the color of a bosonic dressing at the highest level, so the half-filled sector attains this bound for any choice of primaries.

Section~\ref{subsec:survey-limits} explains what survives the alternating sum as \(f\) grows at fixed \(b,N\). At half filling, generators and relations at every level share the same leading distribution in \(x=j/\sqrt f\). Away from zeros of the limiting signed profile, the alternating sum retains a fraction of order \(f^{-\delta_{b,N}/2}\) of their combined multiplicity.

Section~\ref{subsec:strip-profile} relates the zeros of this profile to reversals on the charge lattice. For two colors with the standard Gram degrees, we prove that the half-filled row changes sign exactly \(b-2=\delta_{b,2}\) times for all sufficiently large \(f\). Laguerre zeros fix the asymptotic positions. Tests at three and four colors support the conjecture that the reversal count also equals the resolution length at higher rank for the degrees in appendix~\ref{app:primaries}.

\subsection{What a sign reversal measures}
\label{subsec:strip-observable}
Fix the primary degrees and take the half-filled row \(s_*=\lfloor F/2\rfloor\), with \(F=f(N^2-1)\). Let \(k_0<\cdots<k_m\) be the occupied bosonic charges. The number of sign reversals is
\begin{equation}
 r_{b,f,N}=\#\{\,a:0\le a<m,\quad
             c_{s_*,k_a}c_{s_*,k_{a+1}}<0\,\}.
 \label{eq:strip-reversal-count}
\end{equation}
Setting \(w=1\) instead would sum over \emph{all} rows before reading the signs. Opposite contributions at the same \(j\) could then hide an interface or move it to another charge.

Neighboring rows can change sign at nearly the same boson number. In \eqref{eq:charge-color-decomposition}, each color channel has a fixed profile \(K_{b,N;\lambda}(z)\). Only its multiplicity varies with \(s\). Where the same channels dominate near half filling, the sign boundaries can therefore be nearly vertical.

An internal zero leaves the sign block intact. Since \(D_B(0)=1\), the first occupied site retains the positive singlet count at the lowest degree. Thus \(r\) reversals give \(r+1\) blocks, a terminal sign \((-1)^r\) and \(\lceil r/2\rceil\) negative blocks.

For example, the \(s=4\) row of figure~\ref{fig:survey-matched} reads
\begin{equation}
 \underbrace{6,\ 54,\ 108,\ 108,\ 45}_{j=0,\ldots,4},
 \quad\underbrace{-27,\ -33,\ -9}_{j=5,6,7}.
 \label{eq:strip-first-profile}
\end{equation}
Here \(r=1\). The sign changes between \(j=4\) and \(5\), and the row ends at \(j=7\). Each of the three negative entries gives the alternating sum \eqref{eq:alternating-betti} at its own charges. Their number alone cannot count the relations.\footnote{A different statistic measures the total negative weight. In the full charge map the fraction \(\sum_{s,j}\max(-c_{s,j},0)/\sum_{s,j}|c_{s,j}|\) at \(N=3,f=3\) is \(0.2731\), \(0.07252\) and \(6.48\times10^{-7}\) for \(b=2,3,4\), respectively, in the presentations used here. Any nonzero value excludes a free basis over those primaries.}

Two new sign changes can appear inside a row. Table~\ref{tab:strip-island} gives the exact half-filled rows at \(b=9,\ N=2\) from the finite spin sum \eqref{eq:charge-rank-one-numerator} with the standard Gram degrees. All entries through \(j=19\) are positive at \(f=16\). At \(f=17\) only \(j=16\) turns negative in that interval. This single site adds \emph{two} reversals and preserves the terminal sign.
\begin{table}[htbp]
 \centering
 \begin{tabular}{@{}rrllc@{}}
 \toprule
 \(f\)&\(s_*\)&Positive intervals in \(j\)&Negative intervals in \(j\)&\(r\)\\
 \midrule
 16&24&\(0\!:\!19,\ 23\!:\!25,\ 29\!:\!31\)&
        \(20\!:\!22,\ 26\!:\!28,\ 32\!:\!38\)&5\\
 17&25&\(0\!:\!15,\ 17\!:\!19,\ 23\!:\!25,\ 29\!:\!32\)&
        \(\textcolor{red}{16},\ 20\!:\!22,\ 26\!:\!28,\ 33\!:\!39\)&7\\
 \bottomrule
 \end{tabular}
 \caption[Half-filled rows at nine boson species]{The complete sign profiles at \(b=9,\ N=2\); interval endpoints are included. There are no internal zeros in these two rows.}
 \label{tab:strip-island}
\end{table}

Changing the primary degrees can also change the sign count. At \((b,f,N)=(9,17,2)\), replace one quadratic primary \(p\) by \(p^2\). The old parameter ring is free of rank two over the new one, so the new list remains a system of parameters. The factor \(1+z^2\) moves the starts of the new sign blocks to \(j=21,25,28,31,35\). The reversal count drops from seven to five. The singlet spectrum is unchanged. As we show below, the resolution also has length seven in both descriptions. Under what conditions can we read this length from the signs?

\subsection{The length of the resolution}
\label{subsec:strip-amplitude}
At fixed fermion number, \(H_0\) counts generators, \(H_1\) counts their relations and \(H_2\) counts relations among those relations. The last nonzero level gives the length of a minimal free resolution, or projective dimension, by \eqref{eq:betti-koszul}. For a nonzero row,
\[
 \max\{i:H_i(\boldsymbol p;M_s)\ne0\}
 =\pd_S M_s=D-\depth_{\cB_{b,N}} M_s .
\]
Thus the depth test for freeness in \eqref{eq:classification-depth-test} also measures how far the relations extend. Changing the primaries can redistribute the signed coefficients in \(j\), but leaves this length unchanged. Appendix~\ref{app:resolution-length} gives the proof.

\begin{theorem}[Length of the resolution at fixed fermion number]
\label{thm:strip-amplitude}
Let \(b,N\geq2\), and choose any homogeneous system of bosonic parameters. For every fermion flavor sector the primary Koszul homology vanishes above
\begin{equation}
 \delta_{b,N}=(b-1)\binom N2-(N-1)
             =\frac{(N-1)[N(b-1)-2]}{2}.
 \label{eq:strip-amplitude}
\end{equation}
If \(f\geq b-1\), put \(h=(b-1)\binom N2\). At every total charge \(h\leq s\leq F-h\), including half filling, there exists a flavor multidegree \(\svec\) with \(\lvert\svec\rvert=s\) for which \(\pd_S M_{\svec}=\delta_{b,N}\) for every such choice of parameters.
\end{theorem}

In table~\ref{tab:app-operator-cells}, \(\delta_{3,2}=\delta_{2,3}=1\) but \(\delta_{4,2}=2\). Only the last model admits a second level, responsible for the \(+1\) at \((j,s)=(8,3)\).

\paragraph{Two scales in fermion number.}
For \(f\ge b-1\) and \(b,N\ge2\) outside \(b=N=2\), the first nonfree row occurs at \(s=(b-1)(N-1)\) by theorem~\ref{thm:row-freeness}. The longest chain is guaranteed once \(\min(s,F-s)\ge(b-1)\binom N2\), though it may appear earlier. For \(b=f=3\) (section~\ref{subsec:survey-interior}) this gives
\begin{equation}
 s_{\rm first}=2(N-1),\qquad
 \pd_S M_s=(N-1)^2\quad\text{for}\quad
 N(N-1)\le s\le F-N(N-1).
 \label{eq:three-species-scales}
\end{equation}
A row has the length of its longest flavor summand. At \(N=2\) both thresholds coincide at \(s=2\) (figure~\ref{fig:survey-matched}). At large \(N\), relations first appear with \(O(N)\) fermions. Near half filling, \(O(N^2)\) fermions support \(O(N^2)\) levels of relations.

\paragraph{The upper bound from the zero fiber.}
The configurations at fixed primary values form a \emph{fiber}. Setting all primaries to zero can leave extra degrees of freedom.

\begin{list}{}{\setlength{\leftmargin}{1.5em}\setlength{\rightmargin}{0pt}\setlength{\topsep}{0.4\baselineskip}}
\item[]\textbf{Example.}\enspace In \(R=\C[x,y,z]\), the map \((x,y,z)\mapsto(xy,xz)\) has one-dimensional fibers away from zero. The zero fiber contains the plane \(x=0\). The relation \(z(xy)-y(xz)=0\) gives a cycle \(\eta=z e_1-y e_2\). Since \(y,z\) are coprime, every degree-one cycle is a multiple of \(\eta\), whereas
\[
 d(e_1\wedge e_2)=xy\,e_2-xz\,e_1=-x\eta .
\]
Hence \(H_1=R\eta/(xR\eta)\simeq R/(x)\). The additional dimension of the zero fiber accounts for one nonzero level of relations.
\end{list}

For the matrix model we can set aside the \(b\) independent scalar traces. Write \(W=\mathfrak{sl}_N^{\oplus b}\), \(A=\C[W]\) and \(G=\operatorname{PGL}_N(\C)\). A generic tuple breaks \(G\) completely. Fixing all invariant polynomials then leaves just the gauge orbit. With \(q=\binom N2\) and \(\ell=N-1\), there are \(2q\) off-diagonal and \(\ell\) diagonal gauge directions. Thus a generic fiber has dimension \(2q+\ell=N^2-1\), and the number of independent traceless primaries is \(D_{\rm tl}=\dim W-\dim G=(b-1)(N^2-1)\).

\begin{list}{}{\setlength{\leftmargin}{1.5em}\setlength{\rightmargin}{0pt}\setlength{\topsep}{0.4\baselineskip}}
\item[]\textbf{Example.}\enspace At two colors the zero fiber contains nonzero matrices. Take \(Y_a=x_a E_{12}\) for \(a=1,\ldots,b\). Every trace of a nonempty word vanishes since \(E_{12}\) is traceless and \(E_{12}^2=0\). Conversely, vanishing of all Gram entries forces the traceless matrices to span at most one null direction, as in section~\ref{subsec:free-side}. By Cayley--Hamilton any nonzero matrix in this direction squares to zero. Its image and kernel coincide in a line \(L\subset\C^2\). Taking the first basis vector along \(L\) brings all \(Y_a\) to the form above.

A nonzero tuple determines \(L\) uniquely. Choosing \(L\) gives one complex parameter, and the \(b\) amplitudes \(x_a\) give \(b\) more. We count the fiber before dividing out color rotations. Its dimension is \(b+1\), compared with three for a generic orbit. The excess is \(b-2\), in agreement with \eqref{eq:strip-amplitude}.
\end{list}

At any \(N\), setting all primaries to zero makes every positive-degree invariant vanish (appendix~\ref{app:primary-existence}). The resulting zero fiber \(\mathcal N\), or null cone, consists of tuples that are strictly upper triangular in a common basis. The analog of the line \(L\) is a complete flag, a nested set of color subspaces of dimensions \(1,\ldots,N-1\). Choosing the flag takes \(q\) parameters and the entries above the diagonal supply another \(bq\). A generic tuple fixes its flag uniquely, so \(\dim\mathcal N=(b+1)q\).

Let \(k=\operatorname{codim}_W\mathcal N\). At generic primary values the \(D_{\rm tl}\) equations remove \(D_{\rm tl}\) dimensions. At zero they remove only \(k\). The excess dimension is
\begin{equation}
 D_{\rm tl}-k
 =\dim\mathcal N-\dim(\text{generic fiber})
 =(b+1)q-(2q+\ell)=\delta_{b,N}.
 \label{eq:strip-excess}
\end{equation}
Why does this difference count levels of relations? In a polynomial ring, \(k\) is also the maximum number of constraints in the primary ideal that can be imposed as a \emph{regular sequence}. At each step multiplication by the next constraint must still be injective. In the example above, imposing \(xy=0\) makes \(y\) annihilate the second constraint \(xz\). Thus only one of the two steps is regular.

Locally we can eliminate \(k\) regular combinations of the constraints in the Koszul complex. This leaves \(D_{\rm tl}-k\) auxiliary anticommuting variables. The highest possible degree survives on the zero fiber, giving
\begin{equation}
 \max\{i:H_i(\boldsymbol p;A)\ne0\}
 =D_{\rm tl}-k=\delta_{b,N}.
 \label{eq:strip-ambient-grade}
\end{equation}
This counts levels before the singlet projection. By \eqref{eq:universal-covariant-koszul}, a level survives in a given sector only if the fermions can neutralize the color of a class at that level. Thus \(\delta_{b,N}\) bounds every sector from above. To show that the bound is sharp we look for a color charge that forces the full chain of relations.

\paragraph{Saturating the bound with a charged dressing.}
Take \(Y_1\) diagonal with distinct eigenvalues and set \(Y_2=\cdots=Y_b=0\). Diagonalizing \(Y_1\) leaves a Cartan torus \(T\) of rank \(\ell\). For each positive root, the other \(b-1\) matrices supply \(b-1\) pairs of off-diagonal fluctuations. Denote the \(h=(b-1)q\) pairs by \(x_i,y_i\), with charges \(+\alpha_i,-\alpha_i\). Dividing out the \(\ell\) independent color rotations leaves \(2h-\ell\) parameters in the charged directions. The diagonal fluctuations are independent neutral variables.

We can remove the \(h\) neutral dressings \(u_i=x_i y_i\) one at a time since the pairs use disjoint variables. Consider what happens to
\begin{equation}
 y_\ast=\prod_{i=1}^{h}y_i,\qquad
 \operatorname{wt}(y_\ast)=-\lambda_\ast,\qquad
 \lambda_\ast=(b-1)\sum_{\alpha>0}\alpha .
 \label{eq:strip-extremal-dressing}
\end{equation}
This monomial survives because no \(x_i y_i\) divides it. Yet every nonconstant neutral monomial in the charged variables annihilates it. All the \(y_i\) have negative charge along the same Cartan generator, so a neutral monomial must contain some \(x_i\). Multiplication by \(y_\ast\) supplies the missing \(y_i\).

Thus after \(h\) regular steps no further neutral dressing acts injectively in this charge sector. The remaining \((2h-\ell)-h=h-\ell=\delta_{b,N}\) constraints give precisely the required depth deficit.

\paragraph{Supplying the missing color.}
For \(f\ge b-1\), fill every positive-root mode in each of \(b-1\) fermion flavors. These \(h\) physical fermions supply the charge \(+\lambda_\ast\) needed to neutralize \eqref{eq:strip-extremal-dressing}. We can add opposite-root pairs from the unused flavors and Cartan fermions from any flavor without changing the charge. The allowed occupations include
\begin{equation}
 s=h+2a+d,\qquad 0\le a\le(f-b+1)q,\qquad 0\le d\le f\ell .
 \label{eq:strip-padding}
\end{equation}
Since \(f\ell\ge1\), these choices cover every integer from \(h\) to \(F-h\). Each choice specifies one flavor sector at that total charge.

A shorter global resolution would give a shorter resolution also for fluctuations about our chosen background. The dressing of charge \(-\lambda_\ast\) rules this out. Appendix~\ref{app:resolution-length} makes this argument precise for arbitrary global primaries, even when the local pairs \(u_i\) are absent from the list.

\begin{list}{}{\setlength{\leftmargin}{1.5em}\setlength{\rightmargin}{0pt}\setlength{\topsep}{0.4\baselineskip}}
\item[]\textbf{Example.}\enspace At finite \(f\) the half-filled row can have fewer reversals than the length of the resolution. For \((b,f,N)=(4,3,3)\) we have \(h=9\) and \(F=24\), so the row at \(s=12\) reaches degree \(\delta_{4,3}=7\). Proposition~\ref{prop:three-parameters} gives a parameter system of degrees \(1^4\,2^{10}\,3^9\,4^4\,6\), with superscripts denoting multiplicities. For these degrees the sign changes only five times. The new signs start at \(j=34,35,39,43,46\).
\end{list}

\subsection{A common profile for generators and relations}

\label{subsec:survey-limits}

The preceding example has seven levels of relations but only five reversals. How much of the contribution at each level is visible in the signed row? We fix \(b,N\ge2\) and increase \(f\). In contrast to \eqref{eq:survey-first-overlap}, both \(s\) and \(F-s\) now grow.

The scale follows from color neutrality. First sum over fermion number by setting \(w=1\). Before singlet projection each fermion mode is occupied with probability \(1/2\). For two modes of opposite weights \(+\alpha\) and \(-\alpha\), write \(n_c^+,n_c^-\) for their occupations in flavor \(c\). Together they contribute \(f\) fermions on average, but the bosons need only neutralize their difference. The net weight is \(m_\alpha\alpha\), with
\[
 m_\alpha=\sum_{c=1}^f(n_c^+-n_c^-),\qquad
 \langle m_\alpha\rangle=0,\qquad
 \langle m_\alpha^2\rangle=f\bigl(\tfrac14+\tfrac14\bigr)=\tfrac f2 .
\]
At fixed \(N\) there are finitely many such pairs. Their imbalance is typically of order \(\sqrt f\). The corresponding phase average \(\cos^{2f}(\vartheta/2)\) localizes the color angle \(\vartheta\) to order \(f^{-1/2}\). In the bosonic denominator \(1-ze^{i\vartheta}\simeq(1-z)-i\vartheta\) the two terms compete at \(z=e^{-t/\sqrt f}\). Thus \(x=j/\sqrt f\) resolves the bulk.

Define the signed profile \(\Phi_{b,N}\) by its Laplace transform,
\begin{equation}
 \int_0^\infty e^{-tx}\Phi_{b,N}(x)\,dx
 =\lim_{f\to\infty}\frac{\mathcal Q(z=e^{-t/\sqrt f},1)}{\mathcal Q(1,1)},\qquad t>0 .
 \label{eq:survey-many-f-transform}
\end{equation}

The transform has a thermal interpretation. Summing \eqref{eq:thermal-character} over \(s\) inserts the character of the entire exterior algebra. With \(z=e^{-t/\sqrt f}\) and \(\Ad_U\) acting on \(\g\), this gives
\begin{equation}
 \frac{\mathcal Q(z,1)}{\mathcal Q(1,1)}
 =\frac{\mathcal Q_0(z)}{\mathcal Q_0(1)}
 \left\langle\left[\det_{\g}\!\left(\frac{1+\Ad_U}{2}\right)\right]^{f}
 \right\rangle_{b,z}.
 \label{eq:thermal-profile}
\end{equation}
The prefactor tends to one. Each pair \(e^{\pm i\vartheta}\) contributes \(\cos^2(\vartheta/2)\) to the determinant. Thus the transform of the signed profile is a limit of positive holonomy averages bounded by one.

\paragraph{Fixing the fermion number.}
Does the sum over rows describe the fluctuations in the half-filled row itself? To select \(s_*=\lfloor F/2\rfloor\), introduce a phase \(w=e^{i\varphi}\) and integrate against \(e^{-is_*\varphi}\). Set \(\varphi=v/\sqrt f\) and rescale the color angles as \(\vartheta=y/\sqrt f\). The residual phase \(e^{i(F/2-s_*)\varphi}\) tends to one. Since the adjoint weights \(\omega\), including the zero weights, sum to zero, the quadratic term factorizes:
\begin{equation}
 \exp\!\left[-\frac18\sum_\omega(v+\omega(y))^2\right]
 = e^{-(N^2 - 1) v^2/8}\,
   \exp\!\left[-\frac14\sum_{\alpha>0}\alpha(y)^2\right].
 \label{eq:strip-decoupled-saddle}
\end{equation}
The first Gaussian cancels against the normalization of the row. The second is precisely the color Gaussian in the sum over all rows. At a general filling fraction \(\nu\), the occupation variance of each mode changes from \(1/4\) to \(\nu(1-\nu)\) before conditioning on the total. This changes the charge scale but leaves the two fluctuations decoupled to leading order (appendix~\ref{app:row-inversion}).

\begin{proposition}[A common charge profile for generators and relations]\label{prop:common-profile}

Fix \(b,N\geq2\) and a homogeneous system of bosonic parameters. As \(f\) grows, choose a row of \emph{total} fermion number \(s=s(f)\) with both \(s\) and \(F-s\) tending to infinity. Put
\begin{equation}
 \nu=\frac{s}{F},\qquad L_s=2\sqrt{f\nu(1-\nu)},\qquad
 \delta=\delta_{b,N}=(b-1)\binom N2-(N-1).
 \label{eq:survey-row-scale}
\end{equation}

There are positive constants \(\ell_i\) and a common positive function \(\Psi_{b,N}\) on \(x>0\) such that, for \(j/L_s\to x>0\),
\begin{align}
 \frac{L_s\,c_{s,j}}{\mathcal Q_0(1)\binom Fs}
 &\longrightarrow \Phi_{b,N}(x),
 \label{eq:survey-signed-row}\\
 \frac{\beta_{i;j,s}}{\binom Fs\,L_s^{\delta-1}}
 &\longrightarrow \ell_i\,\Psi_{b,N}(x),
 \qquad 0\leq i\leq\delta .
 \label{eq:survey-betti-row}
\end{align}
Both limits hold locally uniformly for \(x>0\). At each level \(i\), the distribution of \(j/L_s\) with equal weight for each class converges to \(\Psi_{b,N}(x)\,dx/\int_0^\infty\Psi_{b,N}(y)\,dy\), independently of the parameters. For \(\delta>0\), \(\sum_i(-1)^i\ell_i=0\).
\end{proposition}

\paragraph{Why the same shape?}
The zero fiber that fixed the last level of relations also controls the number of classes at each level. Before singlet projection, multiplication by any primary acts as zero on Koszul homology. All levels therefore live on the same zero fiber. At a generic point of this fiber, level \(i\) has multiplicity \(\ell_i\), which can depend on the primaries. At large \(j\), the color content relevant for the projection is that of polynomials on \(\mathcal N\) counted \(\ell_i\) times. Contributions confined to lower-dimensional subsets grow more slowly with \(j\).

This gives a simple count of powers. Put \(d=\dim G=N^2-1\) and \(m=\dim\mathcal N=d+\delta\). The number of degree-\(j\) polynomials on the cone grows as \(j^{m-1}\). The fermion character localizes the group integral to a region of width \(L_s^{-1}\) in each of the \(d\) color directions. After factoring out the number \(\binom Fs\) of fermion states, the two powers combine as
\[
 j^{m-1}L_s^{-d}=(j/L_s)^{m-1} L_s^{\delta-1}.
\]
The same color projection acts at every level, giving the common function \(\Psi_{b,N}\) in \eqref{eq:app-positive-profile}. Appendix~\ref{app:betti-profile} derives this result and controls the tails needed for normalization.

The scale \(L_s\) can grow even when \(s/F\to0\), provided \(s\to\infty\). For the sum over all rows the same limits hold with \(c_{s,j}\) and \(\beta_{i;j,s}\) summed over \(s\), \(\binom Fs\) replaced by \(2^F\), and \(L_s\) by \(\sqrt f\).

\paragraph{How much survives the cancellation?}
For \(b=N=2\) only \(H_0\) contributes and its normalized density is \(\Phi_{2,2}\). For \(\delta>0\), the identity \(\sum_i(-1)^i\ell_i=0\) cancels the leading common profile. To determine the size of the remainder we need the independent calculation of the signed count in \eqref{eq:survey-signed-row}. It scales as \(L_s^{-1}\) per fermion state, compared with \(L_s^{\delta-1}\) at each level. At half filling \(L_{s_*}\sim\sqrt f\), so for \(j/\sqrt f\to x>0\) with \(\Phi_{b,N}(x)\ne0\), the surviving fraction is
\begin{equation}
 \frac{|c_{s_*,j}|}{\sum_{i=0}^{\delta}\beta_{i;j,s_*}}
 \sim \frac{\mathcal Q_0(1)\,|\Phi_{b,N}(x)|}
 {\Psi_{b,N}(x)\sum_{i=0}^{\delta}\ell_i}\,f^{-\delta/2},
 \qquad s_*=\lfloor F/2\rfloor .
 \label{eq:surviving-fraction}
\end{equation}
At three colors the suppression is \(f^{-2}\) for three bosonic species and \(f^{-7/2}\) for four. All contributions have the same physical fermion number. The cancellations follow from the homological signs in \eqref{eq:alternating-betti}, distinct from the fermion parity signs in a supersymmetric index~\cite{Kinney:2005ej,Eleftheriou:2026yct}.

\paragraph{The signed profile at two colors.}

At \(N=2\) we can see explicitly how this color fluctuation is neutralized. The multiplicity of color spin \(\ell\) is \(\mu_{f,\ell}(1)=2^f[\binom{2f}{f-\ell}-\binom{2f}{f-\ell-1}]\), by \eqref{eq:charge-rank-one-mu}. At \(\ell=x\sqrt f\) the binomial has a Gaussian factor \(e^{-x^2}\), and the adjacent difference supplies a factor of \(x\). One bosonic matrix neutralizes this spin at \(j=\ell\). Two matrices give \(K_{2,2;\ell}=(\ell+1)z^\ell+\ell z^{\ell+1}\): \(j\) changes by at most one, but the \(2\ell+1\) possible bosonic partners supply a second factor of \(x\). Thus for \(j/\sqrt f\to x>0\) the two free models give different normalized limits:
\begin{equation}
 \frac{\sqrt f\,\sum_s c_{s,j}}{\mathcal Q(1,1)}\ \longrightarrow\
 \begin{cases}
  2x e^{-x^2}, & b=1 \quad\text{(Rayleigh)},\\[2pt]
  4x^2 e^{-x^2}/\sqrt{\pi}, & b=2 \quad\text{(Maxwell)} .
 \end{cases}
 \label{eq:survey-rayleigh-maxwell}
\end{equation}
With \(b\ge3\) and the standard Gram degrees, the same spin sum gives a Laguerre polynomial multiplying the Gaussian,
\begin{equation}
 \Phi_{b,2}(x)=\frac{4(b-2)!}{\Gamma(b-\tfrac32)}\,
 x^2 e^{-x^2} L_{b-2}^{(1)}(x^2).
 \label{eq:survey-many-f-laguerre}
\end{equation}
Here \(L_n^{(1)}\) denotes the generalized Laguerre polynomial. The profile integrates to one. Its negative lobes reflect cancellations in the numerator. Setting \(b=2\) recovers the Maxwell law.

The cancellation is especially transparent for \(b=3\), \(N=2\) with the six Gram primaries after removing the scalar traces. The two levels in \eqref{eq:app-three-boson-betti} have equal leading multiplicities. Their common density and the signed profile are
\begin{equation}
 \frac{\Psi_{3,2}(x)}{\int_0^\infty\Psi_{3,2}(y)\,dy}=2x^3e^{-x^2},\qquad
 \Phi_{3,2}(x)=\frac{8}{\sqrt\pi}\,x^2(2-x^2)e^{-x^2}.
 \label{eq:survey-betti-example}
\end{equation}
At \(x=\sqrt2\) the signed count changes sign while both generators and first relations retain positive density.

\subsection{Counting sign reversals at half filling}
\label{subsec:strip-profile}
A change of sign in the continuum profile guarantees a reversal on the lattice. Indeed, choose one point in each of any finite sequence of successive sign intervals of \(\Phi_{b,N}\). At half filling \(L_{s_*}\sim\sqrt f\), so by \eqref{eq:survey-signed-row} the nearest sites to \(j=x\sqrt f\) eventually have the indicated signs. It follows that
\begin{equation}
 \liminf_{f\to\infty} r_{b,f,N}\ \geq\
 \operatorname{rev}(\Phi_{b,N}),
 \label{eq:strip-profile-bound}
\end{equation}
where \(\operatorname{rev}\) counts only zeros across which the sign changes.

Could the row cross back and forth near a single zero? Appendix~\ref{app:row-inversion} controls the first lattice difference uniformly on compact subintervals of \(x=j/\sqrt f>0\):
\begin{equation}
 \frac{f\,(c_{s_*,j+1}-c_{s_*,j})}{\mathcal Q_{s_*}(1)}
 = \Phi'_{b,N}(x)+o(1).
 \label{eq:strip-row-difference}
\end{equation}
Near a simple positive zero, \(\Phi'_{b,N}\) has a definite nonzero sign. The discrete coefficients are then strictly monotone across the zero for sufficiently large \(f\), giving exactly one reversal even if a lattice value vanishes.

To obtain the count for the entire row we must also control both ends, where a small absolute error can mask a change of sign. At two colors we can do this all the way to the roof.

\begin{theorem}[Sign reversals at half filling]\label{thm:two-color-signs}
Take \(N=2\) with the standard Gram degrees. Fix \(b\ge2\), put \(n=b-2\), and let \(\xi_1<\cdots<\xi_n\) be the zeros of \(L_n^{(1)}\). In the row \(s_*=\lfloor3f/2\rfloor\), skip zero coefficients and denote by \(j_a(f)\) the first charge of the new sign after reversal \(a\). For all sufficiently large \(f\),
\begin{equation}
 r_{b,f,2}=b-2,\qquad
 j_a(f)=\frac{3n}{2}+\sqrt{f\,\xi_a}+O_b(1),\qquad 1\leq a\leq n .
 \label{eq:strip-two-color-law}
\end{equation}
\end{theorem}
Thus for the standard Gram degrees and sufficiently large \(f\),
\[
 r_{b,f,2}=\pd_S M_{s_*}=b-2 .
\]
The equality concerns the total count. An individual crossing need not correspond to a particular level of relations. For \(b=2\) the spin kernels are nonnegative for every \(f\).

For fixed \(b\ge3\) the last reversal and the roof lie on different scales. Combining \eqref{eq:strip-two-color-law} with \eqref{eq:survey-two-color-roof} gives
\[
 j_{\rm last}=\sqrt{f\,\xi_{b-2}}+O_b(1),
 \qquad R(s_*)=f+3b-5 .
\]
All reversals occur in the bulk at \(j=O(\sqrt f)\). The final band of constant sign extends over \(O(f)\) sites.

\paragraph{Proof outline.}
The \(n\) positive zeros of \(L_n^{(1)}\) are simple~\cite[chs.~5--6]{Szego1975Orthogonal}. Each gives one bulk crossing by \eqref{eq:strip-row-difference}. A more precise expansion centered at \(j=3n/2\) locates these crossings to within \(O_b(1)\) sites. At small charges a fixed-\(j\) expansion gives positive coefficients and overlaps the positive part of the bulk profile.

In the far tail the coefficients are exponentially small on the bulk scale. We shift the color fugacity so that the required color charge is typical in the shifted ensemble. This gives control of the \emph{relative} error and fixes the sign to \((-1)^n\). Counting the few holes in the positive-root modes near the roof gives the same sign at the last occupied sites. Appendix~\ref{app:two-color-controls} proves that these estimates overlap.

\paragraph{Tests at higher rank.}

The first test locates a single reversal. For \(b=2\) and \(N=3\), the angular average in \eqref{eq:survey-many-f-kummer} gives the first positive zero of \(\Phi_{2,3}\) at \(x\simeq4.08556\). Linear interpolation of the exact coefficients gives \(4.09564\) at \(f=128\) and \(4.08812\) at \(f=512\), using \(x=(j-B_{2,3}/2)/\sqrt f\) to remove a finite offset.

A second test counts reversals along the entire half-filled row. At \(N=3\) with \(b=4\) and the degrees of proposition~\ref{prop:three-parameters}, we find five reversals at \(f=3,4,5\) and \(\delta_{4,3}=7\) reversals at \(f=6,12,64,128\). At \(N=4\) with \(b=2\), each of the rows at \(f=12,24,32\) has \(\delta_{2,4}=3\) reversals.

\begin{conjecture}[Sign reversals at higher rank]\label{conj:strip-higher-rank}
Fix \(b\ge2\) and \(N\ge3\), and choose the degree list as in appendix~\ref{app:primaries}. Then the half-filled row has \(r_{b,f,N}=\delta_{b,N}\) sign reversals for all sufficiently large \(f\).
\end{conjecture}

When a system of parameters realizes these degrees, theorem~\ref{thm:strip-amplitude} identifies \(\delta_{b,N}\) with the resolution length at half filling for \(f\ge b-1\). For the conjecture one must still count the sign-changing zeros of the higher-rank profile and exclude additional lattice reversals near multiple zeros and at both ends of the row.

\bookmarksetup{startatroot}
\section{Discussion and outlook}
\label{sec:discussion}

A finite set of seeds always generates the singlet space. Can we add the contributions of their towers to the thermal trace without overcounting? For bosonic oscillators of common frequency, every secondary carries the same spectrum of primary excitations above it~\cite{deMelloKoch:2025ngs,deMelloKoch:2025qeq}. The seed energies therefore fix the relative weights of the towers. With fermions, the answer depends on how the bosons neutralize the fermionic color charge.

Take \(b,N\geq2\) and set aside the exceptional model \(b=N=2\), in which every row is free. Separating one color from the other \(N-1\) leaves \(r=(b-1)(N-1)\) physical bosonic modes of each sign under the relative \(U(1)\). The fermions can supply at most \(f(N-1)\) units of positive charge. For \(b\geq f+2\) this falls short of \(r\), and the towers are independent in every sector. If \(f\geq b-1\), the first relations appear at \(s=r\). Particle--hole symmetry gives the same threshold for holes. In this regime precisely the rows with \(\min(s,F-s)<r\) remain free (theorems~\ref{thm:classification} and~\ref{thm:row-freeness}).

Suppose heavy secondaries describe distinct nonperturbative backgrounds~\cite{deMelloKochRodrigues2026secondary}. For their towers to be independent, the matrix of inner products of the dressed states must have full rank at each charge. In the \((3,3,2)\) model the \(18\) towers at \(s=1\) in \eqref{eq:charge-signed-check} pass this test at every boson number. At \(s=2\) and \(j=5\), the \(3060\) products in section~\ref{sec:NoHironaka} span only \(3051\) states. The nine trace relations \eqref{eq:survey-nine} span the null space. Even when the matrix has full rank, the towers need not be orthogonal or evolve independently. Correlators can test whether excitations localize on a given background, as in studies of half-BPS states labeled by Young diagrams~\cite{Koch:2008Geometries,KochHuangTribelhorn:2018LLM}.

\paragraph{Secondary invariants and resurgence.}
The bottom row of figure~\ref{fig:survey-four-map} gives \(\mathcal Q_0(1)=8\). What does this count tell us about nonperturbative effects? In their integral over four traceless Hermitian \(2\times2\) matrices, de Mello Koch, Raj and Rudra~\cite{deMelloKochEtAl:2026Resurgence} choose a different set of nine Gram primaries. Generic primary values select eight points in the complexified quotient, one on each sheet of the cover. The secondaries form a basis of functions on these points. All eight points have the same action because it depends only on the primaries.

Where sheets meet, the projection onto primary space loses rank. The action can then be stationary in the matrix variables even when its gradient in primary space is nonzero. The authors find such a saddle with a rank-two Gram matrix and establish its Picard--Lefschetz connection to the perturbative vacuum. The action difference locates the leading Borel singularity of the weak-coupling expansion. The first fluctuation correction about this saddle reproduces the first subleading term in the large-order growth of the vacuum coefficients.

Adding fermions to the count leaves the bosonic cover intact. Despite two levels of relations, the three-fermion row of table~\ref{tab:survey-four-betti} sums to \(\mathcal Q_3(1)=8\binom{9}{3}=672\) by \eqref{eq:charge-binomial}. The factor \(84\) counts the fermion states over each generic bosonic configuration. Their coupling to the saddle depends on the fermion interactions.

\paragraph{Which towers carry the entropy?}
Consider the purely bosonic model at fixed \(b\geq2\) and large \(N\). Even the smallest secondary basis has \(\log\mathcal Q_0(1)\sim (b-1)^2N^3/(12b)\) by \eqref{eq:primary-color-product}. A seed drawn uniformly from the optimal basis typically has \(\log(1+j)\sim (b-1)N/(12b)\) by \eqref{eq:primary-color-bounds}. At fixed \(\beta m>0\) its Boltzmann suppression outweighs the growth of the entire basis.

Two results hold for \emph{any} homogeneous choice of primaries. First, for every fixed \(\alpha>0\), counting only the seeds up to \(j=\alpha N^2\) recovers the \(N^2\) term in the logarithm of the cumulative singlet count \eqref{eq:color-physical-window}. Second, at fixed \(\beta m>0\), choosing \(\alpha\) sufficiently large retains the full \(N^2\) contributions to the free energy relative to the vacuum and to the thermal entropy \eqref{eq:thermal-low-seeds}. Primary excitations can still matter at leading order when the free energy is of order one.

Take \(N\to\infty\) before approaching \(T_{\rm H}=m/\log b\) from either side. The scaled mean seed charge \(\langle j\rangle_\beta/N^2\) and the Polyakov loop moment \(\langle |P|^2\rangle\) both jump from \(0\) to \(1/4\) (figure~\ref{fig:polyakov-second-moment}). Redistribution of thermal weight among these low-energy seeds accounts for the leading latent heat \(mN^2/4\). In the optimal basis they form an exponentially small fraction of all seeds by \eqref{eq:thermal-tower-contrast}.

\paragraph{What correlates the two charges?}
For a uniformly sampled secondary at \(b\geq f+2\), \(N\geq2\) and \(f\geq1\), the fermion number is binomial and its covariance with boson number vanishes. The widths reveal how Gauss's law couples the charges. The mean fermionic color Casimir is largest near half filling, where the distribution of boson number is narrowest. The same \(\lambda_{b,N}\) fixes the change in variance between rows and the high-temperature curvature of \(\langle |P|^2\rangle\) in the purely bosonic model, by \eqref{eq:charge-width} and \eqref{eq:thermal-curvature}.

At two colors with standard Gram primaries, the exchange symmetry \eqref{eq:charge-exchange} at \(b=f+2\) makes both marginals binomial. The row widths still depend on \(s\). As \(f\to\infty\) with \(b\geq f+2\), the standardized boson number approaches a Gaussian uniformly in \(s\) and the total variation distance from independence falls as \(2/[3\pi e(b-2)^2]\) by \eqref{eq:survey-local} and \eqref{eq:survey-charge-tv}. At higher rank, do correlations between the squared charge fluctuations in \eqref{eq:survey-charge-mixed} still give the leading departure from independence?

\paragraph{Detecting relations with a thermal probe.}
A static source carrying the color of \(s\) traceless fermions probes the ratio \(\mathcal Q_s/\mathcal Q_0\) in a bosonic Gaussian ensemble. The primary factors cancel. In the range of theorem~\ref{thm:row-freeness}, an even high-temperature expansion is equivalent to freeness of that row. In every nonfree row the first odd power is \((\beta m)^{2r-1}\) by \eqref{eq:reflection-order} and \eqref{eq:thermal-reflection}, with \(r\) the fermion number at which relations first appear. At fixed \(b\) this term moves beyond any given truncation order as \(N\) grows. For \(N\geq3\), \(b\geq2\) and \(f\geq1\), the even cumulants test all rows together. By \eqref{eq:even-cumulant-test}, a global basis exists precisely when \(\kappa_{2n}(\mathcal Q_s)\) has degree at most \(n\) in \(s(F-s)\) for every \(n\geq1\).

At two colors and \(b\geq3\), the first Polyakov loop moment sensitive to a nonfree channel is \(\langle |P|^{2(b-1)}\rangle\) by \eqref{eq:thermal-first-channel}. For \(b=3\) the same spin-two channel that supplies the nine relations in \eqref{eq:survey-nine} gives the leading cubic term in the variance of \(|P|^2\). Dropping the two subtractions in \eqref{eq:thermal-spin-series} would give \(\langle |P|^4\rangle\to9/8\), violating \(|P|\leq1\).

This suggests a test of a Gaussian description of an interacting three-matrix model~\cite{Filev:2015bfss,HaddadYdri:2022Gaussian,Ydri2026Molien}. At each temperature the measured second moment fixes \(z\) uniquely through \eqref{eq:thermal-exact-moments} whenever a fit exists. Equation~\eqref{eq:thermal-variance} then predicts the relative variance of \(|P|^2\) to be \((1-z)^3\) with no further fit. The prediction assumes a common oscillator frequency. Comparisons of gauged and ungauged models offer a complementary probe of the thermal cost of screening color~\cite{Maldacena:2018gauge,BerkowitzEtAl:2018Gauged,PateloudisEtAl:2022BMN}.

\paragraph{Reflection and the last occupied charge.}
A single rational function links this thermal test to the boundary of the charge distribution. For \((b,f,N)=(2,1,3)\), substituting the two-fermion row \eqref{eq:three-color-two-fermion-row} into \eqref{eq:reflection-defect} gives
\[
 \Delta_2(z)=\frac{2(z-1)^3(z+1)(z^2+1)(z^2+z+1)^4}{z^4}.
\]
At \(z=1\) the third-order zero leaves the signed mean at \(j=3\), as in the purely bosonic row, and fixes the first odd term of the response at order \((\beta m)^3\). The fourth-order pole at \(z=0\) gives \(R(2)-B_{2,3}=4\). Changing the primaries can move both endpoints \(R(2)\) and \(B_{2,3}\) while preserving this difference \eqref{eq:charge-relative-roof}.

On the critical line \(b=f+1\), the reflection recursion \eqref{eq:critical-recursion} turns the minimum fermion number required by each color splitting into a staircase bound on \(R(s)\). The bound is sharp through five colors. At six colors a required fermion singlet is absent, while at nine colors three partitions cancel (section~\ref{subsubsec:roof-critical}). In both examples the row ends one unit below the bound \eqref{eq:survey-critical-prediction}. How large can the deficit \(B_{b,N}+br_*-R(s)\) become?

With many fermion species the onset of relations and the shape of the boundary can be resolved separately. In the \((3,8,4)\) model, relations first appear at \(s=6\). The roof follows the translated one-matrix curve \eqref{eq:roof-translation} without interruption for \(8\leq s\leq F-8\). Theorem~\ref{thm:strip-amplitude} guarantees the maximal resolution length of nine for \(12\leq s\leq F-12\). This length may be reached earlier. Can we predict which terms survive the singlet projection between the loss of reflection and the onset of translation? At \(s=6,7\) the roof falls one and two units short of the extrapolated curve, respectively (figure~\ref{fig:roof-four-transition}).

\paragraph{What survives the alternating sum?}
At fixed \(b,N\geq2\) and large \(f\), the imbalance between fermions of opposite color weights is typically of order \(\sqrt f\) at half filling. On this scale generators and relations at every level have the same limiting charge distribution after normalization (proposition~\ref{prop:common-profile}). For \(\delta_{b,N}>0\), only a fraction of order \(f^{-\delta_{b,N}/2}\) of their combined multiplicity survives in the bulk away from zeros of \(\Phi_{b,N}\) by \eqref{eq:surviving-fraction}. At three colors this fraction scales as \(f^{-2}\) for three bosonic species and \(f^{-7/2}\) for four.

Every term at fixed \(s\) has the same fermion parity. The signs alternate with the level of the relation. For \(b=3\) and \(N=2\), the signed profile changes sign at \(x=\sqrt2\) on the scale \(x=j/\sqrt f\) while generators and first relations both retain positive density \eqref{eq:survey-betti-example}. Summing over fermion number before taking the limit gives the same profile on this scale. Its Laplace transform is a limit of nonnegative thermal holonomy averages \eqref{eq:thermal-profile}.

\paragraph{Sign reversals beyond two colors.}
At two colors with standard Gram degrees and fixed \(b\geq3\), all \(b-2\) reversals eventually occur at \(j=O(\sqrt f)\), while the half-filled row extends to \(j=f+3b-5\) by \eqref{eq:strip-two-color-law} and \eqref{eq:survey-two-color-roof}. The reversal count then equals the resolution length. At \((9,17,2)\), changing one primary degree lowers the count from seven to five while the length remains seven. A test of conjecture~\ref{conj:strip-higher-rank} is whether \(\Phi_{4,3}\) has exactly seven positive zeros, all simple. Each would give one reversal by \eqref{eq:strip-row-difference}. One must also control both ends of the row.

\paragraph{Relations and supersymmetry.}
For \(b=f=3\), equation~\eqref{eq:three-species-scales} separates the first relations at \(s=2(N-1)\) from a band of order \(N^2\) rows near half filling where the relations extend over \((N-1)^2\) levels. These scales recall the order-\(N\) angular momentum of sphere giant gravitons~\cite{McGreevyEtAl:2000Giant,BalasubramanianEtAl:2002Giant,Corley:2001zk} and the order-\(N^2\) charges of macroscopic supersymmetric black holes in \(\AdS_5\)~\cite{ChoiEtAl:2018Large,BeniniMilan:2020Black,AgarwalEtAl:2021Indices}. Here \(s\) counts traceless fermions before imposing a supercharge. The bosonic entropy in \eqref{eq:color-physical-window} includes all singlets below the cutoff, and the fermionic term in \eqref{eq:secondary-entropy} sums over all occupations in a free basis. A comparison with black hole entropy requires a count at the appropriate charges after imposing supersymmetry.

Giant gravitons organize corrections to the large-\(N\) index~\cite{GaiottoLee:2021Giant,Murthy:2022Giant,LiuRajappa:2022Giant}. Auxiliary ghosts can impose the trace relations that reduce a freely generated trace space to finite rank~\cite{Lee2024tracevacua,CaputaKoch:2025Trace}. Our Koszul complex starts with the finite-\(N\) singlets and removes primary dressings. The color decomposition \eqref{eq:universal-covariant-koszul} resolves the resulting relations by charge, complementing explicit constructions of fermionic trace identities~\cite{Eleftheriou:2026yct,Procesi:2026rnu}. Choi et al.\ use relations among graviton trace relations to construct operators annihilated by a supercharge~\cite[section~4]{Choi:2023vdm}. How does the supercharge act on our nine relations?

Consider the scalar and fermion letters in the Berenstein--Maldacena--Nastase (BMN) subsector of \(\mathcal N=4\) super Yang--Mills theory~\cite{BerensteinEtAl:2002BMN,GaikwadEtAl:2025Double}. The classical supercharge acts by \(Q_{\rm susy}Y_a=0\) and \(Q_{\rm susy}\Psi_a\propto\epsilon_{abc}[Y_b,Y_c]\)~\cite{Choi:2023znd,KimLeeLeeSong2026cohomologies}. The scalar traces drop out of the commutator. Since the supercharge annihilates every bosonic primary, it induces a differential on primary Koszul homology. Restrict first to the three scalars and three fermions. At two colors the nine first relations of \eqref{eq:survey-nine} sit in the middle term of
\begin{equation}
 0=(H_1)_{3,3}\xrightarrow{\,Q_{\rm susy}\,}
 (H_1)_{5,2}\xrightarrow{\,Q_{\rm susy}\,}
 (H_1)_{7,1}=0 .
 \label{eq:discussion-supercharge}
\end{equation}
The incoming space vanishes because first relations require at least five bosons by \eqref{eq:app-three-boson-betti}. The outgoing space vanishes because the one-fermion row is free. All nine classes thus survive the induced differential on \(H_1\) in this restricted complex. This calculation alone gives no count of BPS states in the full theory.

For \(SU(2)\), Gadde, Raj and Tomar constructed a Hironaka decomposition of the bosonic diagonal image of the BMN graviton ring~\cite[sections~5--6 and appendix~D]{GaddeRajTomar2026Hironaka}. They ask whether it extends to the full graviton cohomology and whether a common set of graviton dressings generates independent towers from finitely many non-graviton classes. The latter question arises in explicit constructions of dressed black hole operators~\cite{deMelloKoch:2024pcs}. To relate \eqref{eq:discussion-supercharge} to these questions, one must restore the field-strength letter and determine whether removing primary dressings commutes with taking supercharge cohomology.

\paragraph{From counting to dynamics.}
Does a state prepared in a single tower stay there? In a study of the Banks--Fischler--Shenker--Susskind or BMN matrix model~\cite{BanksEtAl:1997BFSS,BerensteinEtAl:2002BMN}, one could choose a seed in a free row of the oscillator basis and project onto the span of its primary dressings. The probability of leaving this subspace under the interacting Hamiltonian would measure mixing without assuming that different towers are orthogonal.


\acknowledgments

I want to thank Robert de Mello Koch for suggesting this project and the initial collaboration, Cheng Peng for the initial collaboration and comments on the draft. I thank Yiming Chen, Ziming Ji, Yang Lei, Chunhao Li, and Rajat Raj for inspiring discussions. I am grateful the hospitality of IISER Bhopal and the organizers of the Asian Winter School where part of this work was done. This work is supported by NSFC grant No. 12675092, 12175237.


\appendix
\papertocdepth{1}


\section{Molien--Weyl projection for adjoint oscillators}
\label{app:MolienWeyl}

The Weyl integration formula reduces the full projection to \(N-1\) contour integrals. One angle drops out because the center of \(U(N)\) acts trivially. All oscillator modes remain present. Removing the free fermion traces separately gives \eqref{eq:MW-group}.

\subsection{Projection onto gauge singlets}

Under conjugation each full matrix transforms in \(\gl_N\simeq\C^N\otimes(\C^N)^*\). Let \(\chi_R(U)=\Tr_R U\) denote the character of a color representation \(R\). At fixed occupation the Fock character is a product of symmetric and exterior powers. Haar averaging selects its singlets,
\begin{align}
	\label{eq:character-projection}
	H_{b,f}^{(N)}(\zv;\wv)
	={}&
	\int_{\U(N)}\dd\mu(U)
	\prod_{a=1}^{f}
	\left[
	\sum_{s_a\geq 0}
	w_a^{s_a}\,
	\chi_{\Lambda^{s_a}(\gl_N)}(U)
	\right] \prod_{h=1}^{b}
	\left[
	\sum_{j_h\geq 0}
	z_h^{j_h}\,
	\chi_{\Sym^{j_h}(\gl_N)}(U)
	\right].
\end{align}
The normalization is $\int_{\U(N)}\dd\mu(U)=1$.

For a finite-dimensional representation $R$, the standard symmetric- and exterior-power identities are
\begin{align}
	\label{eq:bosonic-pe}
	\sum_{n=0}^{\infty}x^n\chi_{\Sym^n R}(U)
	&=
	\exp\!\left[
	\sum_{m=1}^{\infty}\frac{x^m}{m}\chi_R(U^m)
	\right]
	=\frac{1}{\det_R(1-xU)},
	\\
	\label{eq:fermionic-pe}
	\sum_{n=0}^{\infty}x^n\chi_{\Lambda^n R}(U)
	&=
	\exp\!\left[
	\sum_{m=1}^{\infty}\frac{(-1)^{m+1}x^m}{m}\chi_R(U^m)
	\right]
	=\det_R(1+xU).
\end{align}
Indeed, an eigenvalue \(\lambda\) of \(U\) on \(R\) contributes \((1-x\lambda)^{-1}\) for bosons and \(1+x\lambda\) for fermions. Multiplying over eigenvalues gives the determinants, and expanding their logarithms gives the exponentials~\cite{fulton2013representation,Benvenuti:2006qr,Feng:2007ur}. Substitution in \eqref{eq:character-projection} yields
\begin{equation}
	\label{eq:compact-MW}
	\boxed{
		H_{b,f}^{(N)}(\zv;\wv)
		=
		\int_{\U(N)}\dd\mu(U)\,
		\frac{
			\displaystyle\prod_{a=1}^{f}
			\det_{\gl_N}\!\left(1+w_a\Ad_U\right)
		}{
			\displaystyle\prod_{h=1}^{b}
			\det_{\gl_N}\!\left(1-z_h\Ad_U\right)
		} .}
\end{equation}
This is the ordinary graded partition function.  An index with an insertion of fermion parity $(-1)^s$ on the sector with $s$ occupied fermion modes would instead replace the fermionic factors $1+w_a\lambda$ by $1-w_a\lambda$.

\subsection{Eigenvalue form of the integrand}

Let the eigenvalues of $U$ be $\epsilon_i$, $i=1,\ldots,N$, with $|\epsilon_i|=1$. The weights of $\gl_N\simeq\C^N\otimes(\C^N)^*$ are $\epsilon_i/\epsilon_j$, hence
\begin{equation}
	\label{eq:adjoint-character}
	\chi_{\gl_N}(U^m)
	=
	\sum_{i,j=1}^{N}\epsilon_i^m\epsilon_j^{-m}
	=
	\Tr(U^m)\Tr(U^{-m}).
\end{equation}
In particular, the zero weight has multiplicity $N$.  Therefore each fermion species contributes
\begin{equation}
	\label{eq:fermion-weight-product}
	\prod_{i,j=1}^{N}
	\left(1+w_a\frac{\epsilon_i}{\epsilon_j}\right)
	=
	(1+w_a)^N
	\prod_{1\leq k<r\leq N}
	\left(1+w_a\frac{\epsilon_r}{\epsilon_k}\right)
	\left(1+w_a\frac{\epsilon_k}{\epsilon_r}\right),
\end{equation}
and each boson species contributes
\begin{equation}
	\label{eq:boson-weight-product}
	\prod_{i,j=1}^{N}
	\frac{1}{1-z_h\epsilon_i/\epsilon_j}
	=
	\frac{1}{(1-z_h)^N}
	\prod_{1\leq k<r\leq N}
	\frac{1}{
		\left(1-z_h\epsilon_r/\epsilon_k\right)
		\left(1-z_h\epsilon_k/\epsilon_r\right)}.
\end{equation}

For a class function \(F(U)\), one unchanged by conjugation and therefore depending only on the eigenvalues, the Weyl integration formula for \(\U(N)\) reads
\begin{equation}
	\label{eq:weyl-integration}
	\int_{\U(N)}\dd\mu(U)\,F(U)
	=
	\frac{1}{N!(2\pi i)^N}
	\oint
	\prod_{j=1}^{N}\frac{\dd\epsilon_j}{\epsilon_j}\,
	\Delta(\bm\epsilon)\,\overline{\Delta(\bm\epsilon)}\,
	F(\bm\epsilon),
\end{equation}
where each contour is the unit circle. The factor \(1/N!\) accounts for permutations of eigenvalues, and the Jacobian is the squared modulus of the Vandermonde determinant \(\Delta\):
\begin{align}
	\label{eq:vandermonde}
	\Delta(\bm\epsilon)
	&=\prod_{k<r}(\epsilon_r-\epsilon_k)
	=\sum_{\sigma\in S_N}\operatorname{sgn}(\sigma)
	\epsilon_{\sigma(1)}^0\epsilon_{\sigma(2)}^1\cdots
	\epsilon_{\sigma(N)}^{N-1},
	\\
	\overline{\Delta(\bm\epsilon)}
	&=\prod_{k<r}(\epsilon_r^{-1}-\epsilon_k^{-1}).
\end{align}
This is the continuous-group counterpart of Molien's formula \cite{molien1897invarianten,Weyl1926Darstellungstheorie,Weyl1939ClassicalGroups,derksen2015computational}. Combining \eqref{eq:fermion-weight-product}\eqref{eq:boson-weight-product}\eqref{eq:weyl-integration} produces
\begin{align}
	\label{eq:eigenvalue-MW}
	H_{b,f}^{(N)}(\zv;\wv)
	={}&
	\frac{1}{N!(2\pi i)^N}
	\oint \prod_{j=1}^{N}\frac{\dd\epsilon_j}{\epsilon_j}\,
	\Delta(\bm\epsilon)\overline{\Delta(\bm\epsilon)}
	\nonumber\\
	&\times
	\prod_{c=1}^{f}
	\left[
	(1+w_c)^N
	\prod_{k<r}
	\left(1+w_c\frac{\epsilon_r}{\epsilon_k}\right)
	\left(1+w_c\frac{\epsilon_k}{\epsilon_r}\right)
	\right]
	\nonumber\\
	&\times
	\prod_{h=1}^{b}
	\left[
	\frac{1}{(1-z_h)^N}
	\prod_{k<r}
	\frac{1}{
		\left(1-z_h\epsilon_r/\epsilon_k\right)
		\left(1-z_h\epsilon_k/\epsilon_r\right)}
	\right].
\end{align}

\subsubsection*{A useful reduction of the Weyl denominator}

The non-Vandermonde part of the integrand in \eqref{eq:eigenvalue-MW}, together with the measure, is symmetric under permutations of the eigenvalues.  Expanding only the first Vandermonde in \eqref{eq:vandermonde}, every permutation term gives the same integral: the sign in the Vandermonde expansion is cancelled by the sign acquired by $\overline\Delta$ under the corresponding relabeling of eigenvalues.  Thus one may use
\begin{equation}
	\label{eq:under-integral-replacement}
	\boxed{
		\Delta(\bm\epsilon)\overline{\Delta(\bm\epsilon)}
		\ \longrightarrow\ 
		N!\left(\prod_{r=1}^{N}\epsilon_r^{r-1}\right)
		\overline{\Delta(\bm\epsilon)}
	}
\end{equation}
\emph{under the symmetric integral}. Equation \eqref{eq:under-integral-replacement} is not a pointwise identity between functions of $\bm\epsilon$.  Its precise meaning is that, for any symmetric function $F(\bm\epsilon)$ for which the integral is defined, we have
\begin{align}
	\label{eq:precise-under-integral}
	&\frac{1}{N!}
	\oint\prod_{j=1}^{N}\frac{\dd\epsilon_j}{2\pi i\epsilon_j}\,
	\Delta\overline\Delta\,F
	\nonumber =
	\oint\prod_{j=1}^{N}\frac{\dd\epsilon_j}{2\pi i\epsilon_j}\,
	\left(\prod_{r=1}^{N}\epsilon_r^{r-1}\right)
	\overline\Delta\,F.
\end{align}
This qualification is important: replacing the Weyl denominator as an ordinary algebraic identity would be incorrect.

\subsection{Cumulative torus variables}

Define new variables by
\begin{equation}
	\label{eq:t-change}
	\epsilon_j=v_1v_2\cdots v_j,
	\qquad j=1,\ldots,N,
\end{equation}
and use the shorthand
\begin{equation}
	\label{eq:tsegment}
	v_{a:r}=\prod_{\ell=a}^{r}v_\ell,
	\qquad 2\leq a\leq r\leq N.
\end{equation}
Then
\begin{equation}
	\frac{\epsilon_r}{\epsilon_k}=v_{k+1:r},
	\qquad 1\leq k<r\leq N.
\end{equation}
The Jacobian matrix is lower triangular:
\begin{equation}
	\frac{\partial\epsilon_i}{\partial v_j}
	=
	\begin{cases}
		\epsilon_i/v_j, & j\leq i,\\
		0, & j>i,
	\end{cases}
\end{equation}
so
\begin{equation}
	\label{eq:jacobian}
	\det\left(\frac{\partial\epsilon_i}{\partial v_j}\right)
	=\prod_{j=1}^{N}\frac{\epsilon_j}{v_j},
	\qquad
	\prod_{j=1}^{N}\frac{\dd\epsilon_j}{\epsilon_j}
	=\prod_{j=1}^{N}\frac{\dd v_j}{v_j}.
\end{equation}

The reduced Weyl factor simplifies without a lengthy determinant calculation.  Indeed,
\begin{align}
	\label{eq:weyl-simplification}
	\left(\prod_{r=1}^{N}\epsilon_r^{r-1}\right)
	\overline\Delta(\bm\epsilon)
	&=
	\left(\prod_{r=1}^{N}\epsilon_r^{r-1}\right)
	\prod_{k<r}
	\epsilon_r^{-1}
	\left(1-\frac{\epsilon_r}{\epsilon_k}\right)
	\nonumber\\
	&=
	\prod_{k<r}
	\left(1-\frac{\epsilon_r}{\epsilon_k}\right)
	=
	\prod_{2\leq a\leq r\leq N}(1-v_{a:r}).
\end{align}
Similarly,
\begin{equation}
	\label{eq:root-pair-change}
	\prod_{k<r}
	\left(1-x\frac{\epsilon_r}{\epsilon_k}\right)
	\left(1-x\frac{\epsilon_k}{\epsilon_r}\right)
	=
	\prod_{2\leq a\leq r\leq N}
	(1-xv_{a:r})(1-xv_{a:r}^{-1}).
\end{equation}

The transformed integrand is independent of $v_1$.  This is expected: conjugation on $\gl_N$ is insensitive to a common multiplication $\epsilon_i\mapsto\lambda\epsilon_i$, so the central $\U(1)$ torus variable decouples.  Its contour integral equals one,
\begin{equation}
	\frac{1}{2\pi i}\oint\frac{\dd v_1}{v_1}=1.
\end{equation}

Combining \eqref{eq:jacobian}, \eqref{eq:weyl-simplification}, and \eqref{eq:root-pair-change} gives the following \((N-1)\)-fold contour integral for the full Hilbert series:
\begin{equation}
	\label{eq:final-MW}
	\boxed{
		\begin{aligned}
			H_{b,f}^{(N)}(\zv;\wv)
			&=
			\frac{
				\displaystyle\prod_{c=1}^{f}(1+w_c)^N
			}{
				\displaystyle\prod_{h=1}^{b}(1-z_h)^N
			}
			\frac{1}{(2\pi i)^{N-1}}
			\oint\prod_{j=2}^{N}\frac{\dd v_j}{v_j}\\[-2pt]
			&\quad\times\prod_{2\leq a\leq r\leq N}
			(1-v_{a:r})
			\frac{
				\displaystyle\prod_{c=1}^{f}
				(1+w_c v_{a:r})(1+w_c v_{a:r}^{-1})
			}{
				\displaystyle\prod_{h=1}^{b}
				(1-z_h v_{a:r})(1-z_h v_{a:r}^{-1})
			} .
		\end{aligned}
	}
\end{equation}
Formula \eqref{eq:final-MW} is the desired multigraded Hilbert series of the invariant superalgebra \eqref{eq:mixed-invariant-algebra}.  For ordinary bosonic matrix invariants, its relation to classical matrix invariant theory is reviewed in, for example, \cite{procesi1976invariant}. The purely fermionic one-matrix model and its trace/Schur bases are discussed in \cite{Berenstein:2019esh}. The mixing fermion-boson system has recently been discussed in \cite{Procesi:2026rnu}.

\subsubsection*{Contour and constant-term prescription}

For an analytic contour interpretation, take
\begin{equation}
	\label{eq:bosonic-domain}
	|z_i|<1,
	\qquad i=1,\ldots,b,
\end{equation}
while all $v_j$ contours are unit circles.  Then a factor $(1-z_i v_{a:r}^{-1})^{-1}$ has its relevant pole inside the product contour, whereas the reciprocal root factor has the corresponding pole outside.  For several variables, the most unambiguous definition is the original product of unit-circle contours inherited from \eqref{eq:weyl-integration}; an iterated residue computation should preserve that choice of contours.

For Hilbert-series purposes, the same answer can be defined formally.  Expand every bosonic denominator in nonnegative powers of the $z_i$ and extract the constant term in each torus variable:
\begin{equation}
	\label{eq:constant-term}
	\frac{1}{2\pi i}\oint\frac{\dd v}{v}\,F(v)
	=\CT_v F(v).
\end{equation}
In a purely fermionic model the integrand is a finite Laurent polynomial, so the contour integral is exactly a finite constant-term extraction.

\subsubsection*{Removing the free fermionic traces}

For each fermion species, the \(N\) diagonal matrix entries have zero torus weight, but only the trace spans a singlet under the full gauge group. Omitting this one mode replaces the fermionic one-particle representation \(\gl_N\) by \(\mathfrak{sl}_N\), whose character is
\begin{equation}
	\chi_{\mathfrak{sl}_N}(U^m)
	=\chi_{\gl_N}(U^m)-1
	=\Tr(U^m)\Tr(U^{-m})-1.
\end{equation}
Thus the only change in the full contour integral \eqref{eq:final-MW} is in its fermionic prefactor:
\begin{equation}
 \widehat H_{b,f}^{(N)}(\zv;\wv)
 =\frac{H_{b,f}^{(N)}(\zv;\wv)}{\prod_{a=1}^{f}(1+w_a)},
 \qquad (1+w_a)^N\longrightarrow(1+w_a)^{N-1}.
 \label{eq:app-reduced-MW}
\end{equation}
The nonzero-root factors and the full bosonic factors \((1-z_i)^{-N}\) are unchanged. If one also imposes \(t_i=0\) for every boson, the series acquires a further factor \(\prod_i(1-z_i)\); that is a different convention and is not denoted by \(\widehat H\).

\subsection{Low-rank checks}

\subsubsection*{General model with \texorpdfstring{$N=1$}{N=1}}

There are no root variables.  Formula \eqref{eq:final-MW} immediately gives
\begin{equation}
	H_{b,f}^{(1)}(\zv;\wv)
	=
	\frac{\prod_{a=1}^{f}(1+w_a)}
	{\prod_{i=1}^{b}(1-z_i)},
\end{equation}
as expected for \(b\) ordinary oscillators and \(f\) Grassmann oscillators. At \(N=1\) each fermion coincides with its trace, so the reduced series is simply \(\widehat H_{b,f}^{(1)}(\zv;\wv)=\prod_i(1-z_i)^{-1}\), independent of \(\wv\).

\subsubsection*{\texorpdfstring{$N=2$}{N=2} with one fermionic matrix}

For $b=0$, $f=1$, and $w_1=w$, \eqref{eq:final-MW} reduces to
\begin{equation}
	H_{0,1}^{(2)}(w)
	=(1+w)^2\CT_t\bigl[(1-t)(1+wt)(1+wt^{-1})\bigr].
\end{equation}
The constant term is $1-w+w^2$, hence
\begin{equation}
	H_{0,1}^{(2)}(w)
	=(1+w)^2(1-w+w^2)
	=1+w+w^3+w^4
	=(1+w)(1+w^3).
\end{equation}
The factors correspond to the exterior generators \(\Tr\psi\) and \(\Tr\psi^3\). Removing the former leaves \(\widehat H_{0,1}^{(2)}(w)=1+w^3\); the cubic trace survives.

\subsubsection*{\texorpdfstring{$N=2$}{N=2} with one bosonic and one fermionic matrix}

For \(b=f=1\), write the fugacities as \(z\) and \(w\). The full contour integral is
\begin{equation}
	\label{eq:N2mixed-integral}
	H_{1,1}^{(2)}(z,w)
	=
	\frac{(1+w)^2}{(1-z)^2}
	\frac{1}{2\pi i}\oint\frac{\dd v}{v}
	\frac{(1-v)(1+wv)(1+wv^{-1})}
	{(1-zv)(1-zv^{-1})}.
\end{equation}
For $|z|<1$, summing the residues inside the unit circle gives
\begin{align}
	H_{1,1}^{(2)}(z,w)
	&=
	\frac{(1+w)^2(1-w+w^2+wz)}{(1-z)^2(1+z)}
	\nonumber\\
	&=
	\frac{
		1+w+w^3+w^4+wz+2w^2z+w^3z
	}{(1-z)(1-z^2)}.
\end{align}
The numerator factors as \((1+w)(1+zw+zw^2+w^3)\). Dividing by \(1+w\) reproduces the reduced series \(\widehat H_{1,1}^{(2)}\) in \eqref{eq:one-one-reduced-HS}, with the same bosonic denominator \((1-z)(1-z^2)\).

\section{Bosonic primary inputs and their certification} \label{app:primaries}
The series \(H_{N,b}(z)=H_{b,0}^{(N)}(z)\) counts invariants of \(b\) full bosonic \(N\times N\) matrices. We specify only the total degree of each primary, not its individual flavor charges. With \(a_d\) primaries of degree \(d\), the quotient dimension fixes their number to \(\sum_d a_d=D=(b-1)N^2+1\) for \(b,N\geq2\). We include all \(b\) linear traces. Choosing the remaining degrees and proving that they admit an \hsop{} are separate problems.

\subsection{Selecting the primary degrees}\label{app:primary-selection}

The numerator \(\mathcal Q_0^{(\boldsymbol a)}(z)=H_{N,b}(z)\prod_d(1-z^d)^{a_d}\) of a bosonic secondary basis must be a polynomial with nonnegative integer coefficients. We check every coefficient for each list in \cref{tab:blueprint-primary-degrees}.\footnote{Nonnegativity at degree \(k\) requires \(a_k\leq [z^k]H_{N,b}(z)\prod_{d<k}(1-z^d)^{a_d}\). For a realized system equality holds precisely when there is no secondary at degree \(k\). We also check the degree \(B_{b,N}\) and the reciprocity \(\mathcal Q_0^{(\boldsymbol a)}(z)=z^{B_{b,N}}\mathcal Q_0^{(\boldsymbol a)}(z^{-1})\).}

The factors in the proposed denominator must account for every pole of the series. A pole of order \(\pi_m\) at a primitive \(m\)-th root of unity requires \(\sum_{m\mid d}a_d\geq \pi_m\)~\cite{dhokovic2007poincare,berele2023denominators}. For every entry in \cref{tab:blueprint-primary-degrees} we read \(\pi_m\) from \(H_{N,b}(z)\) in lowest terms.\footnote{For \(N=6,\ 4\leq b\leq7\) and \(N=7,\ 3\leq b\leq7\), we evaluated the Molien--Weyl formula of appendix~\ref{app:MolienWeyl} by residues. After clearing a common denominator we interpolated over finite fields and recovered the integer coefficients by the Chinese remainder theorem. We checked the result modulo an extra prime and against the character expansion through degree \(30\).} For \(N\leq4\), Berele and Stembridge give explicit denominators for both the invariant ring and the ring of matrix concomitants~\cite{BereleStembridge1999Denominators}.

The number of primaries of degree at most \(k\) cannot exceed the transcendence degree of the algebra generated by traces of words of length at most \(k\)~\cite{procesi1976invariant}.\footnote{Let \(C_b(k)\) count cyclic trace words of lengths \(1\) through \(k\). The cumulative number \(\sum_{d\leq k}a_d\) is bounded above by \(\min\{D,C_b(k)\}\). In all 37 models, trace Jacobians attain this bound at every \(k\) up to saturation. We also found \(D\) algebraically independent traces with the listed degrees in each case. In both tests a nonzero minor modulo \(1\,000\,003\) proves the corresponding lower bound on the rank in characteristic zero. Neither test establishes the null-cone condition.}

Among lists that pass these tests and the null-cone restrictions below, we first minimize the degree product \(\Pi=\prod_d d^{a_d}\). At fixed \((b,N)\) this minimizes the secondary rank whenever the list is realized, since
\[
 \mathcal Q_0^{(\boldsymbol a)}(1)=\Pi\lim_{z\to1}(1-z)^D H_{N,b}(z).
\]
Among ties we maximize the first degree \(j_+>0\) with \([z^{j_+}]\mathcal Q_0^{(\boldsymbol a)}>0\), taking \(j_+=\infty\) for \(\mathcal Q_0^{(\boldsymbol a)}=1\). For a realized system this is the degree of the first nontrivial secondary~\cite{deMelloKochRudraMahu2026Overcrowding}. Among the remaining ties we minimize the numerator degree \(B_{b,N}=\sum_d d\,a_d-bN^2\).

\subsection{The null cone and the existence test}\label{app:primary-existence}

A set of \(D\) homogeneous invariants forms an \hsop{} precisely when its common zero set is the null cone~\cite{derksen2015computational,lopatin2007invariant}. In particular, wherever a positive-degree secondary takes a nonzero value, at least one primary must also be nonzero.

For example, take \(p=x^2\) as the primary in \(\C[x]\). The decomposition \(\C[x]=\C[p]\oplus x\C[p]\) gives the two secondaries \(1\) and \(x\). At the only point where \(p=0\), we have \(x=0\). In the quotient ring \(\C[x]/(x^2)\), however, \([x]\ne 0\) even though \([x]^2=0\). The null-cone condition concerns the values of the operators at points, not their classes modulo the primaries.

To test prescribed degrees we remove the linear traces and work with
\[
 R=\mathbb C[\mathfrak{sl}_N^{\oplus b}]^{PGL_N},\qquad
 \mathcal X=\operatorname{Spec}R,\qquad
 D_{\rm tl}=\dim\mathcal X=(b-1)(N^2-1).
\]
Let \(Z_{\mathcal I}\subset\mathcal X\) be the common zero locus of \emph{all} invariants in the spaces \(R_d\) with \(d\in\mathcal I\). We abbreviate \(Z_{\{2,3\}}\) to \(Z_{2,3}\), and similarly for other sets. The criterion of Dixmier and Kemper~\cite{Dixmier1985Series,Kemper1998Criteria,BrouwerDraismaPopoviciu2015Degrees} states that a general choice realizes the list if and only if
\begin{equation}
 \dim Z_{\mathcal I}\le D_{\rm tl}-\sum_{d\in\mathcal I}a_d
 \qquad\text{for every subset $\mathcal I$ of the nonlinear degrees.}
 \label{eq:primary-dimension-test}
\end{equation}
Each degree enters with its full multiplicity. Necessity follows because the remaining parameters must cut \(Z_{\mathcal I}\) to the vertex. For sufficiency, stratify the punctured quotient by the exact set of degrees whose full spaces vanish. On each stratum, vanishing of every remaining parameter imposes one independent condition on its coefficients. By \eqref{eq:primary-dimension-test} the incidence variety has dimension at most that of the coefficient space. Each nonempty fiber over the coefficients contains a one-dimensional scaling orbit. A general choice therefore avoids all these strata.

To exclude a list it suffices to find a family on which too few primaries survive to cut its quotient image to the vertex.\footnote{We test regular Jordan blocks and selected nonregular block types. On a family where only degrees \(2s,3s,\ldots\) survive, an image of dimension \(r\) requires at least \(r\) primaries in those degrees. If degree \(2s\) supplies at most \(U\) independent directions, at least \(r-U\) must come from degrees \(3s,4s,\ldots\). For example, at \((b,N)=(4,6)\) the block type \((2,2,2)\) gives \(r=27\) and \(U=13\): at least 14 primaries must have even degree six or higher.}

At five colors two families give particularly strong restrictions:
\[
 \sum_{q\ge2}a_{3q}\ge3b-2\quad(b\ge3),\qquad
 \sum_{d\ge6}a_d\ge4b-4\quad(b\ge4).
\]
The first comes from a cyclic grading of block sizes \(1,2,2\) with vanishing cubic traces. For the second take arbitrary combinations of
\[
 J_5,\quad E_{41}-E_{52},\quad E_{31}-E_{42},\quad E_{53}-E_{42},
\]
where \(J_5\) has ones on the first superdiagonal. A closed word of length at most five can contain at most one lower triangular factor. Its trace then vanishes by cancellation. A spanning tuple is irreducible, and conjugation identifies two such tuples only through the normalizer of this space. Its dimension in \(PGL_5\) is four, leaving \(4b-4\) dimensions in the quotient.\footnote{Solving the linear commutator equations gives, modulo scalars, \(\operatorname{diag}(4,3,2,1,0), E_{41}, E_{51}, E_{52}\). The companion calculations give the three-cycle family and the trace ranks for both bounds.}

For two matrices we also use cyclic blocks. Let \(X_1,X_2\) send each of \(m\) blocks to the next, cyclically. Conjugating by successive powers of a primitive \(m\)th root on the blocks scales both matrices by that root. Only degrees divisible by \(m\) survive~\cite{derksen2005universal}. Start in a one-dimensional block. Each word of length \(m\) returns a scalar, giving a tensor \(T\) indexed by words. Traces of length \(m\) are its cyclic sums. Cutting longer closed paths at the starting block expresses their traces as polynomials in \(T\). A nonzero entry gives a word with a nonzero eigenvalue, hence a nonzero power trace. The restricted primaries must therefore cut the tensor family down to \(T=0\).

For \(N=m+2\), \(m=4,5,6\), take block sizes \(1,2,2,1,\ldots,1\). The first three steps give eight arbitrary entries: the outer maps select a row and a column of either middle matrix. Use the same pair of scalars on all remaining steps. For a fixed direction of this pair, at most five cyclic sums need vanish.\footnote{In a flavor basis where the pair is \((1,0)\), all occurrences of \(X_2\) must lie within three consecutive positions. Up to rotation the possibilities are none, one, two adjacent, two separated by one site, or three.} Since nonzero \(T\) determines the direction, varying it gives at least \(8-5+1=4\) dimensions requiring primaries of degrees \(2m,3m,\ldots\). For \(N=8,\ m=5\), use \(1,2,2,2,1\). Grouping the first four letters in pairs gives the product of arbitrary \(4\times2\) and \(2\times4\) matrices. This rank-at-most-two cone has dimension \(12\). At fixed final direction only seven of the eight cyclic words can contribute. Thus at least \(12-7+1=6\) primaries have degrees \(10,15,\ldots\).

At \(N=6\), take a five-cycle with one block of size two and four lines. Its amplitude tensor can be
\[
 T=\lambda(u\otimes v-v\otimes u)\otimes u\otimes v\otimes u ,
\]
where \(u,v\) represent distinct directions in the two-dimensional flavor space, normalized on an affine chart. The first two steps through the double block realize the alternating factor. The strings \(01010\) and \(10010\) are cyclic rotations, so the quintic traces cancel. The last three factors recover both directions, leaving three parameters including the scale. Hence \(\sum_{k\ge2}a_{5k}\ge3\).

For figure~\ref{fig:color-bosons} we also use longer cycles with vanishing one-lap traces. We require each successive matrix flattening of the tensor to have rank at most the corresponding block size. Successive rank factorizations then supply the block maps.\footnote{The companion calculations give lower bounds on the dimensions of these families. In particular, \(\sum_{k\ge2}a_{km}\ge3\) for \(5\le m<N,\ m\ne6\). For \(m\ge7\) the lower bound rises to \(17\) at \(N=m+9\) and to at least \(19\) for \(N\ge m+10\). A three-cycle at seven colors with vanishing cubic and sextic traces also gives \(\sum_{k\ge3}a_{3k}\ge3\) for \(N\ge7\). For several bounds on the same sum we take their maximum.}

\subsection{Degree lists and their status}\label{app:primary-lists}

In \cref{tab:blueprint-primary-degrees}, \textbf{E} denotes an explicit system, \textbf{P} a list realized by a general choice and \textbf{X} a candidate. For an X entry the polynomial numerator is exact, but we do not know whether it counts a secondary basis.

\begin{table}[p]
\centering
\small

\renewcommand{\arraystretch}{0.98}
\setlength{\tabcolsep}{4pt}
\begin{tabular}{@{}rrllrrc@{}}

\toprule
\(b\) & \(N\) & Primary degrees & Degree product \(\Pi\) & \(j_+\) & \(B_{b,N}\) & Status \\
\midrule

2 & 2 & \(1^{2}\,2^{3}\) & \(2^{3}\) & \(\infty\) & 0 & \textbf{E} \\
2 & 3 & \(1^{2}\,2^{3}\,3^{4}\,4\) & \(2^{5}\,3^{4}\) & \(6\) & 6 & \textbf{E} \\
2 & 4 & \(1^{2}\,2^{3}\,3^{4}\,4^{6}\,6^{2}\) & \(2^{17}\,3^{6}\) & \(5\) & 24 & \textbf{E} \\
2 & 5 & \(1^{2}\,2^{3}\,3^{4}\,4^{6}\,5^{6}\,6^{3}\,8\,12\) & \(2^{23}\,3^{8}\,5^{6}\) & \(5\) & 62 & \textbf{P} \\
2 & 6 & \(1^{2}\,2^{3}\,3^{4}\,4^{6}\,5^{6}\,6^{9}\,8^{4}\,10^{3}\) & \(2^{39}\,3^{13}\,5^{9}\) & \(5\) & 118 & \textbf{P} \\
2 & 7 & \(1^{2}\,2^{3}\,3^{4}\,4^{6}\,5^{8}\,6^{9}\,7^{8}\,8^{3}\,10^{4}\,12^{3}\) & \(2^{43}\,3^{16}\,5^{12}\,7^{8}\) & \(6\) & 196 & \textbf{X} \\
2 & 8 & \(1^{2}\,2^{3}\,3^{4}\,4^{6}\,5^{8}\,6^{14}\,7^{6}\,8^{9}\,10^{6}\,12^{4}\,14^{3}\) & \(2^{73}\,3^{22}\,5^{14}\,7^{9}\) & \(7\) & 304 & \textbf{X} \\
\addlinespace
3 & 2 & \(1^{3}\,2^{6}\) & \(2^{6}\) & \(3\) & 3 & \textbf{E} \\
3 & 3 & \(1^{3}\,2^{6}\,3^{7}\,4^{3}\) & \(2^{12}\,3^{7}\) & \(3\) & 21 & \textbf{E} \\
3 & 4 & \(1^{3}\,2^{6}\,3^{11}\,4^{9}\,6^{4}\) & \(2^{28}\,3^{15}\) & \(4\) & 60 & \textbf{P} \\
3 & 5 & \(1^{3}\,2^{6}\,3^{11}\,4^{9}\,5^{11}\,6^{7}\,8^{4}\) & \(2^{43}\,3^{18}\,5^{11}\) & \(4\) & 138 & \textbf{P} \\
3 & 6 & \(1^{3}\,2^{6}\,3^{11}\,4^{24}\,5^{10}\,6^{9}\,8\,10^{4}\,12^{5}\) & \(2^{80}\,3^{25}\,5^{14}\) & \(5\) & 248 & \textbf{X} \\
3 & 7 & \(1^{3}\,2^{6}\,3^{11}\,4^{24}\,5^{14}\,6^{12}\,7^{15}\,10^{5}\,12^{8}\,15\) & \(2^{87}\,3^{32}\,5^{20}\,7^{15}\) & \(5\) & 405 & \textbf{X} \\
\addlinespace
4 & 2 & \(1^{4}\,2^{9}\) & \(2^{9}\) & \(2\) & 6 & \textbf{E} \\
4 & 3 & \(1^{4}\,2^{10}\,3^{9}\,4^{4}\,6\) & \(2^{19}\,3^{10}\) & \(3\) & 37 & \textbf{P} \\
4 & 4 & \(1^{4}\,2^{10}\,3^{16}\,4^{13}\,6^{6}\) & \(2^{42}\,3^{22}\) & \(3\) & 96 & \textbf{P} \\
4 & 5 & \(1^{4}\,2^{10}\,3^{20}\,4^{12}\,5^{16}\,6^{8}\,8^{4}\,12^{2}\) & \(2^{58}\,3^{30}\,5^{16}\) & \(3\) & 216 & \textbf{X} \\
4 & 6 & \(1^{4}\,2^{10}\,3^{24}\,4^{22}\,5^{15}\,6^{19}\,8^{9}\,10^{6}\) & \(2^{106}\,3^{43}\,5^{21}\) & \(4\) & 361 & \textbf{X} \\
4 & 7 & \(1^{4}\,2^{10}\,3^{24}\,4^{28}\,5^{21}\,6^{18}\,7^{22}\,8^{6}\,10^{9}\,12^{6}\) & \(2^{123}\,3^{48}\,5^{30}\,7^{22}\) & \(4\) & 589 & \textbf{X} \\
\addlinespace
5 & 2 & \(1^{5}\,2^{12}\) & \(2^{12}\) & \(2\) & 9 & \textbf{E} \\
5 & 3 & \(1^{5}\,2^{12}\,3^{13}\,4^{7}\) & \(2^{26}\,3^{13}\) & \(2\) & 51 & \textbf{P} \\
5 & 4 & \(1^{5}\,2^{15}\,3^{20}\,4^{17}\,6^{8}\) & \(2^{57}\,3^{28}\) & \(3\) & 131 & \textbf{X} \\
5 & 5 & \(1^{5}\,2^{15}\,3^{27}\,4^{16}\,5^{21}\,6^{9}\,8^{4}\,12^{4}\) & \(2^{76}\,3^{40}\,5^{21}\) & \(3\) & 294 & \textbf{X} \\
5 & 6 & \(1^{5}\,2^{15}\,3^{45}\,4^{24}\,5^{20}\,6^{16}\,8^{3}\,10^{8}\,12^{9}\) & \(2^{114}\,3^{70}\,5^{28}\) & \(4\) & 494 & \textbf{X} \\
5 & 7 & \(1^{5}\,2^{15}\,3^{39}\,4^{32}\,5^{28}\,6^{21}\,7^{29}\,8^{5}\,10^{12}\,12^{11}\) & \(2^{149}\,3^{71}\,5^{40}\,7^{29}\) & \(3\) & 796 & \textbf{X} \\
\addlinespace
6 & 2 & \(1^{6}\,2^{15}\) & \(2^{15}\) & \(2\) & 12 & \textbf{E} \\
6 & 3 & \(1^{6}\,2^{15}\,3^{16}\,4^{9}\) & \(2^{33}\,3^{16}\) & \(2\) & 66 & \textbf{P} \\
6 & 4 & \(1^{6}\,2^{21}\,3^{23}\,4^{21}\,6^{10}\) & \(2^{73}\,3^{33}\) & \(3\) & 165 & \textbf{P} \\
6 & 5 & \(1^{6}\,2^{21}\,3^{33}\,4^{20}\,5^{26}\,6^{10}\,8^{4}\,12^{6}\) & \(2^{95}\,3^{49}\,5^{26}\) & \(3\) & 371 & \textbf{X} \\
6 & 6 & \(1^{6}\,2^{21}\,3^{58}\,4^{30}\,5^{25}\,6^{16}\,10^{10}\,12^{15}\) & \(2^{137}\,3^{89}\,5^{35}\) & \(3\) & 627 & \textbf{X} \\
6 & 7 & \(1^{6}\,2^{21}\,3^{49}\,4^{40}\,5^{35}\,6^{24}\,7^{36}\,8^{4}\,10^{15}\,12^{16}\) & \(2^{184}\,3^{89}\,5^{50}\,7^{36}\) & \(3\) & 1006 & \textbf{X} \\
\addlinespace
7 & 2 & \(1^{7}\,2^{18}\) & \(2^{18}\) & \(2\) & 15 & \textbf{E} \\
7 & 3 & \(1^{7}\,2^{18}\,3^{19}\,4^{11}\) & \(2^{40}\,3^{19}\) & \(2\) & 81 & \textbf{P} \\
7 & 4 & \(1^{7}\,2^{28}\,3^{25}\,4^{25}\,6^{12}\) & \(2^{90}\,3^{37}\) & \(3\) & 198 & \textbf{P} \\
7 & 5 & \(1^{7}\,2^{28}\,3^{37}\,4^{24}\,5^{31}\,6^{12}\,8^{5}\,12^{7}\) & \(2^{117}\,3^{56}\,5^{31}\) & \(3\) & 446 & \textbf{X} \\
7 & 6 & \(1^{7}\,2^{28}\,3^{67}\,4^{36}\,5^{30}\,6^{19}\,10^{12}\,12^{18}\) & \(2^{167}\,3^{104}\,5^{42}\) & \(3\) & 756 & \textbf{X} \\
7 & 7 & \(1^{7}\,2^{28}\,3^{59}\,4^{48}\,5^{42}\,6^{26}\,7^{43}\,8^{2}\,10^{18}\,12^{22}\) & \(2^{218}\,3^{107}\,5^{60}\,7^{43}\) & \(3\) & 1216 & \textbf{X} \\
\bottomrule
\end{tabular}
\caption[Selected bosonic primary degrees]{Bosonic primary degrees. Here \(d^{a_d}\) denotes \(a_d\) primaries of degree \(d\). E marks an explicit construction, P a proof for a general choice and X a candidate. The first positive degree \(j_+\) and the highest degree \(B_{b,N}\) refer to the exact numerator.}\label{tab:blueprint-primary-degrees}
\end{table}

Explicit systems are known for the entries marked E~\cite{teranishi1986ring,teranishi1988hilbert,lopatin2007invariant}. For three \(3\times3\) matrices, Hoge constructs a free basis of rank \(336\)~\cite[corollary~5.2]{hoge2012presentation}. The alternative degrees \(1^3\,2^6\,3^8\,4^2\) supply only two even parameters of degree at least four. The null cone requires three.

For the P entries at four, five and six colors the companion calculations give the bounds in \eqref{eq:primary-dimension-test} and the polynomial checks in Jordan form. For example, after removing the linear traces at four colors the nonlinear degrees are \(2,3,4,6\). Vanishing of the whole degree-four piece forces degree two to vanish, and degree six forces both two and three. It therefore suffices to test the seven sets
\[
 \{2\},\ \{3\},\ \{2,3\},\ \{2,4\},\ \{2,3,4\},\
 \{2,3,6\},\ \{2,3,4,6\}.
\]
At \(b=3\) the corresponding upper bounds on the dimensions are \(24,19,13,15,4,9,0\). The last test alone would not establish existence for the prescribed multiplicities.

For two matrices at six colors, the multiplicities in degrees two, three and four exhaust the single traces in those degrees. We may include all three degrees in every test: after setting the lower degrees to zero, products of traces give no further equations. Among \(5,6,8,10\), vanishing of the degree-ten space forces the quintics to vanish. This leaves twelve tests. The companion calculations verify all twelve, including \(\dim Z_{2,3,4,5,8}\le12\). The resulting rank is \(488\,448\,000\).

At \((b,N)=(3,5)\), the six quadratics and eleven cubics exhaust their respective spaces after the linear traces are removed. It suffices to include both degrees in every test: intersecting with their zero loci lowers dimension by at most the number of equations added. Together with the power relations this leaves twelve tests, all of which hold. The resulting \hsop{} has minimum rank \(1\,373\,398\,026\,370\,560\), including the identity.\footnote{The cycle bounds and the available quadratic and cubic traces give \(\Pi\ge2^{43}3^{18}5^{11}\). At equality only \((a_4,a_6,a_8,a_{12})=(9+h,7-h,4-h,h)\), \(0\le h\le4\), can vary. Each formal numerator has \(j_+=4\) and \(B_{3,5}=138+2h\). Thus the realized list at \(h=0\) wins the last comparison regardless of whether the other ties are realized.}

For comparison, at five colors one can certify the following systems without minimizing the degree product. In addition to the linear traces, their only degrees are
\[
\setlength{\arraycolsep}{5pt}
\begin{array}{c|rrrr|r}
 b & a_2 & a_3 & a_{12} & a_{60} & B_{b,5}\\ \hline
 3 & 6 & 11 & 12 & 19 & 1257\\
 8 & 36 & 0 & 58 & 74 & 5016\\
 14 & 78 & 0 & 94 & 140 & 9348
\end{array}
\]
In the traceless quotient the degree-60 piece vanishes only at the origin, while the zero set of the degree-12 piece has dimension at most \(11b-14=a_{60}\). Thus every sublist containing either degree passes the dimension test. The remaining tests concern just quadratics and cubics.\footnote{The companion calculations prove these bounds by separating nilpotent spans from spans containing a matrix with five distinct eigenvalues. At \(b=3\) the six quadratics and eleven cubics cut out a complete intersection. At \(b=8,14\) the quadratic codimensions follow from counting totally isotropic subspaces for the trace form.} These choices leave \(j_+\) unchanged relative to the selected lists but increase the degree product. In particular, at \(b=8\) this proves existence for the degrees above, not for the smaller product used in section~\ref{subsec:local-law}.

\subsection{Optimal primary degrees at three colors}\label{app:primary-three}

\begin{proposition}\label{prop:three-parameters}
Let \(b\ge4\) and keep the \(b\) linear traces. Among homogeneous systems of parameters for \(b\) complex \(3\times3\) matrices, the following multiplicities minimize \(\Pi\), then maximize \(j_+\), then minimize \(B_{b,3}\). All unlisted nonlinear multiplicities vanish.
\[
 \setlength{\arraycolsep}{5pt}
 \begin{array}{c|rrrr|cc}
     &a_2&a_3&a_4&a_6&j_+&B_{b,3}\\ \hline
 b=4&10&9&4&1&3&37\\
 b\ge5&3b-3&3b-2&2b-3&0&2&15b-24 .
 \end{array}
\]
A general choice of invariants of these degrees gives a system of parameters.
\end{proposition}
\begin{proof}
Here \(D_{\rm tl}=8b-8\). We first bound the number of quadratics, then verify \eqref{eq:primary-dimension-test} and compare the degree products.

\smallskip\noindent\emph{The quadratic obstruction.}
The trace form on \(\mathfrak{sl}_3\) is nondegenerate. Maximal totally isotropic four-planes vary in dimension six, since local graphs over one such plane along an isotropic complement are skew-symmetric \(4\times4\) matrices. For a primitive cube root \(\zeta\), one example is
\[
 W_0=\langle \operatorname{diag}(1,\zeta,\zeta^2), E_{12},E_{23},E_{31}\rangle .
\]
The diagonal member has distinct eigenvalues and the arrows form a directed cycle. Hence an ordered tuple spanning \(W_0\) is irreducible. Such irreducible spanning tuples form a nonempty open subset of the incidence family over the component containing \(W_0\). A spanning tuple determines its plane. All quadratic invariants vanish, since the pair traces span \(R_2\). Irreducible tuples have closed orbits of dimension eight, so
\[
               \dim Z_2\ge 6+4b-8=4b-2,
               \qquad a_2\le4b-6 .
\]
For \(b=5,6,7\) this rules out taking all \(15,21,28\) quadratic traces as parameters, respectively, even when their differentials are independent.

\smallskip\noindent\emph{Dimension tests for existence.}
The second column bounds the dimension of each zero locus. The last two give the dimensions allowed by the proposed multiplicities. The listed tests cover every subset. Indeed \(R_4\) contains every square from \(R_2\), and \(R_6\) contains every cube from \(R_2\) and every square from \(R_3\).
\[
 \setlength{\arraycolsep}{5pt}
\begin{array}{c|c|cc}
 \mathcal I&\text{upper bound}& b\ge5& b=4\\ \hline
 \{2\}&4b-2&5b-5&14\\
 \{3\}&\max(4b-3,3b+3)&5b-6&15\\
 \{2,3\}&2b-3&2b-3&5\\
 \{2,4\}&3b-2&3b-2&10\\
 \{2,3,4\}&0&0&1\\
 \{2,3,6\}&0&\text{--}&4\\
 \{2,3,4,6\}&0&\text{--}&0
 \end{array}
\]
Write \(W=\langle Y_1,\ldots,Y_b\rangle\). For \(d\in \mathcal I\) every trace of a product of \(d\) members of \(W\) vanishes by multilinearity. On \(Z_{2,3}\), Cayley--Hamilton makes every member nilpotent. If every rank is at most one, all matrices share an image line or a kernel plane, unless they are all zero. Indeed two rank-one tensors with independent left and right factors have a rank-two sum. If two left factors are independent, their right factors are proportional and comparison with both forces this on the entire family. Nilpotence then kills every product of two members.

Otherwise put \(J=E_{12}+E_{23}\) in \(W\) by conjugation. For \(Y\in W\), the vanishing of \(\operatorname{Tr}(JY)\), \(\operatorname{Tr}(J^2Y)\) and \(\operatorname{Tr}(JY^2)\) gives \(Y_{31}=0\), \(Y_{21}=-Y_{32}=v\) and \(v(Y_{11}-Y_{33})=0\). If \(v\) vanishes identically the span is strictly upper triangular. Otherwise in the polynomial ring on \(W\), the square trace and determinant yield
\[
 Y=\begin{pmatrix}a&p&q\\ v&-2a&r\\0&-v&a\end{pmatrix},
 \qquad v(r-p)=3a^2,\qquad qv^2=a^3 .
\]
The linear form \(v\) divides \(a^2\), so \(a=\lambda v\) with constant \(\lambda\). For \(F_0=E_{21}-E_{32}\), substitution gives
\(Y=pJ+v(e^{\lambda J}F_0e^{-\lambda J}+\tfrac32\lambda^2J)\).
The only remaining plane up to conjugacy is \(P=\langle J,F_0\rangle\).

Conjugation by the one-parameter groups generated by \(E_{13},E_{31}\) induces both elementary shears on \(P\), hence \(SL_2\). Spanning tuples in \(P^b\) therefore have quotient image of dimension at most \(2b-3\). Equality holds. Quadratic and cubic traces vanish on \(P\), and for \(Y_i=x_iJ+y_iF_0\) one has
\(\operatorname{Tr}(Y_i^2Y_j^2)=-(x_i y_j-y_i x_j)^2\).
The minors determine the spanning array up to \(SL_2\) and squaring has finite fibers. Finally \(\operatorname{Tr}(J^2F_0^2)=\operatorname{Tr}(J^2F_0^2JF_0)=-1\). Either a quartic or a sextic test therefore excludes the spanning plane. This proves all the tests containing 2 and 3.

\smallskip\noindent\emph{The remaining tests.}
Each quotient point has a closed representative. A reducible one has block form \(2+1\). Its two-dimensional blocks determine the scalars by tracelessness. The quotient of \(b\) such blocks has dimension \(4b-3\). If quadratics vanish, their span is isotropic for the nondegenerate form
\(\operatorname{Tr}(AB)+\operatorname{Tr}(A)\operatorname{Tr}(B)\) on \(\mathfrak{gl}_2\). Isotropic two-planes vary in dimension one, giving at most \(2b+1\) parameters even before quotienting. For irreducible tuples in \(Z_2\), containment in a maximal isotropic four-plane gives the matching upper bound \(6+4b-8=4b-2\).

In the two remaining tests on irreducible tuples, we can take a member with nonzero square trace or determinant as the first matrix whenever one exists. A nonzero polynomial of degree at most three in the mixing coefficients is detected on \(\{0,1,2,3\}^b\), so finitely many fixed changes of flavor suffice. After making this member a scalar multiple of a fixed regular diagonal matrix \(H\), its scale adds one dimension and quotienting by its residual torus removes two.

On \(Z_3\) we may assume the first square trace is nonzero, since \(Z_{2,3}\) has been treated. Its determinant vanishes, so take \(H=\operatorname{diag}(1,-1,0)\). From \(\operatorname{Tr}Y=\operatorname{Tr}(H^2Y)=0\) we have \(W=\mathbb C H\oplus U\) with \(U\) off-diagonal. On the six-dimensional off-diagonal space, \(\omega(B,C)=\operatorname{Tr}(H[B,C])\) pairs opposite matrix units nondegenerately. Cubic vanishing makes \(U\) isotropic. For \(k=\dim U=1,2\), the space of choices has dimension at most \(5,7\) respectively, since isotropy cuts the Grassmannian of two-planes by one nontrivial equation. Allowing \(b-1\) more matrices in \(W\) gives at most \(2b+2,3b+3\) quotient dimensions.

For \(k=3\), \(U\) is Lagrangian. Define \(T\) by
\[
 \omega(TB,C)=\operatorname{Tr}\bigl(H(BC+CB)\bigr),\qquad
 T E_{ij}=\frac{h_i+h_j}{h_i-h_j}E_{ij},\qquad H=\operatorname{diag}(h_i).
\]
Cubic vanishing gives \(TU\subset U^{\perp_\omega}=U\). The zero eigenspace of \(T\) is a symplectic plane. Its other two eigenspaces, of eigenvalues \(1,-1\), are mutually dual isotropic planes. Since \(U\) splits into these eigenspaces and is maximal isotropic, it consists of a line in the zero eigenspace and a subspace of the positive eigenspace together with its annihilator in the negative one. These choices have at most two parameters in total. This gives the bound \(1+2+4(b-1)-2=4b-3\).

On \(Z_{2,4}\) an entirely nilpotent span maps to the vertex. Indeed the three pencil equations used above follow by polarizing the square and cubic traces of a nilpotent linear combination, and the exceptional plane fails the quartic test. Otherwise take \(H=\operatorname{diag}(1,\zeta,\zeta^2)\), since the first determinant can be taken nonzero and the square trace vanishes. Again \(W=\mathbb C H\oplus U\) by \(\operatorname{Tr}Y=\operatorname{Tr}(HY)=0\). For \(B\in U\), the three products \(p_{ij}=B_{ij}B_{ji}\), \(ij=12,23,31\), satisfy
\[
 \sum p_{ij}=\sum(h_i^2+h_j^2)p_{ij}=0
\]
by the two vanishing traces of \(B^2,H^2B^2\). The weights in the second sum are distinct. Thus the products lie on a fixed line whose direction has all coordinates nonzero.

If the products are nonzero polynomials, unique factorization forces each of the six entry forms on \(U\) to be proportional to a factor of \(p_{12}\). Hence \(k\le2\). For \(k=2\) the entries \(B_{12},B_{21}\) are independent coordinates and each other pair allows only one rescaling and a discrete interchange. Thus \(U\) varies in dimension at most two. If all products vanish identically, the support has at most one arrow per unordered pair. Acyclic support implies reducibility. For an oriented triangle \(U\) cannot be the entire three-space, since a quartic such as \(\operatorname{Tr}(HE_{12}E_{23}E_{31})\) is nonzero. Two-planes there again vary in dimension two. We obtain \(1+2+3(b-1)-2=3b-2\) for \(k=2\) and at most \(1+5+2(b-1)-2=2b+2\) for \(k=1\). This finishes the existence proof.

\smallskip\noindent\emph{Optimality.}
Let \(m\) count the nonlinear degrees divisible by three and \(l\) those at least four. On the directed triangle \(\langle E_{12},E_{23},E_{31}\rangle\), conjugation realizes scaling by \(\zeta\), so only multiples of three survive. The determinant of a linear combination is a product of three linear forms in the flavor variables. Factorization recovers these forms up to permutations and two independent rescalings. The quotient image thus has dimension at least \(3b-2\) and \(m\ge3b-2\). The nilpotent plane similarly forces \(l\ge2b-3\). Every nonlinear degree obeys
\[
 d\ge 2(3/2)^{\mathbf{1}_{3\mid d}}2^{\mathbf{1}_{d\ge4}},
 \qquad
 \Pi\ge 2^{D_{\rm tl}+2b-3}(3/2)^{3b-2}=2^{7b-9}3^{3b-2}.
\]
The displayed systems attain this bound. Equality permits only \(2,3,4,6\) and forces equality in both count bounds. With \(u=a_6\) and the quadratic obstruction, this yields
\[
 (a_2,a_3,a_4,a_6)=(3b-3+u,3b-2-u,2b-3-u,u),\quad
 0\le u\le b-3 .
\]
For \(b\ge5\), \(\binom{b+1}{2}>4b-6\) forces \(j_+=2\). Minimizing \(B_{b,3}=15b-24+u\) then selects \(u=0\). At \(b=4\), \(u=1\) exhausts all ten quadratics. The symmetric cubic traces alone span dimension \(\binom{6}{3}=20\), by polarizing the nonzero cubic on a single traceless matrix. Thus the nine cubic parameters leave \(j_+=3\), achieving the latest onset.
\end{proof}

\subsection{Fixed rank and many bosonic species}\label{app:primary-many}

At fixed \(N=3,4,5\) the selected multiplicities become linear in \(b\). In each range shown below a general choice of primaries realizes the stated degrees:
\begin{equation}
\setlength{\arraycolsep}{5pt}
\begin{array}{cclc}
N & b & \text{Primary degrees} & B_{b,N}\\ \hline
3 & \geq 5  & 1^b\,2^{3b-3}\,3^{3b-2}\,4^{2b-3} & 15b-24\\
4 & \geq 11 & 1^b\,2^{6b-7}\,3^{3b-3}\,4^{4b-3}\,6^{2b-2} & 34b-47\\
 5 & \geq 14 & 1^b\,2^{6b-6}\,3^{5b-6}\,4^{4b-4}\,5^{5b-4}\,6^{2b-2}\,8^{b-2}\,12^b & 76b-94
\end{array}
\label{eq:primary-many-species}
\end{equation}
The three-color result follows from proposition~\ref{prop:three-parameters}. At four colors the dimension argument applies for \(b\ge6\), but the multiplicities take the form above only from \(b=11\) onwards. By the Cohen--Macaulay property, all three rows give bosonic numerators with nonnegative integer coefficients throughout the indicated ranges.

\begin{proposition}\label{prop:five-parameters}
For \(N=5\) and every \(b\ge14\), the last row of \eqref{eq:primary-many-species} minimizes the secondary rank among homogeneous systems containing the linear traces. With the two tie breakers of appendix~\ref{app:primary-selection}, its multiplicities are unique. They give
\[
 \Pi=2^{21b-22}3^{8b-8}5^{5b-4},\qquad j_+=2,\qquad B_{b,5}=76b-94 .
\]
\end{proposition}

\begin{proof}
\emph{Degree product.}
Cyclic blocks of sizes \((1,2,2)\), \((1,1,1,2)\) and \((1,1,1,1,1)\) force at least \(8b-8,6b-6,5b-4\) degrees divisible by three, four and five, respectively.\footnote{The allowed arrows give \(8,6,5\) entries per matrix. The changes of basis within the blocks have dimensions \(8,6,4\) modulo scalars. A generic tuple is irreducible, so its cyclic grading operator is unique up to a scalar by Schur's lemma.} At least \(4b-4\) degrees are at least six by the four-dimensional span in appendix~\ref{app:primary-existence}. Multiplying
\[
 d\ \ge\ 2(3/2)^{\mathbf 1_{3\mid d}}\,2^{\mathbf 1_{4\mid d}}\,
 (5/2)^{\mathbf 1_{5\mid d}}\,2^{\mathbf 1_{d\ge6}}
\]
over the \(24(b-1)\) nonlinear degrees gives the claimed product as a lower bound. The proposed list attains it.

The trace form on traceless matrices gives \(a_2\le12b-66<\binom{b+1}{2}\), so \(j_+=2\) for every such system.\footnote{As at three colors, a maximal isotropic plane in \(\mathfrak{sl}_5\) can contain a regular diagonal matrix of fifth roots of unity and the cyclic shift. These twelve-planes vary in dimension \(66\), and an open set of spanning tuples is irreducible. Thus \(\dim Z_2\ge12b+66-24\).} Minimizing \(B_{b,5}\) then fixes the multiplicities.\footnote{At equality only \(2,3,4,5,6,8,10,12,15,20\) can occur and the four count bounds are saturated. Write \(V_m=\sum_{q\ge2}a_{mq}\). Up to a constant fixed by the saturated bounds, the degree sum is \(3V_3+4V_4+5V_5+a_{15}+4a_{20}\). The three-cycle family gives \(V_3\ge3b-2\), and the plane spanned by \(J_5,E_{41}-E_{52}\) gives \(V_4\ge2b-2\): only multiples of four survive, all quartics vanish and the projective normalizer has dimension two. The list attains both bounds with \(V_5=0\). These equalities fix all counts, in particular \(a_{12}=V_3+V_4-(4b-4)=b\).}

\smallskip\noindent\emph{Existence.}
The nonlinear degrees are \(2,3,4,5,6,8,12\). If \(d\mid e\), vanishing of \(R_e\) implies vanishing of \(R_d\) by taking powers. Adjoining all such divisors in the support leaves 25 nonempty sets to test in \eqref{eq:primary-dimension-test}. The companion calculations prove all 25 bounds at \(b=14\).\footnote{The file \texttt{five\_ledger.md} lists the bounds and links each to its proof and verification scripts. The calculations use the spaces spanned by the matrices, separating nilpotent spans from those containing a nonnilpotent member.} To extend them to larger \(b\), we count how many parameters each additional matrix can contribute.

Fix a closed representative and let \(s\) be the dimension of the span of its matrices. For fixed \(s\), each additional matrix adds exactly \(s\) dimensions to the corresponding stratum of \(Z_{\mathcal I}\). Indeed one can choose a basis among the matrices. The coefficients of any further linear combination are free, unchanged by conjugation and determined by the tuple. Taking linear combinations preserves both the vanishing of the full pieces and, when the span is unchanged, the closed-orbit condition.

For sets containing 2 the span is totally isotropic, so \(s\le12\). Six bounds that require a smaller slope are
\[
\setlength{\arraycolsep}{5pt}
\begin{array}{c|r@{\qquad}c|r}
 \mathcal I & \dim Z_{\mathcal I}\ \text{at most} &
 \mathcal I & \dim Z_{\mathcal I}\ \text{at most}\\ \hline
 \{2,3,4\}&9b-8 & \{2,4,5\}&9b-10\\
 \{2,3,5\}&8b-8 & \{2,4,5,8\}&8b-8\\
 \{2,3,6\}&11b-10 & \{2,3,5,6\}&6b-6
\end{array}
\]
For each entry \(ub+c\), the bound at 14 already forces \(s\le u\). A nonzero closed tuple in \(Z_2\) has a member of its span with conjugacy orbit of dimension at least 14.\footnote{A nonnilpotent traceless matrix of zero square trace has at least three distinct eigenvalues. A nilpotent of index at least three also has centralizer dimension at most eleven in \(\mathfrak{gl}_5\). If all squares vanish, the matrices anticommute and generate a nilpotent algebra without identity, giving only the vertex in the quotient.} Vary this member over its orbit and take thirteen further matrices in the conjugate span, requiring the tuple to span it. The quotient loses at most 24 dimensions. If \(s\ge u+1\), the dimension at 14 is therefore at least
\[
 14+13s-24\ \ge\ 13(u+1)-10\ >\ 14u+c ,
\]
a contradiction. Since \(s\le12\), every such span already occurs at 14. The six bounds follow for all larger \(b\).

The bound \(s\le12\) suffices for \(Z_2,Z_{2,3},Z_{2,4},Z_{2,5}\) and \(Z_{2,4,8}\). For \(Z_{3,5}\) the span has dimension at most 14, giving the required \(14b-14\) bound from its value at 14.\footnote{Degenerate the span by diagonal conjugation with distinct nonzero weight differences. The limit consists of coordinate arrows and a diagonal subspace. The cubic and quintic traces restrict the diagonal spectra to permutations of \((0,u,-u,v,-v)\). The arrows have no directed triangle. If there are \(e\) arrows, summing the bound of four arrows per triple over triples through a vertex of total degree \(d\) gives \(e+2d\le24\). Thus \(e\ge13\) would force every \(d\le5\), contradicting \(2e\ge26\).} For the remaining sets the companion calculations give bounds directly as functions of \(b\). This proves \eqref{eq:primary-dimension-test} throughout the stated range.
\end{proof}

At \(b=14\) the five-color system has \(B_{14,5}=970\) and
\[
 (a_1,a_2,a_3,a_4,a_5,a_6,a_8,a_{12})=(14,78,64,52,66,26,12,14).
\]
The proof gives a sufficient threshold, not necessarily the smallest one. The list used at \(b=8\) in section~\ref{subsec:local-law} remains a candidate.

\subsection{Large rank at fixed bosonic flavor number}
\label{app:primary-large-rank}

We now fix \(b\ge2\) and let \(N\) grow. We prove the estimates for \(\Pi\) and \(B_{b,N}\) used in theorem~\ref{thm:color-statistics}, with the three choices made in the order specified in appendix~\ref{app:primary-selection}. The key point is that for sufficiently high degrees the null-cone test reduces to a divisibility condition. This lets us count the prime factors required by the cyclic color configurations of section~\ref{subsubsec:color-divisibility} and then distribute them among the primaries.

\paragraph*{Completing a system of parameters.}
After removing the linear traces, we work on the quotient \(\mathcal X\) of dimension \(D_{\rm tl}\) introduced in appendix~\ref{app:primary-existence}. Let \(u_m=\dim\mathcal X^{\mu_m}\), where \(\mu_m\) acts by scaling all matrices by \(m\)-th roots of unity. In particular \(u_1=D_{\rm tl}\). These dimensions are the exponents in the universal Hilbert denominator~\cite[theorem~1.10 and lemma~2.2]{derksen2005universal}. The ordinary pole orders satisfy \(\pi_m\le u_m\). On this fixed locus the parameters of degree divisible by \(m\) must cut the dimension down to zero. Thus, writing \(a_d\) for the multiplicities, we have
\begin{equation}
 T_m:=\sum_{m\mid d,\,d>1}a_d\ge u_m,\qquad
 \log\Pi=\sum_{p,a}T_{p^a}\log p\ge
 S_N:=\sum_{p^a\le N}u_{p^a}\log p ,
 \label{eq:color-valuation}
\end{equation}
where \(p\) is prime and \(a\ge1\). For \(m>1\) the scalar traces vanish on the fixed locus, so the lower bound on \(\Pi\) also holds if they are not chosen as parameters.

At a nonzero point \(x\) of \(\mathcal X\), let \(g\) be the greatest common divisor of the degrees of the homogeneous generators nonzero at \(x\). The scaling stabilizer is \(\mu_g\). At any point fixed by \(\mu_m\) the unique closed orbit over it is preserved by scaling by a primitive root \(\zeta\)~\cite{derksen2015computational}. Thus \(A X_i A^{-1}=\zeta X_i\) on a representative, for one invertible \(A\). Each \(X_i\) maps the generalized eigenspace at \(\lambda\) to that at \(\zeta\lambda\). Grouping these spaces by their position on each orbit of eigenvalues gives \(m\) cyclic blocks. If \(m>N\), a block is missing and every long word vanishes. All words of positive length are then nilpotent, so the quotient point is zero. This proves \(g\le N\) and \(u_m=0\) for \(m>N\).

For \(d\ge N^4\) there exists a member of \(R_d\) nonzero at \(x\) precisely when \(g\mid d\). Indeed choose generators of degree at most \(N^2\)~\cite{procesi1976invariant,razmyslov1974trace} and divide the nonvanishing degrees by \(g\). The resulting integers have gcd one. Their nonnegative sums reach every residue modulo the smallest one. A shortest sum for a residue has fewer terms than the modulus, since a repeated partial residue would allow a deletion. Its value is at most \(N^4/g^2\le d/g\). Adding copies of the smallest integer reaches \(d/g\) exactly.

Fix \(D_{\rm tl}-H\) nonlinear parameters and write \(Y\subset\mathcal X\) for their common zero set. The remaining degrees \(e_1,\ldots,e_H\), all at least \(N^4\), admit a completion to an \hsop{} if and only if
\begin{equation}
 \#\{i:m\mid e_i\}\ge\dim(Y\cap\mathcal X^{\mu_m})
 \qquad (1\le m\le N).
 \label{eq:color-completion}
\end{equation}
Necessity holds at every degree by the height theorem. For sufficiency, stratify \(Y\setminus\{0\}\) by \(g=m\). The preceding argument identifies the degrees whose full spaces are nonzero at a point of this stratum: they are exactly the \(e_i\) divisible by \(m\). Their number is at least the dimension of the stratum by \eqref{eq:color-completion}. Applying the incidence argument of \eqref{eq:primary-dimension-test} to the remaining coefficients on each stratum shows that a general choice has no common zero there. The completed system therefore cuts out the null cone.

\paragraph*{Dimensions of the cyclic fixed loci.}
Write
\[
 \rho=\frac{b-1}{4b},\qquad C=(b-1)\rho=\frac{(b-1)^2}{4b}.
\]
For \(m/N\) bounded away from zero and one we will find \(u_m\sim C(N-m)^2\). To see where it comes from, use matrices on a cycle to read the entries of a set of smaller matrices, one entry per word.
For \(2\lceil\log_b N\rceil+1\le m\le N\) set \(h=\lfloor (b-1)(N-m)/(2b)\rfloor\). Then
\begin{equation}\label{eq:primary-circuit}
 u_m\ge b h^2\ge C(N-m)^2-O_b(N).
\end{equation}
The case \(h=0\) is immediate. Otherwise use \(m\) cyclic blocks and label \(h\) columns by \(0,\ldots,h-1\) in \(\ell=\lceil\log_b h\rceil\) base-\(b\) digits. Starting in a one-dimensional block, each of the first \(\ell\) steps appends the digit specified by the matrix label, sending unused prefixes to zero. The next step uses one of \(b\) arbitrary \(h\times h\) matrices. The transposed prefix maps in reverse order select a row. On the remaining one-dimensional steps only the first label acts, by \(1\). The number of colors is
\[
 m+2\sum_{i=0}^{\ell-1}\big(\lceil h/b^i\rceil-1\big)
 \le m+\frac{2bh}{b-1}\le N .
\]
Pad by zero blocks. The quotient image is fixed by \(\mu_m\). Each central entry occurs as the eigenvalue on the initial line of a word of length \(m\). If the quotient point is zero then every power trace of that word vanishes, hence the entry is zero. Thus the fiber over the vertex in this \(bh^2\)-dimensional family is a single point. The fiber dimension theorem proves \eqref{eq:primary-circuit}.

For \(2\le r\le N^{1/3}\) we will also need
\begin{equation}\label{eq:color-small}
 u_r\ge \rho D_{\rm tl}-O_b(N^{4/3}),\qquad
 u_r\ge D_{\rm tl}/r-O_b(N).
\end{equation}
For the first bound apply \eqref{eq:primary-circuit} to the smallest multiple of \(r\) in its range, using \(u_r\ge u_m\) when \(r\mid m\). For the second bound take \(r\) equal blocks of size \(t=\lfloor N/r\rfloor\). A generic tuple on these blocks has no common proper nonzero invariant subspace, even after forgetting the grading. Indeed, take \(X_1\) to be the cyclic shift and \(X_2=X_1\operatorname{diag}(A_0,\ldots,A_{r-1})\), with \(A_0\) diagonal with distinct entries, all other spectra disjoint from its spectrum, and all entries of \(A_1\) nonzero. Polynomials in \(X_1^{-1}X_2\) give the coordinate projections on block zero. Conjugating by the shift makes \(A_1\) available there, yielding all matrix units; shifts give the rest. Simplicity is open, and simple tuples have closed orbits~\cite{le1990semisimple}. Two conjugate simple tuples have grading operators agreeing up to a scalar after conjugation, by Schur's lemma. Thus only block changes of basis and finitely many shifts identify them. Padding by zeros retains the simple summand. The image has dimension \(brt^2-(rt^2-1)\), as claimed.

The grading above reduces the problem to a cycle with \(b\) arrows per step. Each tuple has a filtration by invariant graded subspaces whose successive quotients are simple, i.e., admit no proper nonzero graded submodule. Passing to their direct sum preserves all word traces, hence the quotient point. Apart from zero-arrow vertex simples, each graded simple has positive dimensions \(v_i\) on the entire cycle. On each step the maps have zero common kernel and their images span the target; otherwise there is a proper nonzero graded submodule. Consequently
\[
 v_{i+1}\le b v_i,\qquad v_i\le b v_{i+1}.
\]
By Schur's lemma the block change-of-basis orbit has dimension \(\sum v_i^2-1\). A simple with \(n=\sum v_i\) thus contributes at most
\begin{equation}
 1+Q(v),\qquad Q(v)=b\sum_i v_i v_{i+1}-\sum_i v_i^2.
 \label{eq:color-cycle-form}
\end{equation}
There are finitely many dimension patterns, so it suffices to bound sums of these contributions with total size at most \(N\).

\begin{lemma}\label{lem:color-upper}
Uniformly for \(2\le m\le N\),
\begin{equation}\label{eq:color-upper}
 u_m\le C(N-m)^2+O_b\big(N\log(2N)+N^2 b^{-m/2}\big).
\end{equation}
\end{lemma}
\begin{proof}
Cut the cycle at a minimum \(w\) and direct both paths from that minimum toward a maximum \(M\), choosing distinct vertices even in the constant case. For an oriented step write \(x\to y\) for its endpoint dimensions. The two paths use \(m\) edges in all. Summing \(y(bx-y)\) and counting the minimum and maximum twice at their respective ends gives
\begin{align}
 Q(v)&=(b-1)Mn-bM^2+(b+1)Mw-w^2-E,\label{eq:color-identity}\\
 E&=\sum_{x\to y}(M-y)(bx-y)\ge0.\nonumber
\end{align}

For \(z=y/x\in[1,b]\), concavity gives \(b-z\ge (b-1)(1-\log_b z)\). For \(z<1\) use \(b/z-1\ge (b-1)(1-\log_b z)\), by \(\log(1/z)\le 1/z-1\) and \(b\log b\ge b-1\). Since \(x,y\ge w\), both cases imply
\[
 bx-y\ge w(b-1)\big(1-\log_b(y/x)\big).
\]
Now \(\sum\log_b(y/x)=2\log_b(M/w)\), \(\sum y=n+M-w\) and \(\sum y\log(y/x)\ge\sum(y-x)=2(M-w)\). Hence
\begin{equation}\label{eq:color-loss}
 E\ge (b-1)w A,\qquad
 A=M\big(m-2\log_b(M/w)\big)-n-M+w .
\end{equation}
Since \(E\ge0\), we may replace \(w\) in front of \(A\) by \(1\). The resulting bound supplies \((b-1)Mm-O_b(n\log(2n))\). We explain why the extra term \((b+1)Mw\) in \eqref{eq:color-identity} does not spoil this estimate.

If \(m>n/2\), then \(w<2\) and the term costs \(O_b(n)\). If \(m\le n/2\) and \(M\le\rho n/4\), we already have \(Q\le(b-1)Mn\le C(n-m)^2\) by \(2v_iv_{i+1}\le v_i^2+v_{i+1}^2\). In the remaining case \(n/M<4/\rho\). Choose \(K_b=4/\rho+1+(b+1)/(b-1)\). If \(m\ge 2\log_b(M/w)+K_b\), then \((b-1)A\ge(b+1)M\), so the extra factor \(w-1\) in \eqref{eq:color-loss} absorbs \((b+1)M(w-1)\). In the opposite case \(w\le M b^{(K_b-m)/2}\). Thus, except for the case already settled,
\[
 Q(v)\le (b-1)M(n-m)-bM^2
       +O_b\big(n\log(2n)+n^2 b^{-m/2}\big).
\]
The quadratic in \(M\) is at most \(C(n-m)^2\). Sum over full-support simples: if there is at least one, \(\sum (n_i-m)^2\le (N-m)^2\). The constants in \(1+Q(v)\) sum to at most \(N\) and vertex simples contribute no parameters. This proves \eqref{eq:color-upper}.
\end{proof}

\paragraph*{The minimum degree product.}
To see how the selection rules accumulate, weight each prime power \(m=p^a\) by \(\Lambda(m)=\log p\) and set \(\Lambda(m)=0\) otherwise. Equations \eqref{eq:primary-circuit} and \eqref{eq:color-upper} give
\begin{equation}\label{eq:color-smoothed}
 S_N=C\sum_{m\le N}\Lambda(m)(N-m)^2+O_b(N^2\log N)
     =\frac C3 N^3+o(N^3).
\end{equation}
Indeed the omitted \(m=O_b(\log N)\) in the lower estimate have total weight \(O_b(\log N)\), and \(\sum_m\Lambda(m)b^{-m/2}<\infty\). For the last equality we used \(\int_0^1(1-x)^2\,dx=1/3\). Higher prime powers contribute only \(O(\sqrt N\log N)\) to the sum of the weights. For any fixed piecewise smooth function \(h\) of bounded variation the prime number theorem and partial summation~\cite{apostol1976analytic} give
\begin{equation}\label{eq:color-pnt}
 \sum_{p\le N}h(p/N)\log p=N\int_0^1 h(x)\,dx+o(N).
\end{equation}

\begin{proposition}\label{prop:color-minproduct}
For fixed \(b\) and all sufficiently large \(N\),
\[
 \boxed{\displaystyle \Pi_{\min}=\exp S_N=\prod_{p^a\le N}p^{u_{p^a}}.}
\]
In every minimizing system \(T_{p^a}=u_{p^a}\) for all prime powers, including those above \(N\). In particular every degree divides \(\operatorname{lcm}(1,\dots,N)\).
\end{proposition}
\begin{proof}
Begin with \(D_{\rm tl}\) positions of value one. For every \(p\le N/2\) and every \(p^a\le N\), multiply the first \(u_{p^a}\) positions by \(p\). For a given prime, the prefixes are nested because \(u_{p^{a+1}}\le u_{p^a}\). For any \(m>1\) made of such primes the number of multiples of \(m\) is at least \(\min_{p^a\mid m} u_{p^a}\ge u_m\). Here and below the minimum is over prime powers dividing \(m\).

A prime \(p>N/2\) has no other multiple up to \(N\). Assign its \(u_p\) copies to the positions with the smallest sum of logs of the primes already assigned in this range, one copy per position. Adding \(\log p\) to these sums keeps their spread at most \(\log N\): the order within each group is unchanged, and a reversed pair differs by at most the increment. By \eqref{eq:primary-circuit} and \eqref{eq:color-pnt} the mean over positions from these primes alone is at least
\[
 \left(\rho\int_{1/2}^1(1-x)^2\,dx-o(1)\right)N
 =(\rho/24-o(1))N.
\]
Thus all degrees exceed \(N^4\) for large \(N\). We have met \eqref{eq:color-completion} with \(Y=\mathcal X\) and used exactly the factors of \(\exp S_N\). Equality in \eqref{eq:color-valuation} now proves all the claims.
\end{proof}

Together with \eqref{eq:color-smoothed} this proves the first limit in \eqref{eq:primary-color-product}. For any \hsop{} containing the linear traces, the arithmetic--geometric mean inequality and \eqref{eq:charge-seed-partner} give a finite-\(N\) bound
\begin{equation}\label{eq:color-am}
 B_{b,N}\ge B_{\rm lo}:=D_{\rm tl}\exp(S_N/D_{\rm tl})-b(N^2-1).
\end{equation}
Without those traces use \(B_{b,N}+bN^2\ge D\exp(S_N/D)\). Both give the same leading rate. But \(\Pi\) controls only the geometric mean. The upper bound on the arithmetic mean requires a separate construction.

\paragraph*{The highest charge at minimum rank.}
We first keep the low degrees fixed to preserve the onset of nontrivial secondaries. Take an \hsop{} attaining the first two optima. Such a choice exists since at fixed product there are only finitely many degree lists. Set \(K=j_+-1\) (provisionally \(K=\infty\) if \(\mathcal Q_0=1\)) and preserve its nonlinear parameters of degrees at most \(K\). We will show that their number \(L\) satisfies
\begin{equation}\label{eq:color-low}
 K\le (4/3+o(1))\log_b N,\qquad L\le N^{4/3+o(1)}.
\end{equation}

Traces of words, identified under cyclic rotation, have no polynomial relations through total degree \(N\). To distinguish a product of traces, put its labeled cycles on disjoint sets of indices with a separate variable on each edge. Only that multiset of cyclic words can contribute the monomial using every edge exactly once, and its coefficient is positive. Trace generation \cite{procesi1976invariant} then identifies the Hilbert series through degree \(N\) with that of a polynomial algebra on necklaces. Since \(\mathcal Q_0\) agrees with \(1\) through degree \(K\), comparison of the successive Euler factors gives
\[
 a_d=w_b(d)=\frac1d\sum_{s\mid d}\varphi(s)b^{d/s}
 \quad(1\le d\le\min(K,N)),
\]
where \(\varphi\) is Euler's totient. Since \(w_b(d)\ge b^d/d\) and \(a_d\le D\), this gives \(K=O_b(\log N)\).

Along any subsequence where \(K\to\infty\), let \(p\le K\) be the largest prime. Then \(p=(1-o(1))K\) by the prime number theorem. A degree equal to \(p\) is not divisible by \(2p\), so proposition~\ref{prop:color-minproduct}, \eqref{eq:color-upper} and \eqref{eq:primary-circuit} give
\[
 \frac{b^p}{p}\le a_p\le T_p-T_{2p}\le u_p-u_{2p}
 \le O_b\big(N\log N+N^2 b^{-p/2}\big).
\]
For the lower bound on \(u_{2p}\) we use a multiple of \(2p\) of order \(O_b(\log N)\) within the circuit range. If \(p\ge(4/3+\varepsilon)\log_b N\) for a fixed \(\varepsilon>0\), the displayed inequality fails for large \(N\). Summing \(w_b(d)\le b^d\) proves \eqref{eq:color-low}; bounded \(K\) is immediate.

Let \(Y\) be the zero locus in \(\mathcal X\) of these \(L\) fixed parameters and let \(H=D_{\rm tl}-L\) be the number of remaining positions. Denote by \(W_m\) the number of \emph{remaining} degrees in the original system divisible by \(m\). By the necessary part of \eqref{eq:color-completion},
\begin{equation}\label{eq:color-witness}
 \dim(Y\cap\mathcal X^{\mu_m})\le W_m,\qquad
 u_q-L\le W_q\le u_q\quad(q\text{ a prime power}).
\end{equation}
In particular, preserving exactly \(W_q\) factors at each prime-power level preserves \(\Pi\). If every replacement degree is larger than \(K\), it leaves the numerator unchanged through \(K\). Thus \(j_+\) cannot decrease and cannot increase by its optimality.

We now balance the prime factors across the remaining \(H\) positions. Call a prime small if \(p\le N^{2/3}\). Give its factor \(p\) to the first \(W_{p^a}\) positions for each \(p^a\le N\). This is possible because the \(W_{p^a}\) are nested for a given prime. For any \(m\le N\) made of small primes, at least \(W_m\) positions are multiples of \(m\), by nesting and \(W_{p^a}\ge W_m\) when \(p^a\mid m\). This settles \eqref{eq:color-completion} for such \(m\), including \(m=1\). Small primes add at most \(O(N^{2/3}\log N)\) to the log degree of any position.

Every other \(m\le N\) has a unique form \(kp\) with \(p>N^{2/3}\) prime and \(k\le N^{1/3}\). No preserved low degree contains \(p\), so \(W_p=u_p\). Among the \(u_p\) positions chosen for \(p\) we need at least \(u_{kp}\) already divisible by \(k\).

To identify positions already divisible by \(k\), take the following nested initial segments.
Set \(V_k=\max(\rho,1/k)\) and let \(\mathcal V\) be the ordered set of distinct values for integers \(k\ge1\). This is a fixed finite set, starting at \(\rho\) and ending at \(1\). Define
\[
 n_1=H,\quad n_V=\lfloor H(V-N^{-1/2})\rfloor\quad(V\in\mathcal V,\ V<1),
 \qquad n_0=0 .
\]
For each \(k\le N^{1/3}\) all of the first \(n_{V_k}\) positions are divisible by \(k\). Indeed for every prime power \(q\mid k\), \eqref{eq:color-small}, \eqref{eq:color-low} and \eqref{eq:color-witness} imply
\[
 W_q/H\ge \max(\rho,1/q)-O_b(N^{-2/3+o(1)})\ge V_k-N^{-1/2}
\]
for large \(N\). The assertion for \(k=1\) is automatic.

We now assign the copies of each large prime. The target fraction below is chosen so that the mean logarithm per position is the same on every segment.
For a large prime put \(x=p/N\) and \(F_x(V)=\rho(1-x/V)_+^2\) for \(V>0\), with \(F_x(0)=0\). Here \(y_+=\max(y,0)\). Require the number of copies of \(p\) in the first \(n_V\) positions to be
\begin{equation}\label{eq:color-quota}
 A_p(V)=\min\left\{u_p,\ \max\left\{\lfloor H F_x(V)\rfloor,\
       \max_{\substack{1\le k\le N/p\\ V_k\le V}}u_{kp}\right\}\right\},
 \qquad A_p(0)=0 ,
\end{equation}
using zero for an empty inner maximum. These integers are nondecreasing, \(A_p(1)=u_p\) and \(A_p(V_k)\ge u_{kp}\) for \(kp\le N\) since \(u_{kp}\le u_p\).

Uniformly for these primes and \(kp\le N\), \eqref{eq:primary-circuit}, \eqref{eq:color-upper} and \eqref{eq:color-low} give \(u_{kp}/H=\rho(1-kx)^2+O_b(N^{-1/2})\). When \(V_k\le V\), we have \(1/k\le V\) and hence \(\rho(1-kx)^2\le F_x(V)\). Also \(u_p/H=F_x(1)+O_b(N^{-1/2})\). Thus
\begin{equation}\label{eq:color-F}
 A_p(V)/H=F_x(V)+O_b(N^{-1/2}).
\end{equation}
The quota in each consecutive block fits its size. In the first block the gap \(\rho-F_x(\rho)\) is at least \(\min(x,\rho)\), which exceeds the errors since \(x>N^{-1/3}\). For the remaining blocks,
\[
 0\le\partial_V F_x(V)
 =\frac{2\rho}{V}\frac{x}{V}(1-x/V)_+\le\frac12
 \quad(V\ge\rho).
\]
The distinct breakpoints have fixed positive spacings. Thus for consecutive \(U<V\) in \(\{0\}\cup\mathcal V\) we have
\(0\le A_p(V)-A_p(U)\le n_V-n_U\) for all sufficiently large \(N\).

In each block \((n_U,n_V]\) give these \(A_p(V)-A_p(U)\) copies to distinct positions with the smallest current product of large primes. As before the spread in the block stays at most \(\log N\). The choice of \(F_x\) ensures
\[
 \int_0^1 F_x(V)\,dx=\rho V/3 .
\]

By \eqref{eq:color-pnt} and \eqref{eq:color-F} the block mean is therefore
\begin{align*}
 \frac{\sum_{N^{2/3}<p\le N}(A_p(V)-A_p(U))\log p}{n_V-n_U}
 &=
 \frac{N\int_0^1 (F_x(V)-F_x(U))\,dx}{V-U}
       +o(N)\\
 &=\frac{\rho N}{3}+o(N).
\end{align*}
Here the rounding and prefix errors cost \(O_b(\sqrt N)\) in the mean, and the omitted primes cost \(O_b(N^{2/3}\log N)\). The spread bound and the contribution of the small primes show that \emph{each} replacement degree satisfies
\begin{equation}\label{eq:color-each}
 \log e_i=\rho N/3+o(N).
\end{equation}
In particular all exceed \(N^4\). For \(m=kp\) the quota at \(V_k\) gives at least \(u_{kp}\) multiples of \(kp\). For every other \(m\) the nested prefixes suffice by \eqref{eq:color-witness}. The completion test \eqref{eq:color-completion} therefore realizes this list. No prime-power count has changed and the low parameters are intact. The final comparison minimizes the sum of the degrees among these ties. Since there are only \(D=O_b(N^2)\) terms, \eqref{eq:color-each} bounds \(\log B_{b,N}\) from above by \(\rho N/3+o(N)\). The lower bound \eqref{eq:color-am} matches it. In particular minimizing \(B_{b,N}\) alone would give the same leading exponent.

The final comparison in appendix~\ref{app:primary-selection} is essential. To see the range of possible roofs, keep the same low parameters but change the distribution of prime factors. Nest the residual prime powers for \(p\le N/2\) as in proposition~\ref{prop:color-minproduct}. For each \(N/2<p\le N\) put one copy in the very first position and distribute the other \(u_p-1\) copies by the same balancing rule among the other \(H-1\) positions. For every prime \(p\le N\), \(u_p\ge1\) by varying the weight of a single directed cycle of length \(p\). The loss of one copy per prime is negligible in the mean over these \(H-1\) positions, so their degrees again exceed \(N^4\). The first position contains \emph{every} prime up to \(N\): for \(p\le K\) this follows from \eqref{eq:color-small} and \eqref{eq:color-low}, and for \(p>K\) no such factor was removed. Its log degree is at least \(\sum_{p\le N}\log p=N+o(N)\). The same completion argument preserves both \(\Pi_{\min}\) and the optimal \(j_+\). Conversely every minimizing degree divides \(\operatorname{lcm}(1,\ldots,N)\), whose logarithm is \(N+o(N)\). Thus this choice has \(\log B_{b,N}/N\to1\), the largest possible rate at minimum rank.

There is also a simple finite-\(N\) bound that needs no threshold for proposition~\ref{prop:color-minproduct}. Omit one nonlinear parameter. By finiteness over the primary ring the common zero set of the others on the projective quotient is finite. At each point some invariant of degree \(N^4\operatorname{lcm}(1,\ldots,N)\) is nonzero by the argument preceding \eqref{eq:color-completion}. A general one avoids all the points. Replacing a higher degree this way would decrease \(\Pi\), so this degree already bounds every nonlinear primary in a minimum-rank system.

\paragraph*{A gap in the primary degrees.}
For the polynomial charge windows in \eqref{eq:color-windows} we need a statement about every system selected by all three comparisons. Recall that \(K=j_+-1\) and that \eqref{eq:color-low} bounds the number \(L\) of nonlinear primaries of degree at most \(K\). For all sufficiently large \(N\), each remaining primary degree \(d\) obeys
\begin{equation}
 d>\exp(\rho N/60),\qquad \rho=\frac{b-1}{4b}.
 \label{eq:color-degree-gap}
\end{equation}
The mean contribution of the primes in \((N/2,N]\) to the logarithm of a nonlinear degree is at least \((\rho/24-o(1))N\), as in proposition~\ref{prop:color-minproduct}. Choose a degree \(d'\) with at least the mean contribution. If \(K<d\le\exp(\rho N/60)\) were another degree, the primes in this interval dividing \(d'\) but not \(d\) would contribute at least \((\rho/24-\rho/60-o(1))N\) to \(\log d'\). Since each contributes at most \(\log N\), we can take five of them. Write \(P\) for their product and replace
\[
 (d',d)\quad\longmapsto\quad(d'/P,Pd).
\]
Both new degrees exceed \(N^4\) since \((N/2)^5<P\le N^5\) and \(d'\) is exponentially large. No count of multiples of any \(m\le N\) decreases: a transferred prime has no other multiple in this range. Fixing all other parameters, \eqref{eq:color-completion} therefore realizes the replacement. It preserves \(\Pi\) and the numerator through \(K\) but decreases the degree sum since \(d'>Pd\). This contradicts the last comparison.

\section{Koszul homology and trace relations}
\label{app:operator-tests}
We compute the four entries of table~\ref{tab:app-operator-cells} using the graded chain spaces \eqref{eq:graded-chain-space}. By \eqref{eq:Tor}, the homology at each charge gives the individual Betti numbers in \eqref{eq:alternating-betti}. We can resolve the bosonic color multiplets before coupling them to fermions or work directly with singlet operators.

\paragraph{Trace conventions.}

The scalar parts of the matrices enter the calculation in different ways. Each \(t_a=\Tr X_a\) is a primary. Its one-variable Koszul complex has only the constants in degree zero. Splitting off these variables and their Koszul slots therefore changes the chain dimensions but not the homology. In contrast, the scalar fermion traces generate a free exterior algebra on \(f\) generators. We use \({\rm red}\) and \({\rm full}\) on \(K_i\) and \(H_i\) to indicate whether the scalar fermion traces are omitted or retained, respectively. Restoring them gives
\begin{equation}
 \dim H_i^{\rm full}(j,s)=\sum_{a=0}^{\min(f,s)}\binom fa\,\dim H_i^{\rm red}(j,s-a).
 \label{eq:app-odd-trace-convolution}
\end{equation}
The same convolution holds for the chain dimensions when the bosonic variables and primary slots are held fixed.

\subsection{Color decomposition of the homology and its evaluation at two colors}
\label{app:koszul-spin}
Let \(A\) be the polynomial ring in the traceless bosonic entries and \(U_s\) the color representation of the traceless fermions at total occupation \(s\). Equation~\eqref{eq:universal-covariant-koszul} pairs each color multiplet in \(H_i(\boldsymbol p;A)_j\) with its dual in \(U_s\): each such pair supplies one singlet. The bosonic calculation is thus the same for every fermion sector. At any \(N\) the fermionic multiplicities are the ones used in the partition function. What is needed in addition is the color content of the bosonic homology at each \(i\), before taking the alternating sum.

At \(N=2\) each traceless boson is a color vector. Start with all its scalar products \(g_{ac}=\Tr(Y_aY_c)\), \(1\leq a\leq c\leq b\), with \(Y_a\) as in \eqref{eq:odd-trace-split}. Recall that \(m_{f,s}(\ell)=[w^s]\mu_{f,\ell}(w)\) is the number of spin-\(\ell\) multiplets in \(U_s\). Equation~\eqref{eq:charge-rank-one-mu} computes it by subtracting the multiplicities of neighboring color weights. On the bosonic side a Young diagram \(\lambda\) with \(j\) boxes specifies a flavor tensor with \(j\) bosonic indices. Its multiplicity \(d_b(\lambda)\) is the number of components of this \(GL(b)\) tensor. The orthogonal Littlewood complex assigns to the same diagram a homological degree \(i_3(\lambda)\) and a surviving color spin. Pairing this spin with the fermions gives~\cite[section~4, theorem~4.4]{samSnowdenWeyman2013littlewood}
\begin{equation}
 \dim H_i^{\rm Gr}(j,s)=
 \sum_{\substack{\lambda\vdash j,\ \ell(\lambda)\leq b\\ i_3(\lambda)=i}}
 d_b(\lambda)\,m_{f,s}\bigl(\sigma(\lambda)\bigr),\qquad
 d_b(\lambda)=\prod_{(a,c)\in\lambda}
 \frac{b+c-a}{\lambda_a-c+\lambda'_c-a+1}.
 \label{eq:app-gram-spin}
\end{equation}
Here \(\ell(\lambda)\) is the number of rows, \(\lambda'_c\) is the length of column \(c\), and \((a,c)\) labels a box. To obtain \(i_3\) and \(\sigma\), start with degree zero. If the first two column lengths sum to at most three, stop. Otherwise, starting at the leftmost box of the bottom row, remove a strip of \(2\ell(\lambda)-3\) boxes along the rim. The strip must be connected, contain no \(2\times2\) square and leave a Young diagram; if this is impossible the term is absent. For a strip spanning \(k\) columns add \(k-1\) to the degree and repeat on the remaining diagram. For the final diagram \(\kappa\) the spin is \(\sigma(\lambda)=\kappa_1-\kappa_3\), with missing rows of length zero. The possible determinant factor of the orthogonal tensor is trivial on the color group \(SO(3)\).

For three bosons all six pairings are primaries. The diagrams in degree zero are \((j)\), \((j-1,1)\) and the volume tensor \((1,1,1)\); those in degree one are \((j-3,2,1)\) and \((j-4,2,2)\), whenever these are partitions. There are no higher groups. For example, at \(j=5\) the diagram \((2,2,1)\) loses a three-box strip spanning two columns. This leaves \((2)\), so the three components of this flavor tensor carry color spin two and occur in \(H_1\). In the next formula we abbreviate \(m_{f,s}(\ell)\) to \(m(\ell)\) and set it to zero outside \(0\leq\ell\leq f\). For \(j\geq1\), \eqref{eq:app-gram-spin} gives
\begin{align}
 \dim H_0^{\rm Gr}(j,s)&=\binom{j+2}{2}m(j)+(j^2-1)m(j-1)+\delta_{j,3}m(0),\notag\\
 \dim H_1^{\rm Gr}(j,s)&=\one_{j\geq5}\bigl((j-3)^2-1\bigr)m(j-3)
                    +\one_{j\geq6}\binom{j-4}{2}m(j-4).
 \label{eq:app-three-boson-betti}
\end{align}
The two terms in \(H_1\) can also be read off from the kernel of multiplication of orthogonal invariants by harmonic polynomials. Be{\v d}at{\v s} computes this kernel for \(k\) vectors in dimension \(2k-3\)~\cite[proposition~3.2]{Bedats2024Nonstable} using the resolutions of Enright and Willenbring~\cite[theorem~2]{EnrightWillenbring2004Howe}. For \(k=3\) and \(\ell\geq2\), the two \(O(3)\) types \((\ell,1)\) and \((\ell)\) restrict to the same \(SO(3)\) spin \(\ell\). The corresponding relations have \(GL(3)\) flavor diagrams \((\ell,2,1)\) and \((\ell,2,2)\), of dimensions \(\ell^2-1\) and \(\binom{\ell}{2}\), respectively. For spin two, Dhont, Cassam-Chena{\"i} and Patras write out the three quintic relations and the sextic relation~\cite[eqs.~(14)--(17)]{DhontCassamChenaiPatras2021Molien}.

At \(j=0\) only the color singlets of the fermion space contribute, all to \(H_0\). For \(f=3,s=2\), two occupied weight-\(+1\) modes give \(m_{3,2}(2)=\binom32=3\) and there is no higher spin. Thus at \(j=5\) there are \(3\times3=9\) first relations and no generators. At the same \(j\) but \(f=s=4\), weight subtraction gives \(m_{4,4}(4)=1\), \(m_{4,4}(2)=36\). The two groups now coexist: \(\dim H_0=24\), \(\dim H_1=108\), and the coefficient in the map is \(24-108=-84\).

For \(b\leq3\) the full Gram list is a system of parameters after the bosonic scalar traces are removed. For \(b\geq4\) there are \(\binom{b+1}{2}\) pairings but only \(3b-3\) quadratic parameters. To see the effect of this choice, extend a parameter list \(\boldsymbol p\) by linear combinations of pairings to a basis of the full list. On adjoining one more pairing \(g\), the complex acquires a second copy of \(K_\bullet(\boldsymbol p;A)\), shifted up by one in homological degree and by two in boson number; the differential from this copy to the first is multiplication by \(g\), up to the exterior sign. Thus the homology for the enlarged list also depends on this multiplication map. In appendix~\ref{app:case-plus} we use the nine chosen quadratics directly.

At higher rank the color pairing still applies, with dual highest weights in place of equal spins. A useful intermediate case is two traceless \(3\times3\) bosons. The eight remaining primaries have degrees \(2^3\,3^4\,4^1\) (appendix~\ref{app:primaries}). The null cone has codimension seven in the sixteen bosonic components: the space of complete flags has dimension three, and the two strictly upper triangular matrices in a fixed flag contribute three parameters each. A regular nilpotent first matrix fixes the flag uniquely, so the generic fiber of this parametrization is zero-dimensional. By grade sensitivity of the Koszul complex in the polynomial ring, its highest nonzero homological degree is therefore \(8-7=1\)~\cite[theorem~1.6.17]{bruns3910}. Writing \(I=(\boldsymbol p)A\), the degree-zero group is \(A/I\); hence the graded color character of the only other group is
\begin{equation}
 \operatorname{ch}_z H_1(\boldsymbol p;A)=\operatorname{ch}_z(A/I)
 -(1-z^2)^3(1-z^3)^4(1-z^4)\operatorname{ch}_z A .
 \label{eq:app-three-color-character}
\end{equation}
The equality follows by taking the Euler character before the singlet projection. The new input is the character of the quotient by the actual primary ideal. Its torus-weight Hilbert series, for instance from a weight-homogeneous Gr\"obner basis of \(I\), would determine both characters for all fermion sectors. The \hyperref[app:case-six]{three-color check} below computes the homology directly in a single sector.

\subsection{Nine first relations in the \texorpdfstring{\((3,3,2)\)}{(3,3,2)} model}
\label{app:case-nine}

At \((j,s)=(5,2)\) we keep the three bosonic traces and their primary slots. Restoring the scalar fermion traces increases the number of singlets from \(\dim K_0^{\rm red}=3051\) to \(\dim K_0^{\rm full}=6219\). The extra states contain one or two such traces, as in \eqref{eq:app-odd-trace-convolution}. We multiply trace operators by each primary, reduce the products using the \(2\times2\) trace identities and compute the ranks by exact row reduction in each flavor sector. At \((5,2)\) the complex terminates at \(K_4\), since even the five lightest distinct primaries require seven bosons. Summing over flavors gives
\[
\setlength{\arraycolsep}{5pt}
\begin{array}{l|rrrrr}
 i & 0 & 1 & 2 & 3 & 4\\ \hline
 \dim K_i^{\rm full}                       &6219&13176&8586&1674&36\\
 \dim\ker d_i                   &6219& 6957&1638&  36& 0\\
 \dim\operatorname{im}d_{i+1}   &6219& 6948&1638&  36& 0\\ \hline
 \dim H_i^{\rm full}                       &   0&    9&   0&   0& 0
\end{array}
\]
Surjectivity of \(d_1\) leaves no generator at this charge. There are \(6957-6948=9\) independent first relations, all in the summand without scalar fermion traces since the lower fermion sectors are free. We now identify the cycles that span these nine classes.

We construct the operators in \eqref{eq:survey-nine} and identify their classes in the charge sector \((j,s)=(5,2)\). The nine primaries are the three scalar traces and the six \(g_{ij}=\Tr(Y_iY_j)\). Let \(T=\Tr(Y_1Y_2Y_3)\) and use the odd traces \(u_{i\alpha}\) and \(C_{k\alpha}\) of \eqref{eq:survey-cofactors}. Write \(Y_i=\mathbf y_i\cdot\boldsymbol\sigma\) and \(\Psi_\alpha=\boldsymbol\psi_\alpha\cdot\boldsymbol\sigma\) in the Pauli basis. Then \(g_{ij}=2\mathbf y_i\cdot\mathbf y_j\) and \(T=2\mathrm i\,\mathbf y_1\cdot(\mathbf y_2\times\mathbf y_3)\). For cyclic \((k,a,c)\), the trace \(C_{k\alpha}=\Tr(Y_aY_c\Psi_\alpha)\) is \(2\mathrm i(\mathbf y_a\times\mathbf y_c)\cdot\boldsymbol\psi_\alpha\). Contracting the three cofactor vectors against \(\mathbf y_r\) gives the determinant identity
\begin{equation}
 \sum_{k=1}^3 g_{rk}C_{k\alpha}=T u_{r\alpha}.
 \label{eq:app-cofactor-operator}
\end{equation}
This is the adjugate identity for the matrix whose columns are the three color vectors, so it holds for all bosonic configurations.

Consider the weight with boson occupations \((2,2,1)\) and fermion occupations \((1,1,0)\). An ordered representative in ordinary traces is
\begin{equation}
 \sum_{(k,a,c)\ {\rm cyclic}}\!\!
 \left[
 \Tr(Y_1Y_k)\Tr(Y_aY_c\Psi_1)\Tr(Y_2\Psi_2)
 +\Tr(Y_2Y_k)\Tr(Y_aY_c\Psi_2)\Tr(Y_1\Psi_1)
 \right]=0 .
 \label{eq:app-nine-trace-representative}
\end{equation}
The sum runs over the three cyclic orderings of \((1,2,3)\). By \eqref{eq:app-cofactor-operator}, its left-hand side is \(T(u_{11}u_{22}+u_{22}u_{11})\), which vanishes since both \(u\)'s are odd. Replacing the first trace in each product by the corresponding Gram slot \(e^{\rm Gr}_{rk}\) gives an ordered chain \(v\in K_1\). Equation~\eqref{eq:app-nine-trace-representative} says \(d_1v=0\).

A short test detects the class of \(v\) directly. Set the scalar traces to zero and use the Gram primaries for the traceless matrices. In this complex every coefficient of a boundary belongs to the Gram ideal. Work over \(\C[\epsilon]/(\epsilon^2)\) and set
\[
 \mathbf y_1=0,\qquad \mathbf y_2=(1,\mathrm i,0),\qquad \mathbf y_3=\epsilon(0,0,1).
\]
All pairings vanish, but \(\mathbf y_2\times\mathbf y_3=\mathrm i\epsilon\mathbf y_2\). The coefficient of the \(g_{11}\) slot is \(C_{11}u_{22}\). It evaluates to \(-4\epsilon(\mathbf y_2\cdot\boldsymbol\psi_1)(\mathbf y_2\cdot\boldsymbol\psi_2)\), which is nonzero since the two fermion flavors are independent. Hence \(v\) is not a boundary.

The full trace calculation gives the same test in the original flavor block. The polarized \(2\times2\) trace identity \eqref{eq:TRN=2} reduces products of graded cyclic words to a basis. In the basis of primaries \(t_a=\Tr X_a\) and \(p_{ac}=\Tr(X_aX_c)\), the slot \(e^{\rm Gr}_{ac}\) for \(a\le c\) lifts to \(e_{ac}-\tfrac12 t_a e_c\), since \(g_{ac}=p_{ac}-\tfrac12 t_a t_c\). Here \(e_{ac}\) and \(e_c\) correspond to \(p_{ac}\) and \(t_c\), respectively. Keeping the scalar fermion traces, we find at this weight
\begin{equation}
 (\dim K_0,\dim K_1,\dim K_2)=(145,334,245),\qquad
 \operatorname{rank}d_2=188,\qquad
 \operatorname{rank}[\,d_2\mid v\,]=189 .
 \label{eq:app-nine-rank}
\end{equation}
The nine nonzero classes have distinct weights given by permutations of \((2,2,1)\) paired with permutations of \((1,1,0)\). Since the total dimension is nine, each weight occurs once. This is the character of \([2,2,1]_B\otimes[1,1,0]_F\), where the brackets give the row lengths of the flavor Young diagram. In particular the two occupied fermion labels transform in \(\Lambda^2\C^3\). Antisymmetrizing \(v\) in these labels gives the cycle \(Z_{33}\) of section~\ref{subsec:survey-interior}. Thus \([Z_{33}]=2[v]\), and \(d_1Z_{33}=0\) is the \(m=\mu=3\) component of \eqref{eq:survey-nine}. Flavor permutations give its other eight components. Under \(SU(3)_B\times SU(3)_F\) these nine relations transform as \((\overline{\mathbf 3},\overline{\mathbf 3})\).

\subsection{Generators and two levels of relations in the \texorpdfstring{\((4,3,2)\)}{(4,3,2)} model}
\label{app:case-plus}
We derive the reduced \(s=3\) row in table~\ref{tab:survey-four-betti}, construct the six classes in \(H_2\) and check the count at \(j=8\) independently. In addition to the four scalar traces, the parameters are the following nine quadratics:
\begin{equation}
 g_{11},\ g_{22},\ g_{33},\ g_{44},\ g_{12},\ g_{13},\
 g_{14}+g_{23},\ g_{24},\ g_{34},\qquad g_{ac}=\Tr(Y_aY_c).
 \label{eq:app-nine-quadratics}
\end{equation}
The combination \(g_{14}+g_{23}\) is the sum over \(a<c\) with \(a+c=5\) in Teranishi's parameter system~\cite[section~7]{teranishi1988hilbert}, after separating the scalar traces and dropping an overall factor. If all nine quadratics vanish, the only possibly nonzero Gram entries are \(g_{14}=-g_{23}=\tau\) and their transposes. The determinant of this Gram matrix is \(\tau^4\), but four vectors in three color dimensions have a singular Gram matrix. Hence all pairings vanish. The span of the four color vectors is then totally isotropic, of dimension at most one, so all triple products vanish as well. The pairings and triple products generate the bosonic invariants~\cite{Weyl1939ClassicalGroups}. The nine quadratics thus cut out the null cone and their number equals the dimension of the traceless bosonic quotient.

The determinant condition has a different meaning for operators modulo primary multiples. In the pure bosonic quotient the class \(\tau\) need not vanish just because it vanishes on all configurations of the zero fiber. Indeed, the even-degree invariants are generated by the Gram entries: a product of two triple products reduces to a determinant of pairings. Their only defining relation is the Gram determinant, since every complex symmetric matrix of rank at most three is a Gram matrix of four vectors in \(\C^3\), and the symmetric determinant is irreducible~\cite{Weyl1939ClassicalGroups}. The nine parameters all have even degree, so setting them to zero in this subring gives \(\C[\tau]/(\tau^4)\). In particular \(\tau^3\ne0\), as used in \eqref{eq:survey-four-generators}.

\paragraph{Which color channels can carry relations?}
For three traceless fermion flavors at \(s=3\), the numbers of states of color weights \(0,1,2,3\) are \(28,18,9,1\), obtained by selecting three of the nine modes in \((1+wu)^3(1+w)^3(1+w/u)^3\). Subtracting adjacent counts gives multiplicities \(10,9,8,1\) for spins \(0,1,2,3\), respectively. We need only these four bosonic channels. Write \(V_\ell\) for the spin-\(\ell\) multiplet. The space of bosonic dressings \(\Hom_G(V_\ell,A)\) depends on the spin but not on the number of fermion flavors that supplied it.

Spins zero, one and two already occur with just two fermion flavors: take the vacuum, a single fermion, or one fermion of each flavor. The \((4,2,2)\) model is free by theorem~\ref{thm:classification}, so these three channels have no higher homology. Indeed each is a direct summand of a free sector, and homology respects direct sums. Their numerators from \eqref{eq:charge-rank-one-numerator} thus count generators alone:
\begin{align*}
 K_{4,2;0}&=1+z^2+4z^3+z^4+z^6,\\
 K_{4,2;1}&=4z+6z^2+4z^3+6z^4+4z^5,\\
 K_{4,2;2}&=10z^2+20z^3+10z^4 .
\end{align*}
At \(j=6\) the only contribution from these three channels is the single spin-zero dressing \(\tau^3\) paired with each of the ten fermionic singlets. The unique spin-three multiplet requires one weight-\(+1\) mode of each flavor in its highest-weight state. All higher relations in this row must therefore have fermion occupations \((1,1,1)\).

\paragraph{Spin three: from ten pairings to nine parameters.}
First treat the ten entries of a symmetric Gram matrix as independent formal variables of degree two. Denote their polynomial ring by \(T\); it acts on the dressings through the actual pairings. The orthogonal Littlewood rule in appendix~\ref{app:koszul-spin} gives the generators at each level of the minimal free resolution of \(\Hom_G(V_3,A)\) over \(T\)~\cite[section~4]{samSnowdenWeyman2013littlewood}. Since all variables are quadratic, odd and even boson numbers form separate complexes. The entries below are the flavor diagrams \(\lambda\), followed by their multiplicities \(d_4(\lambda)\) from \eqref{eq:app-gram-spin}; their boson numbers are the numbers of boxes.
\[
\setlength{\arraycolsep}{5pt}
\begin{array}{c|cccc}
 &i=0&i=1&i=2&i=3\\ \hline
 j\ \text{odd} &(3):20 &(3,2,2):36 &(3,3,2,1):20 &(3,3,3,2):4\\
 j\ \text{even}&(3,1):45 &(3,2,1):64 &(3,3,1,1):20 &(3,3,3,3):1
\end{array}
\]
To see that the list is complete, run the strip removal backwards from the two allowed spin-three diagrams \((3)\) and \((3,1)\). Suppose a strip added to \(\kappa\) gives \(\lambda\) with \(r\) rows and reaches up to row \(h\). It must fill the bottom row and overlap in exactly one column between adjacent rows, so \(\lambda_{a+1}=\kappa_a+1\) for \(h\leq a<r\). Counting the \(2r-3\) added boxes then gives \(\lambda_h=r+h-3\). For either starting diagram, and again after each allowed addition, the only possibilities are \(h=2\) and \(r=3,4\) with \(r\) greater than the number of rows of \(\kappa\). For example \((3,1)\) gives \((3,2,2)\) or \((3,3,2,1)\). These strips span two or three columns, adding one or two to the homological degree. A four-row diagram admits no further addition.

Now let \(S\) be generated by the nine linear combinations in \eqref{eq:app-nine-quadratics}. As a polynomial ring \(T\) is obtained from \(S\) by adjoining one more variable, so the same resolution is free over \(S\). To compute \(\Tor_i^S(\C,\Hom_G(V_3,A))\) we set the nine parameters to zero in this resolution, leaving \(T/S_+T=\C[\tau]\). Here \(S_+\) is the ideal of positive-degree parameters. At this stage \(\tau\) is still a formal variable: the Gram determinant acts by zero on the actual dressings, not on the free modules resolving them.

Within each parity let \(a_i\) denote the boson number of the generators at level \(i\). The differential after setting the parameters to zero has the form \(\tau^{(a_i-a_{i-1})/2}L_i\) with a constant matrix \(L_i\). Its rank is fixed by the preceding list. To see this, first invert the Gram determinant in \(T\). The module of dressings becomes zero, so the bounded free resolution becomes exact and splits, starting from its last surjection onto a free module. It thus stays exact upon restriction to the line of Gram matrices with \(\tau\ne0\), where the determinant is \(\tau^4\). Taking \(\tau=1\) shows that the constant matrices themselves give an exact sequence. Their ranks follow successively from the dimensions:
\[
\setlength{\arraycolsep}{5pt}
\begin{array}{c|c|c}
 & (a_0,a_1,a_2,a_3)&
 (\operatorname{rank}L_1,\operatorname{rank}L_2,\operatorname{rank}L_3)\\ \hline
 j\ \text{odd} &(3,7,9,11)&(20,16,4)\\
 j\ \text{even}&(4,6,8,12)&(45,19,1)
\end{array}
\]

Over \(\C[\tau]\), multiplication by a power of \(\tau\) does not change the kernel. At level \(i\) the cycles are thus polynomials with coefficients in \(\ker L_i=\operatorname{im}L_{i+1}\), with \(L_0=0\). Among these cycles, the boundaries are precisely those divisible by \(\tau^{(a_{i+1}-a_i)/2}\) for \(i<3\); at level three there are no cycles. For example, the first odd differential carries \(\tau^2\), so both the twenty generators at \(j=3\) and their multiples by \(\tau\) at \(j=5\) survive. On the even branch the last diagram \((3,3,3,3)\) has twelve boxes. The last differential therefore maps degree twelve to degree eight with a factor \(\tau^2\). Since \(\ker L_2=\operatorname{im}L_3\) is one-dimensional, the even part of \(H_2\) is a single copy of \(\C[\tau]/(\tau^2)\) starting at \(j=8\). Reading off the multiplicities gives the spin-three numerator separated by level:
\begin{equation}
 K_{4,2;3}(z)=
 \underbrace{20z^3+45z^4+20z^5}_{H_0}
 -\underbrace{(19z^6+16z^7)}_{H_1}
 +\underbrace{(z^8+4z^9+z^{10})}_{H_2}.
 \label{eq:app-four-spin-three}
\end{equation}
Adding \(10K_{4,2;0}+9K_{4,2;1}+8K_{4,2;2}\) to the degree-zero homology contribution gives table~\ref{tab:survey-four-betti}. In particular the spin-three channel alone contributes \(-19\) at \(j=6\), but the spin-zero channel restores ten generators.

\paragraph{The second syzygy at \texorpdfstring{\(j=8\)}{j=8}.}
We now construct the single dependence among the \(171\) dressings at the second circled entry in figure~\ref{fig:survey-four-map}. The key is to find an antisymmetric array of operators with four bosons and three fermions. Dressing each column by the nine quadratics will give a first relation at \(j=6\). Dressing these relations once more will give zero by antisymmetry alone.

First isolate the direction in the Gram matrix that is left over after choosing the primaries. Write \(p_1,\ldots,p_9\) in the order of \eqref{eq:app-nine-quadratics} and take \(\tau=g_{14}\) before passing to the quotient. Then
\[
 g=(g_{ik})=P+\tau J,\qquad
 P=\sum_{r=1}^9p_r A_r=
 \begin{pmatrix}
 p_1&p_5&p_6&0\\
 p_5&p_2&p_7&p_8\\
 p_6&p_7&p_3&p_9\\
 0&p_8&p_9&p_4
 \end{pmatrix},\qquad
 J=\begin{pmatrix}
 0&0&0&1\\
 0&0&-1&0\\
 0&-1&0&0\\
 1&0&0&0
 \end{pmatrix}.
\]
Thus \(A_r\) is the coefficient matrix of \(p_r\) in \(P\), and \(J^2=\one_4\).

To keep the spin-three indices explicit, use the Pauli basis of appendix~\ref{app:case-nine}, so that \(g_{ik}=2\mathbf y_i\cdot\mathbf y_k\). Contract the three color indices with the same complex polarization \(n\), with \(n\cdot n=0\). The common polarization symmetrizes the indices and the null condition removes all traces. With \(N_n=n\cdot\boldsymbol\sigma\), define
\begin{align*}
 x_i&=n\cdot\mathbf y_i=\tfrac12\Tr(N_nY_i),&
 \omega_{ik}&=\mathrm i\,n\cdot(\mathbf y_i\times\mathbf y_k)
              =\tfrac14\Tr(N_n[Y_i,Y_k]),\\
 x&=(x_1,x_2,x_3,x_4)^T,&
 \widetilde\omega_{ik}&=\tfrac12\sum_{a,c=1}^4\epsilon_{ikac}\omega_{ac},
 \qquad \epsilon_{1234}=1 .
\end{align*}
A cubic \(F(n)=F_{abc}n^an^bn^c\) gives a singlet by replacing the polarization factors with the three fermions:
\[
 \mathcal O[F]=F_{\langle abc\rangle}\psi_1^a\psi_2^b\psi_3^c .
\]
Here the color indices are summed, the brackets take the symmetric traceless part, and \(\Psi_\alpha=\boldsymbol\psi_\alpha\cdot\boldsymbol\sigma\). The fermions stay in the indicated flavor order. This contraction pairs the bosonic spin three with the unique fermionic spin three.

For symmetric flavor matrices \(A,B\), set
\begin{equation}
 Z(A,B)=(Jx)^T A\widetilde\omega B(Jx)
       -(x^TJx)\operatorname{tr}_4(A\widetilde\omega BJ),
 \qquad Z_{rr'}=Z(A_r,A_{r'}).
 \label{eq:app-second-array}
\end{equation}
The trace here runs over the four bosonic flavors. Since \(\widetilde\omega\) is antisymmetric, \(Z(A,B)=-Z(B,A)\). Each term contains two \(x\)'s and one \(\omega\), hence four bosons. For example \(Z_{12}=-x_3x_4\omega_{34}\).

To see why the two terms in \eqref{eq:app-second-array} occur together, choose \(n=(1,\mathrm i,0)\), which is possible up to a color rotation and an overall scale. Write \(t_i=y_i^3\) and \(w_i=(y_i^1-\mathrm i y_i^2)/2\), with the superscripts denoting color components. Then
\[
 \omega=xt^T-tx^T,\qquad
 \widetilde\omega x=\widetilde\omega t=0,\qquad
 g=2(xw^T+wx^T+tt^T).
\]
Thus \(g\widetilde\omega=2xw^T\widetilde\omega\). Setting \(A=g\) in \eqref{eq:app-second-array} gives \(2(x^TJx)w^T\widetilde\omega BJx\) for each term before subtraction. For \(A=J\) the terms vanish separately since \(J^2=\one_4\), \(\widetilde\omega x=0\) and \(\operatorname{tr}_4(\widetilde\omega B)=0\). Subtracting the \(\tau J\) direction gives the nine trace identities
\[
 \sum_{r=1}^9 p_r\,\mathcal O[Z_{rr'}]
 =\mathcal O[Z(P,A_{r'})]=0,\qquad r'=1,\ldots,9 .
\]

Before evaluating the traces, write \([Z_{rr'}]\) for the combination of the \(45\) degree-four generator symbols in \(F_0\) representing \(\mathcal O[Z_{rr'}]\). The first relations are the vectors \(R_{r'}=\sum_r p_r[Z_{rr'}]\). They are independent over \(\C\). To see this, suppose \(\sum_{r'}c_{r'}R_{r'}=0\) and put \(B=\sum_{r'}c_{r'}A_{r'}\). Equating the coefficient of each \(p_r\) to zero gives \(Z(A_r,B)=0\). Together with \(Z(J,B)=0\), this gives \(Z(A,B)=0\) for every symmetric \(A\).

The vectors \(x,t,w\) are independent coordinates on the four bosonic matrices. Choose \(x\ne0\) with \(x^TJx=0\). Since \(AJx\) can be any vector, \eqref{eq:app-second-array} implies \(\widetilde\omega BJx=0\). For \(t\) independent of \(x\), the kernel of \(\widetilde\omega\) is the plane spanned by \(x,t\). Varying \(t\) forces \(BJx\) to be parallel to \(x\). Taking \(x\) along each coordinate axis shows that \(BJ\) is diagonal. Taking \(x\) along the sums of axes \(1,2\), \(1,3\) and \(2,4\), which also satisfy \(x^TJx=0\), makes all diagonal entries equal. Hence \(B\) is proportional to \(J\), and \(B_{14}=0\) forces \(B=0\).

We can therefore choose these nine relations as part of the nineteen at \(j=6\). Denote the corresponding basis symbols in \(F_1\) by \(\rho_{r'}\), with \(\partial_1\rho_{r'}=R_{r'}\). The second syzygy is
\begin{equation}
 \mathfrak s_8=\sum_{r'=1}^9 p_{r'}\rho_{r'},\qquad
 \partial_1\mathfrak s_8=\sum_{r,r'=1}^9 p_rp_{r'}[Z_{rr'}]=0 .
 \label{eq:app-second-syzygy}
\end{equation}
The last sum cancels in pairs in \(F_0\), before the generator symbols are replaced by trace operators.

In the Koszul complex the same antisymmetric array gives
\begin{equation}
 \mathscr Z=\sum_{r<r'}\mathcal O[Z_{rr'}]\otimes e_r\wedge e_{r'}
 \ \in K_2(\boldsymbol p;M)_{8,3}.
 \label{eq:app-spin-three-cycle}
\end{equation}
Each component of \(d_2\mathscr Z\) vanishes by the corresponding trace identity. The \(e_1\wedge e_2\) component is nonzero: at our chosen \(n\) it comes from \(-x_3x_4(x_3t_4-x_4t_3)\). Could this cycle be a boundary? With the linear traces split off, three Koszul slots use six bosons, leaving only \(8-3\cdot2=2\) bosons in the coefficient of a chain in \(K_3\). Two spin-one bosons have spin at most two. They cannot neutralize the spin-three fermions, and the differential preserves the fermionic spin. Thus \(\mathscr Z\) spans \(H_2\) at \((8,3)\).

\paragraph{The remaining five classes.}
Multiplication by \(\tau\) commutes with the Koszul differential. The even part of \(H_2\) computed above is \(\C[\tau]/(\tau^2)\) starting at \(j=8\), so \(\tau\mathscr Z\) represents the class at \(j=10\). To add just one boson, rotate the polarization about each of the four color vectors before contracting with the fermions. The operators
\[
 \mathcal D_a=\mathrm i(n\times\mathbf y_a)\cdot\partial_n,\qquad
 \mathcal D_a x_i=\omega_{ai},\qquad
 \mathcal D_a\omega_{ik}=\tfrac12(x_k g_{ai}-x_i g_{ak})
\]
preserve \(n^2=0\) and leave the primaries unchanged. Replacing \(Z_{rr'}\) in \eqref{eq:app-spin-three-cycle} by \(\mathcal D_a Z_{rr'}\) therefore gives four cycles at \(j=9\). Two components suffice to distinguish them. Expanding the cross products gives
\[
 2\omega_{ai}\omega_{kl}=x_k(x_a g_{il}-x_i g_{al})-x_l(x_a g_{ik}-x_i g_{ak}).
\]
Applying this identity to \(Z_{12}=-x_3x_4\omega_{34}\) and \(Z_{34}=-x_1x_2\omega_{12}\), then setting \(g=\tau J\) modulo primary multiples, gives
\begin{align*}
 \mathcal D_a Z_{12}&\equiv \tfrac32\tau x_3x_4(x_3\delta_{a1}+x_4\delta_{a2}),\\
 \mathcal D_a Z_{34}&\equiv-\tfrac32\tau x_1x_2(x_1\delta_{a3}+x_2\delta_{a4}).
\end{align*}
The four monomials are distinct members of the twenty degree-five generators \(\tau x_i x_k x_l\) with \(i\leq k\leq l\). Every component of a Koszul boundary is a primary multiple. The four cycles are therefore independent modulo boundaries and account for the \(4z^9\) in \eqref{eq:app-four-spin-three}.

\paragraph{Independent rank check at \texorpdfstring{\((j,s)=(8,3)\)}{(j,s)=(8,3)}.}
We contract the Koszul factor of the four linear traces and keep all fermionic matrix entries, including their scalar parts. In the resulting complex the \(i\)-th chain has \(\binom9i\) choices of primary slots and its coefficient has charges \((8-2i,3)\). The sum \(g_{14}+g_{23}\) preserves the boson flavor weight only modulo \((1,-1,-1,1)\), the difference between the weights of its two terms. We therefore use the class \([\mathbf j]\) in \(\mathbb Z^4/\langle(1,-1,-1,1)\rangle\) and the three individual fermion occupations to label the blocks.

To obtain the ranks without reducing trace words, form the monomials in the matrix components at each block and Koszul level \(i\). Let \(V_i^{(m)}\) be their color weight-\(m\) space, and let \(E_i:V_i^{(0)}\to V_i^{(1)}\) be the \(SU(2)\) raising operator. A weight-zero vector is a singlet precisely when it is killed by \(E_i\): every positive integer spin contains both weights, with a nonzero raising matrix element. Thus \(K_i=\ker E_i\) in this block and \(\operatorname{rank}E_i=\dim V_i^{(1)}\). If \(D_i\) is the primary multiplication differential on weight zero before singlet projection, then
\begin{equation}
 \operatorname{rank}d_i
 =\operatorname{rank}\begin{pmatrix}E_i\\D_i\end{pmatrix}
  -\dim V_i^{(1)} .
 \label{eq:app-singlet-rank}
\end{equation}
Indeed, projecting the image of the stacked matrix onto its first component has kernel \(D_i(\ker E_i)\). Summing the ranks of these blocks gives
\begin{equation}
\setlength{\arraycolsep}{5pt}
\begin{array}{l|rrrrr}
 i&0&1&2&3&4\\ \hline
 \dim K_i^{\rm full}&97195&230670&180180&49224&2520\\
 \operatorname{rank} d_i&0&97195&133475&46704&2520\\
 \dim H_i^{\rm full}&0&0&1&0&0
\end{array}
\label{eq:app-second-ranks}
\end{equation}
The integer matrices were reduced modulo \(1000003\) and \(1000033\). The resulting stacked ranks give lower bounds in characteristic zero in \eqref{eq:app-singlet-rank}. They already make \(d_1\) surjective and \(d_4\) injective. Then \(d_1d_2=d_3d_4=0\) bounds the middle ranks by \(230670-97195=133475\) and \(49224-2520=46704\), respectively. Both bounds are attained. In particular, \(\dim H_2^{\rm full}=180180-133475-46704=1\); levels above four have no chains at this charge.

The surviving class has fermion weight \((1,1,1)\) and boson weight \([(0,4,4,0)]\). In this block alone, \(\dim K_2^{\rm full}=3116\), \(\operatorname{rank}d_2=2245\) and \(\operatorname{rank}d_3=870\), leaving the same one-dimensional quotient. The representatives \((0,4,4,0)\) and \((2,2,2,2)\), for example, label the same block, not two independent relations. Removing the scalar fermion traces also leaves this class intact: the \(a=1,2\) terms in \eqref{eq:app-odd-trace-convolution} would contribute in multiples of three, and the \(a=3\) term has no \(H_2\) because its reduced fermion sector is purely bosonic and free. Thus the positive entry in the map counts a relation among first relations; no new generator occurs at \((8,3)\).

\subsection{Six first relations in the \texorpdfstring{\((2,1,3)\)}{(2,1,3)} model}
\label{app:case-six}
For \((b,f,N)=(2,1,3)\) choose the traces of \(X_1,X_2\), the three quadratic traces, the four cubic traces \(\Tr(X_1^{3-a}X_2^a)\) for \(0\leq a\leq3\), and \(\Tr(X_1^2X_2^2)\). These are the ten primaries of Teranishi~\cite{teranishi1986ring} used in \eqref{eq:three-color-two-fermion-row}. At \((j,s)=(8,2)\), keeping the scalar fermion trace, we obtain
\[
\setlength{\arraycolsep}{5pt}
\begin{array}{l|rrrrr}
 i&0&1&2&3&4\\ \hline
 \dim K_i^{\rm full}&3876&8876&6646&1762&110\\
 \operatorname{rank} d_i&0&3876&4994&1652&110\\
 \dim H_i^{\rm full}&0&6&0&0&0
\end{array}
\]
It suffices to check that \(d_1\) is onto. Theorem~\ref{thm:strip-amplitude} excludes \(H_i\) for \(i>1\), so the chain dimensions then fix all other ranks. To check surjectivity, set both bosonic traces to zero. The discarded terms already lie in the image of \(d_1\). At boson bidegrees \((a,8-a)\), \(0\le a\le4\), the singlet integral gives target dimensions \(8,42,98,170,198\), respectively.

We obtained matching lower bounds modulo \(1\,000\,003\). For words \(A,B\) in the two traceless matrices, multiply \(\Tr(\psi A)\Tr(\psi B)\) and \(\Tr(\psi A\psi B)\) by all nonconstant monomials in the eight remaining primaries that give the required bidegree. Each product lies in the image. Evaluate at 16 pairs of traceless matrices and retain the 36 coefficients of the exterior square of the nine fermion entries. The resulting evaluation matrices have the five ranks above. A nonzero minor also gives a lower bound in characteristic zero. Exchange of the two matrices covers the other four bidegrees.

The six first relations split equally among three weights. At \((5,3)\) the count is \(1814-774-1038=2\), and at \((4,4)\) it is \(2144-896-1246=2\). Exchanging the bosons gives the last two at \((3,5)\).

Removing the scalar fermion trace selects a direct summand of this homology by \eqref{eq:app-odd-trace-convolution}. Only \(H_1\) can therefore survive in the reduced sector. Since its Euler characteristic is still \(-6\) by \eqref{eq:three-color-two-fermion-row}, all six classes survive. The color decomposition in appendix~\ref{app:three-color-sum} then assigns three to each of the two conjugate channels: the singlet projection splits the complex by intermediate color representation, so the vanishing of all other levels holds separately in each channel.

\FloatBarrier

\section{Evaluating the color-channel sum}
\label{app:color-channel-evaluation}

Section~\ref{sec:color-neutralization} expresses a fixed fermion row as a sum over color multiplets. Appendix~\ref{app:three-color-sum} evaluates the three-color weights in \eqref{eq:three-color-weights} and derives the three channel polynomials entering \eqref{eq:three-color-two-fermion-row}. Appendix~\ref{app:channel-cutoff} gives the corresponding weight recursion at general \(N\) and proves how many boson degrees suffice to recover the full Hilbert series.

\subsection{From oscillator weights to the three-color sum}
\label{app:three-color-sum}
Consider a character \(\chi(u,v)=\sum_{r,t}A_{r,t}u^rv^t\), so \(A_{r,t}\) counts states with a specified response to a diagonal color rotation. The Dynkin labels \((p,q)\) are the differences of adjacent components of the highest weight. For the monomial \(u^rv^t=\epsilon_1^r \epsilon_2^{t-r}\epsilon_3^{-t}\), these differences are \(p=2r-t,\ q=2t-r\). Inverting gives the \(r,t\) in section~\ref{subsubsec:charge-rank-two}; integrality is equivalent to \(p-q=0\bmod 3\).

To remove the lower weights of each multiplet, multiply \(\chi\) by the product \(1-e^{-\alpha}\) over the positive roots \(\alpha\). Here \(e^\alpha\) denotes the phase associated to a weight; the positive root phases are \(u,v,uv\). For one irrep of highest weight \(\lambda\), the Weyl character formula says that this multiplication leaves \(\sum_{\pi\in S_3}\operatorname{sgn}(\pi)e^{\pi(\lambda+\rho)-\rho}\), where \(\rho\) is half the sum of the positive roots and \(S_3\) permutes the three color eigenvalues. Only the identity permutation leaves a dominant exponent: \(\lambda+\rho\) has strictly decreasing components and any other ordering reverses at least one adjacent pair. Thus the coefficient of each dominant monomial in the product counts whole multiplets. Explicitly the factor is
\begin{equation}
 (1-u^{-1})(1-v^{-1})(1-u^{-1}v^{-1})
 =1-u^{-1}-v^{-1}+u^{-2}v^{-1}+u^{-1}v^{-2}-u^{-2}v^{-2}.
\end{equation}
Reading off the coefficient of \(u^rv^t\) yields \eqref{eq:three-color-difference}.

It remains to compute \(E_{r,t}(w)\) and \(B_{r,t}(z)\). First consider just one pair of opposite roots. If the net occupation of the pair is \(n\geq0\), its two occupations are \(m+n\) and \(m\). For \(f\) fermion flavors we choose the occupied flavors independently on each side; for \(b\geq1\) boson flavors we distribute the quanta among \(b\) oscillators on each side. The corresponding one-pair coefficients are
\begin{align}
 L_{f,n}(w)&=\sum_{m=0}^{f-n}\binom f{m+n}\binom fm w^{2m+n},\notag\\
 C_{b,n}(z)&=\sum_{m\geq0}\binom{b+m+n-1}{b-1}\binom{b+m-1}{b-1}z^{2m+n}.
 \label{eq:channel-one-pair}
\end{align}
For negative \(n\) use \(|n|\) in both expressions; \(L_{f,n}=0\) for \(|n|>f\). Let \(k\) be the net occupation of the \(uv\) pair. Since it supplies one unit in each weight direction, the \(u\) and \(v\) pairs must supply \(r-k\) and \(t-k\), respectively. Putting back the two diagonal modes per flavor gives
\begin{align}
 E_{r,t}(w)&=(1+w)^{2f}\sum_{k=-f}^{f} L_{f,k}L_{f,r-k}L_{f,t-k},\notag\\
 B_{r,t}(z)&=(1-z)^{-2b}\sum_{k\in\mathbb Z} C_{b,k}C_{b,r-k}C_{b,t-k}.
 \label{eq:channel-root-convolution}
\end{align}
For the boson sum the two infinite tails can be evaluated explicitly. Set \(y=z^2\) and \(n\geq0\). Expand the first binomial in \eqref{eq:channel-one-pair} as \(\sum_{a=0}^{b-1}\binom{b+n-1}{b-1-a}\binom ma\). Applying \(a\) derivatives to \(\sum_{m\geq0}\binom{b+m-1}{b-1}y^m=(1-y)^{-b}\) and multiplying by \(y^a/a!\) sums the second binomial times \(\binom ma\). We obtain
\begin{align}
 C_{b,n}(z)&=\frac{z^n A_n(y)}{(1-y)^{2b-1}},\notag\\
 A_n(y)&=\sum_{a=0}^{b-1}\binom{b+n-1}{b-1-a}\binom{b+a-1}{a}
                      y^a(1-y)^{b-1-a}.
 \label{eq:channel-one-pair-rational}
\end{align}
This is another expansion of the polynomial in \eqref{eq:charge-rank-one-finite}. At fixed \(y\), \(A_n\) is a polynomial of degree at most \(b-1\) in \(n\). For a dominant target and the shifts in \eqref{eq:three-color-difference}, both root coordinates are nonnegative; exchange \(u,v\) to take \(r\geq t\). Split the sum in \eqref{eq:channel-root-convolution} into \(0\leq k\leq r\), \(k=-m\) and \(k=r+m\) for \(m\geq1\). Suppressing the common argument \(y\), this gives
\begin{align}
 (1-z)^{2b}(1-z^2)^{6b-3}B_{r,t}(z)
 &=\sum_{k=0}^{r}z^{r+|t-k|} A_k A_{r-k} A_{|t-k|}\notag\\
 &\quad+\sum_{m\geq1}(z^3)^m A_m A_{r+m}
       \bigl(z^{r+t}A_{t+m}+z^{2r-t}A_{r-t+m}\bigr).
 \label{eq:channel-a2-tails}
\end{align}
In each tail write the product of three \(A\)'s as \(\sum_{\ell=0}^{3b-3}c_\ell m^\ell\). With \(x=z^3\), replace \(\sum_{m\geq1}m^\ell x^m\) by \((x\partial_x)^\ell[x/(1-x)]\). Hence \((1-z^3)^{3b-2}\) clears both tails. Equations~\eqref{eq:channel-root-convolution}--\eqref{eq:channel-a2-tails}, followed by the six-term subtraction, give rational bosonic channels and polynomial fermionic channels for arbitrary \(b\geq1\) and \(f\).

For the row in \eqref{eq:three-color-two-fermion-row}, \(b=2\) gives \(A_n(y)=(n+1)+(1-n)y\); the tail requires only the first three derivatives and the geometric series itself. The \(\mathbf8\) and \(\mathbf{10}\) have root coordinates \((1,1)\) and \((2,1)\). Using \(B_{r,t}(z)=B_{t,r}(z)\) in the six-term subtraction yields
\begin{align*}
 h_{2;(1,1)}(z)&=B_{1,1}(z)-2B_{2,1}(z)+2B_{3,2}(z)-B_{3,3}(z),\\
 h_{2;(3,0)}(z)&=B_{2,1}(z)-B_{3,1}(z)-B_{2,2}(z)+B_{4,2}(z)+B_{3,3}(z)-B_{4,3}(z).
\end{align*}
Inserting \eqref{eq:channel-a2-tails} and multiplying by \((1-z^2)^3(1-z^3)^4(1-z^4)\) gives the individual contributions
\begin{align*}
 K_{2,3;(1,1)}&=2z+4z^2+4z^3+4z^4+2z^5,\\
 K_{2,3;(3,0)}=K_{2,3;(0,3)}&=z^2+6z^3+7z^4+8z^5+4z^6-3z^8-2z^9-z^{10}.
\end{align*}
The adjoint contributes zero at \(z^8\), while each of the two conjugate channels contributes \(-3\). Adding the three polynomials gives \eqref{eq:three-color-two-fermion-row}; the \hyperref[app:case-six]{three-color Koszul calculation} identifies the six first relations at that charge.

\subsection{The weight recursion and its stopping degree at general \texorpdfstring{\(N\)}{N}}
\label{app:channel-cutoff}
Take \(N\geq2\) and \(b\geq1\). At fixed \(s\) there are finitely many fermion colors because each of the \(f(N^2-1)\) modes can be filled only once. The neutralizing bosonic states, in contrast, extend to arbitrarily high \(j\). We first count them degree by degree and then find a polynomial that clears the poles of every bosonic channel that the fermions can reach. The degree of the resulting numerator tells us where the recursion can stop.

\paragraph{Counting weights and pairing colors.} Use formal variables \(x_i\) for the eigenvalues \(\epsilon_i\) and write \(x^\nu=\prod_i x_i^{\nu_i}\), with \(\sum_i\nu_i=0\). In the unit basis \(e_i\), the oscillator in position \((i,k)\), \(i\ne k\), has weight \(\alpha=e_i-e_k\). Each traceless flavor also has \(N-1\) zero weights. Start the fermion table with a single vacuum at \((s,\nu)=(0,0)\). On adding a fermion mode of weight \(\alpha\), the new entry at \((s,\nu)\) is the old entry there plus that at \((s-1,\nu-\alpha)\): these two terms correspond to an empty and an occupied mode. Repeating over all flavors gives the coefficient of every \(w^sx^\nu\). As at three colors, multiplying by the Weyl denominator extracts the highest weights. In components, if \(A(\nu)\) is an ordinary weight multiplicity, the multiplicity of the multiplet of dominant highest weight \(\lambda\) is
\begin{equation}
 \sum_{\pi\in S_N}\operatorname{sgn}(\pi)\,A(\lambda+\rho-\pi\rho),
 \qquad \rho_i=(N+1-2i)/2.
 \label{eq:channel-general-alternation}
\end{equation}
This follows by the same dominant-weight argument as in appendix~\ref{app:three-color-sum}. Save the resulting fermion multiplicities and the list of their dual highest weights for the bosonic calculation.

Let \(B_j(\nu)\) be the bosonic weight multiplicity and let \(B(z,x)=\sum_{j,\nu}B_j(\nu)z^jx^\nu\). The logarithmic derivative of a single oscillator factor is \(z\partial_z\log(1-zx^\alpha)^{-1}=\sum_{k\geq1}z^kx^{k\alpha}\). Adding the derivatives of all factors, multiplying back by \(B\), and equating coefficients gives
\begin{equation}
 jB_j(\nu)=b\sum_{k=1}^j\left[(N-1)B_{j-k}(\nu)
              +\sum_{i\ne l}B_{j-k}\bigl(\nu-k(e_i-e_l)\bigr)\right],
 \qquad B_0(\nu)=\delta_{\nu,0}.
 \label{eq:channel-general-newton}
\end{equation}
For efficient evaluation, the running sum \(S_{\alpha,j}(\nu)=\sum_{k=1}^jB_{j-k}(\nu-k\alpha)\) is obtained as \(B_{j-1}(\nu-\alpha)+S_{\alpha,j-1}(\nu-\alpha)\), starting with \(S_{\alpha,0}=0\). Permuting the color indices leaves \(B_j\) unchanged. Thus one table of integer weights per degree suffices. Apply \eqref{eq:channel-general-alternation} to this table at the requested highest weights and take its scalar product with the fermion multiplicities as in \eqref{eq:three-color-partition}. At fixed \(s\) the resulting series is \((1-z)^b\widehat H_s(z)\), since both the bosonic and the fermionic scalar traces have been removed.

\paragraph{Which poles can occur?} Each off-diagonal boson contributes \(+1\) unit of color at \(i\), \(-1\) at \(k\), and one unit of boson number. Draw an arrow \(i\to k\) for this mode, with \(b\) copies per ordered pair. A bosonic configuration of weight \(\nu\) assigns a nonnegative integer \(n_e\) to each arrow. Its net outgoing minus incoming occupation at each color must equal the corresponding component of \(\nu\). If \(A\) is the matrix with columns \(e_i-e_k\), the generating function at this weight is therefore
\begin{equation}
 \sum_{j\geq0}B_j(\nu)z^j
  =\frac{1}{(1-z)^{b(N-1)}}
       \sum_{\substack{n_e\geq0\ {\rm integral}\\An=\nu}} z^{\sum_e n_e}.
 \label{eq:channel-flow-series}
\end{equation}
The prefactor counts the neutral oscillators. To bound the poles we use the graph description of matrix invariants~\cite{vanDenBerghGraphTrace} and Brion's vertex formula in the form of~\cite[theorem~3.1]{deLoeraSturmfelsUnimodular}. The latter replaces the generating function of allowed integer occupations by a sum of rational functions, one for the allowed directions near each vertex of the real region \(An=\nu,\ n_e\geq0\). Here each such term can be read off from a tree as follows.

Move the lower bounds to \(n_e\geq-\epsilon_e\), with generic small rational \(0<\epsilon_e<1\). This keeps precisely the same integer occupations and separates vertices at which extra bounds originally met. At a vertex all but \(N-1\) occupations are fixed at their lower bounds. The columns of the remaining arrows must be independent: an undirected cycle gives a linear dependence, while \(N-1\) edges connecting all \(N\) vertices without a cycle form a spanning tree \(T\). Once the non-tree occupations are specified, conservation at a leaf fixes the incident tree occupation. Removing that leaf and repeating fixes every tree occupation integrally. In the cone of directions at this vertex the non-tree occupations can consequently take any integer values \(0,1,\ldots\) independently; the tree occupations enforce color conservation.

Assign an integer \(h_i\) to each color by requiring \(h_i-h_k=1\) on every tree arrow \(i\to k\); one overall additive constant is arbitrary. If all non-tree occupations are zero, the total occupation on the tree is \(h\cdot\nu\), by taking the scalar product of \(An=\nu\) with \(h\). Putting one boson on a non-tree arrow \(e:i\to k\) uses one unit of degree and changes the required tree weight by \(-(e_i-e_k)\). Its net cost is therefore
\begin{equation}
 t_e=1-h_i+h_k,\qquad
 \sum_e n_e=h\cdot\nu+\sum_{e\notin T}t_e n_e .
 \label{eq:channel-tree-cost}
\end{equation}
For example, on the chain \(1\to2\to3\) take \(h=(2,1,0)\). Occupying \(3\to1\) once requires one extra boson on each tree arrow to preserve the three color charges: the net cost is \(3\). Occupying \(1\to3\) instead replaces the two tree bosons by one and has net cost \(-1\). Thus the vertex contributes a monomial \(z^{h\cdot\nu}\) and one geometric factor \(1/(1-z^{t_e})\) per non-tree arrow. These are rational vertex terms; the original positive-power series is their sum with the neutral prefactor in \eqref{eq:channel-flow-series}.

Changing a non-tree occupation can have zero net cost. To take the equal-fugacity limit, first give each individual boson on arrow \(e\) a weight \(z\exp(\tau c_e)\) with generic constants \(c_e\). The geometric factors become \(1/(1-z^{t_e}\exp(\tau c'_e))\), where \(c'_e\) includes the compensating tree flow and is nonzero for generic \(c_e\). The original sum converges near \(\tau=0\) for \(0<|z|<1\), so its value there is the constant Laurent coefficient in \(\tau\) of the vertex sum. Each zero-cost factor has a simple pole in \(\tau\). If there are \(k_0\) such factors, at most \(k_0\) derivatives of the remaining analytic factors are needed to take the constant term. At a root of unity this can add at most \(k_0\) to the pole order; it can do so only if some nonzero \(t_e\) already gives a pole there.

Shift the lowest level \(h_i\) to zero. The tree connects adjacent levels, so no level is skipped and the largest is at most \(N-1\). In particular \(|t_e|\leq N\). We write \(\widehat u_m\) for the bound on the pole order of the bosonic weight series \eqref{eq:channel-flow-series} at a primitive \(m\)-th root of unity. This bound applies before cancellations in the Weyl sum. At \(z=1\) count all non-tree factors and the \(b(N-1)\) neutral ones: \(\widehat u_1=b(N^2-1)-(N-1)\). For \(2\leq m\leq N\), count the directed pairs whose cost is divisible by \(m\), including zero costs for the possible derivatives, and subtract the \(N-1\) tree arrows already used to solve the balance equations. This gives
\begin{equation}
 \widehat u_m=\max\!\left(0,\ \max_h
       \left[b\,\#\{(i,k):i\ne k,\ m\mid(1-h_i+h_k)\}-(N-1)\right]\right).
 \label{eq:channel-pole-orders}
\end{equation}
In the inner maximum keep level profiles with at least one nonzero cost divisible by \(m\); if there is none, take \(\widehat u_m=0\). One enumerates profiles by distributing the \(N\) colors among two or more consecutive nonempty levels. A primitive root of order greater than \(N\) cannot be a pole because no nonzero cost reaches that order. These bounds hold for every \(\nu\) and hence survive the finite sums over permutations and fermion colors.

\paragraph{How many bosonic degrees suffice?} A common denominator removes the finite poles. To bound the degree left in the numerator, we also need the growth at \(z=\infty\). For an integer level profile put \(A_h=\sum_{i<k}|h_i-h_k|\) and let \(n_0(h)\) be the number of unordered pairs on the same level. The ordinary weights in \eqref{eq:channel-general-alternation} have \(\nu=\lambda+\rho-\pi\rho\). Along \(h\), the largest charge the fermions can carry is \(f A_h\): fill the positive-weight member of every unequal pair once per flavor. The dual multiplets obey the same bound. Ordering the levels from largest to smallest pairs them maximally with the decreasing entries of \(\rho\); reversing that order gives the minimum. Their difference is \(\sum_{i<k}|h_i-h_k|=A_h\) since consecutive entries of \(\rho\) differ by one. Hence \(h\cdot\nu\leq(f+1)A_h\).

Each positive \(t_e\) gives a decay \(z^{-t_e}\) at infinity; a negative \(t_e\) gives a bounded factor. Differentiating a regulated factor with respect to \(\tau\) preserves these bounds: for \(t_e>0\) the leading term is \(-z^{-t_e}\exp(-\tau c'_e)\), and for \(t_e<0\) it is \(1\). Taking the Laurent constant term in \(\tau\) therefore preserves the bound on the power of \(z\). For two levels separated by \(g>0\), the two directed costs \(1+g,1-g\) have positive parts summing to \(1+g\); an equal-level pair contributes \(2\). All tree costs vanish. Adding the decay from \(b\) copies of each pair and from the neutral modes, the row therefore grows at most as \(z^{a}\), where
\begin{equation}
 a=\max_h\left\{(f+1-b)A_h-b\left[N-1+\binom N2+n_0(h)\right]\right\}.
 \label{eq:channel-infinity}
\end{equation}
Let \(\Phi_m(z)\) be the polynomial with the primitive \(m\)-th roots as zeros, normalized to have constant term one (in particular \(\Phi_1=1-z\)). Equations~\eqref{eq:channel-pole-orders} and~\eqref{eq:channel-infinity} now give the stopping rule:
\begin{equation}
 U(z)=\prod_{m=1}^N\Phi_m(z)^{\widehat u_m},\qquad
 \deg\!\big[U(z)(1-z)^b\widehat H_s(z)\big]\leq J=\deg U+a .
 \label{eq:channel-reconstruct}
\end{equation}
Indeed, the product has no finite poles and is regular at zero, so is a polynomial; its growth at infinity bounds its degree. Compute \eqref{eq:channel-general-newton} through \(j=J\), multiply each row by \(U\), and keep degrees \(0,\ldots,J\). These are all its numerator coefficients. Common factors of \(U\) and all row numerators can then be cancelled. This is the same finite-determination principle used for matrix semi-invariants in~\cite[remark~6.1]{makamMatrixSemi}; here the bound applies simultaneously to every fermion charge under conjugation. For example, at \((3,3,5)\) the consecutive-level counts give \((\widehat u_1,\ldots,\widehat u_5)=(68,32,20,14,11)\) and \(\deg U=212\). Here \(\widehat u_1=68\) exceeds the fixed-locus dimension \(u_1=D_{\rm tl}=48\) of appendix~\ref{app:primary-large-rank}. The five distinct levels \(0,1,2,3,4\) maximize \eqref{eq:channel-infinity}, giving \(a=20-3(4+10)=-22\). Thus the same \(J=190\) determines all 73 rows before any choice of bosonic primaries.

\section{Bosonic reflection and the obstruction to freeness}
\label{app:boundaries}

We first use graded duality to prove the reflection law of lemma~\ref{lem:free-row-reflection}. We then show how splitting the colors into blocks of sizes \(1\) and \(N-1\) can force relations among bosonic dressings. In the singlet integral, the same splitting controls the leading reflection defect at \(z=1\).

\subsection{Bosonic reflection of free charge sectors}
\label{app:reflection-proof}

Recall lemma~\ref{lem:free-row-reflection} of section~\ref{subsec:reflection-test}: \(\Hilb(M;z)\) counts operators at fixed fermion number, and \(D=bN^2-(N^2-1)\) is the dimension of the bosonic quotient. The exceptional Gram model at \(b=N=2\) is treated in section~\ref{subsec:free-side}.

To see where the two exponents come from, fix an irreducible bosonic background up to simultaneous conjugation. The matrices have no common nonzero proper invariant subspace, so their stabilizer in \(PGL_N(\C)\) is trivial. The fermionic color tensors over this background form the fiber. A covariant assigns such a tensor to each configuration, consistently under gauge transformations; this assignment is a section of the associated vector bundle. For both full and traceless matrices, the trace pairing \((A,B)\mapsto\Tr(AB)\) is gauge invariant and nondegenerate. It induces a nondegenerate pairing on each exterior power, so the fermionic fiber at fixed \(s\) is isomorphic to its dual as a color representation.

The volume form on the space of matrices has degree \(bN^2\): under \(X_i\mapsto zX_i\), each differential of a matrix entry scales by \(z\). Contract this form along the \(N^2-1\) gauge directions to obtain a volume form on the quotient. Each infinitesimal gauge transformation is a vector field of the form \(X\,\partial_X\) and has scaling degree zero; their top exterior product is gauge invariant. The quotient volume form therefore still has degree \(bN^2\).

The exceptional configurations omitted above are the \emph{reducible} bosonic tuples: there is a subspace \(0\ne W\subsetneq\C^N\) that \emph{every} \(X_i\) maps into itself. We have constructed the fiber pairing and the quotient volume form only on irreducible backgrounds, whereas the Hilbert series counts polynomial operators on the whole space. To use this pairing globally, we must control what happens on the omitted set. Brion's extension criterion applies if the reducible locus in matrix space and its image in the quotient both have complex codimension at least two~\cite[sections~4.3--4.4]{brion1993modules}. We count them separately, since passing to gauge invariants discards some of the matrix data.

First count the matrix entries, before dividing by conjugation. Fix \(k=\dim W\) and take the first \(k\) basis vectors to span \(W\). The common invariant subspace forces the same block structure on all \(b\) matrices:
\[
 X_i=\begin{pmatrix} A_i&B_i\\ 0&C_i\end{pmatrix},\qquad i=1,\ldots,b .
\]
For fixed \(W\), the vanishing lower-left blocks impose \(bk(N-k)\) independent conditions. Allowing \(W\) to vary in $\C^N$ restores \(k(N-k)\) parameters: locally a \(k\)-plane is the graph of a linear map \(\C^k\to\C^{N-k}\). We choose this plane only once, since it must work for every matrix. Forgetting which plane was chosen can only lower the dimension of the family. Thus the tuples preserving some \(k\)-plane have codimension at least \((b-1)k(N-k)\) in matrix space.

What survives in the quotient? For any word \(u\) in the bosonic matrices, the product \(u(X)\) is again block upper triangular, so \(\Tr u(X)=\Tr u(A)+\Tr u(C)\), independently of the off-diagonal blocks \(B_i\). Since traces of words generate the bosonic invariants~\cite{procesi1976invariant}, the tuple \(X\) and the block diagonal tuple \(A\oplus C\) give the same point of the quotient. This is not in general the same as being related by an invertible change of basis. To see the distinction, conjugate all \(X_i\) by \(g(t)=\operatorname{diag}(t\one_k,\one_{N-k})\). For \(t\ne0\) this stays in the original orbit and replaces \(B_i\) by \(tB_i\); as \(t\to0\) it gives \(A_i\oplus C_i\). Thus the block diagonal tuple lies in the \emph{closure} of the orbit. Each point of the invariant quotient has a unique closed orbit~\cite{mumford1994geometric}; if we take \(X\) on that orbit, the limit belongs to the orbit itself. Every reducible point of the quotient can therefore be represented by two diagonal blocks, neither of which need be irreducible.

It remains to count the two blocks up to independent changes of basis. A tuple of \(b\geq2\) matrices of size \(m\) has \(bm^2\) entries, and its generic conjugation orbit has dimension \(m^2-1\), since only scalars fix a generic tuple. Its quotient therefore has dimension \((b-1)m^2+1\). Taking \(m=k\) and \(m=N-k\) gives a family of dimension \((b-1)[k^2+(N-k)^2]+2\). Its image under direct sum has at most this dimension. Subtracting from the full quotient dimension \(D=(b-1)N^2+1\) gives codimension at least \(2(b-1)k(N-k)-1\).

Both codimension bounds are smallest at \(k=1\) or \(N-1\), so both meet the extension criterion when \((b-1)(N-1)\geq2\). The exception is \(b=N=2\): a reducible closed orbit is then specified by two unordered size-one blocks, each carrying two eigenvalues. This gives four parameters in a five-dimensional quotient, so the exceptional set really is a divisor. The extension argument therefore does not cover the free Gram model treated in section~\ref{subsec:free-side}.

We can now compute the same graded dual in two ways. First use the primary coordinates \(p_1,\ldots,p_D\) on parameter space. Write \(S=\C[p_1,\ldots,p_D]\), \(\deg p_r=d_r\), and \(\sigma=\sum_r d_r\). Since \(dp_r\) has the same boson number as \(p_r\), the volume form \(\Omega_S=dp_1\wedge\cdots\wedge dp_D\) has degree \(\sigma\). The module of polynomial volume forms is therefore \(S\Omega_S=S(-\sigma)\). An element of \(\Hom_S(M,S\Omega_S)\) assigns such a form to each operator and commutes with primary dressing. Under the freeness hypothesis, choose a homogeneous secondary basis $\{\eta_\alpha\}$ for \(M\). The functional dual to a basis operator \(\eta_\alpha\) extracts its dressing coefficient:
\begin{equation}
 \phi_\alpha\!\left(\sum_\beta P_\beta(\boldsymbol p)\eta_\beta\right)=P_\alpha(\boldsymbol p)\,\Omega_S ,
\end{equation}
so that \(\phi_\alpha(P(\boldsymbol p)\eta_\beta)=\delta_{\alpha\beta}P(\boldsymbol p)\Omega_S\). If \(\eta_\alpha\) has charge \(j\), the output \(P(\boldsymbol p)\Omega_S\) has charge \(\sigma-j\) above that of the input \(P(\boldsymbol p)\eta_\alpha\), independently of the dressing.

Now work on the bosonic quotient itself. At an irreducible background \(X\), evaluating the bosonic dressings of an operator \(O\) leaves a tensor \(O(X)\) in the \(s\)-fermion color space. To define its pairing with another such tensor, write \(A^{(a)}\) for a color matrix \(A\) in fermion species \(a\). In the chosen species basis the one-fermion pairing is \(\langle A^{(a)},B^{(c)}\rangle=\delta_{ac}\Tr(AB)\). It is complex bilinear: there is no Hermitian conjugation. For example, for \(O'=\Tr(\psi_a P(X))\) and \(O=\Tr(\psi_c Q(X))\) with full fermion matrices, the contraction is \(\delta_{ac}\Tr(P(X)Q(X))\). For traceless fermions one uses the traceless parts of \(P\) and \(Q\), since their scalar parts do not couple to \(\Psi_a\) or \(\Psi_c\).

For \(s\) fermions, antisymmetrizing the one-fermion contractions gives the determinant pairing
\[
 \left\langle A_1^{(a_1)}\wedge\cdots\wedge A_s^{(a_s)},\,
 B_1^{(c_1)}\wedge\cdots\wedge B_s^{(c_s)}\right\rangle
 =\det_{1\le r,t\le s}\!\left[\delta_{a_r c_t}\Tr(A_r B_t)\right].
\]
Each term pairs all \(s\) slots, with the sign of the permutation needed to match them. Expand \(O'(X)\) and \(O(X)\) in such wedges and extend the formula bilinearly, multiplying their polynomial coefficients at the same \(X\). This defines \(\langle O'(X),O(X)\rangle\) for general operators. The result is a bosonic invariant because every trace in the contraction is unchanged by simultaneous conjugation. Multiplying by the quotient volume form \(\Omega_{\rm quot}\) constructed above defines the functional
\[
 \varphi_{O'}(O)(X)=\langle O'(X),O(X)\rangle\,\Omega_{\rm quot}(X).
\]
This is a contraction of the two tensors, not a product of their fermion operators. For any bosonic invariant \(h\), we have \(\varphi_{O'}(hO)=h\varphi_{O'}(O)\). Conversely, after dividing a form-valued functional by the nowhere-vanishing \(\Omega_{\rm quot}\), one obtains an ordinary linear functional on each color fiber. Nondegeneracy represents it by a unique tensor \(O'(X)\); the pairing is gauge invariant, so these tensors transform as a covariant. The codimension bounds above ensure that this correspondence between $O'$ and $\varphi_{O'}$ on irreducible backgrounds extends uniquely to the full modules~\cite[sections~4.3--4.4]{brion1993modules}. If \(O'\) has boson number \(j'\) and \(O\) has boson number \(k\), their contraction has degree \(j'+k\), and the volume form adds \(bN^2\). Thus \(\varphi_{O'}\) has degree \(j'+bN^2\): the quotient dual is \(M(-bN^2)\).

Why do these two constructions give the same dual, even though their outputs are forms on different spaces? Write \(\mathcal B\) for the bosonic invariant ring. Since \(\mathcal B\) is finite over its parameter ring \(S\), its canonical module (top forms on the smooth quotient, extended across the exceptional set) has the graded description \(\omega_{\mathcal B}\simeq\Hom_S(\mathcal B,S\Omega_S)\)~\cite{bruns3910}. Thus a quotient form can be evaluated on a bosonic invariant \(h\) to return a parameter-space form. In this description an \(S\)-linear functional \(\phi\) and its corresponding \(\mathcal B\)-linear functional \(\varphi\) determine each other by
\[
 \varphi(O)(h)=\phi(hO),\qquad \phi(O)=\varphi(O)(1),\qquad h\in\mathcal B .
\]
The first rule records how \(\phi\) acts on every invariant dressing of \(O\); the second evaluates at the identity dressing. Starting with \(\phi\) gives back \(\phi(O)\) on setting \(h=1\). Starting with \(\varphi\) gives back \(\varphi(hO)(1)=(h\varphi(O))(1)=\varphi(O)(h)\), since multiplication by \(h\) on a form acts by multiplying its argument by \(h\). Both rules preserve degree: dressing by \(h\) adds precisely the degree of the argument \(h\), and \(1\) has degree zero. This identifies \(\Hom_S(M,S\Omega_S)\) with \(\Hom_{\mathcal B}(M,\omega_{\mathcal B})\) as graded modules; it does not require the two volume forms to have the same charge.

A secondary of degree \(j\) generates a copy of \(S(-j)\), whose dual generator has degree \(\sigma-j\). In \(M(-bN^2)\) a secondary of degree \(j'\) has degree \(bN^2+j'\). Matching the degrees pairs the secondary spaces at \(j\) and \(j'=\sigma-bN^2-j\). Thus their counting polynomial \(P_M(z)\) satisfies \(P_M(z^{-1})=z^{bN^2-\sigma}P_M(z)\). For \(M=M_s\) with the scalar fermion traces removed, \(P_M(z)=\mathcal Q_s(z)\). Restoring the primary towers gives \(\Hilb(M;z)=P_M(z)/\prod_r(1-z^{d_r})\). Under inversion the denominator picks up \((-1)^D z^{-\sigma}\), which proves \eqref{eq:free-row-reflection}. In particular, the degrees of the chosen primaries have dropped out of the test.

\paragraph{Relation to Gorenstein symmetry.}
At \(s=0\) the operator module is the bosonic invariant ring \(\mathcal B\) itself. Its canonical module is \(\omega_{\mathcal B}=\mathcal B\,\Omega_{\rm quot}\simeq\mathcal B(-bN^2)\), so \eqref{eq:free-row-reflection} is the usual Gorenstein reflection of the bosonic Hilbert series~\cite{stanley1978hilbert}. This property of the ring fixes the charge of the volume form; it does not imply that an arbitrary \(\mathcal B\)-module is isomorphic to its canonical dual, even up to a grading shift. For the operator module \(M_s\) at fixed \(s>0\), the additional input is the nondegenerate color pairing within that same fermion sector:
\[
 M_s(-bN^2)\ \xrightarrow{\ \sim\ }\ \Hom_{\mathcal B}(M_s,\omega_{\mathcal B}),\qquad
 O'\ \longmapsto\ \bigl[O\longmapsto\langle O',O\rangle\,\Omega_{\rm quot}\bigr].
\]
It is this pairing that returns the dual to the same row. Freeness over the primary ring \(S\) then turns the graded isomorphism into a reflection of secondary multiplicities.

\subsection{A local obstruction to freeness from bosonic dressings}
\label{app:local-dressings}

The signed count in section~\ref{subsec:nonfree-wall} tests all fermion numbers at once. Here we keep the flavor occupations fixed and exhibit dressings which must obey a relation. Take \(b,N\geq2\) and split the color space into blocks of dimensions \(1\) and \(m=N-1\). Choose a bosonic background which acts irreducibly on each block, with the two blocks inequivalent. For \(m>1\) a diagonal matrix with distinct eigenvalues and a cyclic shift suffice on the larger block; for \(m=1\) take distinct eigenvalue tuples. A transformation preserving this background is scalar on each block. Dividing by the common scalar leaves a relative \(U(1)\), whose complexification is \(T=\C^\times\), the group of nonzero complex rescalings between the two blocks.

An off-diagonal fluctuation is a map from one block to the other. Each boson has \(m\) components in either direction, with relative charges \(+1\) and \(-1\). Among the \(bm\) components of a given sign, \(m\) are changes of gauge: the same off-diagonal parameter \(\epsilon\) acts on all \(b\) matrices by \(\delta X_i=[\epsilon,X_i]\). This map is injective because an element of its kernel would intertwine the inequivalent blocks. There remain \(r=(b-1)m\) bosonic coordinates of each sign; call them \(u_i,v_i\), respectively. The fermion background is zero, so all \(m\) charged modes of either sign per fermion species remain available. Luna's slice theorem identifies the completed singlet module near this closed orbit with the covariants of the remaining fluctuations under \(T\)~\cite{luna1973slices,le2006etale,vspenko2017non}. Here completion means allowing power series about the background. The neutral fluctuations supply independent power-series variables, raising depth and dimension equally. It therefore suffices to keep the charged directions.

The neutral bosonic polynomials are generated by \(Z_{ij}=u_iv_j\): in any neutral monomial each \(u\) can be paired with a \(v\). The matrix \(Z=uv^{\mathsf T}\) has rank at most one. Away from zero its two factors are fixed up to relative rescaling, so the ring \(R\) of these polynomials has dimension \(2r-1\). Use a local degree in which each neutral pair \(uv\) counts as one dressing step. For \(f\geq b-1\), fill all \(m\) positive fermion modes in each of the first \(b-1\) flavors and leave the others empty. The resulting fermion state has relative charge \(+r\). Its line is a direct summand of the color space under \(T\), since a torus representation decomposes into one-dimensional characters. To make a singlet, the bosons must supply \(r\) more \(v\)'s than \(u\)'s. Write \(L_{-r}\) for the \(R\)-module of these dressings.

At \(r=2\) the parameters in \eqref{eq:classification-local-relation} are \(Z_{11},Z_{12}+Z_{21},Z_{22}\). Their common zero on the rank-one cone is the origin. Once both diagonal entries vanish, the determinant and the sum of the off-diagonal entries force both remaining entries to vanish. Thus the nine products in section~\ref{subsec:charge-reflections} test a full system of local parameters.

For arbitrary \(r\), a state \(d\) steps above the minimum contains \(d\) factors of \(u\) and \(d+r\) factors of \(v\). Distributing these bosons among the \(r\) modes of each sign gives \(h_d=\binom{d+r-1}{r-1}\binom{d+2r-1}{r-1}\) independent monomials. The ring \(R\) admits \(2r-1\) degree-one parameters. To see this explicitly, use the coefficients of \(u(t)v(t)\), where \(u(t)=\sum_{i=1}^r u_it^{i-1}\) and \(v(t)=\sum_{i=1}^r v_it^{i-1}\). The coefficients are linear in \(Z\), and their simultaneous vanishing implies \(u(t)=0\) or \(v(t)=0\), hence \(Z=0\). Thus they form a homogeneous system of parameters. A free basis would give at least \((2r-1)h_0\) states at the next step just by dressing the lowest states with these parameters. Instead we find
\begin{equation}
 h_1-(2r-1)h_0=-\frac{r-1}{r+1}\binom{2r-1}{r-1}<0
 \qquad (r\geq2).
 \label{eq:local-dressing-deficit}
\end{equation}
The deficit proves that \(L_{-r}\) is not free over this parameter ring, hence does not have full depth at the vertex by the parameter test \eqref{eq:classification-depth-test}. If the original fixed-flavor module had full depth, it would retain full depth upon localization at this orbit and completion. Every direct summand of the completed module would then have full depth as well. The summand \(L_{-r}\), with the independent neutral directions restored, contradicts this. Thus the global sector with occupations \(m\) in the first \(b-1\) flavors and zero in the others is nonfree for every \(f\geq b-1\) and \(r\geq2\). At the exceptional point \(b=N=2\) one has \(r=1\): every charge-\(-1\) dressing is \(v_1\) times a power of \(u_1v_1\), in accord with the free Gram model.

The same count also locates a nonfree sector with all flavors occupied equally. Fill the \(m\) positive modes of every flavor, giving charge \(k=fm\). Replacing the excess \(r\) of negative bosons by \(k\) gives \(h_0(k)=\binom{k+r-1}{r-1}\) and \(h_1(k)=r\binom{k+r}{r-1}\). The shortfall is \((2r-1)h_0(k)-h_1(k)=h_0(k)(r-1)(k-r+1)/(k+1)>0\) for \(k\geq r\geq2\). This threshold also follows from the criterion for shifted Segre products~\cite[proposition~2.1]{Bruns2005Conic}. Indeed, \(L_{-k}\) pairs degree \(d\) in the \(u\)'s with degree \(d+k\) in the \(v\)'s. For two polynomial rings of dimension \(r\geq2\), the resulting module is maximal Cohen--Macaulay exactly when \(\lvert k\rvert<r\). For example, in the \((3,3,2)\) model both occupations \((1,1,0)\) and \((1,1,1)\) are nonfree. The global bosonic charges and flavor multiplicities of the trace relations are computed in appendix~\ref{app:operator-tests}.

\subsection{Reflection of the singlet integral}
\label{app:reflection-blocks}

The block expansion \eqref{eq:reflection-blocks} gives the recursion \eqref{eq:critical-recursion} on the critical line. For \(f\geq b-1\), the leading correction at \(z=1\) identifies the rows that break bosonic reflection.

To prove \eqref{eq:reflection-blocks}, we temporarily distinguish the bosonic factors by independent variables. This allows us to cancel the contributions of closed color cycles before setting all variables equal to \(z\).

\paragraph{The two expansions of a bosonic factor.}
We use the color graph of \eqref{eq:channel-flow-series}~\cite{vanDenBerghGraphTrace}. Each ordered pair \(i\ne k\) has \(b\) arrows \(e:i\to k\), one per factor \(1/(1-Y_e\epsilon_i/\epsilon_k)\). The \(Y_e\) are temporarily independent. Leave the diagonal factors outside the integral and fix one monomial in the Weyl and fermion numerator. Write \(\nu\) for the negative of its exponent vector. The powers \(n_e\) supplied by the denominators must satisfy \(An=\nu\), where \(A\) has columns \(e_i-e_k\). Thus the outgoing minus incoming power at each color cancels the corresponding exponent of the monomial.

Let \(E\) be the set of all arrows. For \(R\subseteq E\) expand the factors in \(R\) at infinity and the others at zero. The constant term for this monomial has coefficient array
\begin{equation}
 F_R=\sum_{An=\nu}
 \prod_{e\notin R}Y_e^{n_e}\one_{n_e\geq0}
 \prod_{e\in R}(-Y_e^{n_e})\one_{n_e<0}.
 \label{eq:reflection-flows}
\end{equation}
Here \(\one\) denotes an indicator. Multiplication by any Laurent polynomial in the \(Y_e\) is well defined coefficient by coefficient.

Each array becomes a Laurent polynomial after multiplication by finitely many geometric denominators. To see this, on each arrow in \(R\) replace \(n_e\) by \(-1-n_e\) and reverse the arrow. Apart from a common monomial and a shift of \(\nu\), we now sum nonnegative integer flows with weights \(Y_e^{-1}\) on reversed arrows and \(Y_e\) elsewhere. On a directed cycle subtract the smallest flow on its arrows from every flow on that cycle. Summing the subtracted amount gives a geometric series with ratio the product of the cycle weights. The remaining assignments have at least one zero on the cycle. Order its arrows, classify by the first zero, delete that arrow and subtract one on each preceding arrow to impose strict positivity there. Each problem has fewer arrows. When no directed cycle remains, order the vertices so all arrows point forward. The flow across each cut is fixed by \(\nu\) and bounds every arrow crossing it. This completes the induction.

\paragraph{The sign of an ordered partition.}
For an ordered partition \(\pi\) with \(\ell\) blocks, let \(R_\pi\) consist of arrows pointing from later to earlier blocks. The rational functions defined by \eqref{eq:reflection-flows} obey
\begin{equation}
 F_E=\sum_\pi(-1)^{N-\ell}F_{R_\pi}.
 \label{eq:reflection-forest}
\end{equation}
Indeed, expand each negative indicator as \(-\one_{n_e<0}=\one_{n_e\geq0}-1\). The term in which we choose \(-1\) on a set \(T\subseteq R\) has sign \((-1)^{|T|}\) and allows arbitrary integer flows on \(T\), retaining the divergence condition and nonnegativity elsewhere.

If the underlying undirected graph of \(T\) contains a cycle, including a pair of parallel edges, translate the flow by one unit around it, using either sign according to the arrow orientation. This changes no constraint. The array is therefore annihilated by \(1-\prod_e Y_e^{\gamma_e}\), where \(\gamma_e\) is the signed change on each arrow. This binomial is nonzero since the variables are independent.

If \(T\) is a forest, its two coefficients in \eqref{eq:reflection-forest} agree because
\[
 \sum_{\pi:\,T\subseteq R_\pi}(-1)^{N-\ell}=1 .
\]
The first block can be any nonempty subset of the sinks of \(T\), including isolated vertices among the sinks. Removing a first block of size \(k\) leaves the same sum on fewer vertices and contributes \((-1)^{k-1}\). The empty graph on zero vertices has sum one. For \(h\geq1\) sinks, induction gives \(\sum_{k=1}^h(-1)^{k-1}\binom hk=1\).

Multiply the difference in \eqref{eq:reflection-forest} by the product of the cycle binomials above and by a common denominator of the \(F_R\). The resulting Laurent polynomial vanishes coefficient by coefficient. Cancelling the nonzero binomials in the Laurent polynomial ring proves \eqref{eq:reflection-forest} before specialization.

\paragraph{Restoring the matrix fugacity.}
Set \(Y_e=z\). After reversal in \(R_\pi\) all arrows between blocks point forward. Every directed cycle is internal and has weight \(z^j\) for some \(j>0\). For \(R=E\) the cycle weights are \(z^{-j}\). Thus the geometric denominators used on either side remain nonzero as rational functions. Summing the numerator monomials, \(F_{R_\pi}\) gives exactly the expansion prescribed by \(\CT_\pi\), while \(F_E\) gives the expansion on equal circles for \(|z|>1\).

For \(|z|>1\) the series at \(z^{-1}\) converges on equal circles. Replacing \(z\) by \(z^{-1}\) in \eqref{eq:reflection-pair} multiplies each pair by \(z^{2b}\). The diagonal bosons give \((-1)^{bN}z^{bN}\). These powers cancel the prefactor in \eqref{eq:reflected-series} since \(2b\binom N2+bN=bN^2\). The remaining sign \((-1)^{(b-1)N^2+1+bN}=(-1)^{N-1}\) converts \((-1)^{N-\ell}\) in \eqref{eq:reflection-forest} into \((-1)^{\ell-1}\), proving \eqref{eq:reflection-blocks}.

\subsection{Order of the reflection defect at unit fugacity}
\label{app:reflection-order}

Take \(b,N\geq2\), \(f\geq b-1\), \(m=N-1\) and \(r=(b-1)m\). We determine the largest pole of \(\widehat H^{(N)}_\star-\widehat H^{(N)}\) at \(z=1\) and the fermion numbers in its coefficient. In \eqref{eq:reflection-blocks} every coefficient at a fixed power of \(u\) on a pair joining different blocks is regular at \(z=1\), by \eqref{eq:reflection-origin}. Only the block integrals and diagonal oscillators can give poles.

For a block of size \(n\), the pole order is bounded by the dimension \(D(n)\) of its pure bosonic quotient. To see this, count the powers of \((1-z)^{-1}\) as the eigenangles approach one another:
\[
 D(n)=\underbrace{bn}_{\text{diagonal modes}}
     +\underbrace{2(b-1)\binom n2}_{\text{root pairs}}
     -\underbrace{(n-1)}_{\text{angular measure}}
     =(b-1)n^2+1 .
\]
Each root pair contributes \(2b\) powers from the bosonic oscillators, of which the Weyl measure cancels two. The last subtraction comes from rescaling the \(n-1\) independent relative angles.

In the leading coefficient we may set all eigenvalue ratios inside the block to one in the fermion character and in any monomial supplied by the other blocks. Indeed, a monomial of nonzero total degree in a block vanishes upon integrating the common angle. Otherwise fix one angle to zero and write the others as \((1-z)y_i\) with angles in \([-\pi,\pi]\). As \(z\to1^-\), each bosonic root pair including the Weyl measure is uniformly bounded after multiplication by \((1-z)^{2(b-1)}\). For a pair involving the fixed angle the bound improves to \(C(1+y_i^2)^{1-b}\), by \eqref{eq:charge-weyl-kernel}. Their product is integrable. Dominated convergence proves the assertion, with a strictly positive limit for the pure bosonic block.

Merging blocks of sizes \(i,j\) raises the bound by \(2(b-1)ij-1>0\). Among nontrivial splittings the bound is therefore largest for two blocks. Comparing their combined dimension with \(D=D(N)\) gives
\[
 D-D(k)-D(N-k)=2(b-1)k(N-k)-1\geq 2r-1 .
\]
Equality holds only for \(k=1\) or \(N-1\). The cut that requires the fewest fermions in section~\ref{subsec:reflection-recursion} also retains the most bosonic degrees of freedom. To show that the pole has order \(D-(2r-1)\) in a given row, we must show that its leading coefficient survives the singlet projection.

In the \(1+m\) splitting, the eigenvalues within each block coincide at leading order. The \(m\) crossing pairs then share one ratio \(u\), the phase of the first block relative to the second. Setting \(z=1\) in their Laurent coefficients in \eqref{eq:reflection-origin} gives
\[
 \left.W(u)^m\right|_{z=1}
 =\left[(-1)^{b-1}u^{b-1}
 \frac{(1+wu)^f(1+w/u)^f}{(1-u)^{2(b-1)}}\right]^m
 =(-1)^r u^r\frac{(1+wu)^{fm}(1+w/u)^{fm}}{(1-u)^{2r}} .
\]
Neutrality under the relative \(U(1)\) selects the constant term in \(u\). The factor \(u^r\) thus requires the remaining fraction to supply \(u^{-r}\). The traceless fermions within the \(m\)-block and the relative trace of the two blocks supply \(f(m^2-1)+f=fm^2\) neutral modes, giving the factor \((1+w)^{fm^2}\).

For ordered block sizes \(n_1,\ldots,n_\ell\), the \(N!/\prod_a n_a!\) choices of labels combine with the \(1/N!\) in \eqref{eq:reflection-blocks} to give the Weyl factors \(1/n_a!\) of the individual blocks, as in \eqref{eq:critical-splittings}. The two orders of \(1+m\) give equal contributions and coincide for \(N=2\), hence the multiplicity \(2-\delta_{N,2}\). Dividing by the two pure bosonic series removes their pole coefficients and gives
\begin{equation}
\lim_{z\to1^-}
 \frac{\widehat H_\star^{(N)}-\widehat H^{(N)}}
 {\widehat H^{(1)}(z,0)\widehat H^{(m)}(z,0)}
 =(-1)^{r+1}(2-\delta_{N,2})(1+w)^{fm^2}
 [u^{-r}]\frac{(1+wu)^{fm}(1+w/u)^{fm}}{(1-u)^{2r}} .
 \label{eq:reflection-leading}
\end{equation}
The minus sign for two blocks in \eqref{eq:reflection-blocks} combines with \((-1)^r\) from the crossing pairs. After removing this common sign, all coefficients on the right of \eqref{eq:reflection-leading} are nonnegative. Even the constant term of \((1-u)^{-2r}\) suffices: selecting \((wu)^i\) and \((w/u)^{i+r}\) from the two fermion factors gives \(w^{r+2i}u^{-r}\) for \(0\leq i\leq fm-r\). The neutral modes add any number from \(0\) to \(fm^2\), filling the gaps and reaching \(2fm-r+fm^2=F-r\).

Thus the leading coefficient is nonzero in every row from \(r\) to \(F-r\). The pole has order \(D(1)+D(m)\), whereas \(D_B(z)\) in \eqref{eq:reflection-defect} has a zero of order \(D\). Their difference gives the exact order of the zero in \eqref{eq:reflection-order}:
\[
 \operatorname{ord}_{z=1}\Delta_s=D-D(1)-D(m)=2r-1 .
\]

For example, at \((b,f,N)=(3,3,2)\) we have \(r=2\) and \(B_{3,2}=3\). In the first unprotected row, the numerator in \eqref{eq:survey-two-fermion-series} gives
\[
 \Delta_2(z)=z^3\mathcal Q_2(z^{-1})-\mathcal Q_2(z)
 =\frac{3(z-1)^3(z+1)^6}{z^3},
\]
which has the predicted third-order zero at \(z=1\).

\section{Molien--Weyl proof of the Casimir law for the width}
\label{app:charge-width-MW}

We derive the input to \eqref{eq:charge-width-casimir} for \(b,N\geq2\), \((b,N)\ne(2,2)\). It suffices to work with one color multiplet \(V_\lambda\) of section~\ref{subsec:charge-covariants}: traces add when several copies or several multiplets are present. Divide its bosonic channel numerator \(K_{b,N;\lambda}\) by the pure row \(\mathcal Q_0\). The primary factors and the free bosonic traces cancel. By the character projection \eqref{eq:MW-group}, the ratio that remains is the average of \(\overline{\chi_{V_\lambda}}\) over the compact group \(PSU(N)=SU(N)/\mathbb Z_N\), with the traceless bosonic oscillator factors as weight. The bar denotes the dual character, as required to extract the multiplicity of \(V_\lambda\). We first locate the region that contributes through order \(x^2\), where \(z=e^{-x}\), and then expand the character there. At two colors, related Laurent coefficients of covariant Hilbert series can also be obtained directly~\cite{HerbigHerdenSeaton2020}.

\paragraph{The measure near the identity.}
Use traceless eigenangles \(\vartheta\) and write \(\alpha(\vartheta)=\vartheta_i-\vartheta_k\), \(i<k\), for a positive root. There are \(N-1\) independent angles. The Weyl measure contributes \(4\sin^2(\alpha(\vartheta)/2)\) per root pair. Each boson contributes the inverse of \((1-e^{-x}e^{i\alpha(\vartheta)})(1-e^{-x}e^{-i\alpha(\vartheta)})\) for that pair and \(N-1\) zero-weight factors. The eigenangle measure is therefore proportional to~\cite{Weyl1939ClassicalGroups,Aharony:2003sx}
\begin{equation}
 \frac{d^{N-1}\vartheta}{(1-e^{-x})^{b(N-1)}}
 \prod_{\alpha>0}\frac{4\sin^2(\alpha(\vartheta)/2)}
 {[(1-e^{-x})^2+4e^{-x}\sin^2(\alpha(\vartheta)/2)]^b}.
 \label{eq:charge-weyl-kernel}
\end{equation}
All root denominators become small together at the identity. Set \(\vartheta=xy\) there. Each root pair contributes \(x^{-2(b-1)}\), the diagonal modes contribute \(x^{-b(N-1)}\), and the angular Jacobian contributes \(x^{N-1}\). With \(\binom N2\) positive roots the net power is \(x^{-(b-1)(N^2-1)}\). After this factor is removed the limiting density is proportional to
\begin{equation}
 \rho_{b,N}(y)=\prod_{\alpha>0}\frac{\alpha(y)^2}{(1+\alpha(y)^2)^b}.
 \label{eq:charge-scaled-density}
\end{equation}
Two estimates justify using this local expression for a quadratic response: its second moment must be finite, and angles outside this neighborhood must have normalized weight smaller than order \(x^2\).

\paragraph{Tails of the rescaled density.}
Inside a sufficiently small fixed identity neighborhood, \(|\sin(\alpha(xy)/2)|\) is comparable to \(x|\alpha(y)|\), so the rescaled density is bounded by a constant times \(\rho_{b,N}\), including when eigenangles coincide. Each root factor is bounded by a constant times \((1+|\alpha(y)|)^{-2(b-1)}\). The slowest decay occurs when several eigenvalues move together and their differences stay small. Order the eigenvalues and use the adjacent gaps \(v_i=y_i-y_{i+1}\geq0\) as coordinates. Increasing \(k\) distinct gaps separates the eigenvalues into \(k+1\) blocks. At most \(\binom{N-k}{2}\) pairs lie within the blocks (the maximum occurs for one large block and \(k\) singletons). Thus at least \(\binom N2-\binom{N-k}{2}=k(2N-k-1)/2\) roots cross an increased gap.

For an explicit integral bound, divide each gap into bins \(2^{h_i}\leq1+v_i<2^{h_i+1}\). A positive root is the sum of consecutive gaps, so its scale is set by the largest bin in that interval. Order the bin sizes. Increasing the \(k\) largest by one bin doubles their scales: the volume times \(1+\|y\|^2\) costs at most a factor \(2^{k+2}\) in the resulting upper bound, whereas the crossing roots supply at least \(2^{-(b-1)k(2N-k-1)}\). Summing the successive differences of ordered bin sizes is therefore a product of convergent geometric sums provided
\begin{equation}
 (b-1)k(2N-k-1)>k+2,\qquad 1\leq k\leq N-1 .
 \label{eq:charge-tail-test}
\end{equation}
For \(k=1\) the condition is \(2(b-1)(N-1)>3\); for \(k\geq2\), \(2N-k-1\geq k+1\) suffices. Thus throughout the stated range both the mass and the second moment of \(\rho_{b,N}\) are finite. At \(b=N=2\), by contrast, the rank-one density is proportional to \(y^2/(1+y^2)^2\) and its second moment diverges.

\paragraph{Holonomies away from the identity.}
Lift such a holonomy to \(SU(N)\). Suppose its distinct eigenvalues have multiplicities \(n_1,\ldots,n_m\), with \(m\ge2\); a single block would be central and hence the identity in \(PSU(N)\). In a sufficiently small neighborhood, differences between blocks stay away from zero. Only the \(\sum_a\binom{n_a}{2}\) root pairs within blocks can give singular factors. Rescaling their \(N-m\) independent angle differences by \(x\) leaves \(m-1\) relative block angles with bounded integration range. Counting powers exactly as at the identity bounds the local mass by
\begin{equation}
 O\!\left(x^{-b(N-1)-2(b-1)\sum_a\binom{n_a}{2}+(N-m)}\right).
 \label{eq:charge-local-pole}
\end{equation}
This bound is uniform within the neighborhood: after rescaling, keep only the simple roots (adjacent differences) of each block in the product bound and bound the other root factors by constants. Each remaining factor decays as \((1+|v|)^{-2(b-1)}\) in its own coordinate, which is integrable for \(b\ge2\). Dividing the local mass by the identity contribution leaves at least the following power of \(x\):
\begin{equation}
 2(b-1)\sum_{a<c}n_an_c-(m-1)
 \ \geq\ 2(b-1)(N-1)-1>2 .
 \label{eq:charge-proper-gap}
\end{equation}
Indeed, the least costly two-block split is \(1+(N-1)\); splitting a block further into sizes \(u,v\) increases the exponent by \(2(b-1)uv-1\). Compactness gives a finite cover outside any fixed identity neighborhood, so its total normalized mass is \(o(x^2)\). This is why a local expansion can determine the curvature of the full integral.

\paragraph{From color charge to curvature.}
Use the same invariant inner product for \(\|y\|^2\) and for the orthonormal Hermitian generators in \(C_2\). On \(V_\lambda\) let \(C_2(V_\lambda)\) denote the eigenvalue of \(C_2\). The trace of any generator vanishes, since the color algebra is simple. Its invariant quadratic trace form must be a multiple of the inner product. To fix the multiple, sum over an orthonormal basis of the \(N^2-1\) generators: their squared sum is precisely \(C_2\). It follows that
\[
 \frac{\Tr_{V_\lambda}(y^2)}{\dim V_\lambda}
 =\frac{C_2(V_\lambda)}{N^2-1}\,\|y\|^2 .
\]
Subtract the constant \(\dim V_\lambda\) from the character before taking the limit. Its contribution to the numerator is exactly that constant times the denominator, so the subleading terms of the normalization need not be expanded. For each eigenvalue the inequality \(|e^{iv}-1-iv|\leq v^2/2\) bounds the subtracted trace, after its vanishing linear term is removed and after division by \(x^2\), by a constant times \(\|y\|^2\). The finite second moment then permits dominated convergence near the identity; \eqref{eq:charge-proper-gap} makes the remaining contribution vanish after division by \(x^2\). Integrating the quadratic trace gives
\begin{equation}
 \frac{K_{b,N;\lambda}(e^{-x})}{(\dim V_\lambda)\mathcal Q_0(e^{-x})}
 =1-\frac{x^2 C_2(V_\lambda)}{2(N^2-1)}
 \frac{\int \|y\|^2\rho_{b,N}(y)\,d^{N-1}y}{\int \rho_{b,N}(y)\,d^{N-1}y}
 +o(x^2).
 \label{eq:charge-character-expansion}
\end{equation}
Both integrals extend over the real space of diagonal traceless \(y\). The constant term recovers the channel rank \eqref{eq:charge-channel-rank}. The logarithmic curvature at \(z=1\) is twice the displayed quadratic coefficient. For the full row, \eqref{eq:charge-channel-rank} and \eqref{eq:charge-binomial} give each channel the weight \(m_{f,s}(\lambda)\dim V_\lambda/\binom Fs\). The weighted sum of \(C_2(V_\lambda)\) is therefore the mean Casimir over all \(s\)-fermion states. Dividing the resulting curvature shift by the one-fermion shift gives \eqref{eq:charge-width-casimir}.

\paragraph{Evaluating the one-fermion width shift.}
One traceless fermion transforms in the adjoint representation; its \(f\) possible flavors cancel out of the normalized character. A diagonal \(y\) acts on the off-diagonal matrix entry \(E_{ik}\) with eigenvalue \(y_i-y_k\), and on the diagonal entries with eigenvalue zero. Thus the trace of its squared action is \(2\sum_{i<k}(y_i-y_k)^2\), where the factor of two counts \(E_{ik}\) and \(E_{ki}\). Using this trace in \eqref{eq:charge-character-expansion} gives the width lost relative to the empty row:
\begin{equation}
 \lambda_{b,N}=\kappa_2(\mathcal Q_0)-\kappa_2(\mathcal Q_1)
 =\frac{2}{N^2-1}\,
 \frac{\displaystyle\int d^{N-1}y\,\rho_{b,N}(y)\sum_{i<k}(y_i-y_k)^2}
      {\displaystyle\int d^{N-1}y\,\rho_{b,N}(y)} .
 \label{eq:charge-lambda-integral}
\end{equation}
The density is given in \eqref{eq:charge-scaled-density}. This expression is positive and involves neither the fermion flavor number nor a choice of normalization for the Casimir.

At \(N=2\) there is only one eigenvalue difference, \(u=y_1-y_2\). Both integrands are even, so one may integrate over \(u\geq0\); the constant Jacobian cancels. For \(b\geq3\), integrating the derivative of \(u^3/(1+u^2)^{b-1}\) gives no boundary term. Hence the integral of \([3u^2-(2b-5)u^4]/(1+u^2)^b\) vanishes, and \eqref{eq:charge-lambda-integral} reduces to
\begin{equation}
 \lambda_{b,2}=\frac{2}{3}\,
 \frac{\displaystyle\int_0^\infty u^4(1+u^2)^{-b}\,du}
      {\displaystyle\int_0^\infty u^2(1+u^2)^{-b}\,du}
 =\frac{2}{2b-5},\qquad b\geq3 .
 \label{eq:charge-lambda-two-color}
\end{equation}

\section{Local Gaussian law and asymptotic independence at two colors}
\label{app:charge-independence}

We derive \eqref{eq:survey-charge-mobius}, prove \eqref{eq:survey-local} and control the error in \eqref{eq:survey-charge-mixed} for \(n=b-2\geq f\). Throughout, \(F=3f\) and the free fermion traces have been removed.

\paragraph{The color integral.}
In the weight variable \(u=e^{i\vartheta}\) of section~\ref{subsubsec:charge-rank-one}, the singlet multiplicity is the weight-zero multiplicity minus the weight-one multiplicity. The integrand is even in \(\vartheta\), so the projection in \eqref{eq:charge-rank-one-numerator} reads
\begin{equation}
 \mathcal Q(z,w)=
 \frac{(1-z^2)^{3b-3}(1+w)^f}{(1-z)^b}
 \int_0^\pi\frac{d\vartheta}{\pi}\,(1-\cos\vartheta)
 \frac{(1+2w\cos\vartheta+w^2)^f}{(1-2z\cos\vartheta+z^2)^b}.
 \label{eq:independence-integral}
\end{equation}
Writing \(t=\tan^2(\vartheta/2)/r_z^2\) as in section~\ref{subsec:charge-exchange} implements the M\"obius map of ref.~\cite[eq.~(D.2)]{deMelloKochJoungYoon2026HiddenFermions} for the vector model. The three factors become
\begin{align*}
 (1-\cos\vartheta)\,d\vartheta&=\frac{2r_z^3\sqrt t}{(1+t r_z^2)^2}\,dt,\\
 1-2z\cos\vartheta+z^2&=(1-z)^2\frac{1+t}{1+t r_z^2},\\
 1+2w\cos\vartheta+w^2&=(1+w)^2\frac{1+t r_z^2 r_w^2}{1+t r_z^2}.
\end{align*}
Combining these factors gives the power \(n-f\) in \eqref{eq:survey-charge-mobius}. The prefactor outside the integral becomes \(2(1+z)^{3n}(1+w)^F/\pi\). Dividing by the value at \(z=w=1\) gives \eqref{eq:survey-charge-mobius}. The polynomial inside the average has degree at most \(n\) in \(t\), so the required moments follow from the beta integral,
\begin{equation}
 \langle t^k\rangle
 =\frac{\Gamma(k+3/2)\Gamma(n+1/2-k)}
        {\Gamma(3/2)\Gamma(n+1/2)}
 =(2k+1)\frac{\binom nk}{\binom{2n}{2k}},
 \qquad 0\leq k\leq n .
 \label{eq:independence-moment}
\end{equation}
The binomial prefactors cancel all denominators in \(r_z,r_w\), so \eqref{eq:survey-charge-mobius} holds as a polynomial identity.

\paragraph{From fugacities to coefficients.}
For \(0\leq k\leq d\) write
\[
 A_{d,k}(j)=[z^j]\left(\frac{1+z}{2}\right)^d r_z^k,\qquad
 \sum_{k=0}^d\binom dk A_{d,k}(j)v^k
 =P_d(j)(1-v)^j(1+v)^{d-j}.
\]
The second identity follows by summing before extracting the coefficient. In particular,
\[
 A_{d,0}(j)=P_d(j),\qquad
 A_{d,2}(j)=P_d(j)\,\frac{(2j-d)^2/d-1}{d-1}\quad(d\geq2).
\]
Multiply two copies of the generating identity with variables \(v,v'\), divide by \(P_d(j)\) and sum over \(j\). The right-hand side is \((1+vv')^d\). Comparing coefficients gives the Krawtchouk orthogonality relation and, by Cauchy--Schwarz,
\begin{equation}
 \sum_{j=0}^d\frac{A_{d,k}(j)A_{d,\ell}(j)}{P_d(j)}
 =\frac{\delta_{k\ell}}{\binom dk},\qquad
 \sum_{j=0}^d |A_{d,k}(j)|\leq \binom dk^{-1/2}.
 \label{eq:independence-bound}
\end{equation}

\paragraph{Uniform local Gaussian estimate.}
Let \(d=3n\) and \(p_s(j)=c_{s,j}/\mathcal Q_s(1)\), with \(1\le f\le n\). The binomial theorem gives \(|A_{m,k}(a)|\le P_m(a)\). Extract \(w^s\) from \eqref{eq:survey-charge-mobius}, divide by \(P_F(s)=\mathcal Q_s(1)/\mathcal Q(1,1)\), and collect powers of \(t\). Equation~\eqref{eq:independence-moment} gives
\[
 \begin{aligned}
 p_s(j)&=P_d(j)+\sum_{k=1}^n a_{k,s} A_{d,2k}(j),\\
 a_{k,s}&=\langle t^k\rangle
 \sum_{\ell=0}^{\min(k,f)}
 \binom{n-f}{k-\ell}\binom f\ell
 \frac{A_{F,2\ell}(s)}{P_F(s)},\\
 |a_{k,s}|&\le\binom nk\langle t^k\rangle
  =(2k+1)\frac{\binom nk^2}{\binom{2n}{2k}}\le 2k+1 .
 \end{aligned}
\]
The bounds follow from binomial convolution and the middle term in \(\binom{2n}{2k}\). They apply even at \(s=0,F\). Write \(C=\cos(\vartheta/2)\), \(S=\sin(\vartheta/2)\). Fourier inversion gives
\[
 \sup_{s,j}|p_s(j)-P_d(j)|
 \le \frac{1}{2\pi}\int_{-\pi}^{\pi} C^n
 \sum_{k=1}^n(2k+1)S^{2k}\,d\vartheta=O(n^{-3/2}).
\]
Indeed \(d-2k\ge n\). On \(|\vartheta|\le\pi/2\) the sum is \(O(\vartheta^2)\) and \(C^n\le e^{-c n\vartheta^2}\). On the complement the integrand is \(O(n^2 2^{-n/2})\).

To pass to the Gaussian, put \(\tau=\sqrt d/2\), \(x=(j-d/2)/\tau\) and \(\phi(x)=e^{-x^2/2}/\sqrt{2\pi}\). The Fourier integral for \(\tau P_d(j)\) has integrand \(e^{-itx}\cos^d(t/\sqrt d)\) on \(|t|\le\pi\sqrt d/2\) with measure \(dt/(2\pi)\). For \(|t|\le d^{1/8}\) the cosine power is \(e^{-t^2/2}[1+O(t^4/d)]\). A Gaussian majorant bounds both tails. Integration gives \(\sup_j|\tau P_d(j)-\phi(x)|=O(d^{-1})\).

Finally \eqref{eq:survey-row-variance} gives \(\sigma_s^2=d/4+O(1)\) uniformly since \(s(F-s)\le F^2/4\) and \(f\le n\). With \(a=\sigma_s/\tau=1+O(n^{-1})\), boundedness of \(\phi\) and \(x\phi'(x)\) gives \(\sup_x|a\phi(x)-\phi(x/a)|=O(n^{-1})\). Combining these estimates proves \eqref{eq:survey-local}.

\paragraph{Departure from independence.}
Expand the two factors in the average in \eqref{eq:survey-charge-mobius}, taking \(i\) powers of \(t\) from the first and \(\ell\) from the second. The \(\ell=0\) terms sum to the product of the marginals, since setting \(w=1\) gives the generating function of \(q_j/\mathcal Q(1,1)\). Hence
\begin{equation}
 \frac{c_{s,j}-P_F(s)q_j}{\mathcal Q(1,1)}
 =\sum_{i=0}^{n-f}\sum_{\ell=1}^f
 \binom{n-f}{i}\binom f\ell\langle t^{i+\ell}\rangle
 A_{3n,2(i+\ell)}(j) A_{F,2\ell}(s).
 \label{eq:independence-sum}
\end{equation}
The term \(i=0,\ell=1\) is
\[
 P_{3n}(j)P_F(s)(x^2-1)(y^2-1)
 \frac{F}{(2n-1)(3n-1)(F-1)} .
\]
Summing this term against \((j-3n/2)^2\) over \(j\) and dividing by \(P_F(s)\) gives \(F(y^2-1)/[2(2n-1)(F-1)]\). This is exactly the difference between \(\sigma_s^2\) and its mean over \(s\) in \eqref{eq:survey-row-variance}. All higher terms drop out of this moment by orthogonality.

The prefactor of \(P_{3n}(j)P_F(s)(x^2-1)(y^2-1)\) is \((6n^2)^{-1}[1+O(f^{-1})]\) uniformly for \(n\geq f\). Replacing it by \(1/(6n^2)\) costs \(O(f^{-1}n^{-2})\) in summed absolute value, since \(x^2\) and \(y^2\) each have binomial mean one.

\paragraph{The remaining terms.}
For \(f\geq2\) and \(1\leq\ell\leq f\), \(\binom F{2\ell}\geq\binom F2\). Group the remaining terms by \(k=i+\ell\geq2\). By \eqref{eq:independence-bound} and the binomial convolution, the sum of their absolute values over the map is at most
\[
 \frac{1}{\sqrt{\binom F2}}
 \sum_{k=2}^n\frac{\binom nk\langle t^k\rangle}{\sqrt{\binom{3n}{2k}}}
 \ \leq\
 \frac{1}{\sqrt{\binom F2}}
 \sum_{k=2}^n\frac{2k+1}{\sqrt{\binom{3n}{2k}}}.
\]
The inequality uses \eqref{eq:independence-moment} and \(\binom nk^2\leq\binom{2n}{2k}\). In the last sum the \(k=2,3\) terms are \(O(n^{-2})\) and \(O(n^{-3})\). For \(n\geq8\) and \(4\leq k\leq n\), we have \(8\leq 2k\leq 3n-8\), so the remaining sum is at most \(\sum_{k=4}^n(2k+1)/\sqrt{\binom{3n}{8}}=O(n^{-2})\). Thus \(\sum_{s,j}|R_{s,j}|=O(f^{-1}n^{-2})\), proving \eqref{eq:survey-charge-mixed} throughout the stated range.

\section{The last occupied bosonic charge}\label{app:roof-degrees}
For each nonzero row, \(R(s)=\deg_z\mathcal Q_s(z)\). We first determine which fermion numbers can occur in a block at zero boson number (section~\ref{subsec:survey-reference}). We then compute the leading term in the translation range (section~\ref{subsec:survey-roofs}) and the highest degree of each spin channel at two colors (section~\ref{subsubsec:roof-low-ranks}).

\paragraph{Pure fermion singlets.}
For a block of \(n\geq2\) colors, write \(d=n^2-1\) and \(F_n=fd\). For two flavors, expand \(\Psi_a=\sum_A\Psi_a^A T^A\) in a color basis with \(\Tr(T^AT^B)=\delta^{AB}\), \(A=1,\ldots,d\). The singlet pair \(\Omega=\Tr(\Psi_1\Psi_2)=\sum_A\Psi_1^A\Psi_2^A\) raises the fermion number by two. Its powers give all even charges from \(0\) to \(2d\).

For odd charges, contract three fermions of the first flavor with the structure constants to form the invariant three-form \(\eta\). Choose a nonzero component of \(\eta\) and \(r\) pairs from \(\Omega\) outside its three color directions. The second-flavor indices identify the pairs uniquely. Since the pairs commute, all orderings contribute with the same sign to \(\eta\Omega^r\). Taking \(0\le r\le d-3\) gives every odd charge from \(3\) to \(2d-3\).

Filling each additional flavor completely adds \(d\) fermions in a color singlet. For \(f\ge2\) the intervals \([2+kd,2d-2+kd]\), \(0\le k\le f-2\), cover all integers from \(2\) to \(F_n-2\) since \(d\ge3\). The empty and filled states are singlets. A single adjoint contains no singlet, and \eqref{eq:charge-ph} excludes its one-hole partner.

\subsection{Proof of the roof translation theorem}
\label{app:roof-translation-proof}
We prove theorem~\ref{thm:roof-translation} using the same trees as in \eqref{eq:channel-tree-cost}. There are two distinct tasks: to exclude all color orderings except one up to permutation, and to compute the coefficient left by this ordering. An estimate at \(z=\infty\) suffices for the first task but not for the second.

\paragraph{The degree bound with the fermion number held fixed.}
By \eqref{eq:charge-ph} we can replace \(s\) by \(t=\min(s,F-s)\). Using the formal eigenvalues \(x_i\) of appendix~\ref{app:channel-cutoff}, write the fermion character at this charge as \(\chi_t(x)=\sum_\mu m_t(\mu)x^\mu\), where \(m_t(\mu)\) counts ordinary color weight states, not irreducible representations. Choose the \(b\) scalar bosonic traces as linear primaries; any later change of parameters leaves \(R-B\) invariant by \eqref{eq:charge-relative-roof}. Cancel these traces and write \(D_B^{\rm tl}(z)=D_B(z)/(1-z)^b\) for the remaining primary product. Thus \(\deg D_B^{\rm tl}(z)=B_{b,N}+b(N^2-1)\) by the pure-row identity \eqref{eq:charge-seed-partner}. At the exceptional pair \((b,N)=(2,2)\) the same equality follows directly: the three quadratic Gram primaries have total degree six, \(b(N^2-1)=6\), and the pure numerator is one. Since the row numerator is a polynomial, its highest power equals its degree of growth at infinity. The symmetric Weyl constant term takes the form
\begin{equation}
 \mathcal Q_t(z)=\frac{D_B^{\rm tl}(z)}{N!(1-z)^{b(N-1)}}\,
 \underset{x}{\operatorname{CT}}\!
 \left[\chi_t(x^{-1})
 \frac{\prod_{i\ne j}(1-x_j/x_i)}{\prod_{i\ne j}(1-zx_i/x_j)^b}\right].
 \label{eq:roof-fixed-ct}
\end{equation}
Here \(\operatorname{CT}\) selects zero net color charge, and the neutral bosons give the displayed factor outside the constant term. The use of the dual fermion character is immaterial since the adjoint is self-dual. If \(x^{-\eta}\) is selected from the Weyl numerator and \(x^{-\mu}\) from the fermions, the bosonic arrows must carry \(\nu=\mu+\eta\).

In the tree expansion of this bosonic weight series, assign heights \(h_i\) as in \eqref{eq:channel-tree-cost} and permute the colors so \(h_1\geq\cdots\geq h_N\). Neighbors on a tree differ by one, so a path from the highest to the lowest vertex visits every intermediate integer; consecutive gaps in the sorted list are zero or one. Define \(M_h(t)\) to be the sum of the largest \(t\) entries of the adjoint weight list measured by \(h\): each flavor supplies \(h_i-h_j\) for every \(i\ne j\) and \(N-1\) zeros. The Pauli principle gives \(h\cdot\mu\leq M_h(t)\), with equality attained by filling the indicated slots. For each pair \(i<j\) the Weyl factors allow either sign of the root or zero, so \(h\cdot\eta\leq A_h=\sum_{i<j}(h_i-h_j)\).

In the large-\(z\) estimate of appendix~\ref{app:channel-cutoff}, filling all positive-height fermion modes gives \(fA_h\). At fixed fermion number we replace \(fA_h\) by \(M_h(t)\) for each profile \(h\) in \eqref{eq:channel-infinity}. The Weyl contribution and the bosonic decay are unchanged, including the treatment of zero-cost arrows. Adding \(\deg D_B^{\rm tl}(z)\) gives the following upper bound on the degree contributed by this profile:
\begin{equation}
 U(h)=B_{b,N}+M_h(t)-(b-1)A_h+b\bigl[\tbinom N2-n_0(h)\bigr].
 \label{eq:roof-tree-bound}
\end{equation}

\paragraph{Why the principal ordering wins.}
For \(h_*=(N-1,N-2,\ldots,0)\), the one-boson theorem \eqref{eq:survey-principal-roof} gives \(M_{h_*}(t)=R_{1,f,N}(s)\). There are no equal pairs, and \(A_{h_*}=\sum_{i=1}^{N-1}i(N-i)=\binom{N+1}{3}\): the \(i\)-th unit height gap is crossed by \(i(N-i)\) pairs. Hence \(U(h_*)\) is the claimed absolute roof in \eqref{eq:roof-translation}. Suppose \(h\) lacks \(k\geq1\) of those gaps. Then \(A_{h_*}-A_h\) is the sum of \(i(N-i)\) over the missing gaps, bounded by \(k\lfloor N^2/4\rfloor\). Each missing gap also gives a distinct adjacent equal pair, so \(n_0(h)\geq k\).

To compare fermion heights, choose a state realizing \(M_h(t)\) and give first priority in any tie to the \(1\to N\) mode. This is a mode of largest \(h\)-height, so \(\min(t,f)\) copies can be occupied. All remaining modes can be chosen to be forward arrows \(i\to j\) with \(i<j\), or Cartan zeros: this set contains all strictly \(h\)-positive modes and has \(f[\binom N2+N-1]\geq F/2\) slots even when some heights tie. Passing to \(h_*\) gains \(k\) units on each occupied \(1\to N\) and loses nothing on the other slots. The maximum for \(h_*\) is at least the height of this particular state, giving \(M_{h_*}(t)-M_h(t)\geq k\min(t,f)\). Subtracting \eqref{eq:roof-tree-bound} now yields
\begin{equation}
 U(h_*)-U(h)\ \geq\ k[\min(t,f)-q]+b\,n_0(h),
 \qquad q=(b-1)\lfloor N^2/4\rfloor .
 \label{eq:roof-tree-gap}
\end{equation}
Thus when \(t,f\geq q\), no nonprincipal profile can contribute at \(U(h_*)\).

\paragraph{The coefficient of the principal chain.}
Fix the decreasing principal ordering. Each tree edge must go down by one unit, so the tree must use the chain \(1\to2\to\cdots\to N\), choosing one of the \(b\) species at each link. Only a fermion weight \(\mu\) of height \(M_{h_*}(t)\) and the largest Weyl shift can reach \(U(h_*)\). For each \(i<j\) the unique extremal monomial in \((1-x_i/x_j)(1-x_j/x_i)\) for the required shift is \(-x_j/x_i\). Their product is \((-1)^{\binom N2}x^{-2\rho}\): it gives \(\eta=2\rho=(N-1,N-3,\ldots,1-N)\), with prefix sums \(\sum_{j\leq i}(2\rho)_j=i(N-i)\). With all non-tree occupations initially set to zero, flow conservation forces the occupancy of chain link \(i\to i+1\) to be \(\sum_{j\leq i}(\mu_j+2\rho_j)\). A principal-maximizing fermion configuration necessarily fills \(\min(t,f)\) copies of the highest root \(1\to N\), with only forward or neutral modes besides: principal-positive modes and neutral modes already suffice up to half filling. Each prefix of \(\mu\) is consequently at least \(\min(t,f)\). The unperturbed chain flows are strictly positive, so each choice of tree species is a genuine vertex and remains so under the small lower-bound perturbation used above.

Keep distinct fugacities on individual arrows, each of the form \(zu_e\). An upward arrow \(j\to i\), \(i<j\), has positive cost \(1+j-i\): adding it requires one extra boson on every chosen chain edge from \(i\) to \(j\). Its geometric factor at infinity starts with the negative inverse of this whole monomial. It therefore contributes one minus sign and subtracts one fugacity power from every link it crosses. All \(b\binom N2\) upward arrows behave this way. A forward arrow skipping one or more links has negative cost and contributes one at leading order. There are \(b\,i(N-i)\) upward arrows crossing cut \(i\); the remaining exponent of the selected species fugacity on link \(i\to i+1\) is thus
\begin{equation}
 L_i=\sum_{j\leq i}(\mu_j+2\rho_j)-b\,i(N-i)
     =\sum_{j\leq i}\mu_j-(b-1)i(N-i).
 \label{eq:roof-chain-cut}
\end{equation}
In particular \(L_i\geq0\) whenever \(\min(t,f)\geq q\). The inverse fugacities of the upward arrows themselves are common to all species choices and tend to one.

It remains to sum the zero-cost directions. Suppress the link index and let \(u_1,\ldots,u_b\) be the fugacities on its \(b\) parallel forward arrows. If the tree uses species \(a\), adding a boson of species \(c\ne a\) replaces one of species \(a\) without changing the degree. Its factor is \(1/(1-u_c/u_a)\). Thus for a remaining exponent \(L\) the sum over the species chosen by the tree is
\begin{equation}
 S_L(u)=\sum_{a=1}^b\frac{u_a^L}{\prod_{c\ne a}(1-u_c/u_a)} .
 \label{eq:roof-chain-species}
\end{equation}
For \(L\geq0\), resolve \(\prod_c(1-u_cv)^{-1}\) into simple fractions in \(v\). The coefficient of \(1/(1-u_av)\) is obtained by multiplying by \(1-u_av\) and setting \(v=1/u_a\), giving precisely the denominator factor in \eqref{eq:roof-chain-species} inverted. Taking the coefficient of \(v^L\) gives \(S_L(u)=[v^L]\prod_c(1-u_cv)^{-1}\), a polynomial with a regular equal-fugacity limit. In particular \(S_L(1,\ldots,1)=\binom{L+b-1}{b-1}\), the number of ways to share \(L\) bosons among \(b\) species. The species choices on consecutive links are independent. Hence every maximal \(\mu\) has positive magnitude at this degree, proportional to \(m_t(\mu)\prod_{i=1}^{N-1}\binom{L_i+b-1}{b-1}\).

All these terms have the same sign. There are \(\binom N2\) signs from the Weyl numerator, \(b\binom N2\) from upward arrows, \(b(N-1)\) from the neutral oscillators at infinity and \((b-1)(N^2-1)\) from the nonlinear primary factors. The last count is the dimension of the traceless bosonic quotient: \(b(N^2-1)\) coordinates minus \(N^2-1\) gauge directions on a generic orbit. Since \(N^2-1\) and \(N-1\) have the same parity, the neutral and primary signs together give \((-1)^{N-1}\). The \(N!\) orderings give identical contributions after setting the fugacities equal and cancel the \(1/N!\) in \eqref{eq:roof-fixed-ct}. For the primary product specified there the result is
\begin{equation}
 [z^{U(h_*)}]\mathcal Q_t(z)
 =(-1)^{(b+1)\binom N2+N-1}
 \sum_{\mu:\,h_*\cdot\mu=M_{h_*}(t)}m_t(\mu)
 \prod_{i=1}^{N-1}\binom{L_i+b-1}{b-1}\ne0 .
 \label{eq:roof-chain-coefficient}
\end{equation}
There is at least one maximizing state by the filling construction. This proves that \(U(h_*)\) is an occupied degree, not just an upper bound. The sign is not assumed positive, and no freeness of the row has been used.

\paragraph{The last row before the translation sets in.}
Take \(f\geq q,\ t=q-1\). Inequality~\eqref{eq:roof-tree-gap} still excludes every competing profile, since \(b\,n_0(h)-k\geq(b-1)k>0\). Now \(t<f\), so every principal maximizer occupies only \(1\to N\) and has the same weight \(\mu=t(e_1-e_N)\). At a cut maximizing \(i(N-i)\), equation~\eqref{eq:roof-chain-cut} gives \(L_i=-1\). We cannot count this factor by a nonnegative boson occupancy; instead return to the exact same rational sum \eqref{eq:roof-chain-species}. It vanishes even before any fugacities are equated:
\[
 S_{-1}(u)=\sum_{a=1}^b
 \frac{u_a^{\,b-2}}{\prod_{c\ne a}(u_a-u_c)}=0 .
\]
Indeed, interpolate the polynomial \(v^{b-2}\) at the \(b\) distinct values \(u_a\). The coefficient of \(v^{b-1}\) in its Lagrange interpolation is the sum displayed here, whereas \(v^{b-2}\) has no such term. One vanishing link kills the whole chain contribution. Since no other profile reaches this degree, the roof is strictly lower at \(t=q-1\), completing the proof including the endpoint.

\subsection{Highest degree of a two-color spin channel}\label{app:two-spin-degree}
The spin sum in section~\ref{subsubsec:charge-rank-one} gives a change of branch at \(\ell=b-1\). To prove \eqref{eq:survey-spin-degree}, put \(n=b-2\) and absorb the monomial in \eqref{eq:charge-rank-one-finite} into \(U_{n,\ell}(z)=z^\ell A_\ell(z^2)\). Explicitly,
\begin{align}
 U_{n,\ell}(z)&=z^\ell\sum_{r=0}^{n+1}
 \binom{n+\ell+1}{\ell+r}\binom{n+1-\ell}{r}z^{2r},\notag\\
 K_{b,2;\ell}(z)&=(1+z)^n\frac{U_{n,\ell}(z)-U_{n,\ell+1}(z)}{(1-z)^2}.
 \label{eq:survey-U}
\end{align}
In \eqref{eq:charge-rank-one-finite} the signs in the two falling products cancel, giving the coefficient identity
\[
 \binom{b+\ell-1}{\ell}
 \frac{(1-b)_r(\ell+1-b)_r}{(\ell+1)_r\,r!}
 =\binom{b+\ell-1}{\ell+r}\binom{b-1-\ell}{r}.
\]
For a negative upper entry the binomial is the falling product divided by \(r!\). It follows that \(C_{b,\ell}=U_{n,\ell}/(1-z^2)^{2b-1}\). To isolate spin \(\ell\) one subtracts the next weight and divides by \((1-z)^b\) for the \(b\) neutral oscillators. Multiplication by the Gram numerator factor \((1-z^2)^{3b-3}\) leaves \((1-z^2)^{b-2}/(1-z)^b=(1+z)^n/(1-z)^2\), giving the second line of \eqref{eq:survey-U}. Since \(K_{b,2;\ell}\) is a polynomial by \eqref{eq:charge-rank-one-numerator} and \(1+z\) is nonzero at \(z=1\), the difference of the two \(U\)'s is divisible by \((1-z)^2\). Passing from this difference to \(K\) changes its degree by \(n-2\) and preserves its leading coefficient.

If \(0\leq\ell\leq n\), the second binomial in \(U_{n,\ell}\) ends at \(r=n+1-\ell\); the first binomial there is \(\binom{n+\ell+1}{n+1}>0\). For \(U_{n,\ell+1}\) the last index is one smaller, \(r=n-\ell\). Their degrees are consequently \(\ell+2(n+1-\ell)=2n+2-\ell\) and \(\ell+1+2(n-\ell)=2n+1-\ell\). The former wins with positive coefficient. Adding \(n-2\) gives \(\deg K_{b,2;\ell}=3n-\ell\).

If \(\ell\geq n+1\), every term of \(U_{n,\ell}\) has degree at most \(\ell+2n+2\). The \(r=n+1\) term of \(U_{n,\ell+1}\) has degree \(\ell+2n+3\): its first binomial is one and its second is \(\binom{n-\ell}{n+1}=(-1)^{n+1}\binom{\ell}{n+1}\ne0\). Thus the subtraction has top coefficient \((-1)^{n+2}\binom{\ell}{n+1}=(-1)^b\binom{\ell}{b-1}\), and the kernel has degree \(\ell+2n+3+n-2=3n+\ell+1\). These comparisons include the first high spin \(\ell=n+1\) and \(b=2\) (\(n=0\)). Since \(3n=B_{b,2}\), this proves both branches of \eqref{eq:survey-spin-degree}.

\section{Resolution length, large-flavor charge profiles and lattice sign changes}
\label{app:sign-estimates}
We first prove the resolution length theorem at finite \(f\). We then derive the signed and positive profiles of proposition~\ref{prop:common-profile} and use the two-color spin sum to count sign reversals on the entire half-filled row.

\subsection{Proof of the resolution length theorem}
\label{app:resolution-length}
The two bounds in theorem~\ref{thm:strip-amplitude} come from different matrix configurations. The common zero set of the primaries bounds the length from above before projection onto singlets. To attain the bound we examine fluctuations about a closed orbit with unbroken Cartan torus.

\paragraph{Independence of the primary parameters.}
Write \(\cB=\cB_{b,N}\) for the full bosonic invariant ring and \(S=\C[\boldsymbol p]\) for the polynomial ring on a homogeneous system of \(D\) parameters. Let \(M\) be a nonzero row or a nonzero flavor sector. Since \(\cB\) is finite over \(S\), the graded quotient \(\cB/(\boldsymbol p)\) is finite dimensional. Every positive-degree element of this quotient is nilpotent. Hence the radical of \(S_+\cB\) is \(\cB_+\). Depth depends only on the radical of the ideal, so the graded Auslander--Buchsbaum formula over the regular ring \(S\) gives~\cite{bruns3910,eisenbud2013commutative}
\[
 \pd_S M=D-\depth_{S_+}M=D-\depth_{\cB_+}M .
\]
This proves the claimed independence. In particular we can choose the \(b\) scalar traces as parameters and extend a parameter system for the traceless quotient. Adjoining these independent variables increases both dimension and depth by \(b\). In the rest of this proof \(A=\C[W]\), \(W=\mathfrak{sl}_N^{\oplus b}\), \(B=A^G\) and \(S=\C[\boldsymbol p]\subset B\) refer to the traceless problem, with \(D_{\rm tl}=D-b\) parameters.

\paragraph{The ambient Koszul homology.}
The same radical argument in \(B\) identifies the common zero locus of \(\boldsymbol p\) in \(W\) with the null cone \(\mathcal N\) for any choice of homogeneous parameters (appendix~\ref{app:primary-existence}). The Hilbert--Mumford criterion characterizes it as the tuples contracted to zero by a complex one-parameter subgroup of \(G\)~\cite{mumford1994geometric}. Diagonalize this subgroup and order its weights in decreasing order. Only entries of strictly positive weight can be nonzero, so all matrices are strictly upper triangular. Conversely, strictly decreasing weights contract any such tuple.

The space of tuples together with a compatible complete flag is a vector bundle of rank \(bq\) over the irreducible flag variety of dimension \(q\), where \(q=\binom N2\). Its image \(\mathcal N\) is therefore irreducible. Over a dense open set one matrix is regular nilpotent: the kernels of its successive powers recover the flag uniquely. The map forgetting the flag is thus birational and \(\dim\mathcal N=(b+1)q\)~\cite[example~2.1]{KraftWallach2006Nullcone}.

Put \(I=(\boldsymbol p)A\) and \(k=\operatorname{codim}_W\mathcal N\). The grade of \(I\) is the maximal length of a regular sequence in \(I\). Since the polynomial ring \(A\) is Cohen--Macaulay, \(\operatorname{grade}_A I=\operatorname{ht} I=k\). The depth theorem for the Koszul complex~\cite[theorem~1.6.17]{bruns3910} gives
\[
 \max\{i:H_i(\boldsymbol p;A)\ne0\}
 =D_{\rm tl}-\operatorname{grade}_A I
 =D_{\rm tl}-k=\delta_{b,N},
\]
where the last step is \eqref{eq:strip-excess}.

We spell out the local reduction since we will also need the multiplicities in appendix~\ref{app:betti-profile}. At a prime containing \(I\), we can make an invertible change of the primary equations so that the first \(k\) form a regular sequence. At each of the \(k\) steps, prime avoidance over the infinite residue field gives a linear combination outside the associated primes of the preceding quotient. The change of basis preserves the local Koszul complex up to isomorphism; here we forget the internal grading. Taking homology first in the regular slots leaves \(D_{\rm tl}-k\) equations in the quotient ring. Away from the zero fiber the complex is exact since some primary is a unit.

At the generic point \(\mathfrak p=\sqrt I\) the regular local ring \(A_{\mathfrak p}\) has dimension \(k\). The \(k\) cuts leave an Artinian complete intersection. Its maximal ideal is nilpotent, so its socle, the subspace annihilated by the maximal ideal, is nonzero. Multiply a nonzero socle element by the wedge of all remaining Koszul variables. Each remaining equation kills the coefficient, and there is no higher chain that could give this cycle as a boundary. This proves survival in top degree. The same reduction applies in the full matrix ring: the scalar traces vanish on the cone, so its codimension there is \(D-\delta_{b,N}\), even for a parameter system that does not list the traces separately. Tensoring with a fermion space and taking singlets are exact operations by \eqref{eq:universal-covariant-koszul}, proving the upper bound in every sector.

\paragraph{The depth of the extremal dressing module.}
At the diagonal background of section~\ref{subsec:strip-amplitude}, let \(P=\C[x_1,y_1,\ldots,x_h,y_h]\) and \(R=P^T\), with \(h=(b-1)q\) and \(\ell=N-1\). The weights include every root with both signs. A point with all coordinates nonzero has closed torus orbit of dimension \(\ell\), so \(\dim R=2h-\ell\). Let \(L=P_{-\lambda_\ast}\) be the \(R\)-module of dressings of weight \(-\lambda_\ast\) in \eqref{eq:strip-extremal-dressing}.

The \(u_i=x_i y_i\) form a regular sequence in \(P\), since they involve disjoint pairs of variables. All \(u_i\) have weight zero, so at each step taking a given weight space commutes with quotienting by the preceding \(u_i\). The sequence is therefore regular on both \(R\) and \(L\). In \(L/(u_1,\ldots,u_h)L\) the nonzero class of \(y_\ast\) is annihilated by the entire positive-degree ideal \(R_+\), by the monomial argument in the text. The quotient has depth zero at \(R_+\), hence \(\depth_{R_+} L=h\).

Equivalently, extend the \(u_i\) to a homogeneous system of parameters for \(R\) by adjoining \(h-\ell\) elements. In the complex left after eliminating the \(u_i\), the product of \(y_\ast\) with the wedge of the remaining \(h-\ell\) Koszul variables gives a nonzero top class. These variables label constraints. The physical fermions enter through a weight \(+\lambda_\ast\) in the chosen flavor sector, supplied by the occupations in \eqref{eq:strip-padding}.

\paragraph{From the local slice to the global module.}
Let \(p\in\Spec B\) be the quotient point of this closed orbit. As in appendix~\ref{app:local-dressings}, Luna's slice theorem identifies the completed singlet module at \(p\) with the completed covariants of the fluctuations under the stabilizer~\cite{luna1973slices,vspenko2017non}. Here the stabilizer is the whole Cartan torus. Ordering the distinct eigenvalues of \(Y_1\) locally removes Weyl permutations; the off-diagonal fluctuations of \(Y_1\) are gauge directions. The slice consists of the charged pairs in \(P\) and \(b\ell\) neutral diagonal coordinates.

For each \(h\le s\le F-h\), choose a flavor multidegree \(\svec\) as in \eqref{eq:strip-padding}. The occupied state of weight \(+\lambda_\ast\) spans a direct summand of the fermion representation restricted to \(T\). Its singlet dressings give a direct summand of the completed module, obtained from \(L\) by adjoining the \(b\ell\) neutral variables and completing at the origin. The neutral variables raise both dimension and depth by \(b\ell\); completion preserves depth.

Let \(a\in\Spec S\) be the image of \(p\). Since \(B\) is finite over \(S\), completion at \(a\) splits the module as a direct sum of completions at the finitely many points above \(a\). In the factor at \(p\), the ideal generated by the primary deviations \(p_i-a_i\) has radical the maximal ideal. Thus the depth of the dressing summand over the completed parameter ring is \(h+b\ell\). That ring is regular of dimension \(D_{\rm tl}=2h-\ell+b\ell\), so Auslander--Buchsbaum gives projective dimension
\[
 D_{\rm tl}-(h+b\ell)=h-\ell=\delta_{b,N}.
\]
A global free resolution stays exact under localization and completion. Its length must therefore be at least the projective dimension of this summand. Together with the upper bound this proves theorem~\ref{thm:strip-amplitude}. In particular the \(u_i\) need not be global primary trace operators.

\subsection{The signed profile as an angular average}\label{app:angular-profile}
We first evaluate the transform \eqref{eq:survey-many-f-transform} at \(w=1\), including the one-boson case for comparison. We then recover the same profile at fixed fermion number.

For a holonomy eigenangle difference \(\vartheta_i-\vartheta_k\), the normalized fermion factor in the Molien--Weyl integral is \(\cos^{2f}((\vartheta_i-\vartheta_k)/2)\). It restricts each difference to order \(f^{-1/2}\). Rescale the traceless angles as \(\vartheta_i=y_i/\sqrt f\) near the identity of the effective gauge group. For each \(i<k\) the fermions now give \(\exp[-(y_i-y_k)^2/4]\), the Weyl measure supplies \((y_i-y_k)^2\), and the charged bosons give \([t^2+(y_i-y_k)^2]^{-b}\), up to overall powers of \(f\). Each primary factor \(1-z^{d_r}\) contributes \(d_r t/\sqrt f\) to leading order; the factor \(\prod_r d_r\) cancels in the normalized transform. Thus, unlike the finite-\(f\) polynomial, this fixed-\(b\) profile is insensitive to the choice of primary degrees.

The fermion Gaussian depends only on the sum \(\sum_{i<k}(y_i-y_k)^2\), whereas the bosons give a separate denominator for each pair of colors. To do the radial integral, we first combine those denominators. Consider three colors and write \(A_{ik}=t^2+(y_i-y_k)^2\). With \(T_{23}=1-T_{12}-T_{13}\), the Feynman parameter identity replaces the product by an integral over a single denominator:
\[
 \frac{1}{A_{12}^b A_{13}^b A_{23}^b}
 =\frac{\Gamma(3b)}{\Gamma(b)^3}
 \int_0^1 dT_{12}\int_0^{1-T_{12}} dT_{13}\,
 \frac{(T_{12}T_{13}T_{23})^{b-1}}
 {(T_{12}A_{12}+T_{13}A_{13}+T_{23}A_{23})^{3b}} .
\]
The same identity at any \(N\) introduces one integration variable \(T_{ik}\) per color pair. These variables are nonnegative and sum to one, with joint weight proportional to \(\prod_{i<k}T_{ik}^{b-1}\). In particular the common \(t^2\) term is unchanged: \(\sum_{i<k}T_{ik}A_{ik}=t^2+\sum_{i<k}T_{ik}(y_i-y_k)^2\). The bosons now depend on a \emph{weighted} sum of squared differences, while the fermion Gaussian depends on the \emph{unweighted} sum.

Their ratio is the \(Y\) that appears in the continuum profile. To see why it is independent of the radial variable, write \(y_i=r u_i\) with \(\sum_i u_i=0\) and \(\sum_i u_i^2=1\). Tracelessness gives \(\sum_{i<k}(y_i-y_k)^2=N r^2\), so the radial factors in the ratio cancel:
\[
 Y=\frac{\sum_{i<k}T_{ik}(y_i-y_k)^2}{\sum_{i<k}(y_i-y_k)^2}
  =\frac{\sum_{i<k}T_{ik}(u_i-u_k)^2}{\sum_{i<k}(u_i-u_k)^2}.
\]
At fixed \(u\) and \(T_{ik}\), the radial integral therefore contains the Gaussian \(e^{-Nr^2/4}\) and the combined bosonic factor \((t^2+Nr^2Y)^{-b\binom N2}\). After this integral, one still averages over the direction \(u\), with Weyl weight \(\prod_{i<k}(u_i-u_k)^2\) relative to spherical measure, and independently over the Feynman parameters with the weight above. This is the average denoted by brackets below.

To see where the number of bosonic matrices matters, rescale the radial variable by \(r\mapsto tr\) and count the powers of \(t\) outside the integral. The eigenangle measure including the Weyl factor is proportional to \(r^{N^2-2}\,dr\) at fixed direction, so it supplies \(t^{N^2-1}\). Each traceless bosonic matrix contributes \(t^{-(N^2-1)}\) from its neutral and charged modes combined, and each primary contributes one power of \(t\). For \(b\geq2\) the generic stabilizer in \(PGL_N(\C)\) is trivial: subtracting the \(N^2-1\) color-orbit directions from the \(b(N^2-1)\) traceless matrix entries leaves \((b-1)(N^2-1)\) primaries. The powers of \(t\) therefore cancel. For \(b=1\) the measure and the single bosonic matrix already cancel each other's powers. Diagonal color rotations stabilize a generic diagonalized matrix, leaving its \(N-1\) independent eigenvalue coordinates on the quotient. The corresponding trace primaries, of degrees \(2,\ldots,N\), leave an overall factor \(t^{N-1}\).

The remaining radial integral has the same form in both cases. Introducing a Schwinger parameter \(v\) for the combined denominator and doing the Gaussian integral over \(r\) gives
\[
 \int_0^\infty \frac{r^{N^2-2}e^{-Nt^2r^2/4}}{(1+Nr^2Y)^{b\binom N2}}\,dr
 \ \propto\ \int_0^\infty \frac{v^{b\binom N2-1}e^{-v}}{(t^2+4vY)^{(N^2-1)/2}}\,dv .
\]
For \(b\geq2\) this is the kernel to invert: the inverse Laplace transform of \((t^2+4vY)^{-(N^2-1)/2}\) is a power of \(x\) times a Bessel function, and the \(v\) integral gives the confluent hypergeometric function below. For a single matrix one sets \(b=1\) in the same kernel, but must also invert the extra factor \(t^{N-1}\) multiplying it. This amounts to differentiating the inverse of the \(b=1\) kernel \(N-1\) times with respect to \(x\). Before differentiation its expansion starts at \(x^{N^2-2}\), so no boundary terms occur at \(x=0\); the leading power becomes \(x^{N(N-1)-1}\). The two profiles are therefore, for \(x\geq0\),
\begin{equation}
 \begin{aligned}
 b=1:\quad
 \Phi_{1,N}(x)&\ \propto\ x^{N(N-1)-1}
 \left\langle {}_1F_1\!\left(\tfrac{N^2-1}{2};\tfrac{N(N-1)+1}{2};-Yx^2\right)\right\rangle,\\[3pt]
 b\geq2:\quad
 \Phi_{b,N}(x)&\ \propto\ x^{N^2-2}
 \left\langle {}_1F_1\!\left(\tfrac{bN(N-1)}{2};\tfrac{N^2}{2};-Yx^2\right)\right\rangle .
 \end{aligned}
 \label{eq:survey-many-f-kummer}
\end{equation}
Both profiles are normalized by \(\int_0^\infty\Phi_{b,N}(x)\,dx=1\).\footnote{For \(b=1\) the factor multiplying the first line is \((2/N)^{\binom N2}\prod_{k=1}^{N}k!/\Gamma(N(N-1))\). For \(b\geq2\) the factor multiplying the second is \(2^{N^2-1}\Gamma\!\big(b\binom N2\big)\big/\big[\Gamma(N^2-1)\,\Gamma\!\big(b\binom N2-\tfrac{N^2-1}{2}\big)\,\langle Y^{-(N^2-1)/2}\rangle\big]\).}

At \(N=2\) there is only one root, so \(Y=1\) and Kummer's transformation gives \eqref{eq:survey-rayleigh-maxwell} and \eqref{eq:survey-many-f-laguerre} directly~\cite[eqs.~13.2.39 and~18.5.12]{NISTDLMF}. At \(b=8\), for example, the two-color polynomial is \(L_6^{(1)}(x^2)\). At three colors it is proportional to \(x^7\langle e^{-Yx^2}{}_1F_1(-39/2;9/2;Yx^2)\rangle\); at four it is proportional to \(x^{14}\langle e^{-Yx^2}L_{40}^{(7)}(Yx^2)\rangle\). Even in the last case the polynomial is \emph{inside} the color average.

\subsection{Color projection at fixed fermion number}
\label{app:row-inversion}
Write \(d=N^2-1\), \(r=N-1\), \(q=\binom N2\) and \(L=L_s\). Thus \(d=r+2q\) and \(L\to\infty\) precisely when \(\min(s,F-s)\to\infty\). We take all row limits as \(L\to\infty\) and use the bounds below for \(L\geq1\). Take \(K=PSU(N)\) with probability Haar measure and recall that the fermion space \(U_s\) of \eqref{eq:charge-color-decomposition} has dimension \(\binom Fs\). To compute \(u_s(g)=\chi_{U_s}(g)/\dim U_s\), give each mode an independent occupation with probability \(\nu=s/F\) and condition on the total. With \(A_\nu(v,g)=\det((1-\nu)\one+\nu e^{iv}\Ad(g))\), this gives
\[
 u_s(g)=\frac{\int_{-\pi}^{\pi}e^{-isv}A_\nu(v,g)^f\,dv}
               {\int_{-\pi}^{\pi}e^{-isv}A_\nu(v,1)^f\,dv}.
\]
The denominator is \(2\pi\) times the probability of the mean of a binomial law, of order \(L^{-1}\) by Stirling's formula. Let \(\vartheta_\omega\) be the eigenphase for the adjoint weight \(\omega\), including the \(r\) zero weights. Then
\[
 |A_\nu(v,g)|^2=\prod_\omega
 \left[1-4\nu(1-\nu)\sin^2\!\left(\frac{v+\vartheta_\omega}{2}\right)\right].
\]
The sum of the squared sines vanishes only at \(v=0,g=1\) on the effective group, since there are zero weights and the roots separate points of the adjoint torus. Its quadratic part there is positive definite. Hence, writing \(\vartheta\) for the eigenangles with the common phase removed,
\begin{equation}
 |u_s(g)|\leq C e^{-c L^2\operatorname{dist}(g,1)^2},\qquad
 u_s(\vartheta=y/L)\longrightarrow
 \exp\!\left[-\tfrac14\sum_{a<k}(y_a-y_k)^2\right].
 \label{eq:app-row-gaussian}
\end{equation}
Indeed at \(v=t/L\) the linear phase cancels. Since \(\sum_\omega\omega=0\), the quadratic term splits as in \eqref{eq:strip-decoupled-saddle}. The remainder in \(\log(1-\nu+\nu e^{ih})\) after the quadratic term is \(O(\nu(1-\nu)|h|^3)\) uniformly for small \(h\), by Taylor expansion also at \(\nu=0,1\). The integrated limit follows by Gaussian domination even if the filling tends to an endpoint. For the sum over all \(s\) the normalized character is simply \(A_{1/2}(0,g)^f\), with the same estimates at \(L=\sqrt f\).

\paragraph{Local inversion of the signed numerator.}
Keep the full bosonic matrices as in \eqref{eq:intro-charge-map}. Write \(D=bN^2-d\), \(\tau=1+i\xi\) and \(z=e^{-\tau/L}\). Since \(\mathcal Q_s(1)=\binom Fs\,\mathcal Q_0(1)\) by \eqref{eq:charge-binomial}, we obtain
\[
 G_L(\tau)=\frac{\mathcal Q_s(z)}{\mathcal Q_s(1)}
 =\frac{D_B(z)}{\mathcal Q_0(1)}\int_K
   \frac{u_s(g)\,dg}{\det(1-z\,\Ad_{\mathfrak{gl}_N}(g))^b}.
\]
Here \(\Ad_{\mathfrak{gl}_N}\) includes the scalar mode. For each eigenvalue \(\lambda\) the triangle inequality gives
\[
 \frac{|1-z|}{|1-z\lambda|}
 \leq 1+C L\operatorname{dist}(g,1).
\]
Using \(|D_B(z)|\leq(\prod_a d_a)|1-z|^D\) and integrating \eqref{eq:app-row-gaussian} in dimension \(d\), we obtain
\begin{equation}
 |G_L(1+i\xi)|\leq C(L|1-z|)^{-d}\leq C'(1+|\xi|)^{-d},
 \qquad |\xi|\leq\pi L .
 \label{eq:app-row-frequency}
\end{equation}
For fixed \(\Re\tau>0\), rescaling the angles by \(L^{-1}\) gives the same integral as in \eqref{eq:survey-many-f-transform}, with \(t=\tau\). Indeed the primary factors, oscillators and Haar measure give the net power \(L^{-D+bN^2-d}=1\). The Gaussian estimate gives local uniformity on the right half-plane. To identify the inverse explicitly, use the radial variables \(v,Y\) of appendix~\ref{app:angular-profile}. For \(a=vY\geq0\),
\[
 \int_0^\infty e^{-\tau x}
 \frac{x^{d-1}}{\Gamma(d)}\,{}_0F_1\!\left(\,;\,\tfrac{d+1}{2};-ax^2\right)dx
 =(\tau^2+4a)^{-d/2}.
\]
This follows by expanding at large real \(\tau\) and continuing analytically. The hypergeometric factor is a spherical average of a plane wave and has modulus at most one. We can therefore average the inverse over \(v,Y\) before taking its Laplace transform. This identifies the limit of \(G_L\) with the transform of \(\Phi_{b,N}\) throughout \(\Re\tau>0\).

Set \(\Delta c_{s,j}=c_{s,j+1}-c_{s,j}\). For \(a=0,1\), Cauchy inversion gives
\[
 \frac{L^{1+a}\Delta^a c_{s,j}}{\mathcal Q_s(1)}
 =\frac1{2\pi}\int_{-\pi L}^{\pi L}
 e^{\tau j/L}\big[L(e^{\tau/L}-1)\big]^a G_L(\tau)\,d\xi .
\]
The extra factor for \(a=1\) costs at most \(C(1+|\xi|)\). Since \(d\geq3\), the bound is integrable in both cases. Inversion therefore gives \(\Phi_{b,N}^{(a)}(j/L)+o(1)\) uniformly on compact intervals in \(j/L>0\). This proves \eqref{eq:survey-signed-row} and, at half filling, \eqref{eq:strip-row-difference}. The same argument applies to the sum over rows with the unconditioned character. Since \(\sum_s\dim U_s=2^F\), the normalization becomes \(\mathcal Q(1,1)=2^F\mathcal Q_0(1)\).

\subsection{Why all homological degrees have the same profile}
\label{app:betti-profile}
Let \(A_{\rm full}=\C[\mathfrak{gl}_N^{\oplus b}]\) and put \(C_i=H_i(\boldsymbol p;A_{\rm full})\), with the internal shifts of \eqref{eq:graded-chain-space}. By \eqref{eq:universal-covariant-koszul},
\begin{equation}
 \beta_{i;j,s}=\binom Fs\int_K \chi_{C_i(j)}(g)\,u_s(g)\,dg ,
 \label{eq:app-betti-projection}
\end{equation}
where \(C_i(j)\) is the degree-\(j\) part. Here the actual polynomials \(\boldsymbol p\) must be specified. If they include the \(b\) scalar traces, taking homology in those variables first gives the traceless description of appendix~\ref{app:operator-tests}.

\paragraph{Multiplicity along the zero fiber.}
Write \(\mathfrak p\) for the radical of the primary ideal in \(A_{\rm full}\). The flag construction in appendix~\ref{app:resolution-length} shows that the zero fiber \(\mathcal N\) is irreducible of dimension \(m=(b+1)q=d+\delta\). All scalar traces vanish on it. Thus \(R=A_{\rm full}/\mathfrak p=\C[\mathcal N]\) is a domain. Define
\begin{equation}
 \ell_i=\operatorname{length}_{(A_{\rm full})_{\mathfrak p}}
                         (C_i)_{\mathfrak p}.
 \label{eq:app-betti-length}
\end{equation}
This length records the multiplicity of the primary equations transverse to the reduced cone. Apply the local reduction of appendix~\ref{app:resolution-length} to \(A_{\rm full}\) at \(\mathfrak p\). Eliminating \(D-\delta\) regular equations leaves \(\delta\) equations over an Artinian complete intersection.

For each prefix of the remaining equations the top Koszul homology contains the socle of this local ring. Upon adjoining one more equation, the old homology modulo that equation injects into the new homology at the same level. Nakayama's lemma therefore gives \(\ell_i>0\) for every \(0\leq i\leq\delta\). The ring is Gorenstein, so duality into the ring is exact and preserves length. Koszul self-duality gives \(\ell_i=\ell_{\delta-i}\)~\cite{bruns3910}. For \(\delta>0\) the alternating sum of the lengths vanishes by the Euler characteristic of the remaining chain spaces.

Each \(C_i\) is killed by a power of \(\mathfrak p\). Filter by its powers. Each quotient is a finite graded \(R\)-module. Among homogeneous torus weight generators choose a basis over the fraction field of \(R\). These elements give an injection of shifted copies of \(R\) with torsion cokernel, of dimension at most \(m-1\). Localizing the filtration shows that the total number of copies is \(\ell_i\). A fixed degree shift can be removed by multiplication by a power of a nonzero linear weight vector in \(R\), again with cokernel of dimension at most \(m-1\). Such cokernels contribute \(O(j^{m-2})\) in degree \(j\) by the Hilbert polynomial. A fixed weight shift contributes a phase. We obtain on the torus, for \(j\geq1\),
\[
 \chi_{C_i(j)}(\vartheta)
 =\ell_i\chi_{R_j}(\vartheta)+
 O\!\left(j^{m-2}+j^{m-1}|\vartheta|\right).
\]
Both characters are class functions. Using \eqref{eq:app-row-gaussian} in \eqref{eq:app-betti-projection}, the error is \(o(\binom Fs L^{\delta-1})\) for \(j/L\to x>0\). This explains why the shape is common to all levels.

\paragraph{The color multiplets selected by the fermions.}
For a sum-zero weight \(\lambda\) use \(|\lambda|^2=\sum_a\lambda_a^2\), and let \(\rho\) be half the sum of the positive roots. For an irreducible multiplet \(V_\lambda\) we need
\begin{align}
 \int_K\chi_\lambda(g)u_s(g)\,dg
 &= L^{-d}\dim V_\lambda
    \left[a_N e^{-|\lambda+\rho|^2/(NL^2)}+o(1)\right],
 \label{eq:app-betti-gaussian}\\
 a_N&=\frac{N^{-(N-2)/2}}{\pi^{r/2}}
                \left(\frac{2}{N}\right)^q\prod_{k=1}^{N-1}k! .\notag
\end{align}
Here the error inside the brackets is uniform in \(\lambda\). To verify this, set \(\vartheta_N=0\) by a common rotation, put \(A_\eta(\vartheta)=\sum_\sigma\operatorname{sgn}(\sigma)e^{i(\sigma\eta)\cdot\vartheta}\), and write \(\Delta(y)=\prod_{a<k}(y_a-y_k)\). As \(u_s\) is self-dual, the Weyl integral has integrand \(u_s\overline{A_{\lambda+\rho}} A_\rho\) with measure \(d^r\vartheta/[N!(2\pi)^r]\). After setting \(\vartheta=y/L\), replace \(u_s\) by its Gaussian and \(A_\rho\) by \(i^q L^{-q}\Delta(y)\). The error is \(o(L^{-d}\dim V_\lambda)\) by \eqref{eq:app-row-gaussian} and \(|A_{\lambda+\rho}|\leq\dim V_\lambda\,|A_\rho|\). Indeed, \(L^q|A_\rho(y/L)|\leq|\Delta(y)|\). After factoring out \(L^{-d}\dim V_\lambda\), a common majorant on the expanding cube \(|y_a|\leq\pi L\) is \(C e^{-c|y|^2}|\Delta(y)|^2\). This also permits extension to the entire plane \(y_N=0\).

All \(N!\) terms now agree after permutation and translation back to \(y_N=0\). For \(\sum_a\eta_a=0\) the Gaussian transform on that plane is
\[
 \int_{\mathbb R^r}\frac{d^r y}{(2\pi)^r}
 e^{-\sum_{a<k}(y_a-y_k)^2/4-i\eta\cdot y}
 =\frac{N^{-(N-2)/2}}{\pi^{r/2}}e^{-|\eta|^2/N}.
\]
Inserting \(i^q\Delta(y)\) multiplies the right side by \((2/N)^q\Delta(\eta)\). Indeed, applying \((-1)^q\Delta(\partial_\eta)\) along the root directions produces the Gaussian times an alternating polynomial, whose lower-degree terms vanish by divisibility by the Vandermonde. Taking \(\eta=(\lambda+\rho)/L\) and using \(\Delta(\lambda+\rho)=\dim V_\lambda\,\Delta(\rho)\) gives \eqref{eq:app-betti-gaussian}.

\paragraph{The common positive profile.}
Use the same simplex variables \(T_{ak}\) as in \eqref{eq:survey-many-f-kummer}, with density proportional to \(\prod_{a<k}T_{ak}^{b-1}\). At \(N=2\) set \(T_{12}=1\). Define
\[
 \gamma=\sum_{a<k}T_{ak}(e_a-e_k),\qquad
 \mathcal W(\gamma)=\prod_{a<k}\frac{\gamma_a-\gamma_k}{k-a}.
\]
Then the profile in \eqref{eq:survey-betti-row} is
\begin{equation}
 \boxed{\displaystyle
 \Psi_{b,N}(x)=\frac{a_N x^{m-1}}{\Gamma(bq)}
 \mathbb E\!\left[\mathcal W(\gamma)\,
                 e^{-x^2|\gamma|^2/N}\right].}
 \label{eq:app-positive-profile}
\end{equation}
Here the average uses only the simplex variables. To prove the formula, decompose \(R_j=\bigoplus_\lambda n_{j,\lambda}V_\lambda\). For every bounded continuous function \(h\) on \([0,\infty)\) we claim
\begin{equation}
 j^{1-m}\sum_\lambda n_{j,\lambda}\dim V_\lambda\,
 h\!\left(\frac{|\lambda+\rho|^2}{Nj^2}\right)
 \longrightarrow
 \frac{1}{\Gamma(bq)}\mathbb E\!\left[\mathcal W(\gamma)\,
 h\!\left(\frac{|\gamma|^2}{N}\right)\right].
 \label{eq:app-betti-spectrum}
\end{equation}

Let \(B\subset G=PGL_N(\C)\) be the upper triangular Borel, \(\mathfrak n\) the strictly upper triangular matrices, and \(E=G\times^B\mathfrak n^{\oplus b}\) the bundle over the flag variety. By the flag construction in appendix~\ref{app:resolution-length}, the bundle of lines \(\mathbb P(E)\) maps birationally onto \(\mathcal X=\Proj R\). The twisting line bundle pulls back to \(\mathcal O_{\mathbb P(E)}(1)\). Denote the map by \(\pi\). The cokernel of \(\mathcal O_{\mathcal X}\hookrightarrow\pi_*\mathcal O_{\mathbb P(E)}\) and all higher direct images of the structure sheaf are supported in dimension at most \(m-2\), since \(\pi\) is an isomorphism over a dense open set. The projection formula, Serre vanishing and the projective bundle formula~\cite{hartshorne2013algebraic} therefore allow us to replace \(R_j\) in the sum by the Euler characteristic of \(\Sym^j E^*\) on \(G/B\). The error before rescaling is \(O_h(j^{m-2})\). Indeed, the error representations come from sections of twists of the fixed sheaves of smaller support, so even their dimensions counted with absolute multiplicity obey this bound.

A filtration of \(\Sym^j E^*\) by \(B\)-weights gives line bundles indexed by \(k_\alpha\geq0\) with \(\sum_{\alpha>0} k_\alpha=j\). Each has fiber weight \(-\gamma_{\boldsymbol k}=-\sum_{\alpha>0} k_\alpha\alpha\) and occurs with multiplicity \(\prod_\alpha\binom{k_\alpha+b-1}{b-1}\). By Borel--Weil--Bott~\cite[ch.~4]{weyman2003cohomology} and the Weyl dimension formula, its Euler characteristic has signed dimension \(\mathcal W(\gamma_{\boldsymbol k}+\rho)\) and shifted squared norm \(|\gamma_{\boldsymbol k}+\rho|^2\). A singular shifted weight gives zero. Both tests are unchanged by dualizing the resulting representation. The multiplicities sum to \(\binom{j+bq-1}{bq-1}\). After division by this sum they are the probabilities obtained by drawing \(T\) and making \(j\) multinomial trials with probabilities \(T_\alpha\), as follows by the simplex integral. Thus \(\boldsymbol k/j\) converges in law to \(T\). Since \(\mathcal W\) has degree \(q\) and \(bq+q=m\), this gives \eqref{eq:app-betti-spectrum}.

Although \(\mathcal W\) can have either sign, the left side of \eqref{eq:app-betti-spectrum} is nonnegative for \(h\geq0\). At \(h=1\) its limit is strictly positive by the Hilbert polynomial of \(R\). The resulting measure is supported on a compact interval away from zero, since \(\gamma\cdot\rho\geq1\). Hence \(\Psi_{b,N}(x)>0\) for \(x>0\). Applying \eqref{eq:app-betti-spectrum} to \(h(t)=e^{-x^2t}\) in \eqref{eq:app-betti-gaussian} proves \eqref{eq:survey-betti-row}, since \(j^{m-1}L^{-d}\sim x^{m-1}L^{\delta-1}\). Indeed \(e^{-(j/L)^2t}\to e^{-x^2t}\) uniformly for \(t\geq0\) along every sequence \(j/L\to x>0\). This gives uniformity on compact subintervals of \(x>0\). The proof uses only \eqref{eq:app-row-gaussian} for the fermions, so it also applies to \(\sum_s\beta_{i;j,s}\) with \(L=\sqrt f\) and with \(\binom Fs\) replaced by \(2^F\). For \(N=2\), \(\mathcal W=2\), \(|\gamma|^2=2\) and \(\Psi_{b,2}(x)=2x^be^{-x^2}/[\sqrt\pi\,\Gamma(b)]\), as used in \eqref{eq:survey-betti-example}.

\paragraph{Normalization over a whole row.}
We give the tail estimate needed to turn the local limit into a probability law. Any multiplet in \(C_i(j)\) has \(|\lambda|\geq c j-C\). First consider a multiplet in \(R_j\). It cannot vanish identically on \(\mathfrak n^{\oplus b}\), since the translates cover \(\mathcal N\). There every coordinate function has weight at most \(-1\) on the diagonal generator \(\rho\), so some weight of the multiplet evaluates to at most \(-j\). Its lowest value is \(-\lambda\cdot\rho\). Each quotient in the earlier filtration of \(C_i\) is generated over \(R\) by finitely many color multiplets in fixed degrees. Tensoring with any fixed multiplet changes the bound by at most a constant, by tensor duality.

For \(V_\lambda\) contributing to \eqref{eq:app-betti-projection} one also has \(|\lambda|\leq C\min(s,F-s)\leq C'L^2\) by exterior duality. We claim
\[
 0\leq\int_K\chi_\lambda u_s\,dg
 \leq C L^{-d}\dim V_\lambda\, e^{-c|\lambda|^2/L^2}.
\]
For this estimate write \(Z\) for a small real traceless diagonal matrix. In the complexified group,
\[
 |u_s(g e^{-Z})|\leq C\exp\!\left[
 -c L^2\operatorname{dist}(g,1)^2+C L^2 |Z|^2\right].
\]
Indeed \((|A_\nu(v,g e^{-Z})|^2-1)/[\nu(1-\nu)]\) extends smoothly to \(\nu=0,1\) since \(\det\Ad=1\). At \(Z=0\) it is bounded above by \(-c(v^2+\operatorname{dist}(g,1)^2)\) by the sine product. Its first derivative in \(Z\) vanishes at \(v=0,g=1,Z=0\) by tracelessness. Taylor expansion, absorption of the mixed term and integration in \(v\) give the estimate.

By Schur's lemma the character integral divided by \(\dim V_\lambda\) equals the same integral with the character replaced by the matrix element \(v^*\pi_\lambda(g)v\) of a unit highest weight vector \(v\). Right translation of the entire integrand by \(e^{itZ}\) preserves its integral for real \(t\), hence for complex \(t\) by analyticity. At \(t=i\) the matrix element acquires the factor \(e^{-\lambda\cdot Z}\). Taking \(Z=\epsilon\,\operatorname{diag}(\lambda)/L^2\) with \(\epsilon>0\) sufficiently small proves the claim. Since \(\dim C_i(j)=O((1+j)^{m-1})\), we conclude
\[
 \beta_{i;j,s}\leq C \binom Fs L^{-d}(1+j)^{m-1}e^{-cj^2/L^2},
 \qquad
 \sum_j\beta_{i;j,s}\sim \binom Fs L^\delta\ell_i
                 \int_0^\infty\Psi_{b,N}(x)\,dx .
\]
The second assertion follows by Riemann summation with the first as a dominating bound. For \(L<1\), \(\min(s,F-s)\) is bounded, so the weight bounds above also bound \(j\). In particular \(\sum_j\beta_{i;j,s}\leq C \binom Fs(1+L)^\delta\) for every row.

There is a useful joint interpretation. Give each triple \((i,j,s)\) probability proportional to \(\beta_{i;j,s}\). In the limit, \(i\), \(j/\sqrt f\) and \((2s-F)/\sqrt F\) are independent, with respective laws
\[
 \Pr(i=k)=\frac{\ell_k}{\sum_a\ell_a},\qquad
 \frac{\Psi_{b,N}(x)\,dx}{\int_0^\infty\Psi_{b,N}(y)\,dy},\qquad
 \mathcal N(0,1).
\]
Indeed \(L/\sqrt f\to1\) uniformly for \(|2s-F|\leq A\sqrt F\) at fixed \(A\). Apply the row limits there and use the binomial central limit theorem. The all-row bound controls the omitted mass by a constant times the binomial tail as \(A\to\infty\).

\subsection{Proof of the two-color sign theorem}
\label{app:two-color-controls}
We prove theorem~\ref{thm:two-color-signs} by following the half-filled row as we add bosons. Fix \(n=b-2\), write \(s_*=\lfloor3f/2\rfloor\), and put \(q_n(j)=c_{s_*,j}\) and \(A_f=\sqrt{\pi f}/\binom{3f}{s_*}\). For \(j\ge0\), the fermionic weight multiplicities are \(e_f(j)=[w^{s_*}]e_{f,j}(w)\) in the notation of \eqref{eq:charge-rank-one-mu}. For either sign of \(j\),
\[
 e_f(j)=[w^{s_*}u^j]\{(1+w)(1+wu)(1+w/u)\}^f .
\]
Equation~\eqref{eq:charge-rank-one-numerator} gives \(q_0(j)=2e_f(j)+(j-1)e_f(j-1)-(j+1)e_f(j+1)\) for \(j\geq1\), and \(q_0(0)=e_f(0)-e_f(1)\). The operator \((1-z^2)^{-1}(1+z\partial_z/b)\) raises \(b\) by one in the bosonic weight kernel \(\{(1-zu)(1-z/u)\}^{-b}\). Restoring the Gram numerator factors then gives the finite recurrence
\begin{align}
 (n+2)q_{n+1}(j)={}&(j+n+2)q_n(j)+(j-1)q_n(j-1) \notag\\
 &+(3n+2-j)q_n(j-2)+(4n+5-j)q_n(j-3),
 \label{eq:strip-gram-recurrence}
\end{align}
with zero entries outside the support.

\paragraph{The central profile.}
Keep \(n\) fixed. Write \(h=f^{-1/2}\) and \(\epsilon_f=3f/2-s_*\in\{0,1/2\}\). We first interpolate the normalized values \(A_f e_f(j)\) at \(x=jh\) by the even function
\[
 E_f(x)=\frac{2^{3f} A_f}{(2\pi)^2}
 \int_{[-\pi,\pi]^2}\!\!
 e^{i\epsilon_f\varphi-ix\vartheta/h}
 \prod_{\sigma=0,\pm1}\cos^f\!\left(\frac{\varphi+\sigma\vartheta}{2}\right)
 \,d\varphi\,d\vartheta .
\]
The product before taking its \(f\)-th power has absolute value one only at the origin. Its modulus to the power \(f\) is bounded by \(e^{-c f(\varphi^2+\vartheta^2)}\) by the quadratic expansion and compactness. Set \((\varphi,\vartheta)=h(v,y)\). The factor \(e^{i\epsilon_f\varphi}\) can be replaced by its cosine by symmetry in \(\varphi\). On \(|v|+|y|\le f^{1/8}\) the resulting weight is
\[
 e^{-(3v^2+2y^2)/8}\big[1+O(h^2(v^2+v^4+y^4))\big].
\]
The omitted integral is exponentially small in \(f^{1/4}\), also after inserting any fixed power of \(y\). Stirling's formula gives \(2^{3f}A_f h^2=\pi\sqrt{3/2}\,[1+O(h^2)]\). Gaussian integration therefore gives \(E_f(x)=e^{-x^2}+O(h^2)\) with any fixed number of derivatives on compact sets, for either parity of \(f\). This is the local expansion used below, cf.~\cite{BhattacharyaRao2010Normal}.

Now center \(q_n\) at \(x=h(j-3n/2)\), using the interpolation just obtained in the finite shifts. For \(j\ge3n+1\) all base indices use the formula for \(q_0(j)\) with \(j\ge1\). We claim that
\[
 A_f q_n(j)=\widetilde\Phi_n(x)+O(h^2),\qquad
 \widetilde\Phi_n(x)=\frac{2^{3n+2}}{n+1}x^2e^{-x^2}L_n^{(1)}(x^2)
\]
with the same derivative control. For the standard Gram degrees this is the profile in \eqref{eq:survey-many-f-laguerre} up to normalization,
\[
 \widetilde\Phi_n(x)=\sqrt{\pi}\,\mathcal Q_0(1)\Phi_{n+2,2}(x),\qquad b=n+2 .
\]
For \(n=0\) the centered expression is
\[
 2E_f(x)-E_f(x-h)-E_f(x+h)+\frac{x}{h}[E_f(x-h)-E_f(x+h)] .
\]
Its leading term is \(4x^2e^{-x^2}\). In \eqref{eq:strip-gram-recurrence} put \(j=x/h+3(n+1)/2\). The four input arguments are \(x+(3/2-r)h\), \(0\le r\le3\). The coefficients of \(x/h\) are \(1,1,-1,-1\), while the remaining coefficients are symmetric and sum to \(8(n+1)\). Taylor expansion of the paired shifts gives
\[
         (n+2)\widetilde\Phi_{n+1}=4x\widetilde\Phi_n'+8(n+1)\widetilde\Phi_n .
\]
The antisymmetric shifts divided by \(h\) cost one derivative of the interpolated error, so the error remains \(O(h^2)\). The formula for \(\widetilde\Phi_n\) follows from
\((n+1)L_{n+1}^{(1)}(t)=(n+2-t)L_n^{(1)}(t)+t\,\partial_t L_n^{(1)}(t)\), also verified by comparing polynomial coefficients.

In particular \(h^{-1}A_f[q_n(j+1)-q_n(j)]=\widetilde\Phi_n'(x+h/2)+O(h^2)\). Each simple positive zero thus gives one strictly monotone crossing, with any zero site skipped. 

\paragraph{Positivity at small charges.}
At fixed \(j\) the central approximation alone cannot fix the sign. Evenness and the derivative estimates give
\(E_f(jh)=E_f(0)-j^2h^2+O_j(h^4)\).
The coefficient of \(h^2\) in \(A_f q_0(j)\) is \(1\) at \(j=0\) and \(4j^2+2\) for \(j\ge1\). Consequently
\[
 A_fq_n(j)=h^2[z^j]\frac{(1+z)^{3n+3}}{(1-z)^3}+O_{n,j}(h^4).
\]
Indeed the generating function at \(n=0\) is \((1+z)^3/(1-z)^3\). In the recurrence the operator on the generating function is
\[
 \frac{z(1-z)(1+z)^2\partial_z+(n+2)+3nz^2+(4n+2)z^3}{n+2},
\]
which multiplies the displayed leading function by \((1+z)^3\). This proves positivity at every fixed site. Since \(\widetilde\Phi_n(x)\sim2^{3n+2}x^2\) at zero, the compact estimate proves positivity for small positive \(x\) as soon as \(j-3n/2\) exceeds a sufficiently large fixed constant. The two estimates overlap.

\paragraph{Cancellation in the shift polynomial.}
Let \(\mathcal E_f(u)=\sum_m e_f(m)u^m\). For \(j\ge3n+1\) encode the finite shifts by a Laurent polynomial \(D_n(j,u)\), so that \(q_n(j)=[u^j]D_n(j,u)\mathcal E_f(u)\). Its initial value and recursion are
\[
 \begin{aligned}
 D_0(j,u)&=j(u-u^{-1})+2-u-u^{-1},\\
 (n+2)D_{n+1}(j,u)&=\sum_{r=0}^3 (c_rj+d_r)u^r D_n(j-r,u),\\
 (c_r)_{r=0}^3&=(1,1,-1,-1),\qquad
 (d_r)_{r=0}^3=(n+2,-1,3n+2,4n+5).
 \end{aligned}
\]
Write \(D_n(j,u)=\sum_{k=0}^{n+1}j^k p_{n,k}(u)\). Each coefficient has exponents in \([-1,3n+1]\), and
\[
 (u-1)^k\mid p_{n,k}(u),\qquad
 p_{n,n+1}(u)=\frac{(u-u^{-1})(1+u-u^2-u^3)^n}{(n+1)!}.
\]
To see divisibility, the terms contributing to the new \(j^k\) from old powers \(j^a\) with \(a\ge k\) already have \(k\) factors. The only other contribution, from \(a=k-1\), gains the factor \(\sum c_ru^r=(1-u)(1+u)^2\). This also gives the leading coefficient by induction. The factors of \(u-1\) record exactly the cancellation needed near the central scale.

\paragraph{Uniform tilted integral.}
Take \(M\sqrt f\le j\le f-K\), with \(M,K\) sufficiently large constants depending only on \(n\). Put
\[
 \alpha=j/f,\qquad u=\frac{1+\alpha}{1-\alpha},\qquad
 d=1-u^{-1},\qquad V=f(1-\alpha^2).
\]
Exponential tilting~\cite{ChagantySethuraman1993Strong} makes the target color charge typical. At this radius the three independent occupation probabilities are \(p_\sigma=(1+\sigma\alpha)/2\), for \(\sigma=0,\pm1\). The mean total occupation and color weight are \(3f/2\) and \(j\). Define
\[
 \begin{aligned}
 W(\varphi,\vartheta)&=e^{-is_*\varphi-ij\vartheta}
 \prod_{\sigma=0,\pm1}(1-p_\sigma+p_\sigma e^{i(\varphi+\sigma\vartheta)})^f,\\
 I[g]&=\int_{[-\pi,\pi]^2}g(\vartheta)\,W(\varphi,\vartheta)\,d\varphi\,d\vartheta .
 \end{aligned}
\]
Extraction of both coefficients on \(|w|=1\) and the color circle of radius \(u\) gives the exact ratio
\[
             \frac{q_n(j)}{e_f(j)}
             =\frac{I[D_n(j,u e^{i\vartheta})]}{I[1]} .
\]
We need two moment bounds, the first with cancellation. For any fixed integer \(m\ge0\),
\[
 \frac{|I[\vartheta]|}{I[1]}\le \frac C V,\qquad
 \frac{\int |\vartheta|^m|W|\,d\varphi\,d\vartheta}{I[1]}\le C_m V^{-m/2}.
\]

Indeed, the identity \(|1-p+pe^{ia}|^2=1-4p(1-p)\sin^2(a/2)\) gives
\[
 |W|\le e^{-c(f\varphi^2+V\vartheta^2)} .
\]
The zero slot controls \(\varphi\), and the positive slot controls the circular distance of \(\varphi+\vartheta\) to zero. On this square \(|\vartheta|\) is at most the sum of those distances. This proves the bound also near the edges of the square.

Set \(v=\sqrt f\,\varphi,\ y=\sqrt V\,\vartheta\). In a fixed sufficiently small neighborhood in the original angles we have
\[
 \log W=-\frac{(1+2V/f)v^2}{8}-\frac{y^2}{4}
           +O\!\left(\frac{|v|+|v|^3+|y|^3}{\sqrt V}\right).
\]
The mixed quadratic term vanishes since \(p_+(1-p_+)=p_-(1-p_-)\). The linear error includes the half-integer displacement of \(s_*\). The cubic remainder for a single logarithm is \(O(p(1-p)|a|^3)\) uniformly in \(p\in[0,1]\), by differentiating three times at small angles. This yields the stated bound even when \(\alpha\) approaches one.

Denote the exponential of the displayed quadratic part by \(G(v,y)\). The identity \(e^z-e^w=(z-w)\int_0^1 e^{t z+(1-t)w}\,dt\) and the two Gaussian bounds imply
\[
 \int_{\mathbb R^2}(1+|y|)
 \big|W(v/\sqrt f,y/\sqrt V)-G(v,y)\big|\,dv\,dy=O(V^{-1/2}),
\]
where \(W\) is extended by zero outside the rescaled square. Outside the small neighborhood the integral is \(O(e^{-c' V})\). The mass of \(G\) is bounded above and away from zero since \(0<V/f\le1\). Thus \(I[1]\asymp (fV)^{-1/2}\) for \(V\ge K\) large enough. Oddness gives \(\int yG=0\), proving the improved first moment. The absolute moments follow directly from the Gaussian bound.

\paragraph{Relative error after cancellation.}
Put \(p=p_{n,n+1}\) and \(R=3n+1\). Divisibility and the finite exponent range give
\[
 \begin{aligned}
 |p_{n,k}(u e^{i\vartheta})|&\le C_n u^R(d+|\vartheta|)^k,\qquad
 |p(u)|\asymp_n u^R d^{n+1},\\
 \left|\left.\partial_\vartheta^a p(u e^{i\vartheta})\right|_{\vartheta=0}\right|
 &\le C_n u^R d^{\max(n+1-a,0)},\qquad a=1,2 .
 \end{aligned}
\]
Indeed \(u^{-R}p_{n,k}(u)\) is a polynomial in \(u^{-1}\) divisible by \((1-u^{-1})^k\). For the leading term we have
\[
 u^{-R}p(u)=\frac{(-1)^n}{(n+1)!}\,d^{n+1}(1+u^{-1})^{2n+1}.
\]
The derivative bound at any angle holds with \(d\) replaced by \(d+|\vartheta|\).

Suppose \(Vd^2\ge1\) and \(jd\ge1\). The absolute moments bound the sum of the terms \(k\le n\), divided by \(I[1]j^{n+1}|p(u)|\), by
\(C_n\sum_{k=0}^n(jd)^{k-n-1}=O_n((jd)^{-1})\).
Taylor-expand the leading coefficient in \(\vartheta\) through its linear term. Relative to \(p(u)\), the linear contribution is \(O_n((Vd)^{-1})\) by the improved first moment. The integrated remainder is at most
\[
 C_n\frac{\int \vartheta^2(d+|\vartheta|)^{\max(n-1,0)}
                |W|\,d\varphi\,d\vartheta}{I[1]d^{n+1}}
       = O_n((Vd^2)^{-1}).
\]
For this last estimate use \(V^{-1/2}\le d\le1\). All constants are independent of the position of \(j\) in the tilted range.

Finally \((jd)^{-1}=(1+\alpha)/(2f\alpha^2)\) and
\((Vd^2)^{-1}=(1+\alpha)/(4f\alpha^2(1-\alpha))\). Splitting at \(\alpha=1/2\) bounds their sum by \(C(f/j^2+1/(f-j+1))\). In particular the two size assumptions above hold by taking \(M,K\) large. Substitution gives
\[
 \frac{q_n(j)}{e_f(j)}
 =(-1)^n\frac{2^{3n+2}}{(n+1)!}
   \frac{f^{n+1}\alpha^{2n+2}}{(1+\alpha)(1-\alpha)^{3n+1}}
   \left[1+O_n\!\left(\frac{f}{j^2}+\frac1{f-j+1}\right)\right].
\]
Choose \(M,K\) so the relative error is less than \(1/2\). This fixes the sign throughout the interval, including \(j\) close to either end.

\paragraph{The last occupied sites.}
The largest exponent in \(D_n\) is \(R\), and \(\mathcal E_f\) ends at \(f\). Put \(J=f+R\). At fixed distance \(a\ge0\) from the right edge, the weight multiplicity is
\[
 e_f(f-a)=\sum_{r=0}^a\binom fr\binom f{a-r}
   \binom f{\lfloor f/2\rfloor+2r-a}
   =\binom f{\lfloor f/2\rfloor}\frac{2^a f^a}{a!}
                    [1+O_a(f^{-1})].
\]
Here \(r\) counts holes in positive slots and \(a-r\) counts occupied negative slots. The coefficient of \(u^R\) in \(D_n(J-a,u)\) is
\((-1)^n f^{n+1}/(n+1)!+O_{n,a}(f^n)\).
All lower powers either pair with a weight \(e_f(f-a')\) for \(0\le a'<a\), or give zero. Consequently
\[
 q_n(J-a)=(-1)^n\binom f{\lfloor f/2\rfloor}
   \frac{2^a f^{n+a+1}}{a!(n+1)!}\,[1+O_{n,a}(f^{-1})] .
\]
This includes \(a=0\) and covers all sites \(f-K<j\le J\) by a finite set of estimates.

Take \(M\) beyond every positive zero of \(\widetilde\Phi_n\) and use the central estimate up to \(x=M+1\). Away from zero and fixed small neighborhoods of those roots, compactness fixes the signs. The left endpoint is positive, and the entire right tail has sign \((-1)^n\). Each of the \(n\) simple positive roots contributes exactly one reversal. The \(O(h^2)\) value estimate and nonzero slope put its first new nonzero sign within \(O(1)\) sites of \(3n/2+\sqrt{f\,\xi_a}\), also when one lattice value is zero. This proves \eqref{eq:strip-two-color-law} for every fixed \(n\), with the empty root list understood for \(n=0\).


\newpage


\providecommand{\href}[2]{#2}\begingroup\raggedright\endgroup



\begin{thebibliography}{100}

\bibitem{Maldacena1998LargeN}
J.M.~Maldacena, \emph{The large {$N$} limit of superconformal field theories
  and supergravity},
  \href{https://doi.org/10.4310/ATMP.1998.v2.n2.a1}{\emph{Adv. Theor. Math.
  Phys.} {\bfseries 2} (1998) 231}
  [\href{https://arxiv.org/abs/hep-th/9711200}{{\ttfamily hep-th/9711200}}].

\bibitem{GubserKlebanovPolyakov1998Correlators}
S.S.~Gubser, I.R.~Klebanov and A.M.~Polyakov, \emph{Gauge theory correlators
  from non-critical string theory},
  \href{https://doi.org/10.1016/S0370-2693(98)00377-3}{\emph{Phys. Lett. B}
  {\bfseries 428} (1998) 105}
  [\href{https://arxiv.org/abs/hep-th/9802109}{{\ttfamily hep-th/9802109}}].

\bibitem{Witten1998Holography}
E.~Witten, \emph{Anti de {Sitter} space and holography},
  \href{https://doi.org/10.4310/ATMP.1998.v2.n2.a2}{\emph{Adv. Theor. Math.
  Phys.} {\bfseries 2} (1998) 253}
  [\href{https://arxiv.org/abs/hep-th/9802150}{{\ttfamily hep-th/9802150}}].

\bibitem{McGreevyEtAl:2000Giant}
J.~McGreevy, L.~Susskind and N.~Toumbas, \emph{Invasion of the giant gravitons
  from anti-de {Sitter} space},
  \href{https://doi.org/10.1088/1126-6708/2000/06/008}{\emph{JHEP} {\bfseries
  06} (2000) 008} [\href{https://arxiv.org/abs/hep-th/0003075}{{\ttfamily
  hep-th/0003075}}].

\bibitem{BalasubramanianEtAl:2002Giant}
V.~Balasubramanian, M.~Berkooz, A.~Naqvi and M.J.~Strassler, \emph{Giant
  gravitons in conformal field theory},
  \href{https://doi.org/10.1088/1126-6708/2002/04/034}{\emph{JHEP} {\bfseries
  04} (2002) 034} [\href{https://arxiv.org/abs/hep-th/0107119}{{\ttfamily
  hep-th/0107119}}].

\bibitem{Jevicki:1979mb}
A.~Jevicki and B.~Sakita, \emph{The quantum collective field method and its
  application to the planar limit},
  \href{https://doi.org/10.1016/0550-3213(80)90046-2}{\emph{Nucl. Phys. B}
  {\bfseries 165} (1980) 511}.

\bibitem{deMelloKoch:2002nq}
R.~de~Mello~Koch, A.~Jevicki and J.P.~Rodrigues, \emph{Collective string field
  theory of matrix models in the {BMN} limit},
  \href{https://doi.org/10.1142/S0217751X04017847}{\emph{Int. J. Mod. Phys. A}
  {\bfseries 19} (2004) 1747}
  [\href{https://arxiv.org/abs/hep-th/0209155}{{\ttfamily hep-th/0209155}}].

\bibitem{deMelloKoch:2025ngs}
R.~de~Mello~Koch and A.~Jevicki, \emph{{Structure of loop space at finite N}},
  \href{https://doi.org/10.1007/JHEP06(2025)011}{\emph{JHEP} {\bfseries 06}
  (2025) 011} [\href{https://arxiv.org/abs/2503.20097}{{\ttfamily
  2503.20097}}].

\bibitem{procesi1976invariant}
C.~Procesi, \emph{The invariant theory of n$\times$ n matrices},
  {\emph{Advances in mathematics} {\bfseries 19} (1976) 306}.

\bibitem{Corley:2001zk}
S.~Corley, A.~Jevicki and S.~Ramgoolam, \emph{{Exact correlators of giant
  gravitons from dual N=4 SYM theory}},
  \href{https://doi.org/10.4310/ATMP.2001.v5.n4.a6}{\emph{Adv. Theor. Math.
  Phys.} {\bfseries 5} (2002) 809}
  [\href{https://arxiv.org/abs/hep-th/0111222}{{\ttfamily hep-th/0111222}}].

\bibitem{Bhattacharyya:2008rb}
R.~Bhattacharyya, S.~Collins and R.~de~Mello~Koch, \emph{{Exact Multi-Matrix
  Correlators}},
  \href{https://doi.org/10.1088/1126-6708/2008/03/044}{\emph{JHEP} {\bfseries
  03} (2008) 044} [\href{https://arxiv.org/abs/0801.2061}{{\ttfamily
  0801.2061}}].

\bibitem{deMelloKoch:2012sie}
R.~de~Mello~Koch, P.~Diaz and N.~Nokwara, \emph{{Restricted Schur Polynomials
  for Fermions and integrability in the su(2|3) sector}},
  \href{https://doi.org/10.1007/JHEP03(2013)173}{\emph{JHEP} {\bfseries 03}
  (2013) 173} [\href{https://arxiv.org/abs/1212.5935}{{\ttfamily 1212.5935}}].

\bibitem{KochSmolicSmolic:2007Giants}
R.~de~Mello~Koch, J.~Smolic and M.~Smolic, \emph{Giant gravitons with strings
  attached. {I}},
  \href{https://doi.org/10.1088/1126-6708/2007/06/074}{\emph{JHEP} {\bfseries
  06} (2007) 074} [\href{https://arxiv.org/abs/hep-th/0701066}{{\ttfamily
  hep-th/0701066}}].

\bibitem{Sundborg:1999ue}
B.~Sundborg, \emph{{The Hagedorn transition, deconfinement and N=4 SYM
  theory}}, \href{https://doi.org/10.1016/S0550-3213(00)00044-4}{\emph{Nucl.
  Phys. B} {\bfseries 573} (2000) 349}
  [\href{https://arxiv.org/abs/hep-th/9908001}{{\ttfamily hep-th/9908001}}].

\bibitem{Aharony:2003sx}
O.~Aharony, J.~Marsano, S.~Minwalla, K.~Papadodimas and M.~Van~Raamsdonk,
  \emph{{The Hagedorn - deconfinement phase transition in weakly coupled large
  N gauge theories}},
  \href{https://doi.org/10.4310/ATMP.2004.v8.n4.a1}{\emph{Adv. Theor. Math.
  Phys.} {\bfseries 8} (2004) 603}
  [\href{https://arxiv.org/abs/hep-th/0310285}{{\ttfamily hep-th/0310285}}].

\bibitem{Kristensson:2020nly}
A.T.~Kristensson and M.~Wilhelm, \emph{{From Hagedorn to Lee-Yang: partition
  functions of $ \mathcal{N} $ = 4 SYM theory at finite N}},
  \href{https://doi.org/10.1007/JHEP10(2020)006}{\emph{JHEP} {\bfseries 10}
  (2020) 006} [\href{https://arxiv.org/abs/2005.06480}{{\ttfamily
  2005.06480}}].

\bibitem{KochJevickiZheng:2026Thermal}
R.~de~Mello~Koch, A.~Jevicki and J.~Zheng, \emph{Trace relations and partition
  functions},  \href{https://arxiv.org/abs/2610.36455}{{\ttfamily 2610.36455}}.

\bibitem{deMelloKoch:2025rkw}
R.~de~Mello~Koch and A.~Jevicki, \emph{{Hilbert space of finite N multi-matrix
  models}}, \href{https://doi.org/10.1007/JHEP11(2025)145}{\emph{JHEP}
  {\bfseries 11} (2025) 145}
  [\href{https://arxiv.org/abs/2508.11986}{{\ttfamily 2508.11986}}].

\bibitem{deMelloKochEtAl:2026Lectures}
R.~de~Mello~Koch, M.~Kim, A.L.~Mahu and A.~Rudra, \emph{A pedagogical
  introduction to invariant theory and finite-{$N$} holography},
  \href{https://arxiv.org/abs/2608.22952}{{\ttfamily 2608.22952}}.

\bibitem{deMelloKoch:2025qeq}
R.~de~Mello~Koch, M.~Kim and H.J.R.~Van~Zyl, \emph{{From symmetry to structure:
  gauge-invariant operators in multi-matrix quantum mechanics}},
  \href{https://doi.org/10.1007/JHEP01(2026)031}{\emph{JHEP} {\bfseries 01}
  (2026) 031} [\href{https://arxiv.org/abs/2507.01219}{{\ttfamily
  2507.01219}}].

\bibitem{hochster1974rings}
M.~Hochster and J.L.~Roberts, \emph{Rings of invariants of reductive groups
  acting on regular rings are {Cohen--Macaulay}}, {\emph{Advances in
  mathematics} {\bfseries 13} (1974) 115}.

\bibitem{deMelloKochRodrigues2026secondary}
R.~de~Mello~Koch and J.P.~Rodrigues, \emph{Secondary invariants and
  non-perturbative states},
  \href{https://doi.org/10.1007/JHEP06(2026)251}{\emph{JHEP} {\bfseries 06}
  (2026) 251} [\href{https://arxiv.org/abs/2604.15600}{{\ttfamily
  2604.15600}}].

\bibitem{deMelloKochEtAl:2026Resurgence}
R.~de~Mello~Koch, V.~Raj and A.~Rudra, \emph{{Hironaka} geometry and resurgence
  in finite-{$N$} matrix models},
  \href{https://arxiv.org/abs/2609.04664}{{\ttfamily 2609.04664}}.

\bibitem{deMelloKochRudraMahu2026Overcrowding}
R.~de~Mello~Koch, A.~Rudra and A.L.~Mahu, \emph{Overcrowding and the
  {Finite-$N$} {Hilbert} space},
  \href{https://arxiv.org/abs/2607.23025}{{\ttfamily 2607.23025}}.

\bibitem{BanksEtAl:1997BFSS}
T.~Banks, W.~Fischler, S.H.~Shenker and L.~Susskind, \emph{{M} theory as a
  matrix model: {A} conjecture},
  \href{https://doi.org/10.1103/PhysRevD.55.5112}{\emph{Phys. Rev. D}
  {\bfseries 55} (1997) 5112}
  [\href{https://arxiv.org/abs/hep-th/9610043}{{\ttfamily hep-th/9610043}}].

\bibitem{BerensteinEtAl:2002BMN}
D.~Berenstein, J.~Maldacena and H.~Nastase, \emph{Strings in flat space and pp
  waves from {$\mathcal N=4$} super {Yang--Mills}},
  \href{https://doi.org/10.1088/1126-6708/2002/04/013}{\emph{JHEP} {\bfseries
  04} (2002) 013} [\href{https://arxiv.org/abs/hep-th/0202021}{{\ttfamily
  hep-th/0202021}}].

\bibitem{Choi:2023vdm}
J.~Choi, S.~Choi, S.~Kim, J.~Lee and S.~Lee, \emph{{Finite N black hole
  cohomologies}}, \href{https://doi.org/10.1007/JHEP12(2024)029}{\emph{JHEP}
  {\bfseries 12} (2024) 029}
  [\href{https://arxiv.org/abs/2312.16443}{{\ttfamily 2312.16443}}].

\bibitem{Eleftheriou:2026yct}
G.~Eleftheriou, Z.~Ji and S.~Murthy, \emph{{Fermionic trace relations and
  supersymmetric indices at finite $N$}},
  \href{https://arxiv.org/abs/2605.08085}{{\ttfamily 2605.08085}}.

\bibitem{Berenstein:2019esh}
D.~Berenstein and R.~de~Mello~Koch, \emph{{Gauged fermionic matrix quantum
  mechanics}}, \href{https://doi.org/10.1007/JHEP03(2019)185}{\emph{JHEP}
  {\bfseries 03} (2019) 185}
  [\href{https://arxiv.org/abs/1903.01628}{{\ttfamily 1903.01628}}].

\bibitem{Procesi:2026rnu}
C.~Procesi, \emph{{Fermionic matrices and super Cayley--Hamilton algebras}},
  \href{https://arxiv.org/abs/2605.22745}{{\ttfamily 2605.22745}}.

\bibitem{deMelloKochEtAl:2025Collective}
R.~de~Mello~Koch, A.~Jevicki, G.~Kemp and A.~Rudra, \emph{Collective theory at
  finite-{$N$}: reduction of the emergent {Hilbert} space},
  \href{https://doi.org/10.1007/JHEP04(2026)048}{\emph{JHEP} {\bfseries 04}
  (2026) 048} [\href{https://arxiv.org/abs/2510.22525}{{\ttfamily
  2510.22525}}].

\bibitem{GaddeRajTomar2026Hironaka}
A.~Gadde, R.~Raj and S.~Tomar, \emph{{Hironaka} decompositions in
  supersymmetric theories: an exploration},
  \href{https://arxiv.org/abs/2610.36094}{{\ttfamily 2610.36094}}.

\bibitem{Maldacena:2018gauge}
J.~Maldacena and A.~Milekhin, \emph{To gauge or not to gauge?},
  \href{https://doi.org/10.1007/JHEP04(2018)084}{\emph{JHEP} {\bfseries 04}
  (2018) 084} [\href{https://arxiv.org/abs/1802.00428}{{\ttfamily
  1802.00428}}].

\bibitem{CampostriniWosiek2004D4}
M.~Campostrini and J.~Wosiek, \emph{High precision study of the structure of
  {$D=4$} supersymmetric {Yang--Mills} quantum mechanics},
  \href{https://doi.org/10.1016/j.nuclphysb.2004.10.022}{\emph{Nucl. Phys. B}
  {\bfseries 703} (2004) 454}
  [\href{https://arxiv.org/abs/hep-th/0407021}{{\ttfamily hep-th/0407021}}].

\bibitem{Trzetrzelewski2007singlets}
M.~Trzetrzelewski, \emph{{Number of gauge singlets in supersymmetric
  Yang--Mills quantum mechanics}},
  \href{https://doi.org/10.1103/PhysRevD.76.085012}{\emph{Phys. Rev. D}
  {\bfseries 76} (2007) 085012}
  [\href{https://arxiv.org/abs/0708.2946}{{\ttfamily 0708.2946}}].

\bibitem{van1990cohen}
M.~Van~den Bergh, \emph{{Cohen--Macaulayness} of modules of covariants},
  \href{https://doi.org/10.1007/BF01243917}{\emph{Inventiones Mathematicae}
  {\bfseries 106} (1991) 389}.

\bibitem{vspenko2017non}
{\v{S}}.~{\v{S}}penko and M.~Van~den Bergh, \emph{Non-commutative resolutions
  of quotient singularities for reductive groups},
  \href{https://doi.org/10.1007/s00222-017-0723-7}{\emph{Inventiones
  mathematicae} {\bfseries 210} (2017) 3}
  [\href{https://arxiv.org/abs/1502.05240}{{\ttfamily 1502.05240}}].

\bibitem{VanDenBergh1991SL2}
M.~Van~den Bergh, \emph{{Cohen--Macaulayness} of modules of invariants for
  {$SL_2$}}, \href{https://doi.org/10.1016/0021-8693(91)90308-U}{\emph{J.
  Algebra} {\bfseries 142} (1991) 273}.

\bibitem{vanDenBergh1994converse}
M.~Van~den Bergh, \emph{A converse to {Stanley}'s conjecture for
  {$\mathrm{SL}_2$}},
  \href{https://doi.org/10.1090/S0002-9939-1994-1181176-5}{\emph{Proceedings of
  the American Mathematical Society} {\bfseries 121} (1994) 47}.

\bibitem{Broer1994BinaryForms}
B.~Broer, \emph{Classification of {Cohen--Macaulay} modules of covariants for
  systems of binary forms}, \href{https://doi.org/10.2307/2160164}{\emph{Proc.
  Amer. Math. Soc.} {\bfseries 120} (1994) 37}.

\bibitem{deMelloKochJoungYoon2026HiddenFermions}
R.~de~Mello~Koch, E.~Joung and J.~Yoon, \emph{{Color Singlets at Finite $N$:
  The Shape of Phase Space and Hidden Fermions}},
  \href{https://arxiv.org/abs/2612.15870}{{\ttfamily 2612.15870}}.

\bibitem{Weyl1939ClassicalGroups}
H.~Weyl, \emph{{The Classical Groups: Their Invariants and Representations}},
  no.~1 in Princeton Mathematical Series, Princeton University Press,
  Princeton, NJ (1939).

\bibitem{Benvenuti:2006qr}
S.~Benvenuti, B.~Feng, A.~Hanany and Y.-H.~He, \emph{{Counting BPS Operators in
  Gauge Theories: Quivers, Syzygies and Plethystics}},
  \href{https://doi.org/10.1088/1126-6708/2007/11/050}{\emph{JHEP} {\bfseries
  11} (2007) 050} [\href{https://arxiv.org/abs/hep-th/0608050}{{\ttfamily
  hep-th/0608050}}].

\bibitem{HanadaJevickiPengWintergerst2019Anatomy}
M.~Hanada, A.~Jevicki, C.~Peng and N.~Wintergerst, \emph{{Anatomy of
  deconfinement}}, \href{https://doi.org/10.1007/JHEP12(2019)167}{\emph{JHEP}
  {\bfseries 12} (2019) 167}
  [\href{https://arxiv.org/abs/1909.09118}{{\ttfamily 1909.09118}}].

\bibitem{AletHanadaJevickiPeng2021Entanglement}
F.~Alet, M.~Hanada, A.~Jevicki and C.~Peng, \emph{{Entanglement and confinement
  in coupled quantum systems}},
  \href{https://doi.org/10.1007/JHEP02(2021)034}{\emph{JHEP} {\bfseries 02}
  (2021) 034} [\href{https://arxiv.org/abs/2001.03158}{{\ttfamily
  2001.03158}}].

\bibitem{GautamHanadaJevickiPeng2023MatrixEntanglement}
V.~Gautam, M.~Hanada, A.~Jevicki and C.~Peng, \emph{{Matrix entanglement}},
  \href{https://doi.org/10.1007/JHEP01(2023)003}{\emph{JHEP} {\bfseries 01}
  (2023) 003} [\href{https://arxiv.org/abs/2204.06472}{{\ttfamily
  2204.06472}}].

\bibitem{ZhangPeng2025GaugingComplexSYK}
Z.~Zhang and C.~Peng, \emph{{Gauging the complex SYK model}},
  \href{https://doi.org/10.1007/JHEP08(2025)217}{\emph{JHEP} {\bfseries 08}
  (2025) 217} [\href{https://arxiv.org/abs/2502.18595}{{\ttfamily
  2502.18595}}].

\bibitem{derksen2015computational}
H.~Derksen and G.~Kemper, \emph{Computational invariant theory}, Springer
  (2015).

\bibitem{KochGhoshVanZyl:2025Fortuity}
R.~de~Mello~Koch, A.~Ghosh and H.J.R.~Van~Zyl, \emph{Bosonic fortuity in vector
  models}, \href{https://doi.org/10.1007/JHEP06(2025)246}{\emph{JHEP}
  {\bfseries 06} (2025) 246}
  [\href{https://arxiv.org/abs/2504.14181}{{\ttfamily 2504.14181}}].

\bibitem{BhattacharyyaKochStephanou:2008Product}
R.~Bhattacharyya, R.~de~Mello~Koch and M.~Stephanou, \emph{Exact
  multi-restricted {Schur} polynomial correlators},
  \href{https://doi.org/10.1088/1126-6708/2008/06/101}{\emph{JHEP} {\bfseries
  06} (2008) 101} [\href{https://arxiv.org/abs/0805.3025}{{\ttfamily
  0805.3025}}].

\bibitem{KochGossmanTribelhorn:2017Tensor}
R.~de~Mello~Koch, D.~Gossman and L.~Tribelhorn, \emph{Gauge invariants,
  correlators and holography in bosonic and fermionic tensor models},
  \href{https://doi.org/10.1007/JHEP09(2017)011}{\emph{JHEP} {\bfseries 09}
  (2017) 011} [\href{https://arxiv.org/abs/1707.01455}{{\ttfamily
  1707.01455}}].

\bibitem{razmyslov1974trace}
J.P.~Razmyslov, \emph{Trace identities of full matrix algebras over a field of
  characteristic zero}, {\emph{Mathematics of the USSR-Izvestiya} {\bfseries 8}
  (1974) 727}.

\bibitem{berele1988trace}
A.~Berele, \emph{Trace identities and z/2z-graded invariants},
  {\emph{Transactions of the American Mathematical Society} (1988) 581}.

\bibitem{Ambrozinski2014ThreeColors}
Z.~Ambrozi{\'n}ski, \emph{{$D=4$} supersymmetric {Yang--Mills} quantum
  mechanics with three colors},
  \href{https://arxiv.org/abs/1409.7435}{{\ttfamily 1409.7435}}.

\bibitem{KochJevickiYoon:2026Bilocal}
R.~de~Mello~Koch, A.~Jevicki and J.~Yoon, \emph{Finite {$N$} {Hilbert} spaces
  of bilocal holography},
  \href{https://doi.org/10.1007/JHEP07(2026)084}{\emph{JHEP} {\bfseries 07}
  (2026) 084} [\href{https://arxiv.org/abs/2602.20788}{{\ttfamily
  2602.20788}}].

\bibitem{AhnEtAl:2026Bilocal}
B.~Ahn, R.~de~Mello~Koch, V.~Garg, A.~Jevicki and J.~Yoon, \emph{Finite-{$N$}
  operator algebras and the {Hilbert} space of bilocal holography},
  \href{https://doi.org/10.1007/JHEP11(2026)077}{\emph{JHEP} {\bfseries 11}
  (2026) 077} [\href{https://arxiv.org/abs/2607.04143}{{\ttfamily
  2607.04143}}].

\bibitem{eisenbud2013commutative}
D.~Eisenbud, \emph{Commutative algebra: with a view toward algebraic geometry},
  Springer Science \& Business Media (2013).

\bibitem{weibel1994introduction}
C.A.~Weibel, \emph{An introduction to homological algebra}, no.~38 in Cambridge
  Studies in Advanced Mathematics, Cambridge University Press (1994),
  \href{https://doi.org/10.1017/CBO9781139644136}{10.1017/CBO9781139644136}.

\bibitem{teranishi1988hilbert}
Y.~Teranishi, \emph{The {Hilbert} series of rings of matrix concomitants},
  {\emph{Nagoya Mathematical Journal} {\bfseries 111} (1988) 143}.

\bibitem{DhontCassamChenaiPatras2021Molien}
G.~Dhont, P.~Cassam-Chena{\"i} and F.~Patras, \emph{Molien generating functions
  and integrity bases for the action of the {$SO(3)$} and {$O(3)$} groups on a
  set of vectors}, \href{https://doi.org/10.1007/s10910-021-01277-9}{\emph{J.
  Math. Chem.} {\bfseries 59} (2021) 2294}
  [\href{https://arxiv.org/abs/1511.01311}{{\ttfamily 1511.01311}}].

\bibitem{Ydri2026Molien}
B.~Ydri, \emph{{Molien--Weyl} singlet counting and {BFSS}$_2$--factorization in
  {Gaussian} matrix quantum mechanics},
  \href{https://arxiv.org/abs/2605.04621}{{\ttfamily 2605.04621}}.

\bibitem{samSnowdenWeyman2013littlewood}
S.V.~Sam, A.~Snowden and J.~Weyman, \emph{Homology of {Littlewood} complexes},
  \href{https://doi.org/10.1007/s00029-013-0119-5}{\emph{Selecta Mathematica}
  {\bfseries 19} (2013) 655} [\href{https://arxiv.org/abs/1209.3509}{{\ttfamily
  1209.3509}}].

\bibitem{bereleHookMatrix}
A.~Berele, \emph{Using hook {Schur} functions to compute matrix cocharacters},
  \href{https://doi.org/10.1080/00927872.2011.630711}{\emph{Communications in
  Algebra} {\bfseries 41} (2013) 1123}
  [\href{https://arxiv.org/abs/1011.1639}{{\ttfamily 1011.1639}}].

\bibitem{teranishi1986ring}
Y.~Teranishi, \emph{The ring of invariants of matrices}, {\emph{Nagoya
  Mathematical Journal} {\bfseries 104} (1986) 149}.

\bibitem{bruns3910}
W.~Bruns and J.~Herzog, \emph{Cohen--Macaulay Rings}, vol.~39 of
  \emph{Cambridge Studies in Advanced Mathematics}, Cambridge University Press,
  revised~ed. (1998),
  \href{https://doi.org/10.1017/CBO9780511608681}{10.1017/CBO9780511608681}.

\bibitem{mumford1994geometric}
D.~Mumford, J.~Fogarty and F.~Kirwan, \emph{Geometric invariant theory},
  vol.~34, Springer Science \& Business Media (1994).

\bibitem{le1990semisimple}
L.~Le~Bruyn and C.~Procesi, \emph{Semisimple representations of quivers},
  {\emph{Transactions of the American Mathematical Society} {\bfseries 317}
  (1990) 585}.

\bibitem{stanley1996combinatorics}
R.P.~Stanley, \emph{Combinatorics and commutative algebra}, vol.~41 of
  \emph{Progress in Mathematics}, Birkh{\"a}user, 2~ed. (1996),
  \href{https://doi.org/10.1007/b139094}{10.1007/b139094}.

\bibitem{itoh2016invariant}
M.~Itoh, \emph{Invariant theory in exterior algebras and amitsur--levitzki type
  theorems}, {\emph{Advances in Mathematics} {\bfseries 288} (2016) 679}.

\bibitem{kostant1963lie}
B.~Kostant, \emph{Lie group representations on polynomial rings},
  {\emph{American Journal of Mathematics} {\bfseries 85} (1963) 327}.

\bibitem{Korcyl2010Bricks}
P.~Korcyl, \emph{Recursive approach to supersymmetric quantum mechanics for
  arbitrary fermion occupation number}, {\emph{Acta Phys. Polon. B} {\bfseries
  41} (2010) 795} [\href{https://arxiv.org/abs/0912.5265}{{\ttfamily
  0912.5265}}].

\bibitem{Lavicka2019Semistable}
R.~L{\'a}vi{\v c}ka, \emph{Separation of variables in the semistable range},
  in \emph{Topics in Clifford Analysis}, pp.~395--403, Springer (2019),
  \href{https://doi.org/10.1007/978-3-030-23854-4_19}{DOI}
  [\href{https://arxiv.org/abs/1902.02555}{{\ttfamily 1902.02555}}].

\bibitem{Stanley1979Combinatorics}
R.P.~Stanley, \emph{Combinatorics and invariant theory}, {\emph{Proc. Sympos.
  Pure Math.} {\bfseries 34} (1979) 345}.

\bibitem{vanDenBergh1989trace}
M.~Van~den Bergh, \emph{Trace rings of generic matrices are {Cohen--Macaulay}},
  \href{https://doi.org/10.1090/S0894-0347-1989-1001850-7}{\emph{Journal of the
  American Mathematical Society} {\bfseries 2} (1989) 775}.

\bibitem{stanley1978hilbert}
R.P.~Stanley, \emph{Hilbert functions of graded algebras}, {\emph{Advances in
  Mathematics} {\bfseries 28} (1978) 57}.

\bibitem{brionDixmier1991}
M.~Brion and J.~Dixmier, \emph{Comportement asymptotique des dimensions des
  covariants}, \href{https://doi.org/10.24033/bsmf.2165}{\emph{Bulletin de la
  Soci{\'e}t{\'e} Math{\'e}matique de France} {\bfseries 119} (1991) 217}.

\bibitem{brion1993modules}
M.~Brion, \emph{Sur les modules de covariants},
  \href{https://doi.org/10.24033/asens.1665}{\emph{Annales scientifiques de
  l'{\'E}cole Normale Sup{\'e}rieure} {\bfseries 26} (1993) 1}.

\bibitem{fulton2013representation}
W.~Fulton and J.~Harris, \emph{Representation theory: a first course}, Springer
  Science \& Business Media (2013).

\bibitem{koszul1950homologie}
J.-L.~Koszul, \emph{Homologie et cohomologie des algebres de lie},
  {\emph{Bulletin de la Soci{\'e}t{\'e} Math{\'e}matique de France} {\bfseries
  78} (1950) 65}.

\bibitem{reeder1997exterior}
M.~Reeder, \emph{Exterior powers of the adjoint representation},
  {\emph{Canadian Journal of Mathematics} {\bfseries 49} (1997) 133}.

\bibitem{hesselink1980nullcone}
W.H.~Hesselink, \emph{Characters of the nullcone}, {\emph{Mathematische
  Annalen} {\bfseries 252} (1980) 179}.

\bibitem{kato1982spherical}
S.-i.~Kato, \emph{Spherical functions and aq-analogue of kostant's weight
  multiplicity formula}, {\emph{Inventiones mathematicae} {\bfseries 66} (1982)
  461}.

\bibitem{Kinney:2005ej}
J.~Kinney, J.M.~Maldacena, S.~Minwalla and S.~Raju, \emph{{An Index for 4
  dimensional super conformal theories}},
  \href{https://doi.org/10.1007/s00220-007-0258-7}{\emph{Commun. Math. Phys.}
  {\bfseries 275} (2007) 209}
  [\href{https://arxiv.org/abs/hep-th/0510251}{{\ttfamily hep-th/0510251}}].

\bibitem{Szego1975Orthogonal}
G.~Szeg{\H{o}}, \emph{Orthogonal Polynomials}, vol.~23 of \emph{American
  Mathematical Society Colloquium Publications}, American Mathematical Society,
  Providence, RI, 4~ed. (1975).

\bibitem{Koch:2008Geometries}
R.~de~Mello~Koch, \emph{Geometries from {Young} diagrams},
  \href{https://doi.org/10.1088/1126-6708/2008/11/061}{\emph{JHEP} {\bfseries
  11} (2008) 061} [\href{https://arxiv.org/abs/0806.0685}{{\ttfamily
  0806.0685}}].

\bibitem{KochHuangTribelhorn:2018LLM}
R.~de~Mello~Koch, J.-H.~Huang and L.~Tribelhorn, \emph{Exciting {LLM}
  geometries}, \href{https://doi.org/10.1007/JHEP07(2018)146}{\emph{JHEP}
  {\bfseries 07} (2018) 146}
  [\href{https://arxiv.org/abs/1806.06586}{{\ttfamily 1806.06586}}].

\bibitem{Filev:2015bfss}
V.G.~Filev and D.~O'Connor, \emph{The {BFSS} model on the lattice},
  \href{https://doi.org/10.1007/JHEP05(2016)167}{\emph{JHEP} {\bfseries 05}
  (2016) 167} [\href{https://arxiv.org/abs/1506.01366}{{\ttfamily
  1506.01366}}].

\bibitem{HaddadYdri:2022Gaussian}
A.~Haddad and B.~Ydri, \emph{{Monte-Carlo} simulation of the {Gaussian BFSS}
  matrix model at large number of dimensions},
  \href{https://arxiv.org/abs/2209.14696}{{\ttfamily 2209.14696}}.

\bibitem{BerkowitzEtAl:2018Gauged}
E.~Berkowitz, M.~Hanada, E.~Rinaldi and P.~Vranas, \emph{Gauged and ungauged:
  {A} nonperturbative test},
  \href{https://doi.org/10.1007/JHEP06(2018)124}{\emph{JHEP} {\bfseries 06}
  (2018) 124} [\href{https://arxiv.org/abs/1802.02985}{{\ttfamily
  1802.02985}}].

\bibitem{PateloudisEtAl:2022BMN}
S.~Pateloudis, G.~Bergner, N.~Bodendorfer, M.~Hanada, E.~Rinaldi and
  A.~Sch{\"a}fer, \emph{Nonperturbative test of the {Maldacena--Milekhin}
  conjecture for the {BMN} matrix model},
  \href{https://doi.org/10.1007/JHEP08(2022)178}{\emph{JHEP} {\bfseries 08}
  (2022) 178} [\href{https://arxiv.org/abs/2205.06098}{{\ttfamily
  2205.06098}}].

\bibitem{ChoiEtAl:2018Large}
S.~Choi, J.~Kim, S.~Kim and J.~Nahmgoong, \emph{Large {AdS} black holes from
  {QFT}}, \href{https://doi.org/10.1007/s40042-026-01671-z}{\emph{J. Korean
  Phys. Soc.} (2026) } [\href{https://arxiv.org/abs/1810.12067}{{\ttfamily
  1810.12067}}].

\bibitem{BeniniMilan:2020Black}
F.~Benini and E.~Milan, \emph{Black holes in {4d} {$\mathcal{N}=4$}
  super-{Yang--Mills}},
  \href{https://doi.org/10.1103/PhysRevX.10.021037}{\emph{Phys. Rev. X}
  {\bfseries 10} (2020) 021037}
  [\href{https://arxiv.org/abs/1812.09613}{{\ttfamily 1812.09613}}].

\bibitem{AgarwalEtAl:2021Indices}
P.~Agarwal, S.~Choi, J.~Kim, S.~Kim and J.~Nahmgoong, \emph{{AdS} black holes
  and finite {$N$} indices},
  \href{https://doi.org/10.1103/PhysRevD.103.126006}{\emph{Phys. Rev. D}
  {\bfseries 103} (2021) 126006}
  [\href{https://arxiv.org/abs/2005.11240}{{\ttfamily 2005.11240}}].

\bibitem{GaiottoLee:2021Giant}
D.~Gaiotto and J.H.~Lee, \emph{The giant graviton expansion},
  \href{https://arxiv.org/abs/2109.02545}{{\ttfamily 2109.02545}}.

\bibitem{Murthy:2022Giant}
S.~Murthy, \emph{Unitary matrix models, free fermion ensembles, and the giant
  graviton expansion},  \href{https://arxiv.org/abs/2202.06897}{{\ttfamily
  2202.06897}}.

\bibitem{LiuRajappa:2022Giant}
J.T.~Liu and N.J.~Rajappa, \emph{Finite-$n$ indices and the giant graviton
  expansion},  \href{https://arxiv.org/abs/2212.05408}{{\ttfamily 2212.05408}}.

\bibitem{Lee2024tracevacua}
J.H.~Lee, \emph{Trace relations and open string vacua},
  \href{https://doi.org/10.1007/JHEP02(2024)224}{\emph{JHEP} {\bfseries 02}
  (2024) 224} [\href{https://arxiv.org/abs/2312.00242}{{\ttfamily
  2312.00242}}].

\bibitem{CaputaKoch:2025Trace}
P.~Caputa and R.~de~Mello~Koch, \emph{Gauge invariants at arbitrary {$N$} and
  trace relations}, \href{https://doi.org/10.1007/JHEP12(2025)165}{\emph{JHEP}
  {\bfseries 12} (2025) 165}
  [\href{https://arxiv.org/abs/2509.05834}{{\ttfamily 2509.05834}}].

\bibitem{GaikwadEtAl:2025Double}
A.~Gaikwad, T.~Kibe, S.~van Leuven and K.~Mathieson, \emph{To gauge or to
  double gauge? {Matrix} models, global symmetry, and black hole cohomologies},
  \href{https://doi.org/10.1007/JHEP05(2026)133}{\emph{JHEP} {\bfseries 05}
  (2026) 133} [\href{https://arxiv.org/abs/2512.02103}{{\ttfamily
  2512.02103}}].

\bibitem{Choi:2023znd}
S.~Choi, S.~Kim, E.~Lee, S.~Lee and J.~Park, \emph{{Towards quantum black hole
  microstates}}, \href{https://doi.org/10.1007/JHEP11(2023)175}{\emph{JHEP}
  {\bfseries 11} (2023) 175}
  [\href{https://arxiv.org/abs/2304.10155}{{\ttfamily 2304.10155}}].

\bibitem{KimLeeLeeSong2026cohomologies}
S.~Kim, J.~Lee, S.~Lee and J.~Song, \emph{Black hole cohomologies in
  \(\mathcal{N}=4\) {SYM}},  \href{https://arxiv.org/abs/2610.20340}{{\ttfamily
  2610.20340}}.

\bibitem{deMelloKoch:2024pcs}
R.~de~Mello~Koch, M.~Kim, S.~Kim, J.~Lee and S.~Lee, \emph{{Brane-fused black
  hole operators}}, \href{https://doi.org/10.1007/JHEP07(2025)216}{\emph{JHEP}
  {\bfseries 07} (2025) 216}
  [\href{https://arxiv.org/abs/2412.08695}{{\ttfamily 2412.08695}}].

\bibitem{Feng:2007ur}
B.~Feng, A.~Hanany and Y.-H.~He, \emph{{Counting gauge invariants: The
  Plethystic program}},
  \href{https://doi.org/10.1088/1126-6708/2007/03/090}{\emph{JHEP} {\bfseries
  03} (2007) 090} [\href{https://arxiv.org/abs/hep-th/0701063}{{\ttfamily
  hep-th/0701063}}].

\bibitem{molien1897invarianten}
T.~Molien, \emph{{\"U}ber die invarianten der linearen substitutionsgruppen},
  {\emph{Sitzungsberichte der K{\"o}niglich Preussischen Akademie der
  Wissenschaften zu Berlin} (1897) 1152}.

\bibitem{Weyl1926Darstellungstheorie}
H.~Weyl, \emph{{Zur Darstellungstheorie und Invariantenabz{\"a}hlung der
  Projektiven, der Komplex- und der Drehungsgruppe}},
  \href{https://doi.org/10.1007/BF02565334}{\emph{Acta Mathematica} {\bfseries
  48} (1926) 255}.

\bibitem{dhokovic2007poincare}
D.{\v{Z}}.~{\DH}okovi{\'c}, \emph{Poincar{\'e} series of some pure and mixed
  trace algebras of two generic matrices}, {\emph{Journal of Algebra}
  {\bfseries 309} (2007) 654}.

\bibitem{berele2023denominators}
A.~Berele, \emph{Denominators for one variable poincar{\'e} series of generic
  matrices}, {\emph{Journal of Algebra} {\bfseries 618} (2023) 195}.

\bibitem{BereleStembridge1999Denominators}
A.~Berele and J.R.~Stembridge, \emph{Denominators for the {Poincar{\'e}} series
  of invariants of small matrices},
  \href{https://doi.org/10.1007/BF02785575}{\emph{Israel J. Math.} {\bfseries
  114} (1999) 157}.

\bibitem{lopatin2007invariant}
A.~Lopatin, \emph{The invariant ring of triples of 3x3 matrices over a field of
  arbitrary characteristic}, {\emph{arXiv preprint arXiv:0704.2410} (2007) }
  [\href{https://arxiv.org/abs/0704.2410}{{\ttfamily 0704.2410}}].

\bibitem{Dixmier1985Series}
J.~Dixmier, \emph{Quelques r{\'e}sultats et conjectures concernant les
  s{\'e}ries de {Poincar{\'e}} des invariants des formes binaires},  in
  \emph{S{\'e}minaire d'Alg{\`e}bre Paul Dubreil et Marie-Paule Malliavin},
  vol.~1146 of \emph{Lecture Notes in Mathematics}, pp.~127--160, Springer
  (1985), \href{https://doi.org/10.1007/BFb0074537}{DOI}.

\bibitem{Kemper1998Criteria}
G.~Kemper, \emph{Computational invariant theory}, {\emph{Queen's Papers in Pure
  and Applied Mathematics} {\bfseries 114} (1998) 5}.

\bibitem{BrouwerDraismaPopoviciu2015Degrees}
A.E.~Brouwer, J.~Draisma and M.~Popoviciu, \emph{The degrees of a system of
  parameters of the ring of invariants of a binary form},
  \href{https://doi.org/10.1007/s00031-015-9335-8}{\emph{Transform. Groups}
  {\bfseries 20} (2015) 953}.

\bibitem{derksen2005universal}
H.~Derksen, \emph{Universal denominators of {Hilbert} series},
  \href{https://doi.org/10.1016/j.jalgebra.2004.10.029}{\emph{Journal of
  Algebra} {\bfseries 285} (2005) 586}
  [\href{https://arxiv.org/abs/math/0305111}{{\ttfamily math/0305111}}].

\bibitem{hoge2012presentation}
T.~Hoge, \emph{A presentation of the trace algebra of three 3$\times$ 3
  matrices}, {\emph{Journal of Algebra} {\bfseries 358} (2012) 257}
  [\href{https://arxiv.org/abs/1104.0904}{{\ttfamily 1104.0904}}].

\bibitem{apostol1976analytic}
T.M.~Apostol, \emph{Introduction to Analytic Number Theory}, Undergraduate
  Texts in Mathematics, Springer, New York (1976),
  \href{https://doi.org/10.1007/978-1-4757-5579-4}{10.1007/978-1-4757-5579-4}.

\bibitem{Bedats2024Nonstable}
D.~Be{\v d}at{\v s}, \emph{Separation of variables for scalar-valued
  polynomials in the non-stable range},
  \href{https://doi.org/10.1016/j.jalgebra.2024.04.013}{\emph{J. Algebra}
  {\bfseries 651} (2024) 281}
  [\href{https://arxiv.org/abs/2309.11154}{{\ttfamily 2309.11154}}].

\bibitem{EnrightWillenbring2004Howe}
T.J.~Enright and J.F.~Willenbring, \emph{Hilbert series, {Howe} duality and
  branching for classical groups},
  \href{https://doi.org/10.4007/annals.2004.159.337}{\emph{Ann. of Math.}
  {\bfseries 159} (2004) 337}.

\bibitem{vanDenBerghGraphTrace}
M.~Van~den Bergh, \emph{Explicit rational forms for the {Poincar\'e} series of
  the trace rings of generic matrices}, {\emph{Israel Journal of Mathematics}
  {\bfseries 73} (1991) 17}.

\bibitem{deLoeraSturmfelsUnimodular}
J.A.~{De Loera} and B.~Sturmfels, \emph{Algebraic unimodular counting},
  \href{https://doi.org/10.1007/s10107-003-0383-9}{\emph{Mathematical
  Programming} {\bfseries 96} (2003) 183}
  [\href{https://arxiv.org/abs/math/0104286}{{\ttfamily math/0104286}}].

\bibitem{makamMatrixSemi}
V.~Makam, \emph{Hilbert series and degree bounds for matrix (semi-)invariants},
  {\emph{Journal of Algebra} {\bfseries 454} (2016) 14}
  [\href{https://arxiv.org/abs/1510.08420}{{\ttfamily 1510.08420}}].

\bibitem{luna1973slices}
D.~Luna, \emph{Slices {\'e}tales},
  \href{https://doi.org/10.24033/msmf.110}{\emph{M{\'e}moires de la
  Soci{\'e}t{\'e} Math{\'e}matique de France} {\bfseries 33} (1973) 81}.

\bibitem{le2006etale}
L.~Le~Bruyn and C.~Procesi, \emph{{\'E}tale local structure of matrix
  invariants and concomitants},  in \emph{Algebraic Groups Utrecht 1986},
  vol.~1271 of \emph{Lecture Notes in Mathematics}, pp.~143--175, Springer,
  1987, \href{https://doi.org/10.1007/BFb0079236}{DOI}.

\bibitem{Bruns2005Conic}
W.~Bruns, \emph{Conic divisor classes over a normal monoid algebra},
  \href{https://doi.org/10.1090/conm/390/07293}{\emph{Contemp. Math.}
  {\bfseries 390} (2005) 63}
  [\href{https://arxiv.org/abs/math/0408110}{{\ttfamily math/0408110}}].

\bibitem{HerbigHerdenSeaton2020}
H.-C.~Herbig, D.~Herden and C.~Seaton, \emph{Hilbert series associated to
  symplectic quotients by {$\mathrm{SU}_2$}},
  \href{https://doi.org/10.1142/S0218196720500435}{\emph{International Journal
  of Algebra and Computation} {\bfseries 30} (2020) 1323}
  [\href{https://arxiv.org/abs/1809.07760}{{\ttfamily 1809.07760}}].

\bibitem{KraftWallach2006Nullcone}
H.~Kraft and N.R.~Wallach, \emph{On the nullcone of representations of
  reductive groups},
  \href{https://doi.org/10.2140/pjm.2006.224.119}{\emph{Pacific J. Math.}
  {\bfseries 224} (2006) 119}.

\bibitem{NISTDLMF}
{National Institute of Standards and Technology}, ``{NIST Digital Library of
  Mathematical Functions}.'' \url{https://dlmf.nist.gov/}.

\bibitem{hartshorne2013algebraic}
R.~Hartshorne, \emph{Algebraic geometry}, Springer Science \& Business Media
  (2013).

\bibitem{weyman2003cohomology}
J.~Weyman, \emph{Cohomology of vector bundles and syzygies}, vol.~149 of
  \emph{Cambridge Tracts in Mathematics}, Cambridge University Press (2003).

\bibitem{BhattacharyaRao2010Normal}
R.N.~Bhattacharya and R.R.~Rao, \emph{Normal Approximation and Asymptotic
  Expansions}, vol.~64 of \emph{Classics in Applied Mathematics}, Society for
  Industrial and Applied Mathematics, Philadelphia, PA (2010),
  \href{https://doi.org/10.1137/1.9780898719895}{10.1137/1.9780898719895}.

\bibitem{ChagantySethuraman1993Strong}
N.R.~Chaganty and J.~Sethuraman, \emph{Strong large deviation and local limit
  theorems}, \href{https://doi.org/10.1214/aop/1176989136}{\emph{The Annals of
  Probability} {\bfseries 21} (1993) 1671}.

\end{thebibliography}
\end{document}